\documentclass[11pt]{article} 

\usepackage[utf8]{inputenc}   
\usepackage{xcolor}           

\usepackage[margin=1in]{geometry} 

\usepackage{float}

\usepackage{mathtools}        
\usepackage{amsmath}          
\usepackage{amsthm}           
\usepackage{amsfonts}         
\usepackage{nicefrac}         

\usepackage{soul}             
\usepackage{paralist}
\usepackage{siunitx}          

\usepackage{placeins}

\usepackage{titlesec}

\usepackage{caption}

\newcolumntype{E}{S[table-format=2.2e-1, table-figures-uncertainty=1]}
\newcolumntype{P}{S[table-format=3.0]}  

\usepackage{upgreek}          
\usepackage{dsfont}           

\usepackage[numbers]{natbib}  
\usepackage{graphicx}         
\usepackage{subfig}           
\usepackage{multirow}         
\usepackage[linesnumbered,ruled,vlined]{algorithm2e}
\SetKwInput{KwInput}{Input}
\SetKwInput{KwOutput}{Output}
\SetKwBlock{Begin}{Begin}{end}
\SetKwFor{ForEachPar}{for each (in parallel)}{do}{end}
\usepackage{comment}          

\usepackage{authblk}          

\usepackage{hyperref}         
\usepackage{indentfirst}      

\usepackage{bm}        
\usepackage{mathrsfs}  

\usepackage{array,tabularx,booktabs}   

\newcolumntype{L}[1]{>{\raggedright\arraybackslash}p{#1}} 
\newcolumntype{C}[1]{>{\centering\arraybackslash}p{#1}}   
\newcolumntype{R}[1]{>{\raggedleft\arraybackslash}p{#1}}  

\graphicspath{ {Figures/} }

\title{Rapid Prediction of Stiffness, Strength, and Failure Modes for Stretch-Dominated Mechanical Metamaterials}
\author[1]{Lucas Stevenson\thanks{Present affiliation: Lockheed Martin, Lexington, KY 40516, USA.}}
\author[1]{Kaijie Jin\thanks{Present affiliation: Taiwan Semiconductor Manufacturing Company (TSMC), Phoenix, AZ 85083, USA.}}
\author[1]{Gavin Tincher}
\author[1]{Rayan Pasha}
\author[1]{Rong Jin}
\author[2]{Ryan Watkins}
\author[1]{Xingsheng Sun\footnote{Corresponding author: xingsheng.sun@uky.edu.}}

\affil[1]{Department of Mechanical and Aerospace Engineering, University of Kentucky, Lexington, KY 40506, USA}
\affil[2]{Jet Propulsion Laboratory, California Institute of Technology, Pasadena, CA, 91109, USA}
\date{}
\begin{document}

\maketitle
\begin{abstract}

Mechanical metamaterials based on lattice architectures offer excellent stiffness-to-weight and strength-to-weight performance, but predicting their mechanical response using conventional solid-element finite element analysis (FEA) can be computationally expensive. This work presents an efficient framework combining bar-element FEA and static limit analysis (LA) to predict the stiffness, strength, and failure behavior of stretch-dominated lattice structures under quasi-static loading. Assuming a linearly elastic-perfectly plastic base material, FEA estimates the effective Young's modulus and the onset of strut yielding or buckling, while LA predicts the global collapse strength by accounting for load redistribution among struts. The framework is verified against analytical solutions under simple and combined loading conditions and validated through uniaxial compression experiments on additively manufactured octet-truss lattices and comparisons with high-fidelity ANSYS simulations. The results demonstrate that the proposed framework achieves accuracy comparable to solid-element simulations while reducing computational cost by approximately six to seven orders of magnitude. A parametric study further investigates the effects of lattice size and loading conditions on failure mechanisms. The results reveal substantial load redistribution under uniaxial compression, while the difference between first-member failure and global collapse decreases under biaxial and triaxial compression. The proposed framework provides an efficient tool for rapid mechanical characterization, parametric studies, and design optimization of stretch-dominated mechanical metamaterials.

\end{abstract}

\section{Introduction}

Mechanical metamaterials, also known as architected materials, represent a highly promising category of lightweight materials characterized by a repeating geometric arrangement of interconnected rods, plates, or smooth surfaces, forming a porous and often three-dimensional framework. Drawing inspiration from nature, where biological systems like bones or plant cell walls exhibit lattice-like arrangements, these metamaterials manifest in diverse forms, including trusses, honeycombs, and grids. Materials used in metamaterials encompass metals, polymers, and ceramics. Consequently, the mechanical behaviors of mechanical metamaterials are influenced by both the properties of the parent material and the structural characteristics of their three dimensional microscopic unit cells. Noteworthy for their exceptional specific strength and stiffness at low relative densities (volume fractions), mechanical metamaterials are attractive for lightweight structural applications where efficient load-bearing capacity is required. Their mechanical behavior can be tailored to specific loading scenarios, making them well suited for performance-driven structural design \cite{mao2025customized,linul2026mechanical,tancognedejean2016additively}. They are also well-suited for high-strain-rate and impact-driven applications \cite{weeks2023effect,weeks2022high,portela2021supersonic,weeks2022shock}.

Among the many classes of mechanical metamaterials, truss- or rod-based lattice metamaterials are particularly attractive because their mechanical response can be directly related to the axial, bending, and buckling behavior of the constituent struts. These architectures provide a clear connection between unit-cell topology and macroscopic properties, enabling efficient design, modeling, and optimization. Depending on nodal connectivity and load-transfer paths, lattice metamaterials are commonly classified as bending-dominated or stretch-dominated. In bending-dominated lattices, external loads are mainly carried by flexural deformation of the struts, which generally leads to lower stiffness and strength at low relative densities. In contrast, stretch-dominated lattices carry loads primarily through axial tension and compression, allowing the struts to use material more efficiently. As a result, stretch-dominated lattices typically exhibit higher specific stiffness and specific strength than bending-dominated architectures at the same relative density~\cite{gibson1997cellular,deshpande2001effective,evans2001topological,wadley2006multifunctional,schaedler2016architected}. These advantages make stretch-dominated lattice metamaterials promising candidates for lightweight load-bearing components, sandwich cores, energy-absorbing structures, and impact-resistant systems. This work focuses on stretch-dominated lattice metamaterials.

Additive manufacturing (AM) and mechanical testing have played a central role in advancing the design and realization of mechanical metamaterials. AM enables the fabrication of complex three-dimensional architectures that are difficult or impossible to produce using conventional manufacturing methods, including periodic lattices, graded lattices, hierarchical architectures, and micro- or nanoscale architected materials. Techniques such as fused deposition modeling~\cite{dong2018optimizing,silva2021comparison}, digital light processing~\cite{saadi2025digital}, projection microstereolithography~\cite{zheng2012design,zheng2014ultralight}, two-photon lithography~\cite{buckmann2012tailored,bauer2014high}, direct ink writing~\cite{lewis2006direct,saadi2022direct}, and powder bed fusion~\cite{tancognedejean2016additively,yan2019lightweight,maconachie2019slm} have been widely used to fabricate metamaterials across different material systems and length scales. Mechanical testing is then required to quantify the realized properties and validate the intended design, including stiffness, strength, energy absorption, deformation modes, and failure mechanisms. Depending on the target application, these tests may include quasi-static tension and compression using universal testing machines~\cite{iso13314,saadi2025digital,tancognedejean2016additively}, micro- or nano-scale mechanical testing~\cite{zheng2014ultralight,bauer2014high}, drop-weight impact testing~\cite{mines2013drop,tancognedejean2016additively}, Kolsky-bar or split-Hopkinson-pressure-bar testing~\cite{hazeli2019microstructure, weeks2023effect, weeks2022high, weeks2022shock}, and laser-induced particle impact testing~\cite{portela2021supersonic}. Together, AM and mechanical testing form an experimental design-validation loop, in which architecture, material selection, fabrication constraints, and measured mechanical performance are iteratively connected. Detailed reviews on AM and mechanical testing of mechanical metamaterials can be found in Refs.~\cite{jiao2023mechanical,surjadi2025enabling,khan2024systematic,riaz2025review,yin2023review}.

Modeling and simulation provide a complementary pathway for understanding and designing mechanical metamaterials before costly fabrication and testing. Analytical models and scaling laws have been used to relate effective stiffness and strength to relative density, unit-cell topology, and dominant deformation mechanisms, such as stretching, bending, yielding, and buckling~\cite{gibson1997cellular,deshpande2001effective}. Finite element analysis (FEA) has become one of the most widely used tools for predicting the mechanical response of lattice metamaterials. Simplified beam- or bar-element models are commonly used for rapid estimates of effective stiffness, strength, and deformation modes because they represent the lattice as a network of one-dimensional struts with relatively low computational cost~\cite{deshpande2001effective,smith2013finite,guo2020finite,zheng2023unifying}. In contrast, high-fidelity solid-element models can resolve local stress concentrations, joint effects, contact, plasticity, buckling, and progressive failure, although at substantially higher computational cost~\cite{smith2013finite,guo2020finite,tancognedejean2016additively,maskery2018effective}. More recently, topology optimization~\cite{clausen2015topology,berger2017mechanical}, homogenization~\cite{vigliotti2012linear}, multiscale modeling~\cite{rodrigues2002hierarchical,xia2015multiscale}, and data-driven approaches~\cite{bessa2019bayesian,ha2023rapid} have been introduced to accelerate the inverse design of mechanical metamaterials with prescribed properties. However, high-fidelity simulations of large lattice systems remain computationally expensive, and their accuracy depends strongly on how well manufacturing defects, material nonlinearities, boundary conditions, and failure mechanisms are represented.

These limitations are particularly important for early-stage design, uncertainty quantification, and large-scale parametric studies~\cite{glaesener2023predicting, jin2026optimal}, where a large number of simulations are often required to explore the effects of geometry, material properties, boundary conditions, and loading paths. In addition, active learning and machine-learning workflows require large and diverse datasets for model training, validation, and iterative design improvement. Such datasets are difficult to obtain from experiments or high-fidelity solid-element simulations alone, but can be generated efficiently using low-cost simulations that still retain the essential physics of lattice deformation and failure. Predicting collapse is especially challenging: high-fidelity nonlinear FEA can, in principle, capture progressive collapse, but it requires detailed modeling of material nonlinearity, geometric instability, contact, imperfections, and failure evolution, whereas simplified beam- or bar-element FEA typically provides a first-member-failure estimate rather than a global collapse capacity. Therefore, efficient and physically interpretable computational models are needed not only for rapid mechanical characterization, but also for scalable data generation, uncertainty analysis, and design optimization. This motivates the development of a framework that combines the computational efficiency of bar-element FEA with the collapse-prediction capability of limit analysis (LA) to rapidly predict the elastic response, first-member failure, load redistribution, collapse strength, and associated failure modes of stretch-dominated lattice metamaterials.

The remainder of the paper is organized as follows. Section~\ref{sec:method} presents the proposed FEA-LA framework, including the bar-element FEA and static LA formulations, experimental procedures, and solid-element ANSYS simulations. Section~\ref{sec:result} presents the results and discussion, including verification against analytical solutions, validation against experimental measurements and ANSYS simulations, comparison of computational cost, and a parametric study of lattice size and loading condition under uniaxial, biaxial, and triaxial compression. Finally, Section~\ref{sec:summary} concludes the paper with a summary of the key findings, limitations, and future research directions.

\section{Methodology}
\label{sec:method}

\begin{figure}[htbp]
    \centering
    \includegraphics[width=0.4\textwidth]{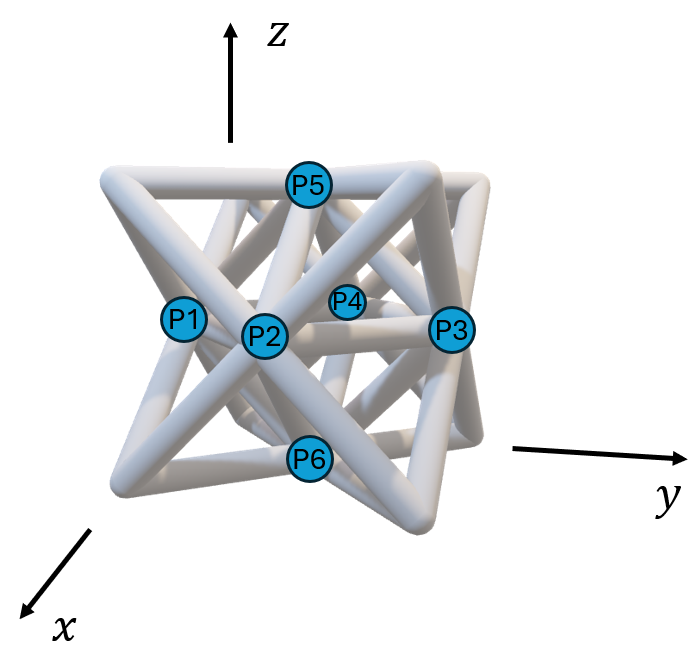}
    \caption{Octet-truss unit cell with labeled nodes.}
    \label{fig:analytical_unit_cell}
\end{figure}

This work focuses on the octet-truss lattice, a representative stretch-dominated architecture composed of periodically connected tetrahedral and octahedral units. Because loads are carried primarily through axial tension and compression of the struts, octet-truss lattices exhibit high specific stiffness and strength at low relative densities. This efficient load-transfer mechanism makes the octet-truss lattice a common benchmark for studying the mechanical response of lattice metamaterials~\cite{deshpande2001effective,gibson1997cellular,evans2001topological}. A representative unit cell of the octet-truss lattice is shown in Fig.~\ref{fig:analytical_unit_cell}, with nodes labeled P1-P6.

\subsection{Numerical Methods}

Bar-element FEA and LA are used to predict the effective mechanical properties of lattice structures, including the effective Young's modulus, yield strength, ultimate strength, and failure modes. The FEA model is used to compute the elastic response and the corresponding member axial-force distribution under prescribed macroscopic loading. LA is then used to estimate the collapse strength by identifying the largest external load that can be equilibrated by admissible internal member forces. In addition, LA provides the distribution of tensile and compressive failed members at the collapse load, thereby offering insight into the corresponding failure mode. Both approaches idealize the lattice as a network of axial-force-carrying struts, but they serve different purposes: the FEA model provides the elastic stiffness and a first-member-failure estimate, whereas LA provides a global capacity estimate that permits force redistribution at collapse.

\subsubsection{Linearly Elastic-Perfectly Plastic Idealization}
\label{sec:epp_assumption}

The lattice struts are idealized as linearly elastic-perfectly plastic members. This assumption is appropriate for the present study because the primary objective is to predict the onset of yielding, ultimate load, and collapse capacity, rather than to reproduce the full post-yield stress-strain response of the base material. For lattice structures, the effective strength is often governed by member-level mechanisms, including axial yielding, plastic collapse, and elastic instability. Neglecting strain hardening therefore provides a simplified but physically meaningful representation of the dominant strength-controlling mechanisms, which is sufficient for comparing the relative strength of different lattice designs. Similar idealizations have been widely used in the mechanics of cellular and lattice materials, where effective stiffness and collapse strength are related to the elastic deformation, plastic yielding, and buckling of the underlying struts or cell walls~\cite{gibson1997cellular,gibson1982mechanics,deshpande2001effective,evans2001topological,wadley2006multifunctional}.

In addition to tensile and compressive yielding, buckling is included as a separate compressive failure limit because lattice struts are often slender and may lose stability before reaching the material yield or ultimate strength. This treatment leads to an asymmetric member-level strength response: tensile members are primarily limited by material strength, whereas compressive members may be limited by either material strength or elastic instability. Treating yielding and buckling as competing failure mechanisms is consistent with prior studies of lattice and cellular materials, as well as classical column-stability theory~\cite{deshpande2001effective,andrews1999creep,tancognedejean2016additively,timoshenko1961theory}. Although this idealization does not explicitly resolve imperfection-sensitive post-buckling behavior or progressive degradation of individual struts, it provides a tractable and physically interpretable framework for incorporating both material yielding and buckling into axial-force-based lattice strength predictions.

\subsubsection{Finite Element Analysis Using Bar Elements}
\label{sec:fea}

The lattice structure is modeled as a three-dimensional network of interconnected struts. Each strut is represented using a bar element with three translational degrees of freedom at each node. Since the bar element carries only axial force, this model provides an axial-force-based idealization of the lattice response. The lattice is therefore idealized as a finite-dimensional structure composed of \(m\) axial-force-carrying struts and \(n\) free nodal degrees of freedom. Let \(\mathbf{u}\in\mathbb{R}^n\) denote the nodal displacement vector and \(\mathbf{f}\in\mathbb{R}^n\) denote the external force vector. The assembled finite element equilibrium equation is
\begin{equation}
\mathbf{K}\mathbf{u}=\mathbf{f},
\label{eq:global_fea_equilibrium}
\end{equation}
where \(\mathbf{K}\in\mathbb{R}^{n\times n}\) is the global stiffness matrix. Loading is applied by prescribing a displacement on the loaded surface while constraining the opposite surface. For uniaxial compression and tension, the effective strain, effective stress, and effective Young's modulus are calculated as
\begin{equation}
\varepsilon^*
=
\frac{\Delta H}{H},
\qquad
\sigma^*
=
\frac{F}{A_{\mathrm{app}}},
\qquad
E^*
=
\frac{\sigma^*}{\varepsilon^*},
\label{eq:effective_modulus}
\end{equation}
where \(H\) is the initial specimen height, \(\Delta H\) is the imposed displacement, \(F\) is the total reaction force on the loaded surface, and \(A_{\mathrm{app}}\) is the apparent cross-sectional area.

The FEA solution is used to estimate the onset of member-level failure. Under a small reference strain, the axial force in each strut is first computed as \(N_i^{(0)}\). The applied load is then scaled until the first strut reaches either its tensile material capacity or compressive capacity. The tensile and compressive capacities of strut \(i\) are defined as
\begin{equation}
N_i^\mathrm{t} = A_i\sigma_\mathrm{y},
\qquad
N_i^\mathrm{c}
=
\min\left(A_i\sigma_\mathrm{y},P_{\mathrm{cr},i}\right),
\label{eq:member_capacities}
\end{equation}
where \(A_i\) denotes the cross-sectional area and \(\sigma_\mathrm{y}\) denotes the yield strength of the base material. The Euler buckling load is given by
\begin{equation}
P_{\mathrm{cr},i}
=
\frac{\pi^2E_\text{s}I_i}{(K_il_i)^2}.
\label{eq:euler_buckling}
\end{equation}
Here, \(E_\text{s}\) is the Young's modulus of the base material, \(I_i\) is the second moment of area, \(l_i\) is the strut length, and \(K_i\) is the effective length factor representing the end-restraint condition of the strut. In this work, all struts are assumed to have uniform properties, such that \(A_i=A\), \(I_i=I\), \(l_i=l\), and \(K_i=K\), and therefore \(P_{\mathrm{cr},i}=P_\mathrm{cr}\).

For a given reference elastic solution, the member-level load factor to first failure is
\begin{equation}
\lambda_i
=
\begin{cases}
\dfrac{N_i^\mathrm{t}}{N_i^{(0)}}, & N_i^{(0)}>0,\\[8pt]
\dfrac{N_i^\mathrm{c}}{|N_i^{(0)}|}, & N_i^{(0)}<0,
\end{cases}
\label{eq:member_load_factor}
\end{equation}
where \(N_i^{(0)}>0\) denotes tension and \(N_i^{(0)}<0\) denotes compression. The macroscopic load factor to first failure is
\begin{equation}
\lambda_\mathrm{y}=\min_i\lambda_i.
\label{eq:global_load_factor}
\end{equation}
The corresponding effective yield strength is estimated as
\begin{equation}
\sigma_\mathrm{y}^*
=
\lambda_\mathrm{y}\sigma_0^*,
\label{eq:fea_strength}
\end{equation}
where \(\sigma_0^*\) is the effective stress from the reference elastic simulation. The corresponding effective yield strain is 
\begin{equation}
\varepsilon_\mathrm{y}^*
=
\frac{\sigma_\mathrm{y}^*}{E^*}.
\label{eq:fea_strain}
\end{equation}

\subsubsection{Limit Analysis Using Static Formulation}
\label{sec:limit_analysis}

LA is used to estimate the collapse strength of the lattice from a rigid-plastic structural perspective~\cite{Drucker1952Extended,Anderheggen1972Finite,Sloan1988Lower}. Classical LA can be formulated in two complementary ways: the kinematic formulation and the static formulation~\cite{Hill1950Mathematical, Krabbenhoft2005New, Nielsen2011Limit}. The kinematic formulation is based on admissible collapse mechanisms and provides an upper-bound estimate of the collapse load by minimizing the internal plastic dissipation among all compatible velocity fields. In contrast, the static formulation is based on admissible internal force fields and provides a lower-bound estimate by maximizing the load that can be equilibrated while satisfying all yield or capacity constraints. In this work, we adopt the static formulation because the lattice is represented as an axial-force-carrying strut network, for which equilibrium and member capacity constraints can be written directly in terms of the strut axial forces.  Furthermore, manufacturing-induced geometric imperfections, particularly those associated with additive manufacturing, can reduce the load-carrying capacity of lattice structures. Therefore, the conservative, equilibrium-based estimate provided by the static formulation is particularly relevant for assessing their collapse strength.

Under the linearly elastic-perfectly plastic idealization, collapse occurs when the applied load reaches the maximum value that can be equilibrated by an admissible internal force field. The compatibility and equilibrium equations of the lattice system are
\begin{equation}
\boldsymbol{\varepsilon}
=
\mathbf{B}\mathbf{u},
\qquad
\mathbf{B}^\text{T}\mathbf{N}
=
\mathbf{f},
\label{eq:compatibility_equilibrium}
\end{equation}
where \(\boldsymbol{\varepsilon}\in\mathbb{R}^m\) is the vector of strut axial strains, \(\mathbf{B}\in\mathbb{R}^{m\times n}\) is the strain-displacement matrix, and \(\mathbf{N}\in\mathbb{R}^m\) is the vector of member axial forces.

For proportional loading, the external force vector is expressed as
\begin{equation}
\mathbf{f}
=
P\hat{\mathbf{f}},
\label{eq:proportional_loading}
\end{equation}
where \(P\) is the load parameter and \(\hat{\mathbf{f}}\) is the prescribed reference loading pattern. The goal of static limit analysis is to determine the largest value of \(P\) for which there exists an internal axial-force distribution that satisfies equilibrium while remaining within the admissible member capacities.

Using the tensile and compressive capacities defined in Eq.~\eqref{eq:member_capacities}, the admissible member-force set is
\begin{equation}
\mathcal{K}
=
\left\{
\mathbf{N}\in\mathbb{R}^m:
-N_i^\text{c}
\leq
N_i
\leq
N_i^\text{t},
\quad i=1,\dots,m
\right\}.
\label{eq:admissible_force_set}
\end{equation}
This admissible set incorporates the member-level capacity constraints consistent with the elastic-perfectly plastic idealization described in Section~\ref{sec:epp_assumption}, while also accounting for compressive buckling. The static LA problem is then written as
\begin{equation}
P_\text{c}
=
\max_{P,\mathbf{N}}
\left\{
P:
\mathbf{B}^\text{T}\mathbf{N}
=
P\hat{\mathbf{f}},
\quad
\mathbf{N}\in\mathcal{K}
\right\}.
\label{eq:static_limit_analysis}
\end{equation}
This formulation gives the largest load parameter for which the applied load can be balanced by an admissible internal force field. Collapse occurs when no internal force distribution can satisfy both global equilibrium and all member-level capacity constraints.

The safe-load region can be defined as
\begin{equation}
\mathcal{S}
=
\left\{
\mathbf{f}\in\mathbb{R}^n:
\mathbf{f}
=
\mathbf{B}^\text{T}\mathbf{N},
\quad
\mathbf{N}\in\mathcal{K}
\right\}.
\label{eq:safe_load_region}
\end{equation}
The lattice is safe when the applied load vector lies inside \(\mathcal{S}\). Collapse occurs when the proportional loading path \(P\hat{\mathbf{f}}\) reaches the boundary of this region.

Because the admissible force set \(\mathcal{K}\) is defined by linear inequalities, the static LA problem can be solved as a linear programming problem:
\begin{equation}
\begin{aligned}
P_\text{c}
=
\max_{P,\mathbf{N}}
\quad & P \\
\text{s.t.}
\quad &
\mathbf{B}^\text{T}\mathbf{N}
=
P\hat{\mathbf{f}},
\\
&
-N_i^\text{c}
\leq
N_i
\leq
N_i^\text{t},
\qquad i=1,\dots,m.
\end{aligned}
\label{eq:static_lp}
\end{equation}
The optimization variables are the load parameter \(P\) and the member axial-force vector \(\mathbf{N}\). The equality constraint enforces global equilibrium, while the inequality constraints enforce the tensile and compressive capacities of every strut.

To account for the competition between material yielding and buckling, the admissible force set can be written explicitly using the buckling-corrected compressive capacity. With a uniform effective length factor \(K_i=K\), this set is
\begin{equation}
\mathcal{K}(K,\sigma_\text{y})
=
\left\{
\mathbf{N}:
-\min\left(A_i\sigma_\text{y},
\dfrac{\pi^2E_\text{s}I}{(Kl)^2}\right)
\leq
N_i
\leq
A_i\sigma_\text{y},
\quad i=1,\dots,m
\right\}.
\label{eq:capacity_set_K}
\end{equation}
The buckling-corrected static LA problem is therefore
\begin{equation}
P_\text{c}(K,\sigma_\text{y})
=
\max_{P,\mathbf{N}}
\left\{
P:
\mathbf{B}^\text{T}\mathbf{N}
=
P\hat{\mathbf{f}},
\quad
\mathbf{N}\in\mathcal{K}(K,\sigma_\text{y})
\right\}.
\label{eq:capacity_based_limit_analysis}
\end{equation}

After the collapse load parameter \(P_\text{c}\) is obtained, the corresponding external force vector is calculated from Eq.~\eqref{eq:proportional_loading}. The effective ultimate strength predicted by LA is then computed as
\begin{equation}
\sigma_{\mathrm{lim}}^*
=
\frac{F_\text{c}}{A_{\mathrm{app}}},
\label{eq:limit_strength_direct}
\end{equation}
where \(F_\text{c}\) is the total collapse force on the loaded surface. This static formulation provides a capacity-based collapse model for lattice structures with buckling-corrected strut capacities. Unlike the FEA-based first-member-failure estimate, static limit analysis permits redistribution of axial forces among members and therefore provides a global estimate of the collapse load. The active capacity constraints at the optimum also identify the failed tensile and compressive members, which can be used to characterize the predicted failure mode.

\subsubsection{Relationship Between FEA and LA}
\label{sec:fea_la_relationship}

The bar-element FEA and LA models are closely related but serve different purposes. In the FEA model, a small prescribed displacement is applied to the lattice, and the resulting reaction force and member axial forces are obtained from the elastic stiffness matrix. This calculation provides the effective Young's modulus $E^*$ and a reference axial-force distribution. The effective yield strength $\sigma_{\mathrm{y}}^*$ is then estimated by scaling this elastic solution until the first strut reaches its tensile or compressive capacity.

In contrast, LA does not rely on the elastic axial-force distribution. Instead, it searches for the largest load that can be supported by any admissible internal force field satisfying global equilibrium and all member capacity constraints. Therefore, the FEA-based strength represents a first-member-failure estimate, whereas the LA strength represents a global collapse-capacity estimate that permits redistribution of axial forces within the lattice. For the same lattice structure subjected to the same loading pattern, the collapse strength $\sigma_{\mathrm{lim}}^*$ predicted by LA is therefore expected to be greater than or equal to the FEA-based first-member-failure strength $\sigma_{\mathrm{y}}^*$, i.e.,
\begin{equation}
\sigma_{\mathrm{lim}}^* \geq \sigma_{\mathrm{y}}^* .
\label{eq:fea_la_strength_relation}
\end{equation}
This inequality reflects the fact that first-member failure does not necessarily imply global collapse, since the remaining members may still redistribute and carry additional load. 

\begin{figure}[htbp]
\centering
\includegraphics[width=0.4\textwidth]{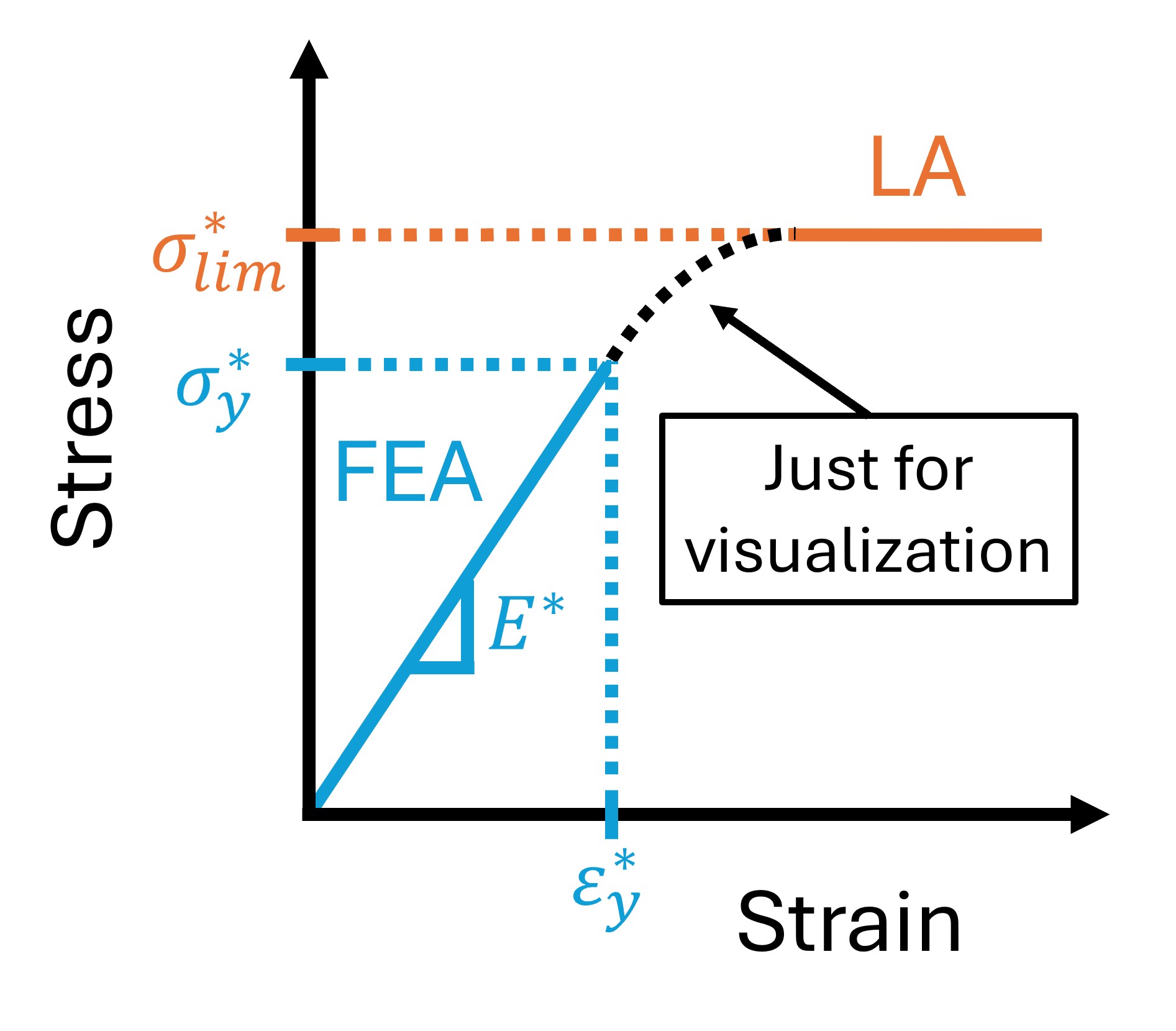}
\caption{Schematic illustration of a ``stress-strain" curve predicted by bar-element FEA and LA.}
\label{fig:intro_stress_strain}
\end{figure}

To visualize the results obtained from the proposed framework and to facilitate comparison with experimental measurements and commercial-software simulations, an illustrative ``stress-strain" curve is constructed. The linearly elastic portion of the curve is obtained from the bar-element FEA results, whereas the perfectly plastic plateau is defined using the collapse strength predicted by LA. A smooth transition is introduced between these two regimes solely for visualization purposes. A schematic illustration of this construction is shown in Fig.~\ref{fig:intro_stress_strain}.

\subsubsection{Numerical Implementation}
\label{subsec:numerical_implementation}

The proposed FEA-LA framework was implemented in MATLAB. The lattice geometry is defined by the nodal coordinates and element connectivity, with each strut represented as a two-node bar element containing three translational degrees of freedom per node. In the FEA model, the global stiffness matrix is assembled from the individual bar-element stiffness matrices. After applying the prescribed boundary conditions, the nodal displacements and member axial forces are obtained by solving the linear equilibrium equations. The effective elastic properties are then calculated from the applied displacements and reaction forces, while the first-member-failure load is determined by scaling the elastic member forces until the tensile or compressive capacity of any strut is reached.

For the LA model, a sparse equilibrium matrix is constructed using the directional cosines of each strut. The rows corresponding to constrained degrees of freedom are removed to enforce the prescribed supports. To accommodate different tensile and compressive capacities, the axial force in each strut is decomposed into two nonnegative variables representing its tensile and compressive force components. The resulting linear programming problem maximizes the external load factor while satisfying global equilibrium and all member-level capacity constraints. The compressive capacity incorporates the competition between material yielding and Euler buckling, as described in Section~\ref{sec:epp_assumption}.

The linear programming problem is solved using the \texttt{linprog} function in the MATLAB Optimization Toolbox. The default solver employs the dual-simplex algorithm, with an optimality tolerance of $10^{-7}$ and a constraint feasibility tolerance of $10^{-7}$. These default settings are retained in the present implementation. After optimization, the collapse load factor and corresponding member axial forces are extracted from the solution. The member stresses are then calculated by dividing the axial forces by their respective cross-sectional areas.

To identify struts reaching their tensile or compressive capacities, a separate relative stress-comparison tolerance of $10^{-9}$, scaled by the maximum prescribed member capacity stress or unity, whichever is larger, is employed. Struts whose computed axial stresses reach the corresponding capacity limits within this tolerance are classified as failed members. This tolerance is used only for failure identification and is independent of the convergence tolerances employed by the linear programming solver.

\subsection{Experimental Techniques}

\subsubsection{Uniaxial Compression of Lattice Specimens}

\begin{figure}[htbp]
\centering
\includegraphics[width=0.95\textwidth]{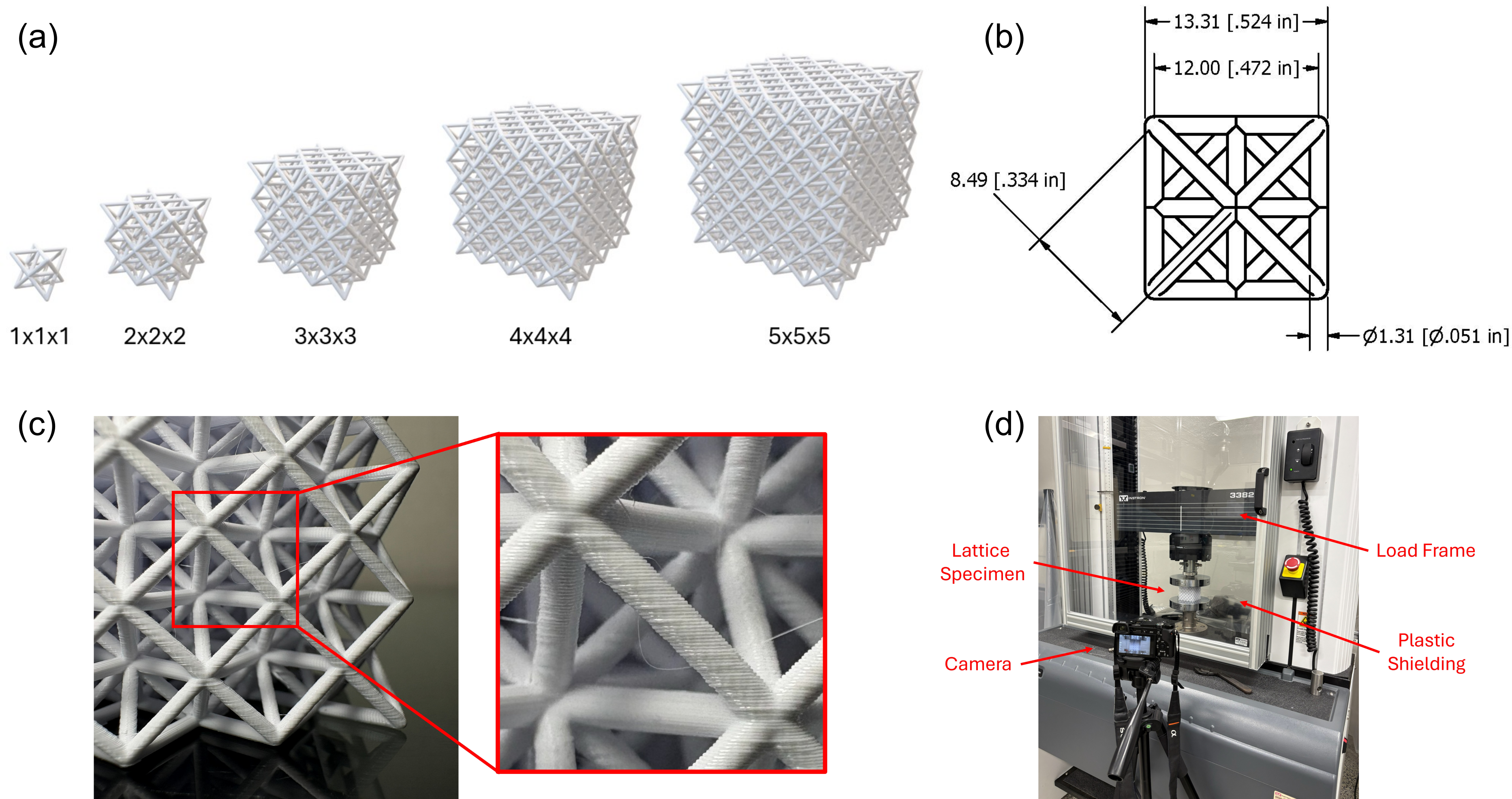}
\caption{Experimental setup for compression tests of octet-truss lattices: (a) octet-truss lattices with different number of unit cells; (b) unit cell dimensions in mm [in.]; (c) as-printed specimen quality; and (d) uniaxial compression test setup.}
\label{fig:lattices_experiment}
\end{figure}

A series of uniaxial compression experiments were conducted on 3D printed plastic octet-truss lattices to generate stress-strain data for simulation validation. There were five different lattices tested with the following numbers of unit cells: $1\times1\times1,\ 2\times2\times2,\ 3\times3\times3,\ 4\times4\times4,$ and $5\times5\times5$, as shown in Fig.~\ref{fig:lattices_experiment}(a). These sizes were selected to capture the homogenization of the effective material properties of the octet-truss lattice as the number of unit cells increases and the influence of edge effects diminishes. Each lattice was composed of struts with $l/a=13$ where $l$ and $a$ are the strut-wise length and radius, respectively. The lattices were designed such that the dimensions of one unit cell are those shown in Fig.~\ref{fig:lattices_experiment}(b). This strut aspect ratio was chosen such that buckling instability was present, and the dimensions were large enough such that the lattices could be manufactured with minimal defects. In this work, all struts are assumed to have the same radius and length.

The designed lattices were then 3D printed through fused deposition modeling (FDM) using a Bambu Lab P1S equipped with a 0.2 mm diameter nozzle. The filament used was a high quality polyethylene terephthalate glycol (PETG) from the supplier 3DXTECH. The specimens were printed with a layer height of 0.1~mm, a line width of 0.22~mm, and all struts were assigned maximum wall loops to ensure a solid cross-section, corresponding to approximately three loops per strut. No sparse infill was used. The printing speed was set to 15~mm/s, and a 5~mm brim was applied on both the outer and inner regions to improve bed adhesion. The bed temperature was maintained at 80$^{\circ}$C. The nozzle temperature was set to 255$^{\circ}$C for the first layer and 265$^{\circ}$C for the remaining layers. A flow ratio of 1.025 was used, with both the part-cooling and auxiliary fans set to 90\%. During printing, the printer lid and door were propped open to provide ventilation. 

Fig.~\ref{fig:lattices_experiment}(c) illustrates the print quality of a lattice specimen. Excellent quality was achieved with all struts intact. Digital caliper measurements of 40 randomly selected struts yielded a mean diameter of $\bar{d}=1.301$ mm and a standard deviation of $s_d=0.027$ mm. Minimal stringing was noticed, and the PETG filament was kept in a dry environment throughout the printing process to minimize moisture contamination. After printing, test specimens were placed in sealed bags with silica gel beads to keep them dry while the other specimens were printed. Once all specimens were printed, they were placed in the lab environment for 40 hours to acclimate. Note that the samples were conditioned according to procedure A outlined in ASTM standard D618-21 with an average conditioning temperature of 22$^{\circ}$C and average conditioning humidity of 57\% \cite{ASTMD618_21}. 

Uniaxial compression testing was conducted on an Instron 3382 load frame fitted with a 100 kN load cell, and followed ASTM D695-23 for testing rate, number of specimens (five), and data post processing \cite{ASTMD695_23}. Fig.~\ref{fig:lattices_experiment}(d) shows the test setup. The lattice specimens were placed between polished stainless steel platens and were allowed to expand laterally as loading was applied. The stainless-steel-PETG contact was assumed to be approximately frictionless. Loading was applied until the first peak on the load-displacement curve was achieved. The strain rate used for all specimens was $3.3\times10^{-4}\ \text{s}^{-1}$ which is considered quasi-static. All tests were videoed to allow visual analysis on deformation patterns and failure modes after testing. 

Each experiment generated a load-displacement curve with a toe region, linearly elastic region, yield point, and plastic peak. The slope of the load-displacement curve was found locally using sliding window regression with a window size of approximately 5\% of the number of displacement values recorded. The toe region was trimmed off by locating the point where the maximum slope occured, and removing all the data prior to that point. A line with the max slope was connected from this max slope point to the origin. This new load-displacement curve was then converted to an engineering stress-strain curve by using the definitions given in Eq.~(\ref{eq:effective_modulus}). The values for $H$ and $A_\text{app}$ were found from measurements of the experimental specimens with digital calipers prior to testing. Note that $H$ and $A_\text{app}$ are based on node center to node center measurements, so the caliper measurements for specimen length, width, and height were reduced by the average diameter measurement of $\bar{d}=1.301$~mm and used accordingly. 

The maximum slope of the stress-strain curve was taken as the effective Young's modulus, and the 0.2\% offset line method was utilized to compute the yield point of each specimen following ASTM D695-23. The max stress was found by finding the peak stress on the stress-strain curve. The stress-strain curves of each specimen were interpolated onto a common strain field and then averaged to generate an average stress-strain curve for each lattice type. For lattices with specimens failing at a wide range of strain values, a mean of surviving specimens approach was used to keep generating the mean curve and not get overruled by early failing specimens. 

\subsubsection{Uniaxial Tension of the Base Material}
\label{subsec:uniaxial_tension_base_mat}

\begin{figure}[htbp]
\centering
\includegraphics[width=0.95\textwidth]{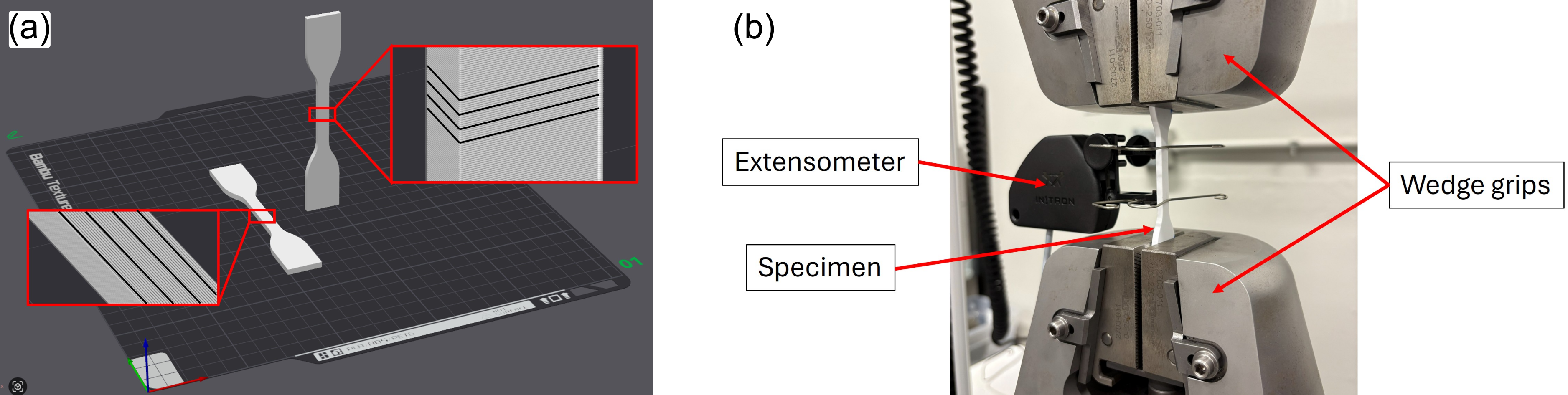}
\caption{Experimental setup for tension tests of dogbone specimens: (a) print orientations of uniaxial tension dogbone specimens; and (b) uniaxial tension test setup.}
\label{fig:dogbone_specimens}
\end{figure}

Uniaxial tension experiments were also conducted on 3D printed PETG dogbones to obtain data on the Young's modulus of the base material making up the lattices, $E_\text{s}$. The experiments followed ASTM standard D638-22 for specimen dimensions (Type IV, $1/4$ in thickness), number of specimens (five), testing rate, and data post processing \cite{ASTMD638_22}. There were two sample types as shown in Fig.~\ref{fig:dogbone_specimens}(a). One set was printed parallel to the print bed and the other printed perpendicular to the print bed. The resulting experimental data created two values for $E_\text{s}$ which are referred to as $E_{\text{s},0^{\circ}}$ and $E_{\text{s},90^{\circ}}$ for the samples printed parallel and perpendicular to the bed, respectively. The dogbone specimens were printed with the same print settings as the lattice samples. Excellent quality was achieved with negligible differences from ASTM D638-22 Type IV test-section cross sectional area for all specimens. 

Fig.~\ref{fig:dogbone_specimens}(b) shows the test setup for uniaxial tension tests. An extensometer was attached to the test section of each specimen and measured the engineering strain during the test. The testing rate for the samples printed parallel to the print bed followed that recommended in the testing standard (5 mm/min). However, a reduced crosshead rate of 1 mm/min was used for specimens printed perpendicular to the build plate to comply with ASTM D638-22 requiring failure within a 0.5-5 minute window and to mitigate the risk of premature fracture while the extensometer was attached.

Each uniaxial tension experiment generated a data set of strain values from the extensometer and load values from the load cell. The load data was converted to engineering stress by dividing by the specimen test section cross sectional area which was measured with digital calipers for each specimen. The slope of the stress-strain curve was found through linear interpolation and represents the Young's modulus of the 3D printed PETG. The five specimens tested for each sample type created Young's modulus values that were then averaged. The resulting mean values were $\bar{E}_{\text{s},0^{\circ}} = 1971.1$ MPa and $\bar{E}_{\text{s},90^{\circ}} = 1801.6$ MPa, with corresponding standard deviations of $s_{E_{\text{s},0^{\circ}}} = 4.8$ MPa and $s_{E_{\text{s},90^{\circ}}} = 36.1$ MPa. The relatively low variability within each sample group indicates good repeatability.

\subsection{Commercial ANSYS Simulations}
\label{sec:Ansys_setup}

\begin{figure}[htbp]
\centering
\subfloat[Imperfection Pattern]{
    \includegraphics[width = 0.4\textwidth]{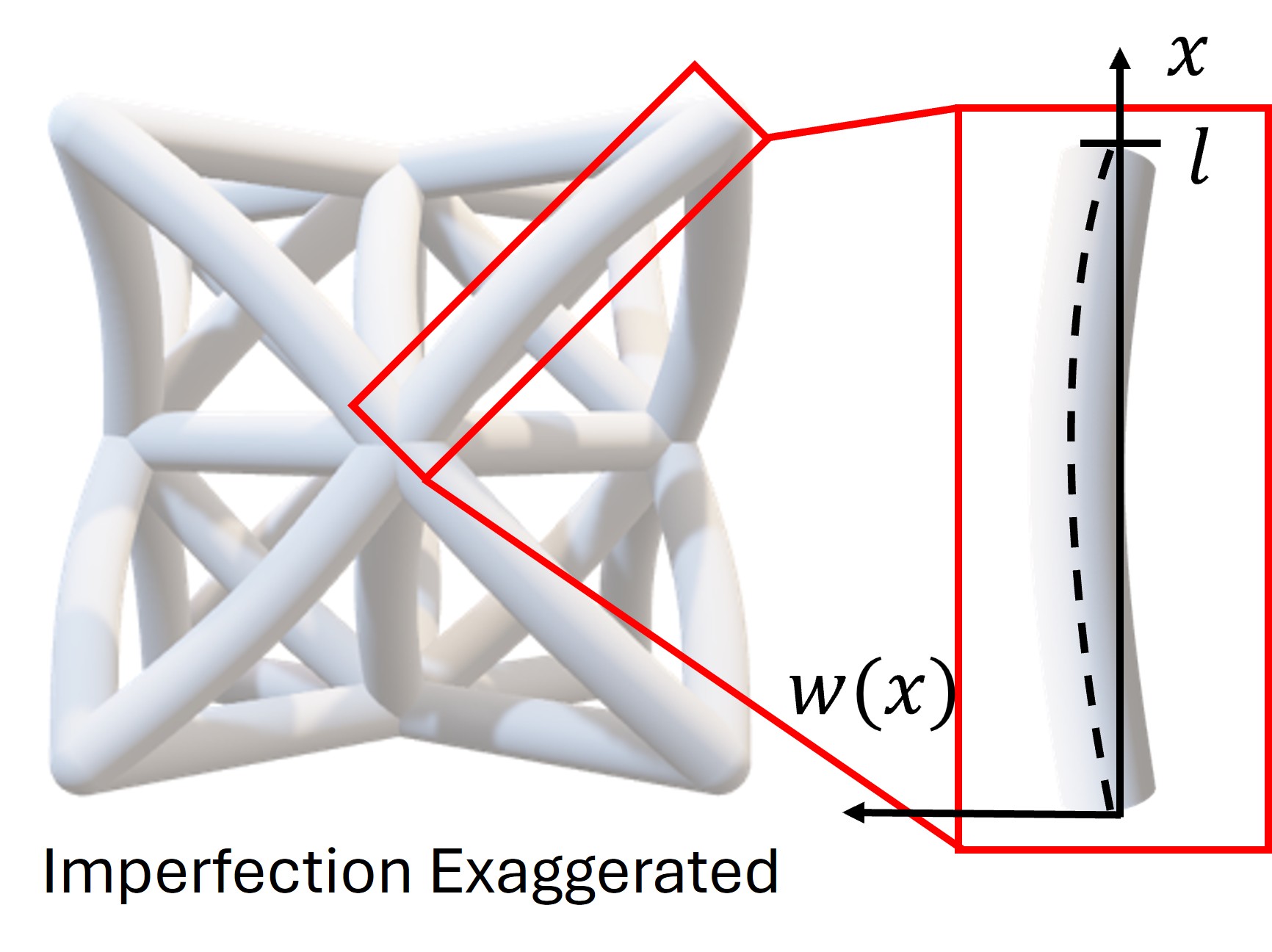}
    \label{fig:ansys_imperfection}
}
\hfill
\subfloat[Boundary Conditions]{
    \includegraphics[width = 0.55\textwidth]{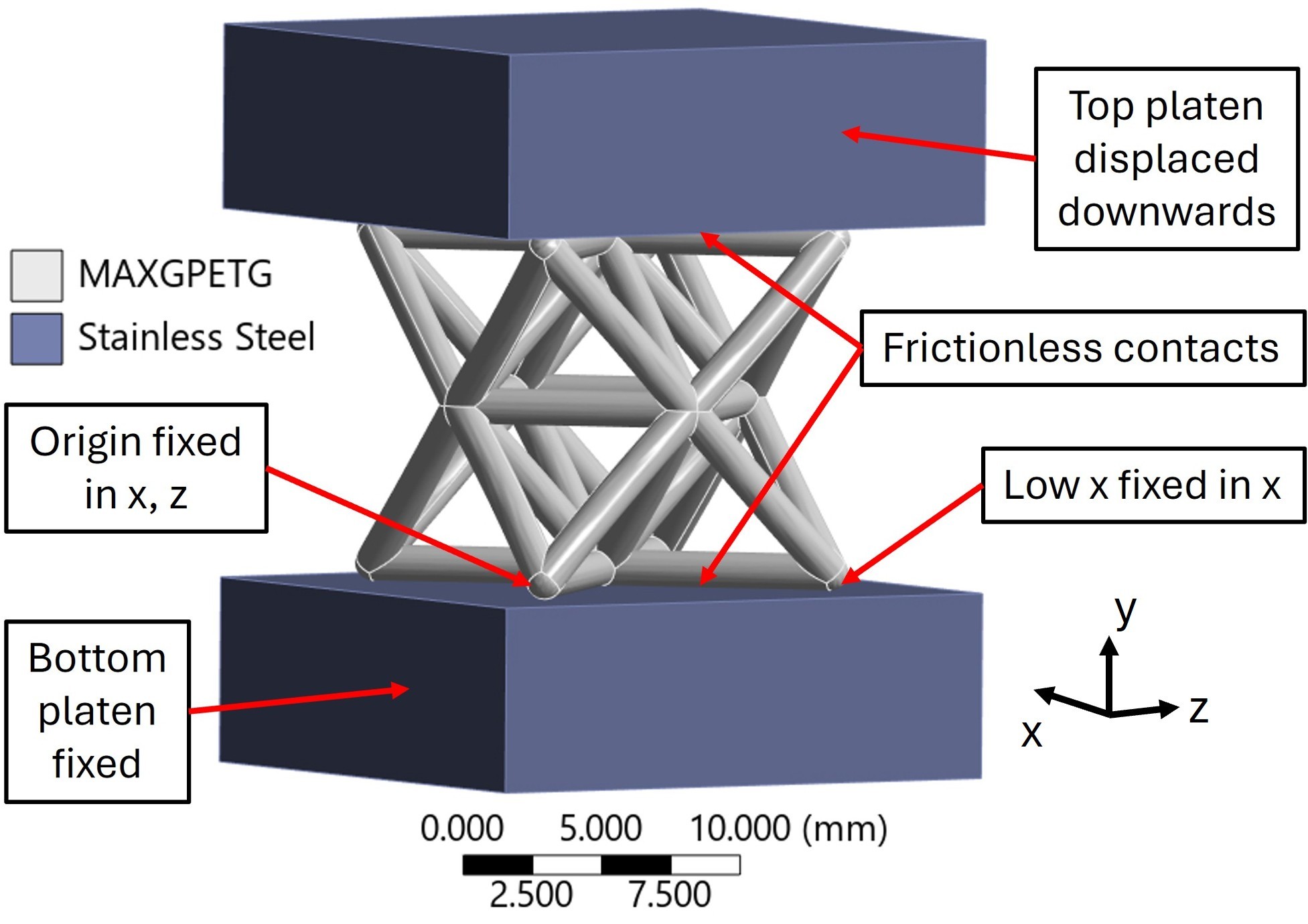}
    \label{fig:ansys_BC}
}
\caption{Simulation setup for ANSYS compression tests: (a) exaggerated imperfection pattern for one octet-truss unit cell and the imperfection shape of one strut; and (b) uniaxial compression boundary conditions for a $1\times1\times1$ octet-truss lattice.}
\label{fig:ansys_setup_1}
\end{figure}

To further verify the FEA-LA model and compare computational cost, a solid-element FEA model was run in ANSYS Mechanical 2025 R2. Each of the experimental lattices ($1\times1\times1,\ ...,\ 5\times5\times5$) were imported into ANSYS with five random imperfection patterns that ensured five unique equilibrium paths and thus five stress-strain curves that were averaged to get the overall behavior of the lattice structure independent of buckling pattern. Each strut that would likely be in compression (all except those perpendicular to the loading direction) were assigned an imperfection shape. This shape was the same one used by Despande et al.~\cite{deshpande2001effective} in their FEA simulations where the initial transverse deflection, $w$, is defined as
\begin{equation}
    w(x)=\frac{\zeta a}{2}\left[1-\cos{\frac{2\pi x}{l}}\right],
\end{equation}
where $\zeta$ is a dimensionless imperfection parameter. This parameter was set to $0.01$ which matches the choice of Deshpande et al. so that plastic limit load values are unaffected by the imperfections. Each strut with the imperfection shape was then rotated randomly about its central axis by five random angles to generate the five different lattice imperfection patterns. Fig.~\ref{fig:ansys_setup_1}(a) illustrates an exaggerated imperfection pattern for a single unit cell, as well as a single strut.

Within ANSYS Mechanical, quasi-static  and large deformation were both turned on. Two large stainless steel platens were modeled, and the contact between them and the lattice was frictionless. The stainless steel platens were modeled as deformable solids but can be considered effectively rigid due to their substantially higher stiffness than the lattice material and their relatively large thickness. The PETG lattice material was modeled as an isotropic linearly elastic-perfectly plastic material with a Young's modulus of $E_\text{s}=1886.4$ MPa and Poisson's ratio $\nu_s=0.38$~\cite{mercado2020experimental}. The Young's modulus corresponds to the average of the experimentally measured values for specimens printed in $0^{\circ}$ and $90^{\circ}$ orientations as discussed in Section~\ref{subsec:uniaxial_tension_base_mat}. For the Poisson's ratio, Deshpande et al.~\cite{deshpande2001effective} showed that variation in the base material's Poisson's ratio has a negligible effect on the octet-truss effective Young's and shear moduli. Thus, $\nu_s=0.38$ serves as a computationally stable and justified isotropic baseline for this study.
 
The boundary conditions were selected to match those used in the bar-element finite element model. The bottom corner node located nearest the origin of the principal material coordinate system was constrained in all translational degrees of freedom. To prevent rigid-body motion while avoiding overconstraint, the remaining bottom corner node with the smallest $x$-coordinate and largest $z$-coordinate was constrained in the $x$-direction only. The bottom platen was fixed, and a prescribed downward displacement was applied to the top platen to simulate uniaxial compression. The boundary conditions are shown for the $1\times1\times1$ lattice in Fig.~\ref{fig:ansys_setup_1}(b).

\begin{figure}[htbp]
\centering
\subfloat[1x1x1 Mesh]{
    \includegraphics[height = 2.2in]{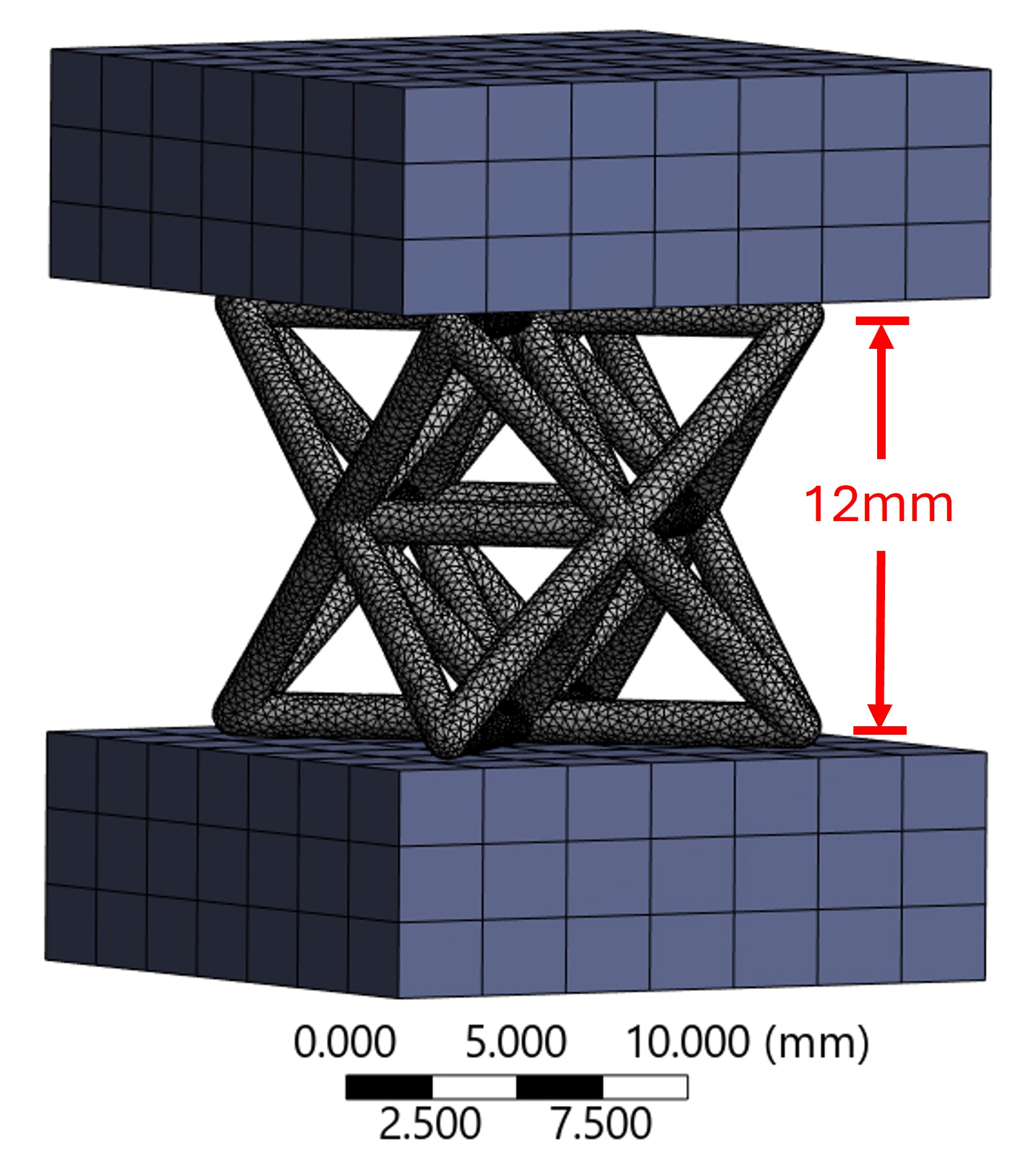}
    \label{fig:ansys_1x1x1_mesh}
}
\hfill
\subfloat[5x5x5 Mesh]{
    \includegraphics[height = 2.2in]{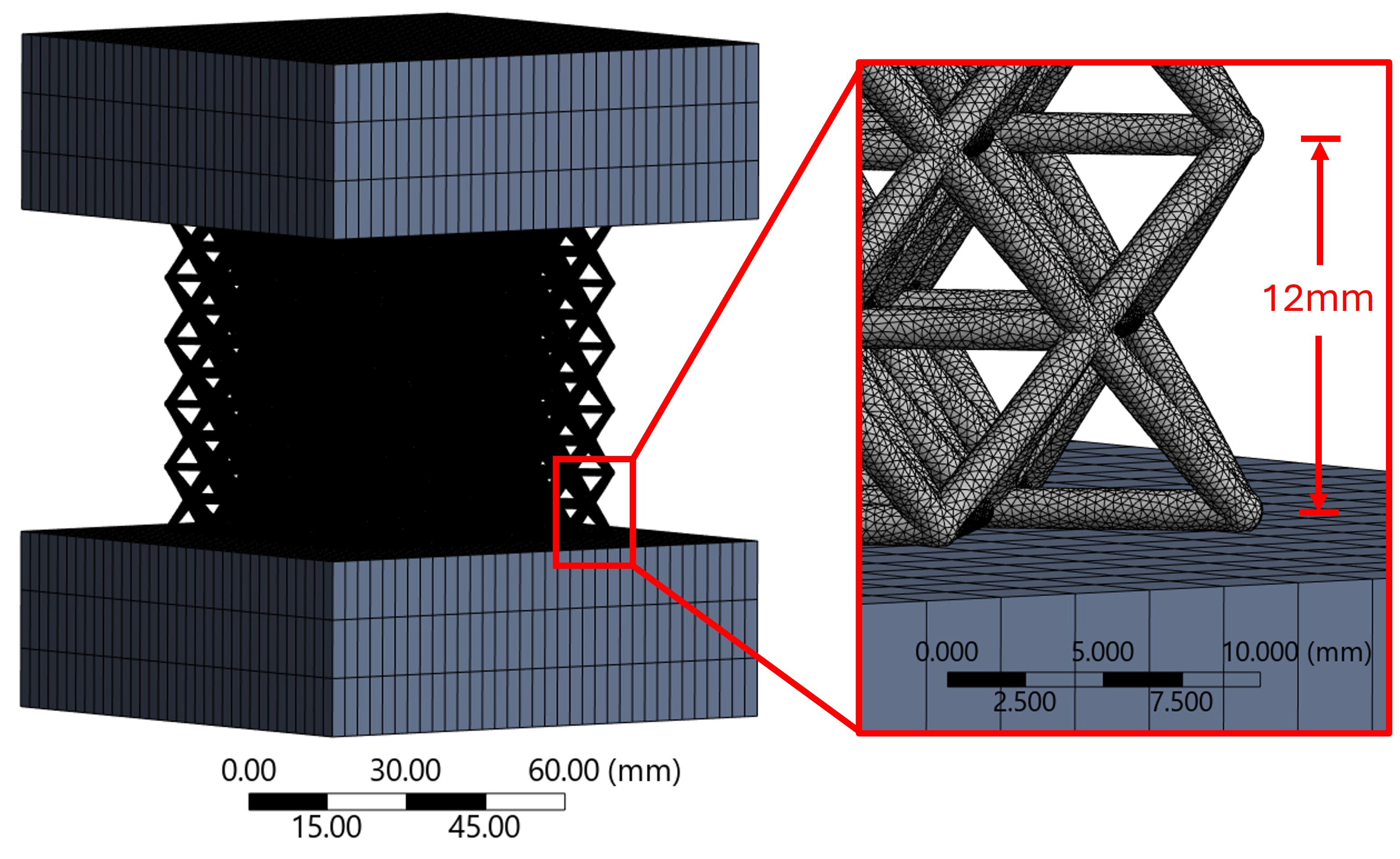}
    \label{fig:ansys_5x5x5_mesh}
}
\caption{Meshes used for ANSYS solid-element FEA: (a) a $1\times1\times1$ lattice; and (b) a $5\times5\times5$ lattice.}
\label{fig:ansys_mesh}
\end{figure}

The mesh was composed of quadratic elements with an element size of 0.3 mm for all lattices which was backed by a mesh convergence study conducted on a $1\times1\times1$ lattice. The details of this study are outlined in Appendix \ref{sec:ANSYSMeshConvergenceStudy}. The $1\times1\times1$ lattice had 178k nodes and 112.5k elements and this resolution was maintained for the larger lattices. As a result, the $5\times5\times5$ lattice had 15.5 million nodes and 9.9 million elements. These meshes are shown in Fig.~\ref{fig:ansys_mesh}.

The automatically variable timestep settings of the simulation for each lattice were: initial displacement step, 0.0012 mm; minimum displacement step, 0.00012 mm; and maximum displacement step, 0.06 mm. These values were chosen to enable larger steps during the elastic deformation of the lattices and thus lower computation cost, but they were small enough to ensure a smooth transition to the smaller displacement steps needed to compute the plastic deformation. 

\FloatBarrier
\section{Results and Discussion}
\label{sec:result}

Now that the FEA-LA model has been introduced, we verify it against analytical cases from the literature and validate it against uniaxial compression experimental data. We also compare the FEA-LA model with a solid-element model simulated using commercial software.

\subsection{Analytical Verification}

To verify the FEA-LA model, the analytical collapse solutions developed by Deshpande et al.~\cite{deshpande2001effective} for octet-truss lattices were adopted as benchmark solutions. The first solution comes from the effective elastic properties of the octet-truss lattice. A single unit cell with anti-periodic boundary conditions is modeled. The cubic symmetrical compliance matrix is given as follows~\cite{deshpande2001effective}

\begin{equation}
\begin{Bmatrix}
\varepsilon_{xx}^* \\
\varepsilon_{yy}^* \\
\varepsilon_{zz}^* \\
\gamma_{yz}^* \\
\gamma_{xz}^* \\
\gamma_{xy}^*
\end{Bmatrix}
=
\begin{bmatrix}
s_1 & -s_2 & -s_2 & 0 & 0 & 0 \\
    & s_1 & -s_2 & 0 & 0 & 0 \\
    &     & s_1 & 0 & 0 & 0 \\
\multicolumn{3}{c}{\text{sym}} & s_3 & 0 & 0 \\
    &     &     &     & s_3 & 0 \\
    &     &     &     &     & s_3
\end{bmatrix}
\begin{Bmatrix}
\sigma_{xx}^* \\
\sigma_{yy}^* \\
\sigma_{zz}^* \\
\tau_{yz}^* \\
\tau_{xz}^* \\
\tau_{xy}^*
\end{Bmatrix},
\label{eq:compliance}
\end{equation}
where $x, y, z$ are the principal material axes defined in Fig.~\ref{fig:analytical_unit_cell} and $s_1, s_2,$ and $s_3$ are three independent compliances. The analytical expressions for these compliances are given by~\cite{deshpande2001effective}
\begin{subequations}
\begin{align}
\frac{1}{s_1}
&=
\frac{2\sqrt{2}\pi}{3}
\left(\frac{a}{l}\right)^2 E_\text{s}
=
\frac{\bar{\rho}}{9}E_\text{s},
\label{eq:s1}
\\
\frac{1}{s_2}
&=
2\sqrt{2}\pi
\left(\frac{a}{l}\right)^2 E_\text{s}
=
\frac{\bar{\rho}}{3}E_\text{s},
\label{eq:s2}
\\
\frac{1}{s_3}
&=
\frac{\pi}{\sqrt{2}}
\left(\frac{a}{l}\right)^2 E_\text{s}
=
\frac{\bar{\rho}}{12}E_\text{s},
\label{eq:s3}
\end{align}
\end{subequations}
where $\bar{\rho}$ is the relative density of the lattice, i.e., ratio of the lattice density to the density of the base material.

\subsubsection{Effective Moduli and Strengths}

Considering a uniaxial tension case in \(x\)-direction, it is known that $\sigma^*_{yy}=\sigma^*_{zz}=0$, and thus using Eq.~(\ref{eq:compliance}) and Eq.~(\ref{eq:s1}), it can be found that

\begin{equation}
\varepsilon_{xx}^*=s_1\sigma_{xx}^*
\Rightarrow
E_{xx}^*=\frac{1}{s_1}
\Rightarrow
\frac{E_{xx}^*}{E_\text{s}}=\frac{\bar{\rho}}{9},
\label{eq:Exx/Es}
\end{equation}
where $E_{xx}^*$ is the effective Young's modulus of the lattice in the $x$-direction. Similarly, considering a shear case in the \(xy\)-plane and using Eq.~(\ref{eq:compliance}) and Eq.~(\ref{eq:s3}), it can be found that

\begin{equation}
\gamma_{xy}^*=s_3\tau_{xy}^*
\Rightarrow
G_{xy}^*=\frac{1}{s_3}
\Rightarrow
\frac{G_{xy}^*}{E_\text{s}}=\frac{\bar{\rho}}{12},
\label{eq:Gxy/Es}
\end{equation}
where $G_{xy}^*$ is the effective shear modulus of the lattice in the \(xy\)-plane.

\begin{figure}[htbp]
\centering

\subfloat[Uniaxial tension in $x$]{
    \includegraphics[width=0.35\textwidth]{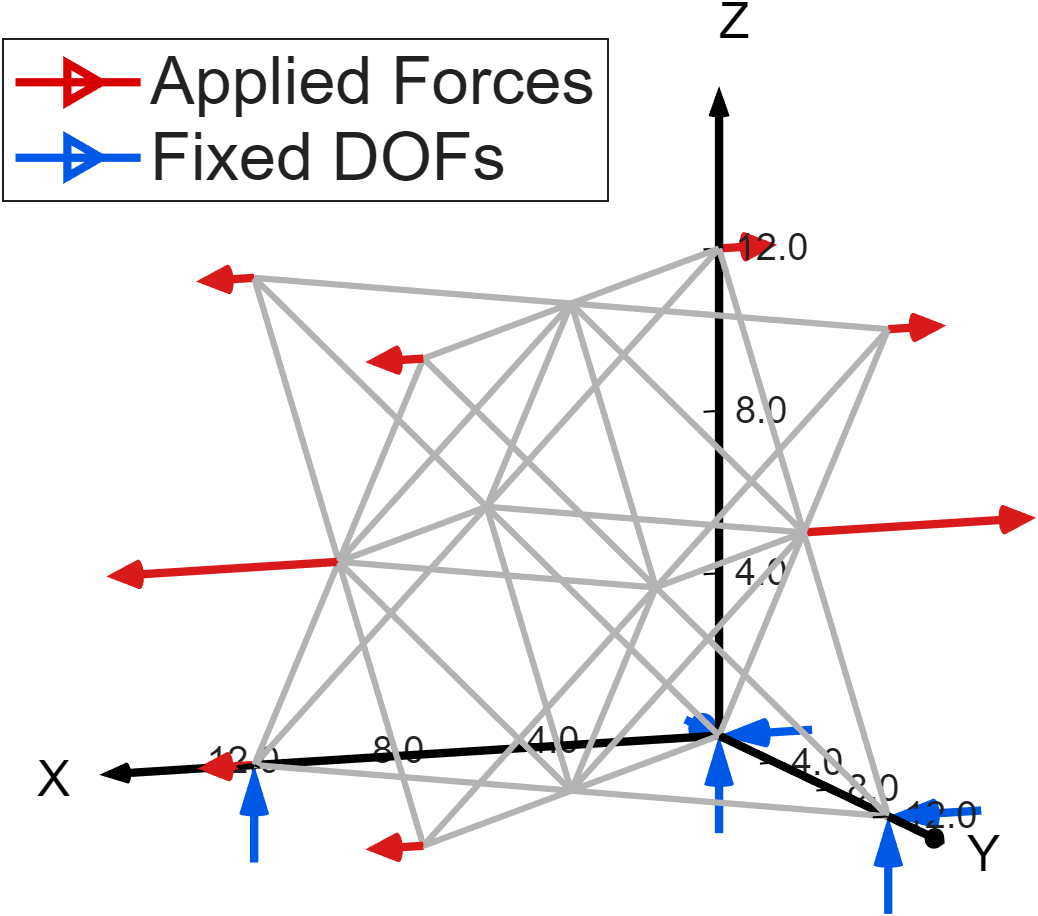}
    \label{fig:Uniaxial_x_BC}
}
\hspace{1em}
\subfloat[Shear in $xy$]{
    \includegraphics[width=0.35\textwidth]{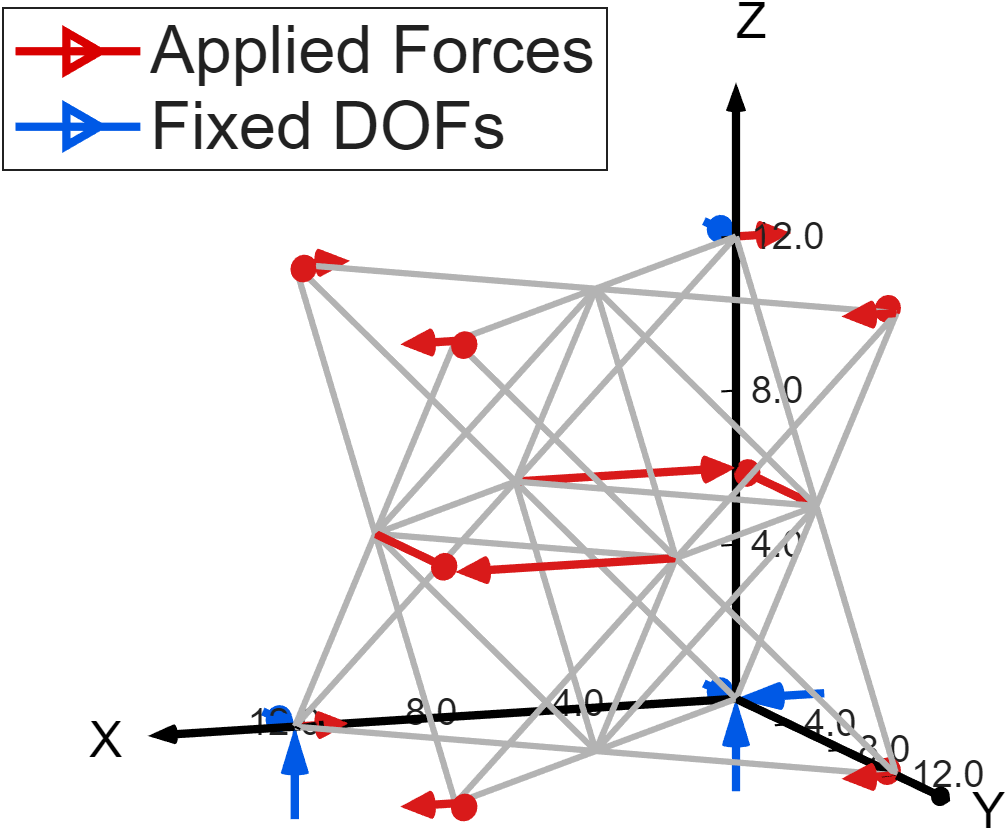}
    \label{fig:Shear_xy_BC}
}

\caption{Anti-periodic boundary conditions for (a) uniaxial tension in the $x$-direction and (b) shear in the $xy$-plane.}
\label{fig:antiperiodic_BCs}
\end{figure}

Fig.~\ref{fig:antiperiodic_BCs} illustrates the anti-periodic boundary conditions used for uniaxial tension and shear loading in both the FEA and LA models. The force applied at the corner nodes is $1/4$ the magnitude of the force at the face center nodes. The degrees of freedom (DOFs) of the unit cell are constrained only as needed to prevent rigid-body translation and rotation.

\begin{figure}[htbp]
\centering

\subfloat[]{
    \includegraphics[height=0.45\textwidth]{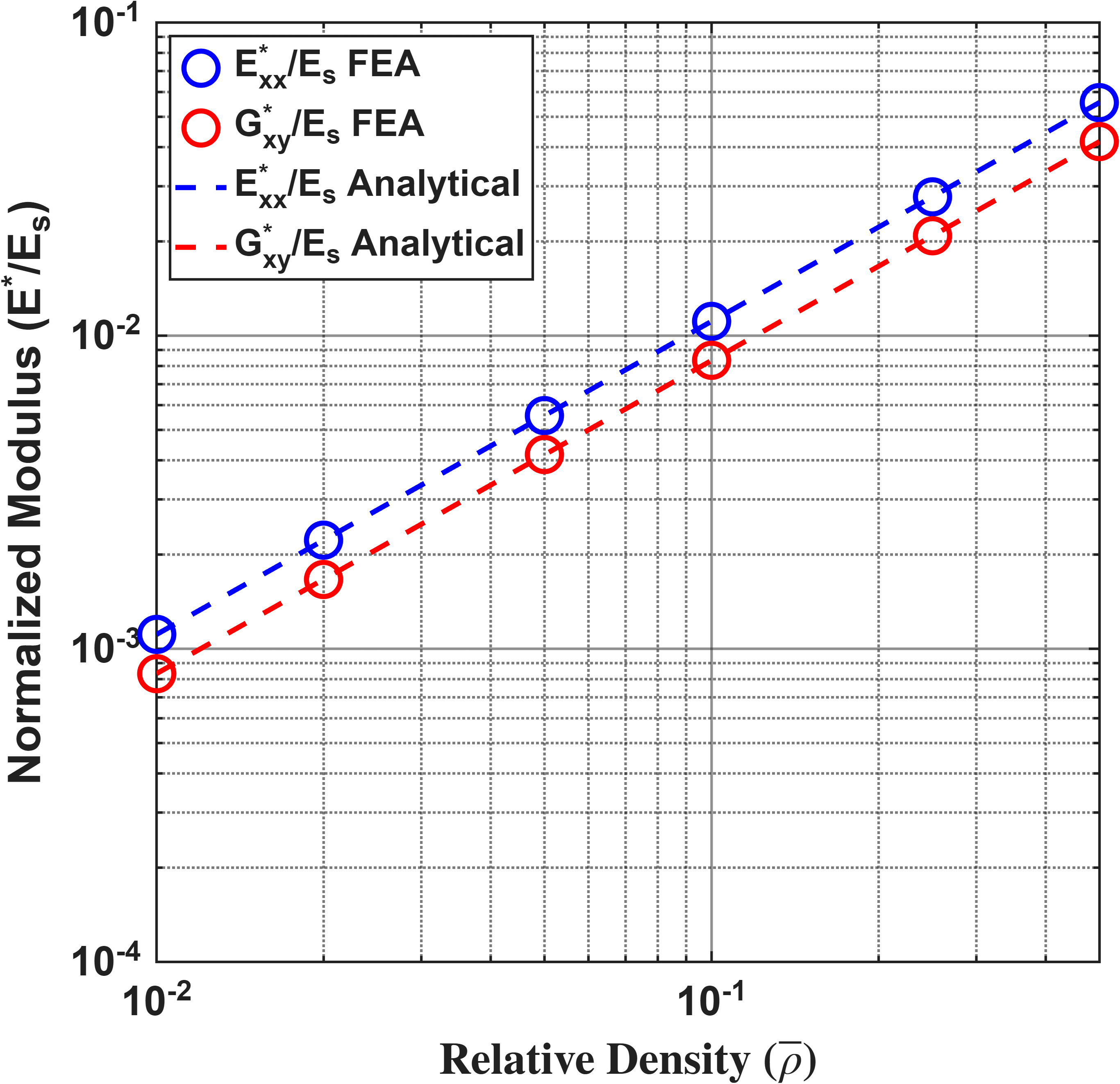}
    \label{fig:moduli_v_rho}
}
\hfill
\subfloat[]{
    \includegraphics[height=0.45\textwidth]{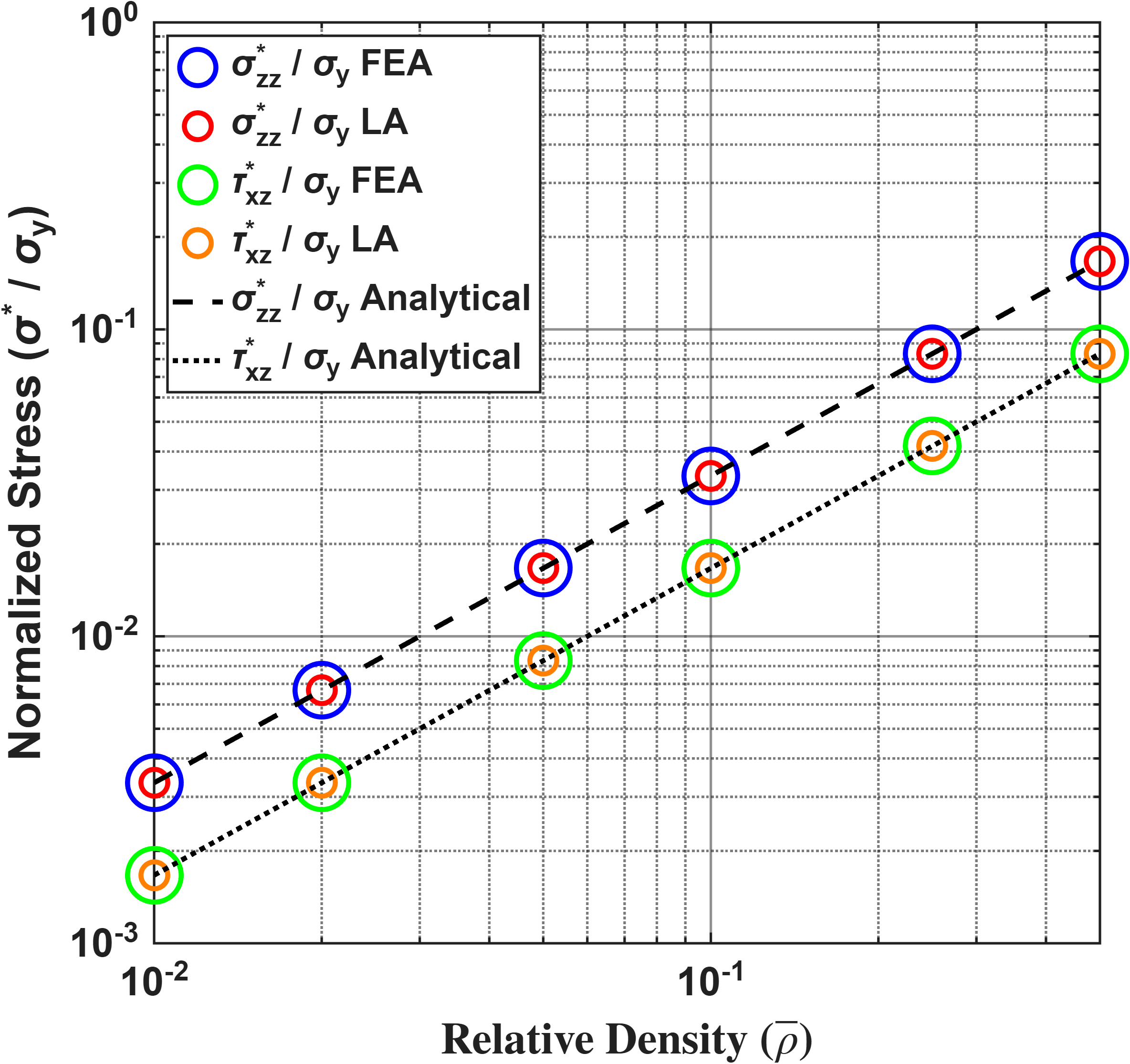}
    \label{fig:stress_v_rho}
}

\caption{Comparison with analytical solutions for the effective moduli and strengths at different relative densities: (a) effective Young's modulus and shear modulus; and (b) effective tensile strength and shear strength.}
\label{fig:moduli_sig_analytical}
\end{figure}

Fig.~\ref{fig:moduli_sig_analytical}(a) shows the analytical predictions for the effective Young’s modulus and shear modulus of the octet-truss lattice as functions of relative density (Eq.~(\ref{eq:Exx/Es}) and Eq.~(\ref{eq:Gxy/Es})), plotted as dashed lines on the log-log scale. The circles represent six different relative density cases that were simulated by the bar-element FEA model. $E_{xx}^*$ and $G_{xy}^*$ were found according to Eq.~(\ref{eq:effective_modulus}). There is excellent agreement between the FEA model and the analytical lines. Note that since these moduli depend on strain data, LA does not apply for this case. 

The analytical expressions for effective uniaxial strength in the $z$-direction and shear strength in the $xz$-plane are given as~\cite{deshpande2001effective}
\begin{equation}
\frac{\sigma_{zz}^*}{\sigma_\text{y}}=2\sqrt2\pi\left(\frac{a}{l}\right)^2=\frac{1}{s_2E_\text{s}}=\frac{\bar{\rho}}{3},
\label{eq:sigzz/sigy}
\end{equation}
and
\begin{equation}
\frac{\tau_{xz}^*}{\sigma_\text{y}}=\sqrt2\pi\left(\frac{a}{l}\right)^2=\frac{1}{2s_2E_\text{s}}=\frac{\bar{\rho}}{6},
\label{eq:sigxz/sigy}
\end{equation}
respectively.

Fig.~\ref{fig:moduli_sig_analytical}(b) shows the analytical solutions for effective uniaxial stress in the $z$-direction and shear stress in the $xz$-plane (Eq.~(\ref{eq:sigzz/sigy}) and Eq.~(\ref{eq:sigxz/sigy})), plotted as a dashed line and dotted line, respectively, on the log-log scale. As with the moduli, six different relative density cases were ran in the bar-element FEA model which are shown as the large circles. $\sigma_{zz}^*$ and $\tau_{xz}^*$ were found according to Eq.~(\ref{eq:effective_modulus}). Since these stresses do not require any strain or displacement data, the LA model was also computed for the same relative densities and are shown as the small circles. Excellent agreement is observed among the FEA predictions, LA predictions, and analytical solutions. For this simple one unit-cell sturcture and loading case, the first-member-failure strength coincides with the ultimate strength, as indicated by the overlap between the FEA and LA predictions.

\subsubsection{Collapse Envelopes}

\begin{figure}[htbp]
    \centering
    \includegraphics[width=0.9\textwidth]{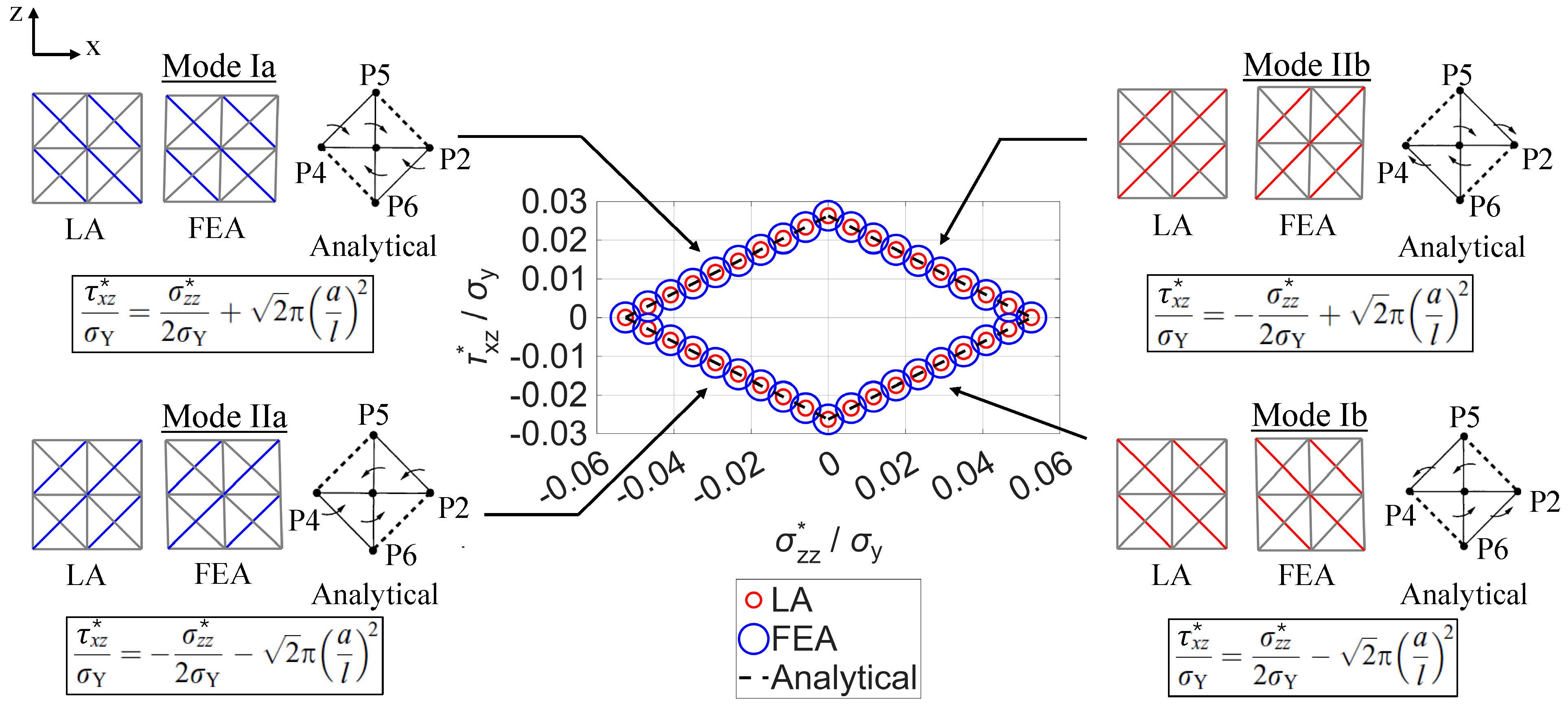}
    \caption{Shear-tension plastic collapse envelope for analytical, FEA, and LA solutions.}
    \label{fig:ST_Envelope}
\end{figure}

\begin{figure}[htbp]
    \centering
    \includegraphics[width=0.9\textwidth]{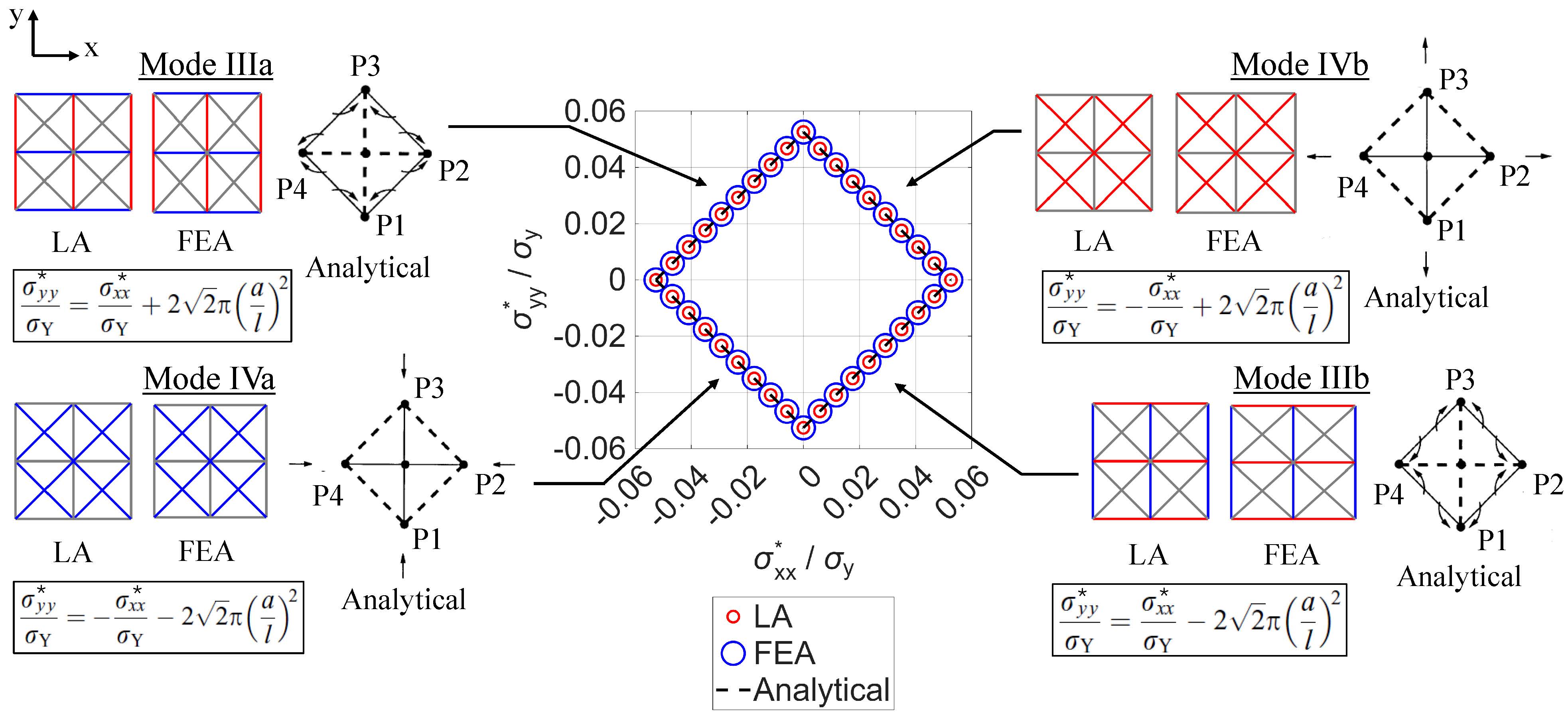}
    \caption{Tension-tension plastic collapse envelope for analytical, FEA, and LA solutions.}
    \label{fig:TT_Envelope}
\end{figure}

The next verification cases are collapse envelopes for combined shear-tension and tension-tension loading. Deshpande et al.~\cite{deshpande2001effective} provided analytical solutions for the four boundaries of the plastic collapse envelope under the assumption of material yielding only, without considering buckling instability. Figs.~\ref{fig:ST_Envelope} and~\ref{fig:TT_Envelope} show these analytical solutions for shear-tension and tension-tension loading, respectively, together with the predictions from the bar-element FEA model (large blue circles) and the LA model (small red circles). The analytical collapse modes reported by Deshpande et al.~\cite{deshpande2001effective} are also compared with the failure fields predicted by the FEA and LA models. In these failure-field plots, struts colored red indicate tensile yielding, whereas struts colored blue indicate compressive yielding. Fig.~\ref{fig:analytical_unit_cell} shows the reference points on the octet-truss unit cell that are used in the analytical collapse-mode figures to help orient the reader. Overall, excellent agreement is observed among the analytical collapse envelopes, the numerical predictions, and the corresponding failure modes. It should be noted that the analytical solutions identify only the failed struts, whereas the proposed FEA-LA model also predicts the specific type of failure, namely tensile or compressive yielding.

\begin{figure}[htbp]
    \centering
    \includegraphics[width=0.9\textwidth]{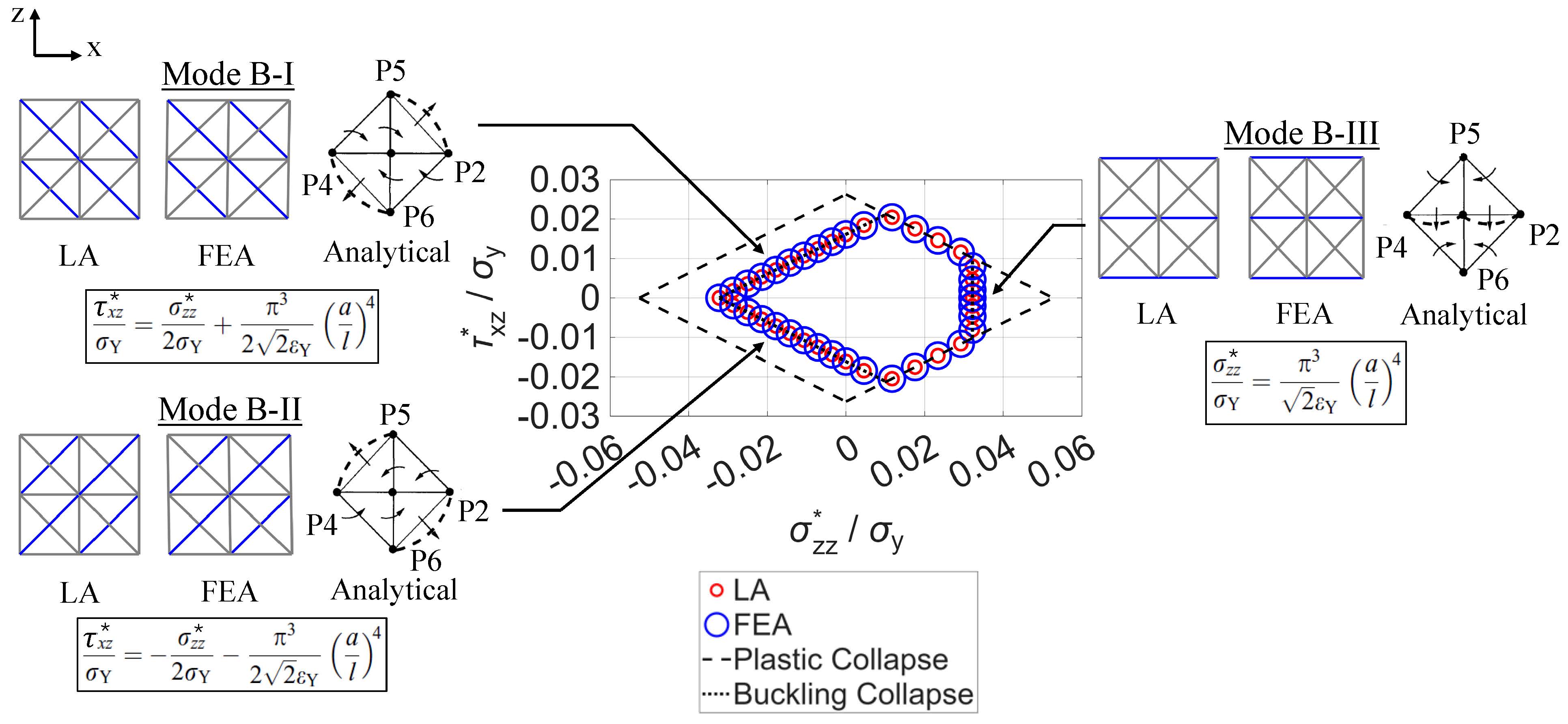}
    \caption{Shear-tension buckling collapse envelope for analytical, FEA, and LA solutions.}
    \label{fig:ST_Buckling_Envelope}
\end{figure}

\begin{figure}[htbp]
    \centering
    \includegraphics[width=0.9\textwidth]{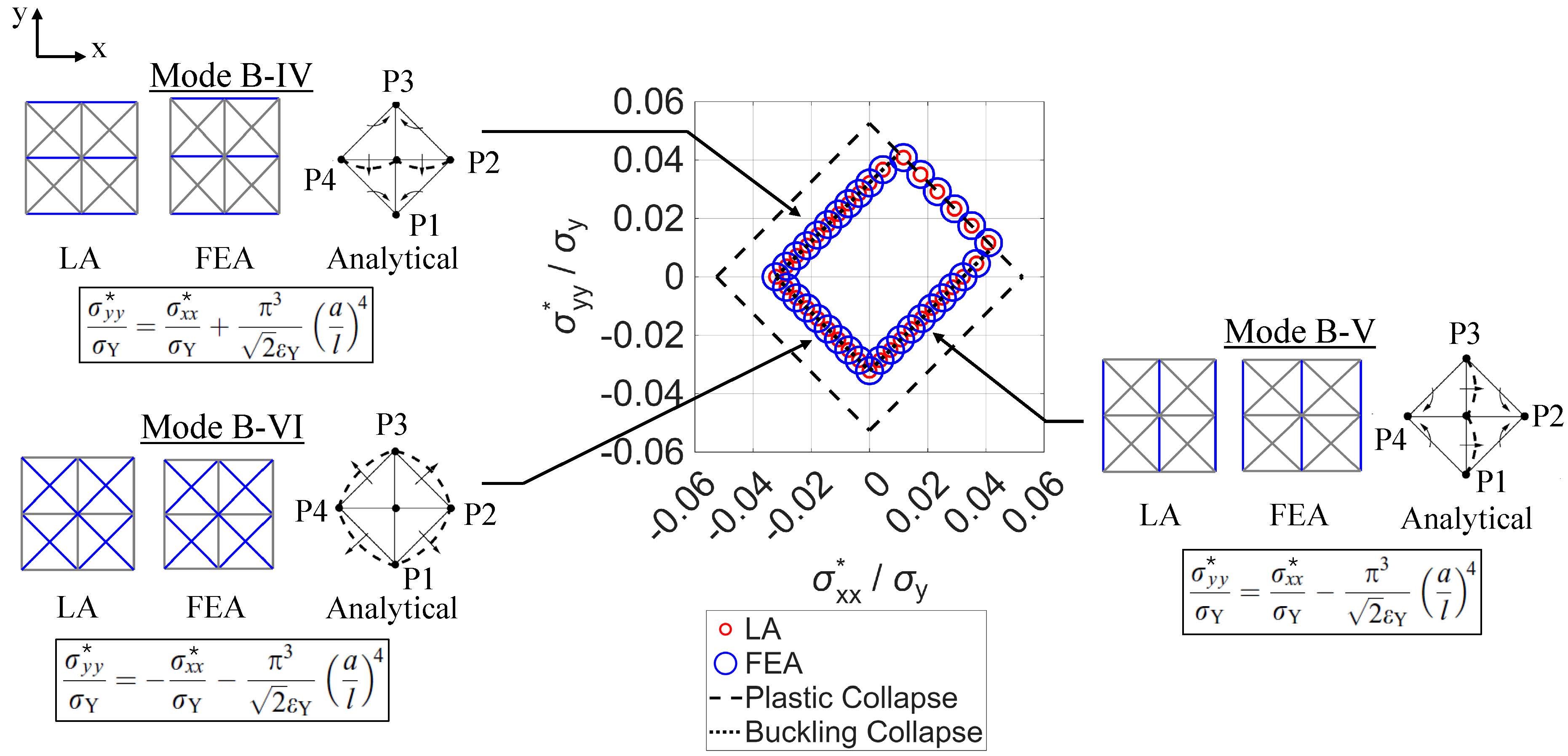}
    \caption{Tension-tension buckling collapse envelope for analytical, FEA, and LA solutions.}
    \label{fig:TT_Buckling_Envelope}
\end{figure}

Despande et al.~\cite{deshpande2001effective} also supply analytical solutions for three new boundaries of the collapse envelope that are modeled with buckling instability. Figs.~\ref{fig:ST_Buckling_Envelope} and \ref{fig:TT_Buckling_Envelope} shows these solutions for shear-tension and tension-tension, respectively, along with the results from the bar-element FEA model (large blue circles) and LA model (small red circles). Like before, the analytical collapse modes are also supplied by Despande et al.~\cite{deshpande2001effective} which can be compared against the failure fields from the FEA and LA models. There is excellent agreement between the models and the buckling-based analytical envelope, and the failure mode figures. Again, the proposed FEA-LA model is able to predict the specific failure type of the failed struts, namely tensile yielding or compressive buckling.

\subsection{Experimental Validation and ANSYS Verification}
\label{subsec:lattice_size_homogenization}

Each lattice size (\(1\times1\times1,\ldots,5\times5\times5\)) included five experimental specimens and five ANSYS simulations with different imperfection patterns. Appendix~\ref{sec:ExpAnsysResults} summarizes the corresponding stress-strain curves, presents the average curves for both the experimental and ANSYS results, and examines the homogenization of the lattice response as the number of unit cells increases. Excellent repeatability is observed within both the experimental and ANSYS datasets, with the largest variation occurring near the peak stress in the plastic regime. As the number of unit cells increases, the stress-strain curves increasingly converge, indicating a reduction in size and boundary effects. This trend is particularly evident in the experimental results. For the remainder of this work, only the average stress-strain curves will be used to represent the experimental and ANSYS data.

\begin{figure}[htbp]
\centering

\subfloat[Experiment: $\varepsilon^*=0$]{
    \includegraphics[width=0.31\textwidth]{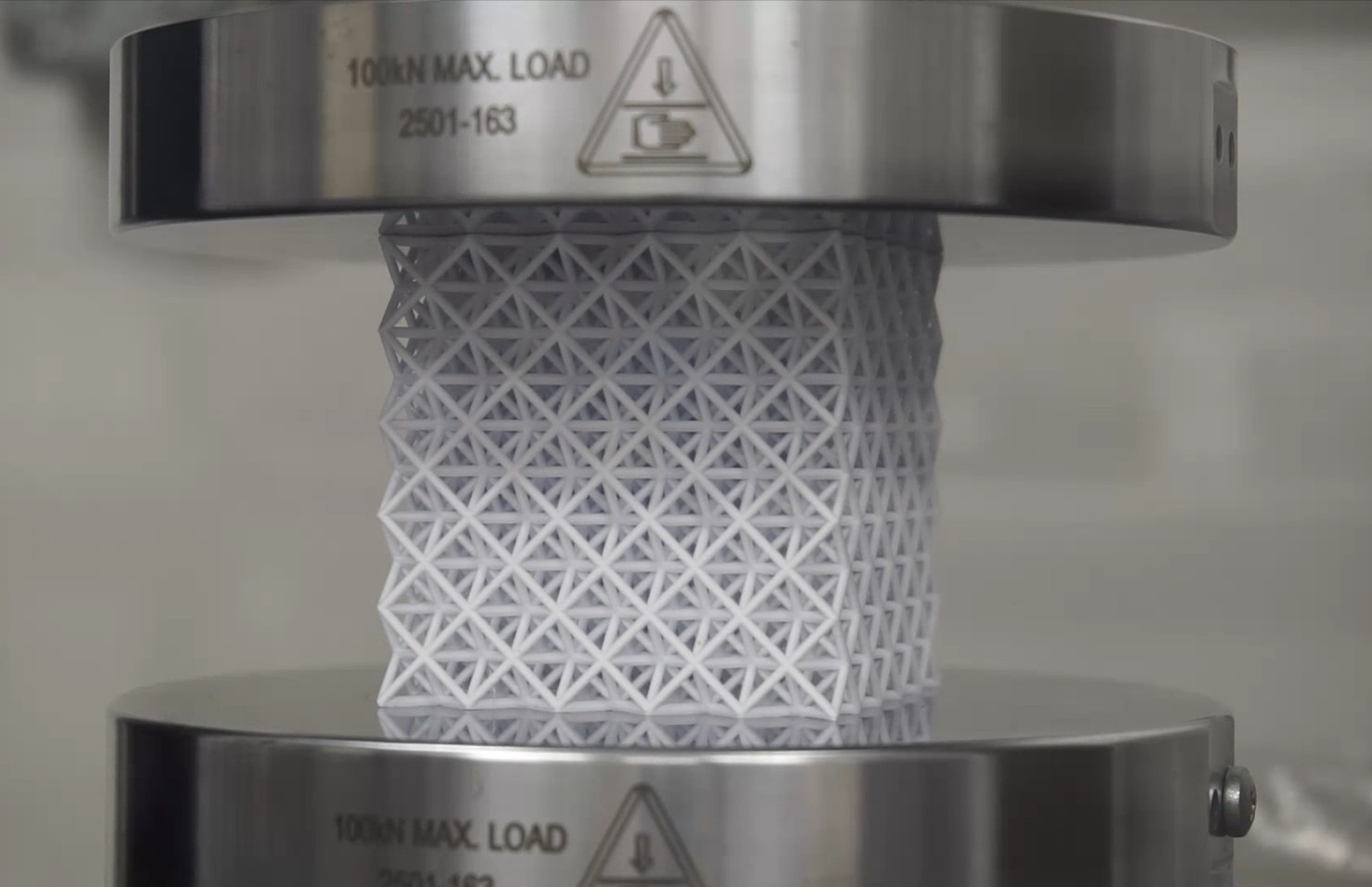}
    \label{fig:5x5x5_exp_frame_1}
}
\hfill
\subfloat[Experiment: $\varepsilon^*=0.05$]{
    \includegraphics[width=0.31\textwidth]{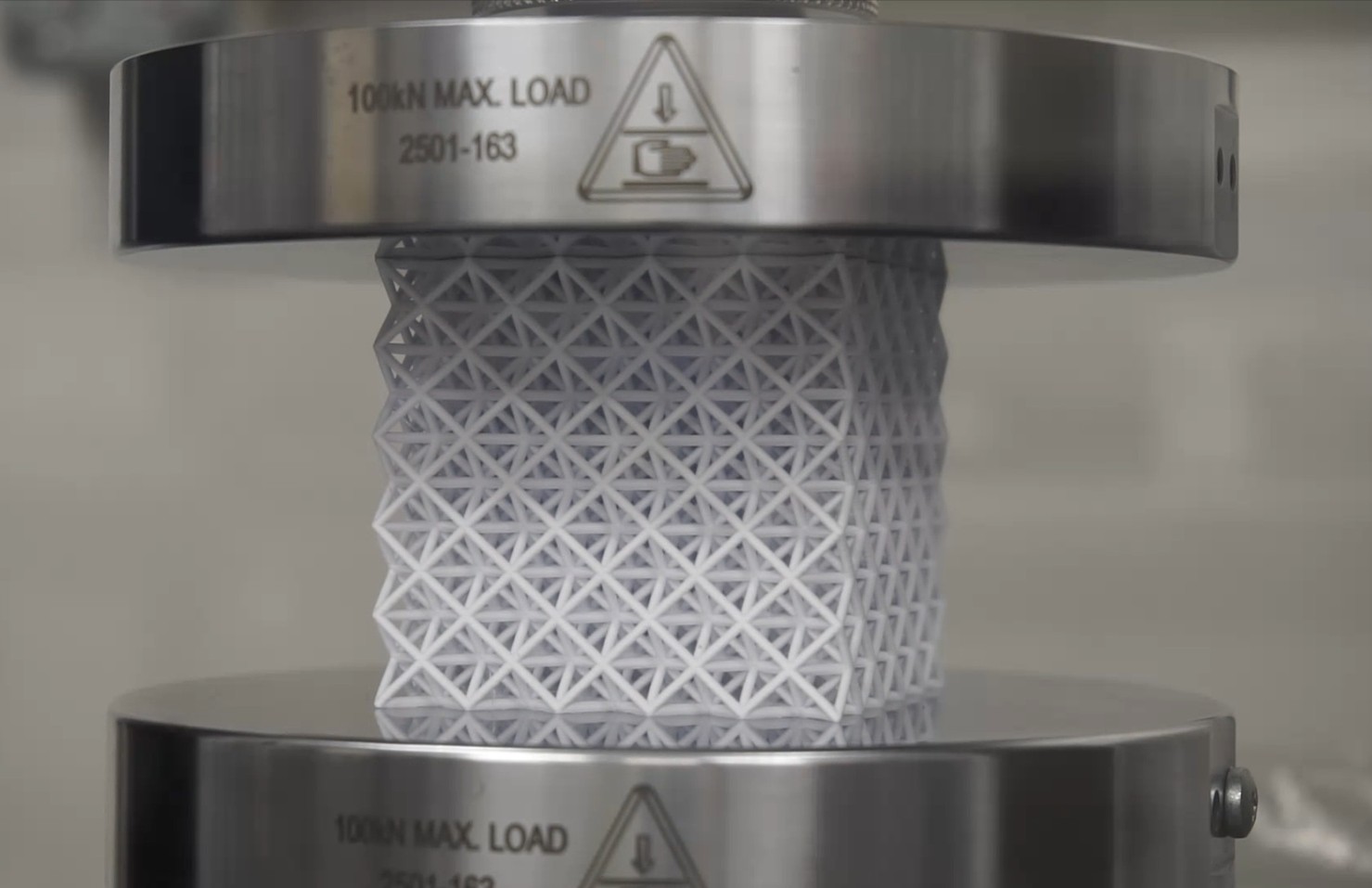}
    \label{fig:5x5x5_exp_frame_2}
}
\hfill
\subfloat[Experiment: $\varepsilon^*=0.09$]{
    \includegraphics[width=0.31\textwidth]{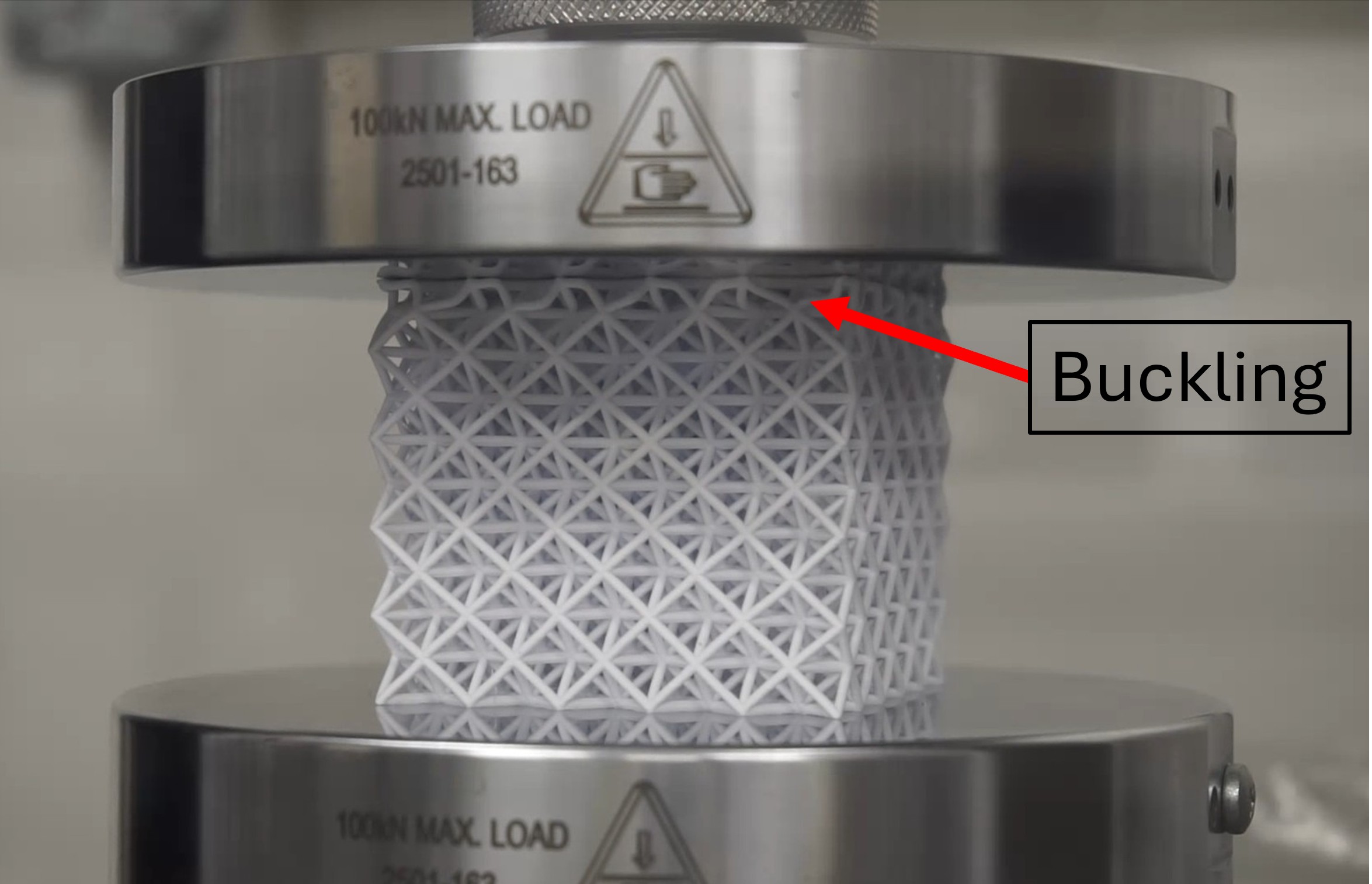}
    \label{fig:5x5x5_exp_frame_3}
}

\vspace{0.5em}

\subfloat[ANSYS: $\varepsilon^*=0$]{
    \includegraphics[width=0.27\textwidth]{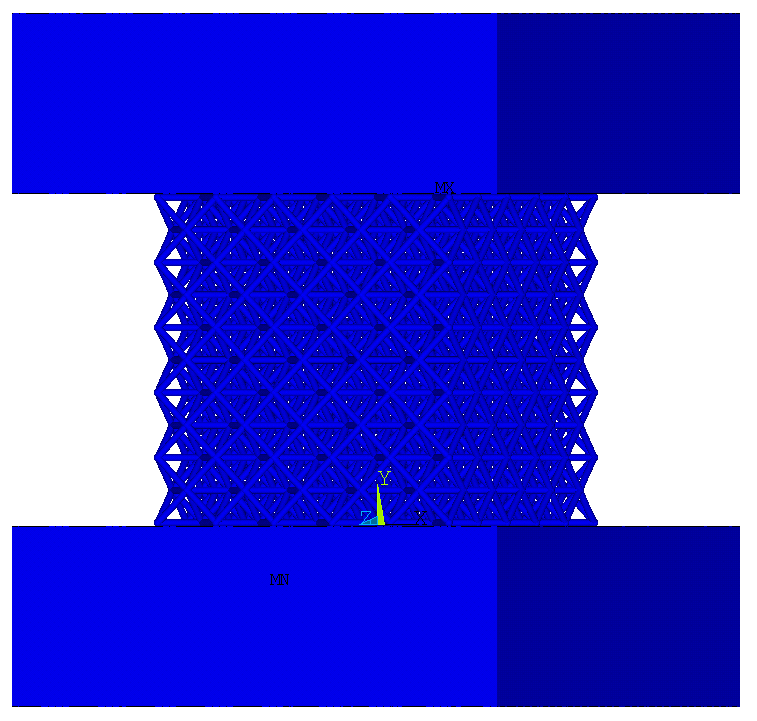}
    \label{fig:5x5x5_ansys_frame_1}
}
\hfill
\subfloat[ANSYS: $\varepsilon^*=0.05$]{
    \includegraphics[width=0.27\textwidth]{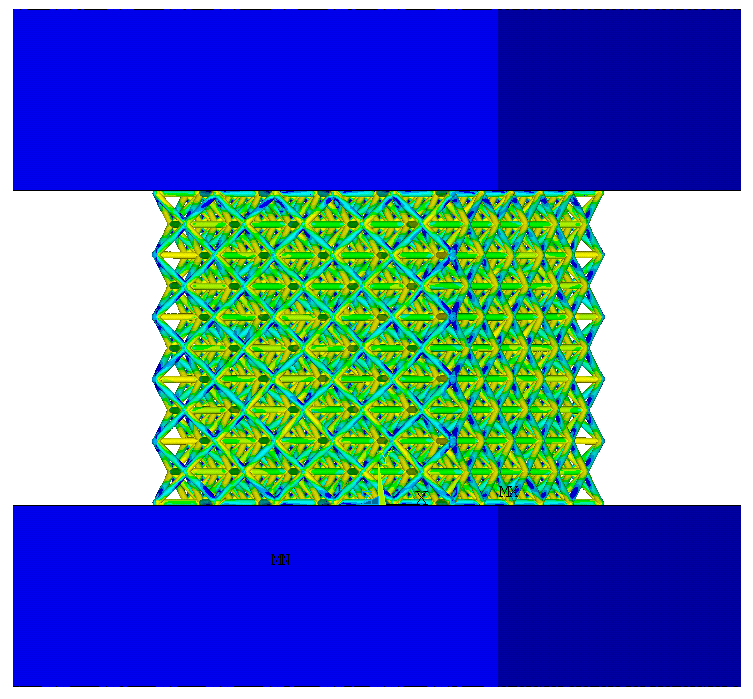}
    \label{fig:5x5x5_ansys_frame_2}
}
\hfill
\subfloat[ANSYS: $\varepsilon^*=0.06$]{
    \includegraphics[width=0.27\textwidth]{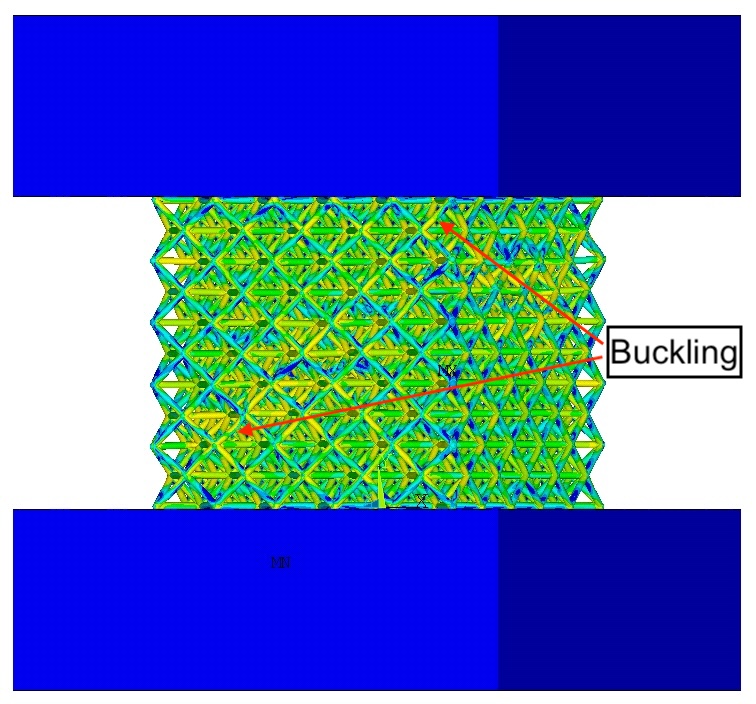}
    \label{fig:5x5x5_ansys_frame_3}
}
\hspace{0.5em}
\raisebox{1em}{%
    \includegraphics[width=0.12\textwidth]{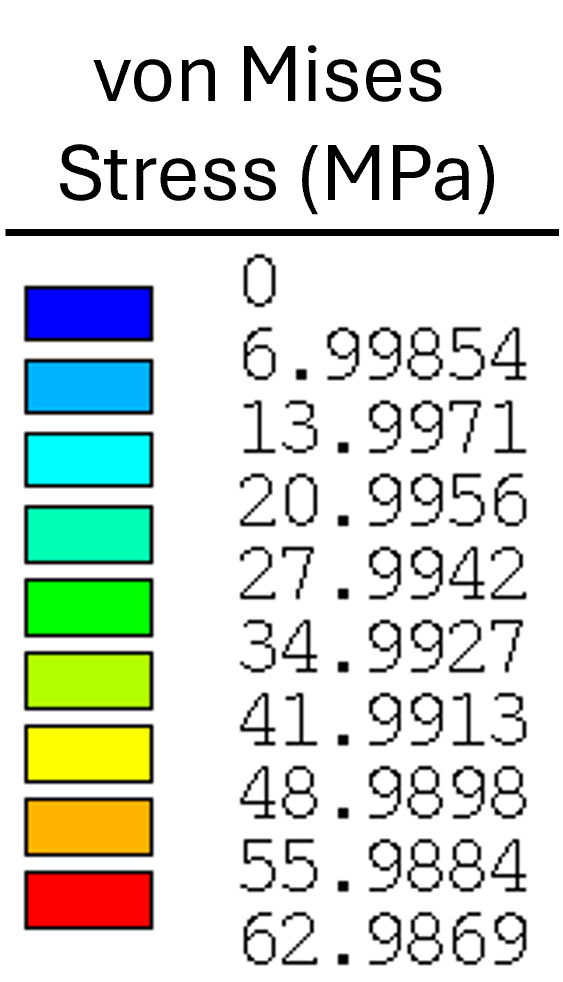}%
}

\caption{Progressive deformation of \(5\times5\times5\) lattice specimens: (a-c) experimental deformation during uniaxial compression testing; and (d-f) ANSYS von Mises stress distributions. The strain levels are indicated in each subfigure, and representative buckled struts are highlighted by red arrows.}
\label{fig:5x5x5_exp_ansys_frames}
\end{figure}

Fig.~\ref{fig:5x5x5_exp_ansys_frames} shows a representative \(5\times5\times5\) experimental specimen and an ANSYS specimen at several stages of uniaxial compression. As shown in Fig.~\ref{fig:5x5x5_exp_ansys_frames}(a)-(c), the lattice initially undergoes lateral expansion until buckling initiates in a localized group of struts near the top of the specimen. The onset of buckling corresponds to the sharp stress drop observed near the end of the stress-strain response. The affected struts undergo lateral buckling without immediate fracture, while the corresponding ANSYS simulations exhibit localized deformation and elevated von Mises stresses, as shown in Fig.~\ref{fig:5x5x5_exp_ansys_frames}(d)-(f).

\begin{figure}[htbp]
\centering

\setlength{\tabcolsep}{6pt} 

\begin{tabular}{cc}

\begin{tabular}[b]{@{}c@{\hspace{4pt}}c@{}} 
    \includegraphics[width=0.23\textwidth]{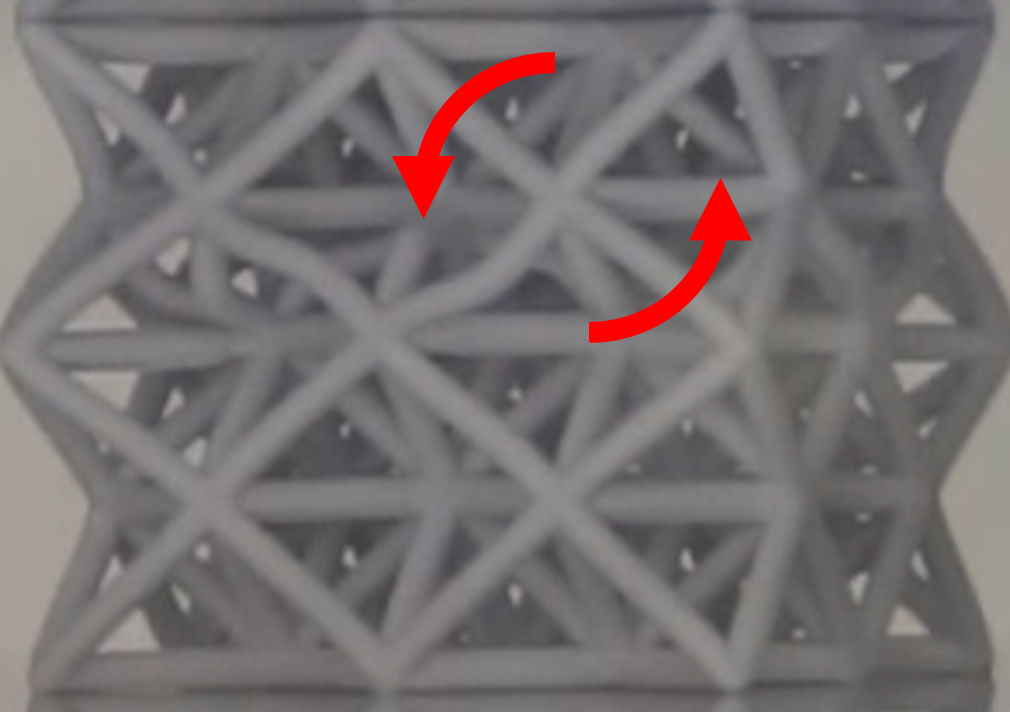} & 
    \includegraphics[width=0.23\textwidth]{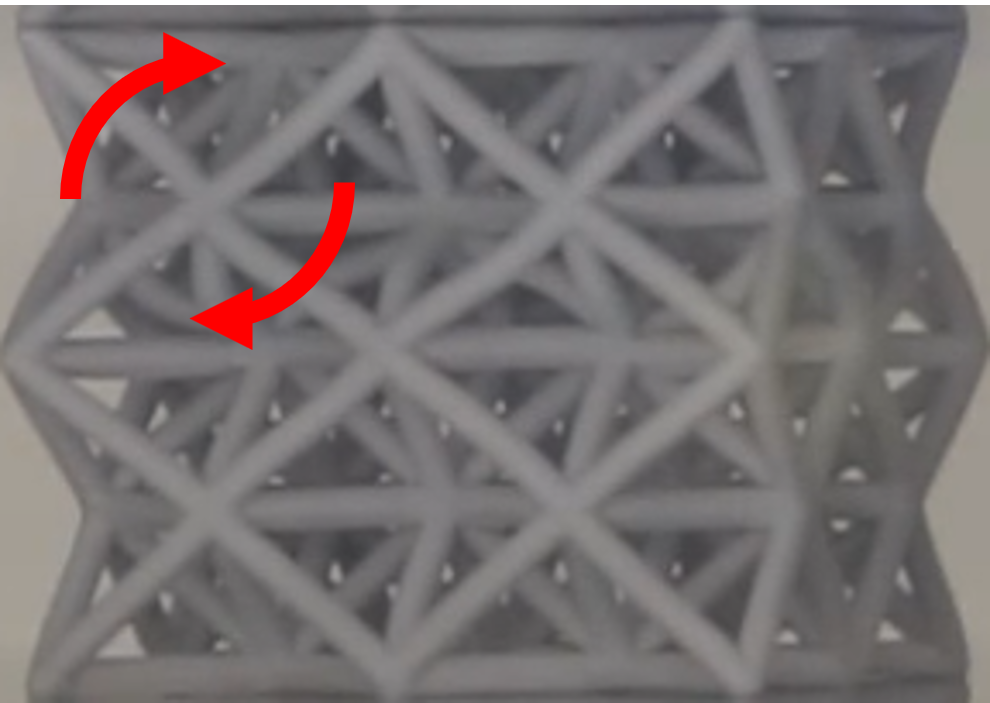} \\[4pt] 
    \includegraphics[width=0.23\textwidth]{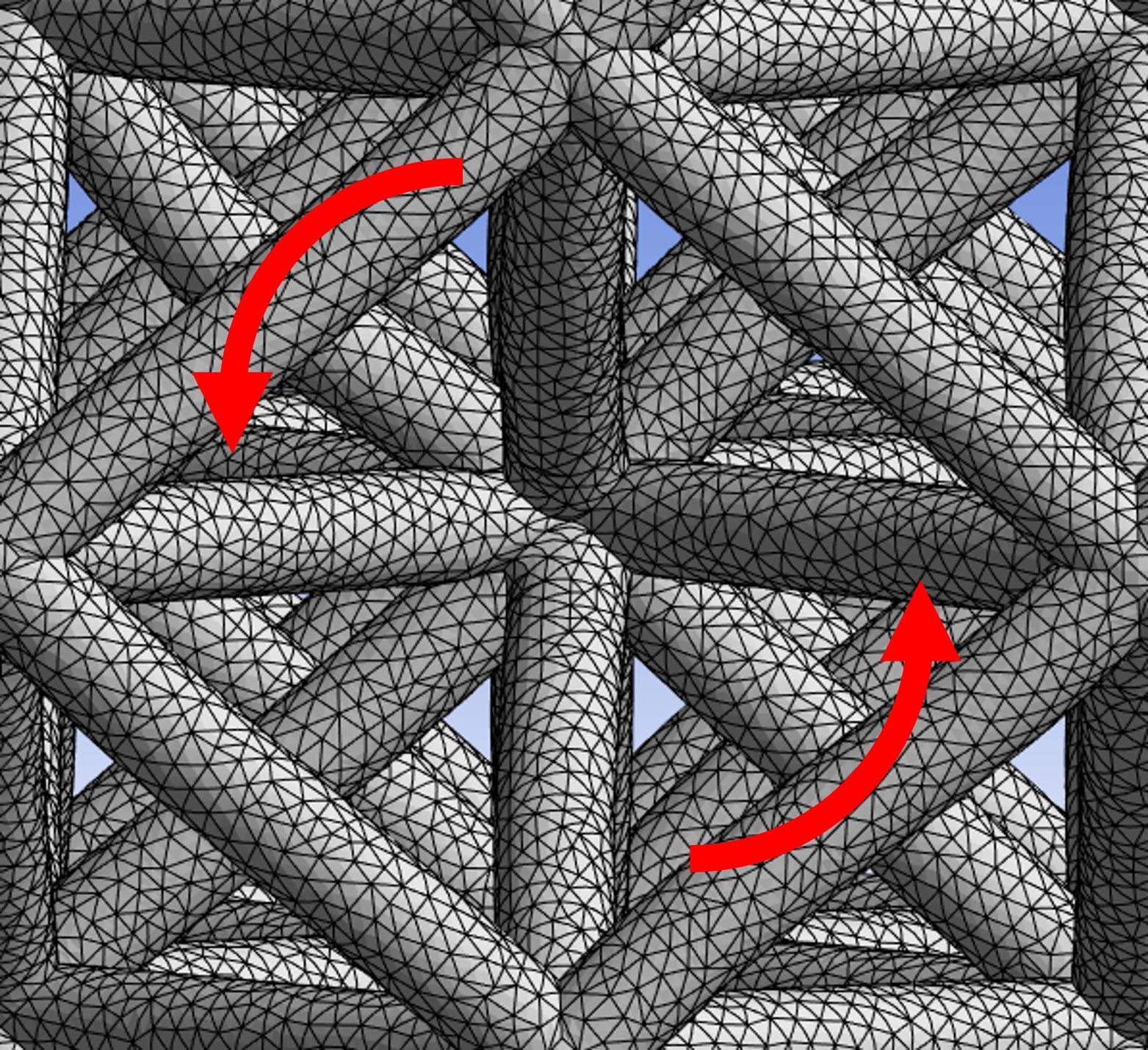} & 
    \includegraphics[width=0.23\textwidth]{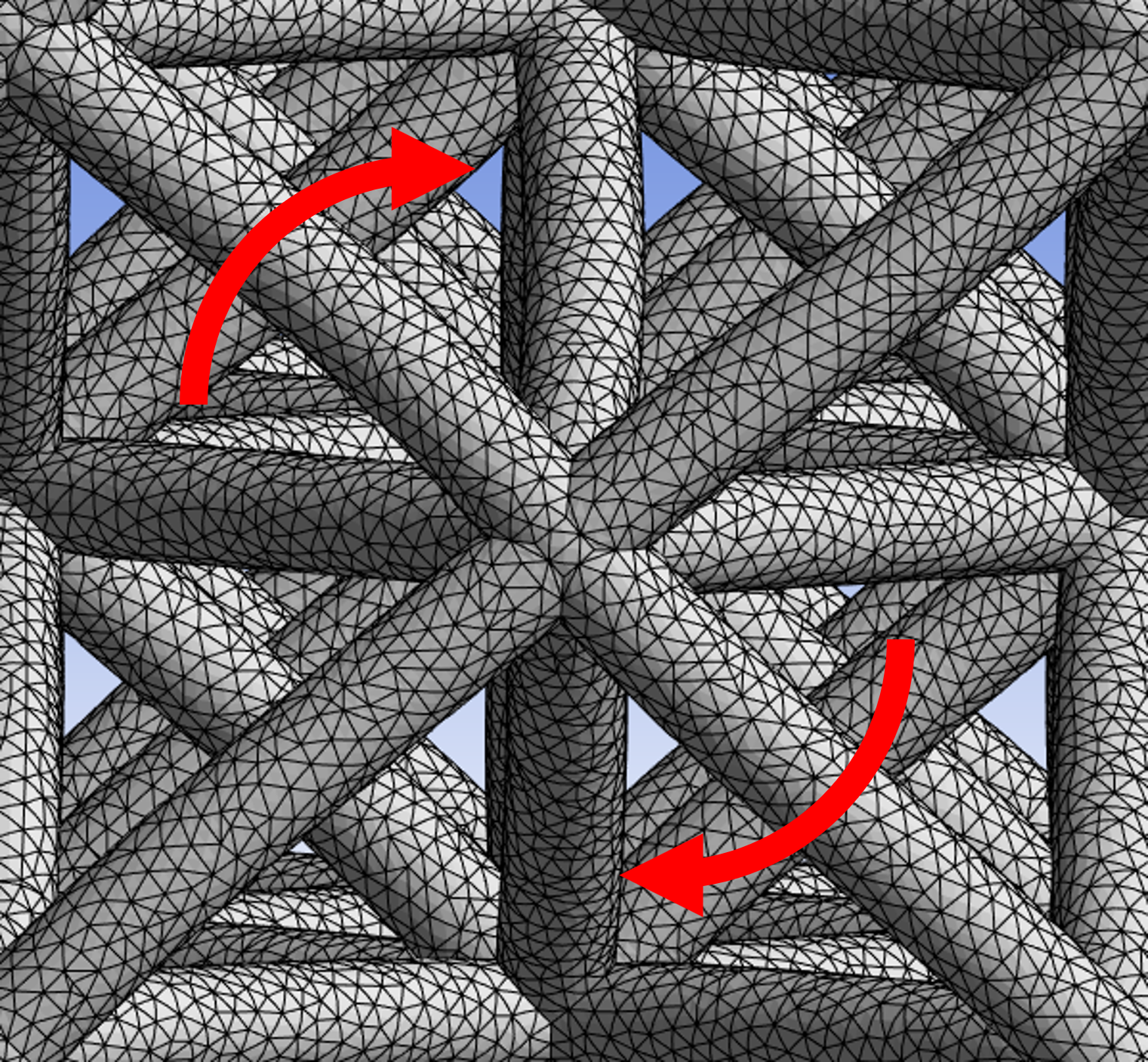} \\[4pt] 
    \multicolumn{2}{c}{\small (a)}
\end{tabular} &

\begin{tabular}[b]{@{}c@{}} 

    \includegraphics[width=0.42\textwidth, height=0.3\textheight, keepaspectratio=false]{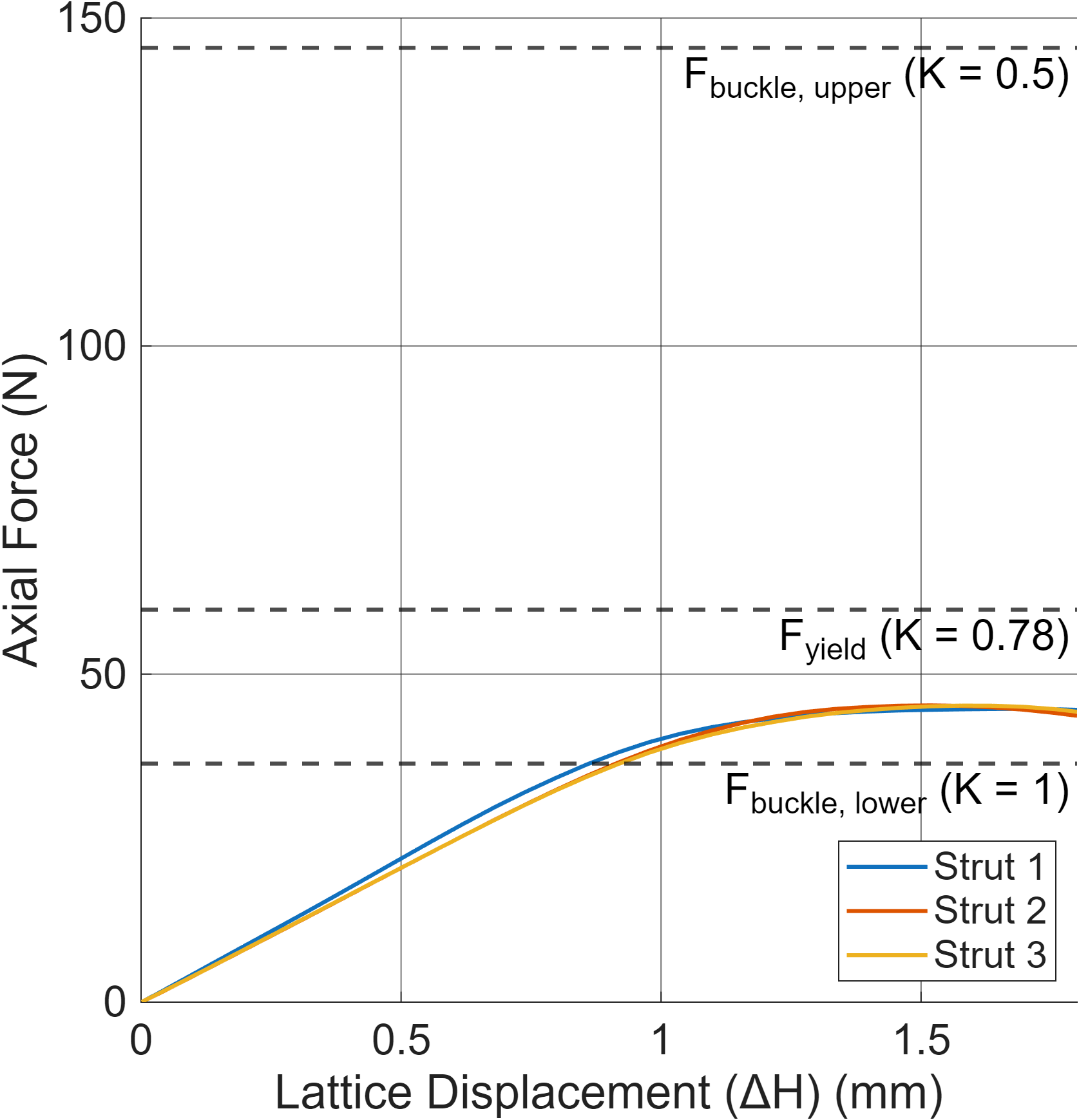} \\[4pt] 
    \small (b)
\end{tabular}

\end{tabular}

\caption{Buckling behavior of octet-truss lattices: (a) experimental and ANSYS buckling modes; and (b) axial forces in selected struts compared with buckling and yielding limits.}
\label{fig:buckled_struts}

\end{figure}

To further investigate the buckling mechanisms, Fig.~\ref{fig:buckled_struts}(a) presents close-up views of buckled struts observed in the experiments and ANSYS simulations. Both results show that buckling is accompanied by collective rotation of the interconnected lattice joints, rather than being confined to the bending deformation of individual struts with fully restrained ends. This collective deformation suggests relatively weak rotational restraint at the joints, providing a possible physical explanation for why the calibrated effective length factors approach the pinned-pinned condition (\(K=1\)), as discussed in the following sections.

Fig.~\ref{fig:buckled_struts}(b) further presents the axial compressive forces transmitted across three selected buckled struts in a \(2\times2\times2\) ANSYS simulation. The forces increase with the applied displacement and reach approximately 40-45~N. These values are substantially lower than the Euler buckling load of 147.6~N for the fixed-fixed condition (\(K=0.5\)) and are much closer to the pinned-pinned buckling load of 36.4~N (\(K=1\)), while remaining below the material compressive yield capacity of 59.8~N (\(K=0.78\)). This observation provides additional support for the use of an effective length factor approaching the pinned-pinned condition. Importantly, the struts continue to transmit substantial compressive forces as lateral buckling develops, indicating that the onset of buckling does not necessarily result in an immediate loss of axial load-carrying capacity. This behavior provides qualitative support for the capacity-based approximation adopted in the LA formulation, in which struts reaching their buckling limits are not automatically removed from the structure. Nevertheless, the present LA model does not explicitly capture post-buckling deformation or the evolution of residual compressive resistance.

It is noted that both the experiments and ANSYS simulations were terminated shortly after the first peak in force, or equivalently stress, because the objective was to validate the proposed FEA-LA framework up to the onset of structural failure. Post-peak deformation and progressive collapse were therefore not characterized, as reflected in the stress-strain curves presented in Appendix~\ref{sec:ExpAnsysResults}.

\subsubsection{Comparison of Effective Mechanical Properties}

Prior to comparing the FEA-LA predictions with the experimental and ANSYS results, the base material Young's modulus, $E_\text{s}$, must be selected in the FEA-LA model. Because the 3D printed PETG exhibits anisotropic behavior, uniaxial tensile tests were performed on specimens printed in the $0^{\circ}$ and $90^{\circ}$orientations (Section~\ref{subsec:uniaxial_tension_base_mat}). These experiments yielded $E_{\text{s},0^{\circ}}=1971.1$ MPa and $E_{\text{s},90^{\circ}}=1801.6$ MPa, which define the allowable range
\begin{equation}
    1801.6\leq E_\text{s} \leq 1971.1~\text{MPa}.
    \label{eq:allowable_E_s}
\end{equation}
This range is first used to calibrate the effective Young's modulus of the lattices predicted by the FEA-LA model. For each lattice size, the calibrated value of \(E_\text{s}\) is selected from the range defined in Eq.~\eqref{eq:allowable_E_s} to minimize the difference between the FEA-LA prediction of the effective Young's modulus and the corresponding experimental value of \(E^*\). The resulting calibrated elastic stress-strain responses for the five lattice sizes are shown in Fig.~\ref{fig:comparison_stress_strain_1}, together with the experimental and ANSYS results. A quantitative comparison of \(E^*\) obtained from the experiments, ANSYS simulations, and the FEA-LA model is provided in Table~\ref{tab:accuracy_comparison_lattice_size}, while the corresponding calibrated values of \(E_\text{s}\) are summarized in Table~\ref{tab:calibration_parameters}. Overall, the FEA-LA model predicts \(E^*\) in excellent agreement with both the experimental measurements and the ANSYS predictions. The largest error of the FEA-LA model is \(11.8\%\), occurring for the \(5\times5\times5\) lattice, compared with \(0.5\%\) for the corresponding ANSYS prediction. Although the FEA-LA error is larger, it remains acceptable given the substantially lower computational cost of the proposed model. Moreover, Table~\ref{tab:calibration_parameters} shows that, for lattice sizes from \(2\times2\times2\) to \(5\times5\times5\), the calibrated base-material modulus reaches the upper bound, \(E_{\text{s},0^{\circ}}=1971.1\) MPa. This result suggests that, when calibration is not performed, the modulus measured from the \(0^{\circ}\) specimens provides a reasonable estimate of \(E_\text{s}\) for predicting the effective Young's modulus of the octet-truss lattice using the FEA-LA model, even though the individual struts exhibit some degree of anisotropic behavior.

The FEA-LA model provides bounds on the effective yield and maximum stresses by accounting for uncertainty in the strut buckling capacity. Because the Euler buckling load depends on the effective length factor \(K\), the range \(0.5 \leq K \leq 1\), where \(K=0.5\) and \(K=1\) correspond to fixed-fixed and pinned-pinned end-restraint conditions, respectively, defines a corresponding range of compressive strut capacities. Using the mean strut diameter and length gives \(A=1.329~\text{mm}^2\), \(l=8.485~\text{mm}\), and \(I=0.141~\text{mm}^4\). Together with the calibrated values of \(E_\text{s}\) in Table~\ref{tab:calibration_parameters}, these parameters are used to determine the lower and upper bounds of the compressive capacity. For all specimens, \(K=1\) yields an Euler buckling load below the material compressive yield load, \(A\sigma_\text{y}=59.821~\text{N}\)~{\cite{3dxtech3dxmaxpetg}}; thus, the lower-bound capacity is governed by buckling. In contrast, \(K=0.5\) yields an Euler buckling load greater than the material compressive yield load for all specimens; thus, the upper-bound capacity is governed by material yielding.

The effects of the range of strut compressive capacities on the effective yield strength \(\sigma_\text{y}^*\) and maximum strength \(\sigma_\text{lim}^*\) of the lattice specimens are shown in the first column of Fig.~\ref{fig:comparison_stress_strain_1} for each lattice size. In these figures, the lower strength bound corresponds to pinned-pinned (PP) buckling (\(K=1\)), whereas the upper bound corresponds to the transition between buckling and material yielding (MY), at which the Euler buckling load equals the compressive yield load (\(K=0.78\)). The predicted yield strengths are indicated by distinct markers. The corresponding numerical values of the effective yield strength \(\sigma_\text{y}^*\), yield strain \(\varepsilon_\text{y}^*\), and maximum strength \(\sigma_\text{lim}^*\) are summarized in Table~\ref{tab:accuracy_comparison_lattice_size}. Notably, most of the experimental and ANSYS stress-strain responses after yielding fall within the PP-MY range predicted by the proposed FEA-LA model, particularly for the larger lattice specimens. This agreement demonstrates that the FEA-LA framework can capture the range of post-yield strength associated with uncertainty in the strut buckling condition.

We further calibrate the effective length factor \(K\) for each of the five lattice sizes using the experimental yield and maximum stresses. Specifically, one value of \(K\) is determined by matching the predicted maximum strength, \(\sigma_\text{lim}^*\), to the experimental maximum stress, while a second value is obtained by matching the predicted yield strength, \(\sigma_\text{y}^*\), to the experimental yield stress. In both cases, \(K\) is selected within the allowable range \(0.78 \leq K \leq 1\). The final calibrated value of \(K\) is then taken as the average of the two values obtained from the yield-strength and maximum-strength calibrations.

The second column of Fig.~\ref{fig:comparison_stress_strain_1} compares the stress-strain responses predicted by the calibrated FEA-LA model with the experimental and ANSYS results. Table~\ref{tab:accuracy_comparison_lattice_size} summarizes the calibrated values of \(\sigma_\text{y}^*\), \(\varepsilon_\text{y}^*\), and \(\sigma_\text{lim}^*\), while Table~\ref{tab:calibration_parameters} lists the effective length factors used in the calibrated FEA-LA model for each lattice size. The ANSYS solid-element model more consistently captures the linear-elastic region of the stress-strain response, but tends to overpredict the effective yield and maximum stresses. After calibration, the errors in \(\sigma_\text{y}^*\), \(\varepsilon_\text{y}^*\), and \(\sigma_\text{lim}^*\) predicted by the FEA-LA model are lower than those obtained from ANSYS for lattices larger than \(1\times1\times1\). Specifically for the \(5\times5\times5\) lattice, the corresponding errors are \(6.0\%\), \(12.6\%\), and \(5.9\%\) for the FEA-LA model, compared with \(15.4\%\), \(15.0\%\), and \(6.9\%\) for ANSYS, respectively. 

Another notable observation is that the calibrated effective length factors approach the pinned-pinned condition (\(K=1\)), consistent with the joint rotations observed in the experiments and ANSYS simulations in Fig.~\ref{fig:buckled_struts} and the assumption adopted by Deshpande et al.~\cite{deshpande2001effective}. This agreement suggests that the pinned-pinned approximation provides a reasonable estimate of the effective buckling capacity and can be adopted when experimental calibration is unavailable. However, because the lattice joints are physically continuous rather than ideal hinges, the calibrated effective length factors should not be interpreted as direct measures of the actual end-restraint conditions. Instead, they represent effective parameters that may also account for geometric imperfections and limitations of the bar-element representation, which does not explicitly capture joint rotations or strut bending.

\begin{figure}[htbp]
\centering

\setlength{\tabcolsep}{3pt}

\begin{tabular}{C{0.3\textwidth}C{0.3\textwidth}}

\textbf{PP-MY Range} &
\textbf{Final Calibrated} \\[0.5em]

\includegraphics[width=\linewidth]{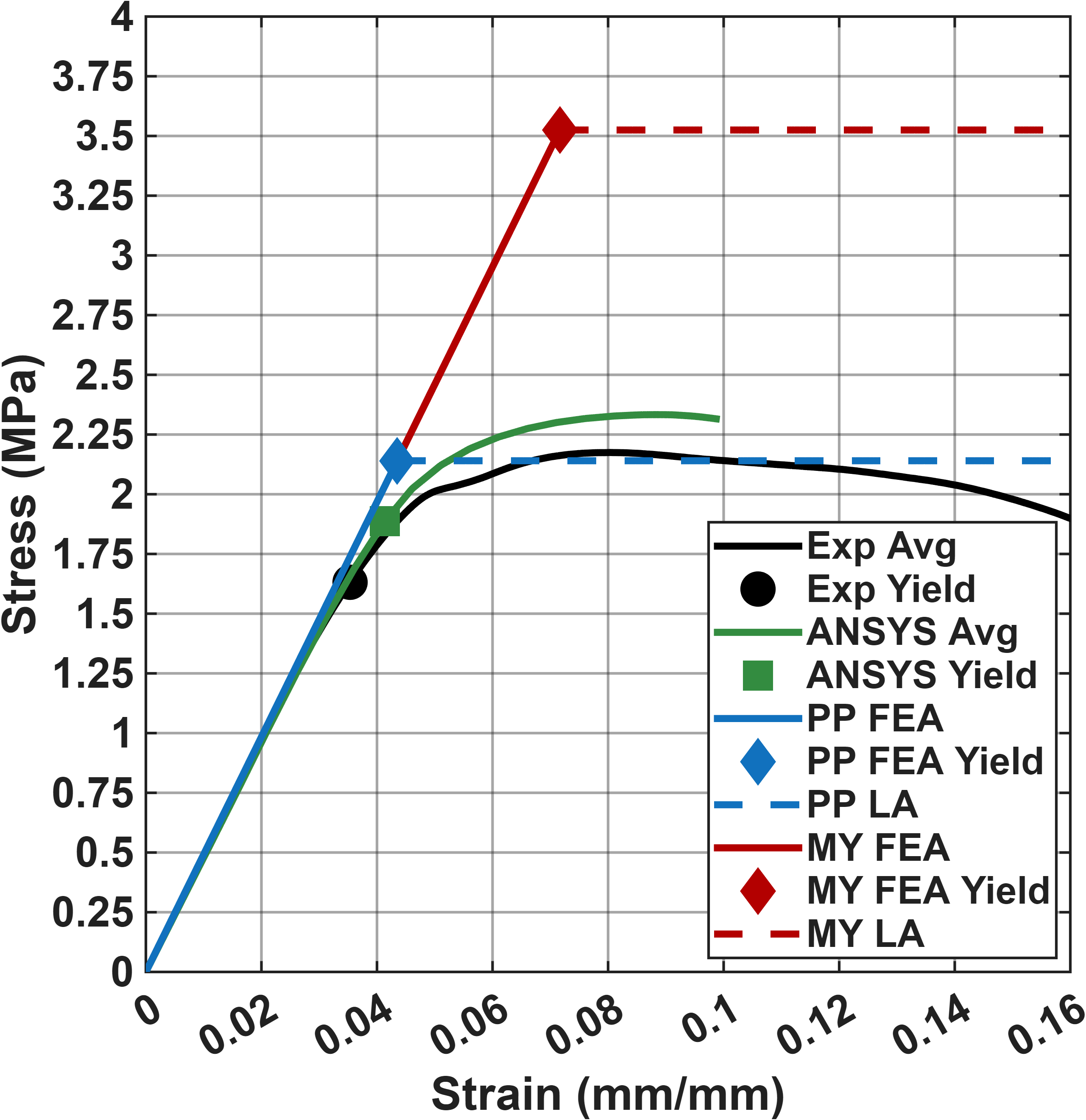} &
\includegraphics[width=\linewidth]{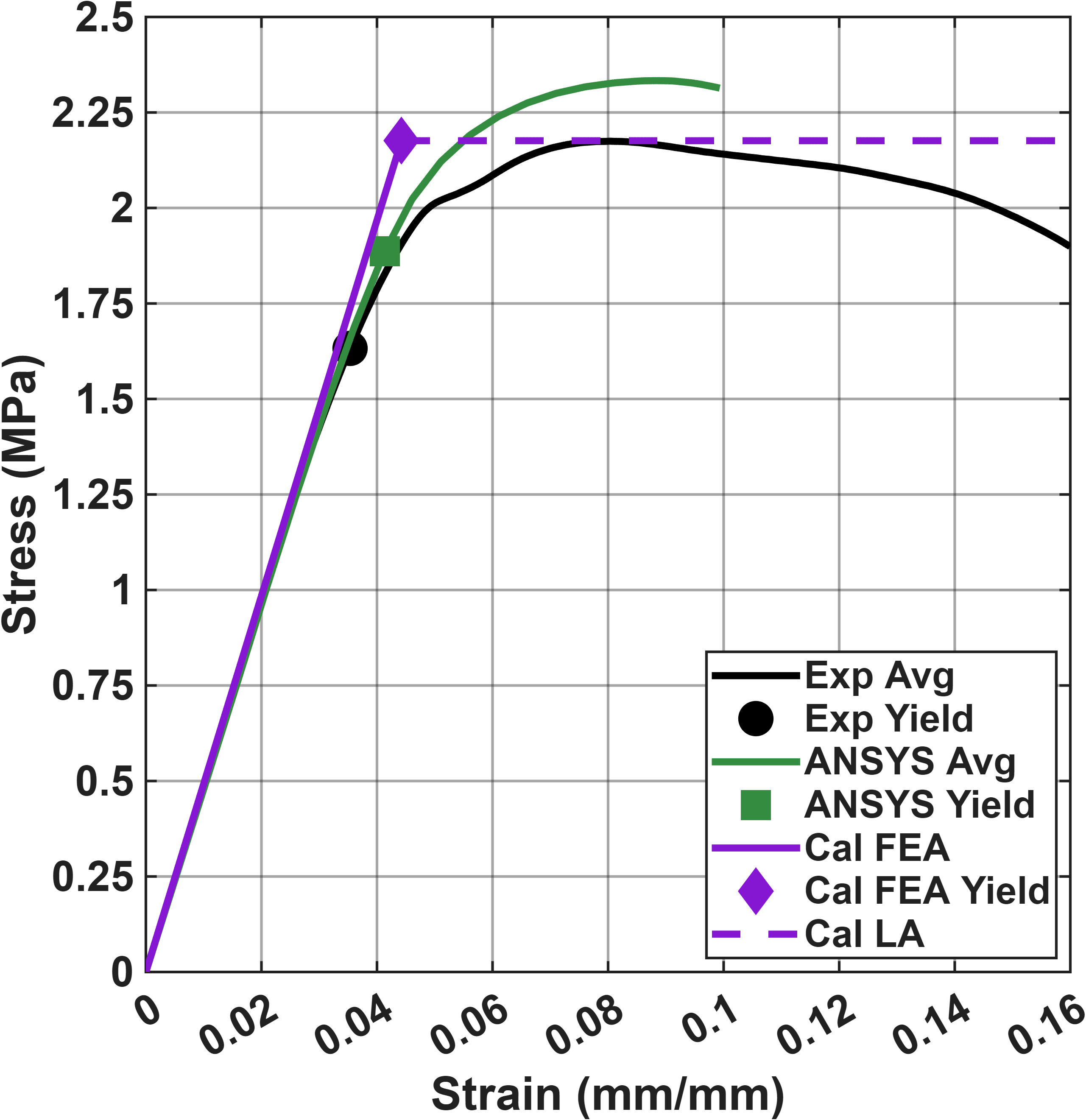} \\

\multicolumn{2}{c}{(a) $1\times1\times1$} \\[1em]

\includegraphics[width=\linewidth]{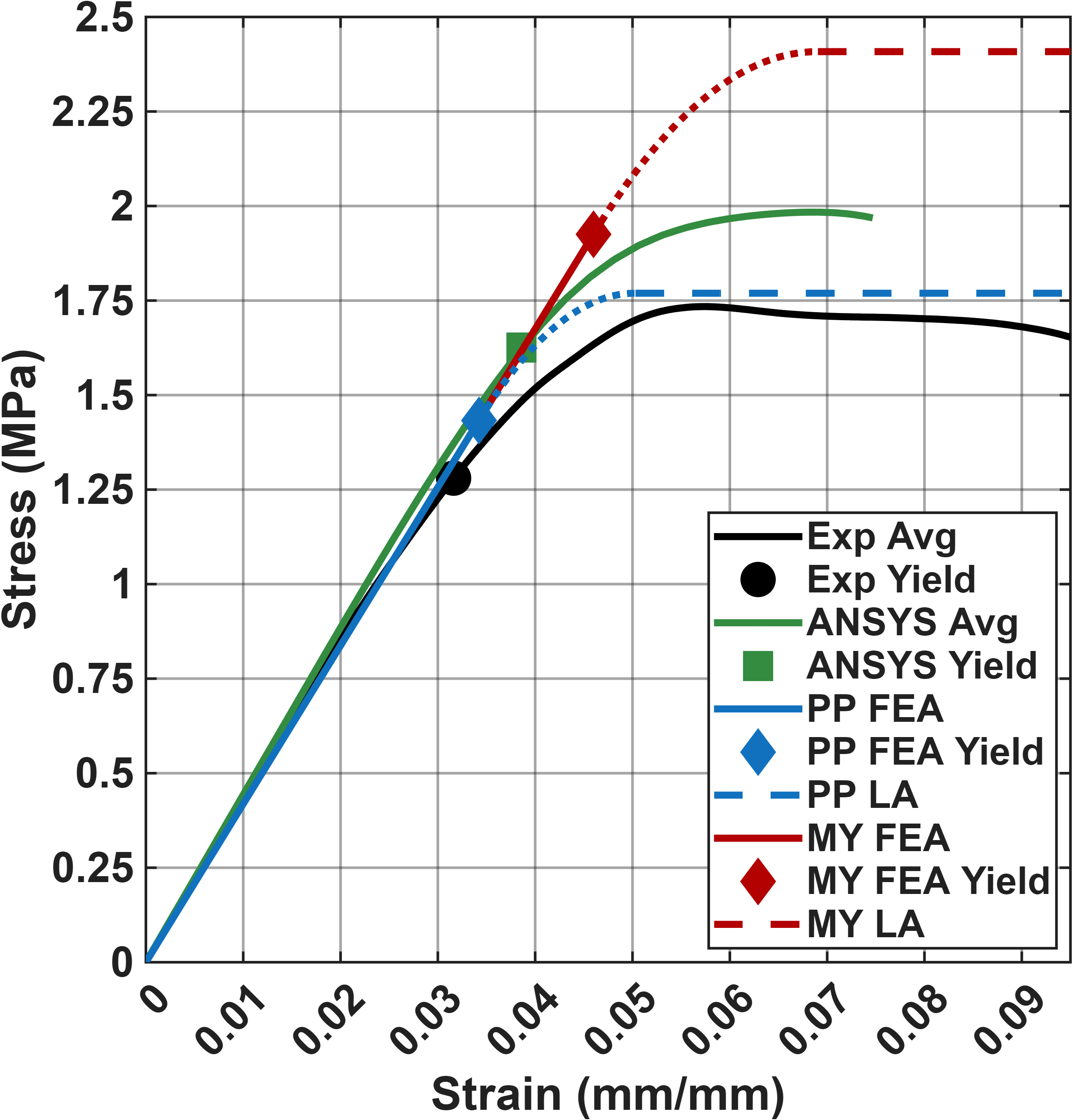} &
\includegraphics[width=\linewidth]{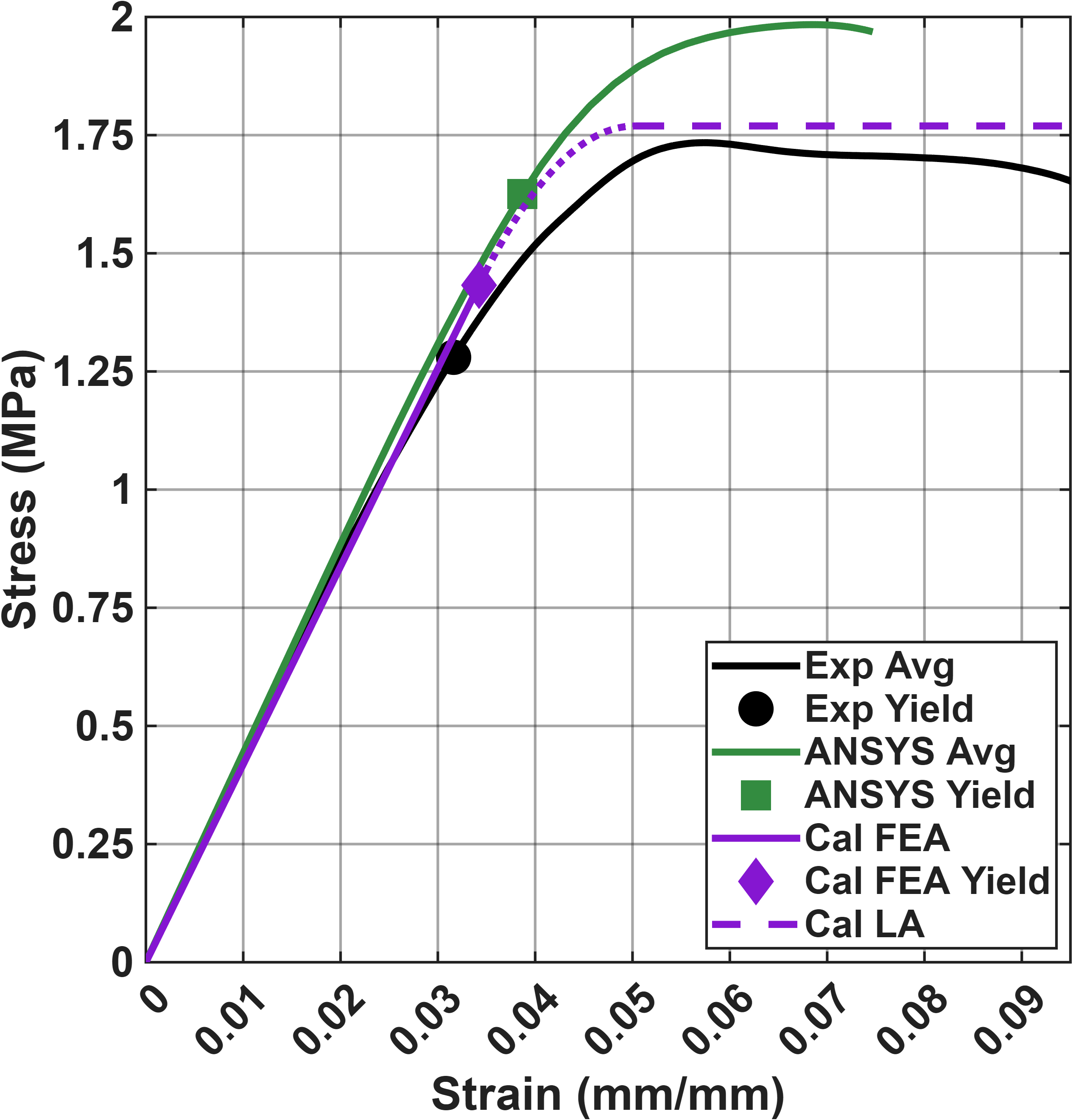} \\

\multicolumn{2}{c}{(b) $2\times2\times2$} \\[1em]

\includegraphics[width=\linewidth]{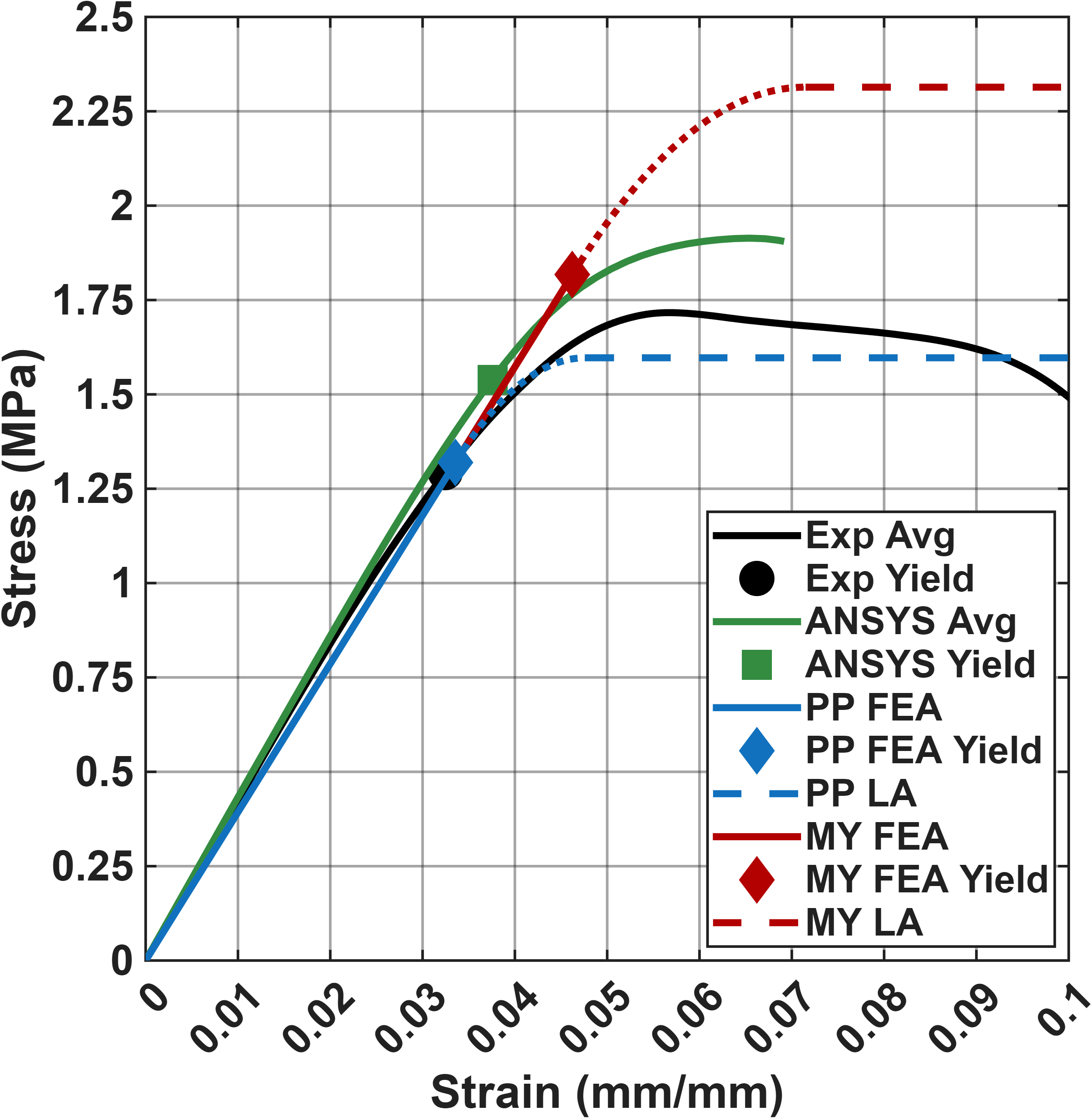} &
\includegraphics[width=\linewidth]{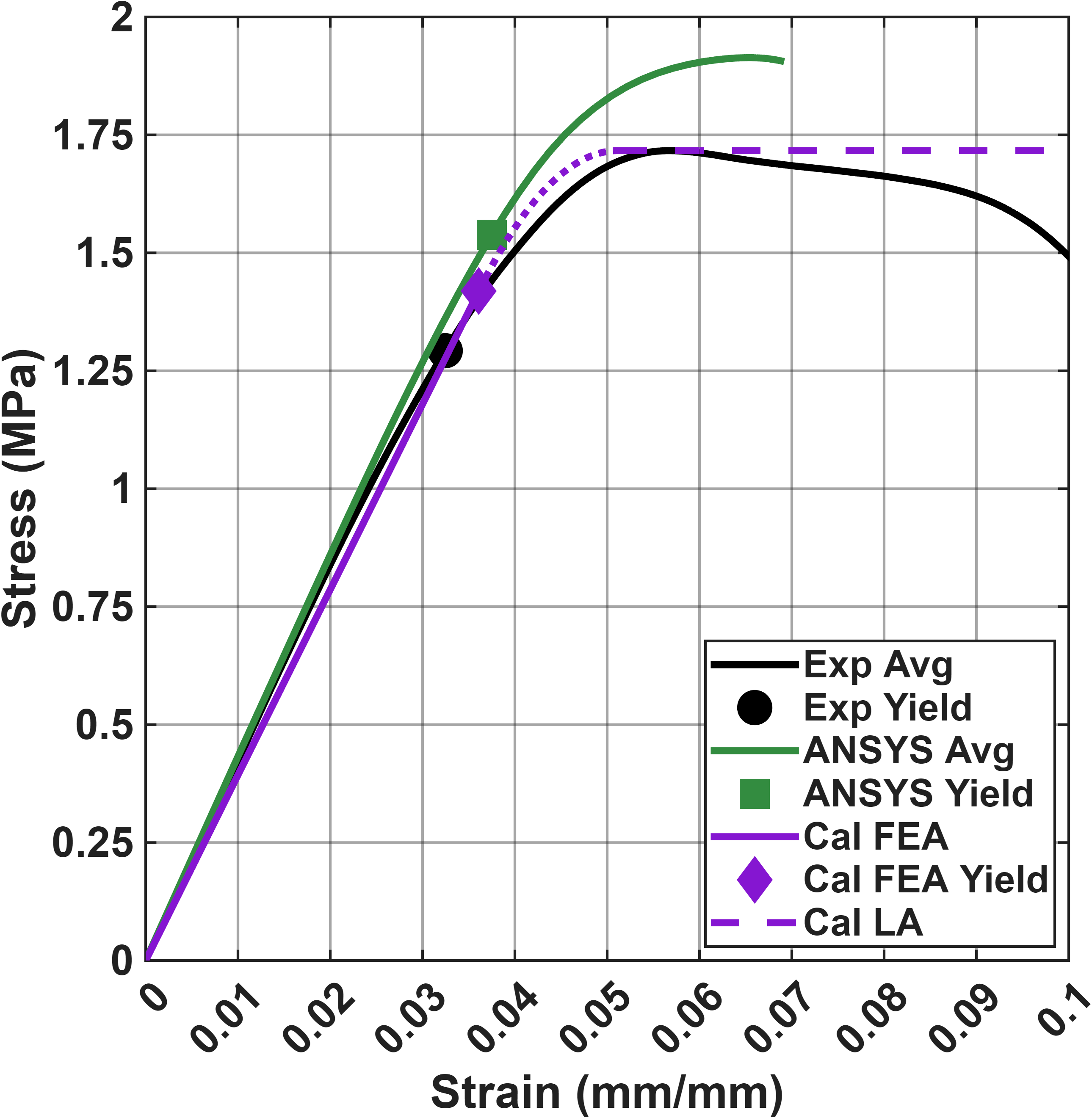} \\

\multicolumn{2}{c}{(c) $3\times3\times3$}

\end{tabular}

\caption{Comparison of stress-strain curves obtained from experiments, FEA-LA, and ANSYS for: (a) $1\times1\times1$; (b) $2\times2\times2$; (c) $3\times3\times3$; (d) $4\times4\times4$; and (e) $5\times5\times5$.}
\label{fig:comparison_stress_strain_1}

\end{figure}

\begin{figure}[htbp]
\ContinuedFloat
\centering

\setlength{\tabcolsep}{3pt}

\begin{tabular}{C{0.3\textwidth}C{0.3\textwidth}}

\textbf{PP-MY Range} &
\textbf{Final Calibrated} \\[0.5em]

\includegraphics[width=\linewidth]{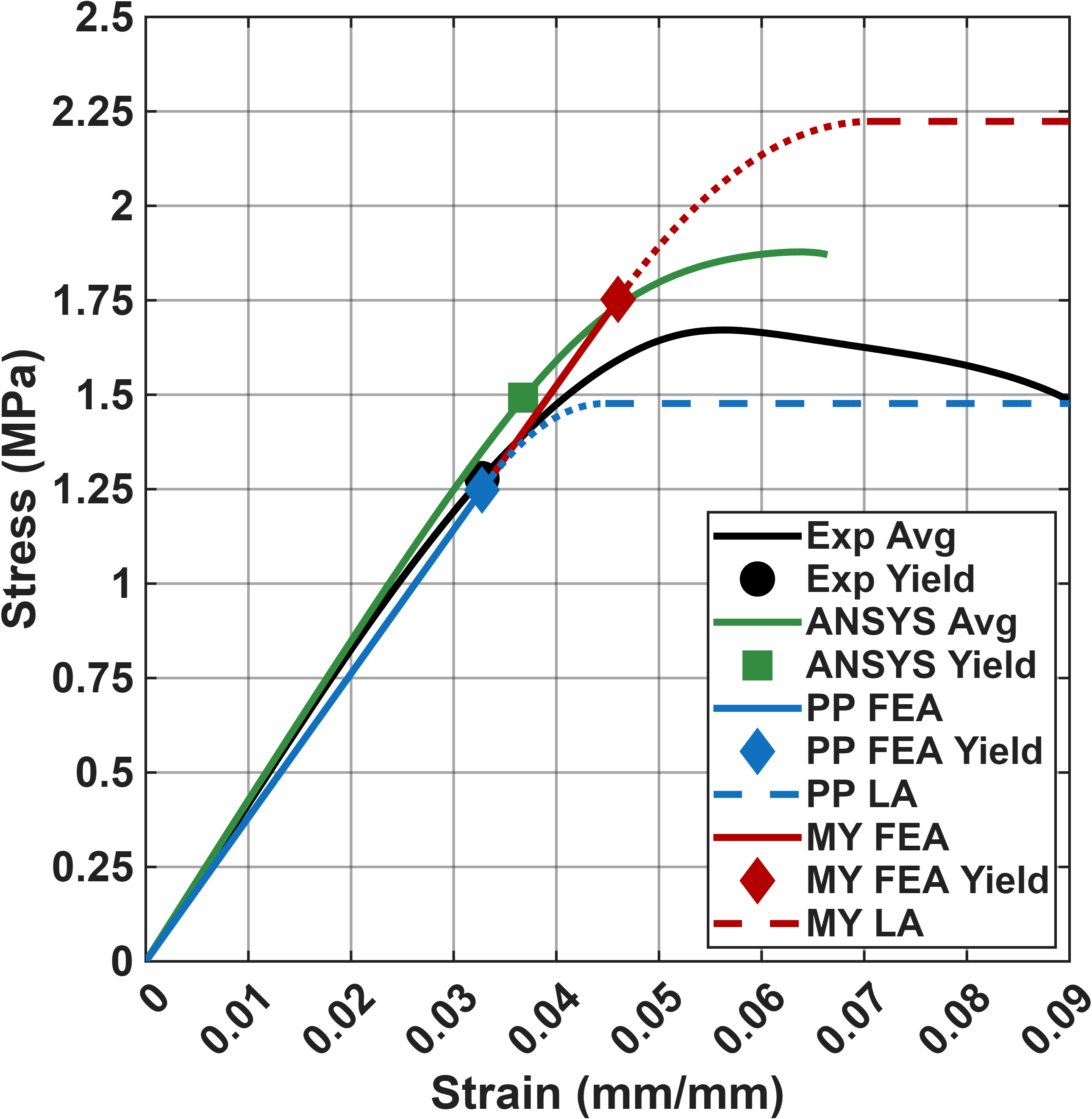} &
\includegraphics[width=\linewidth]{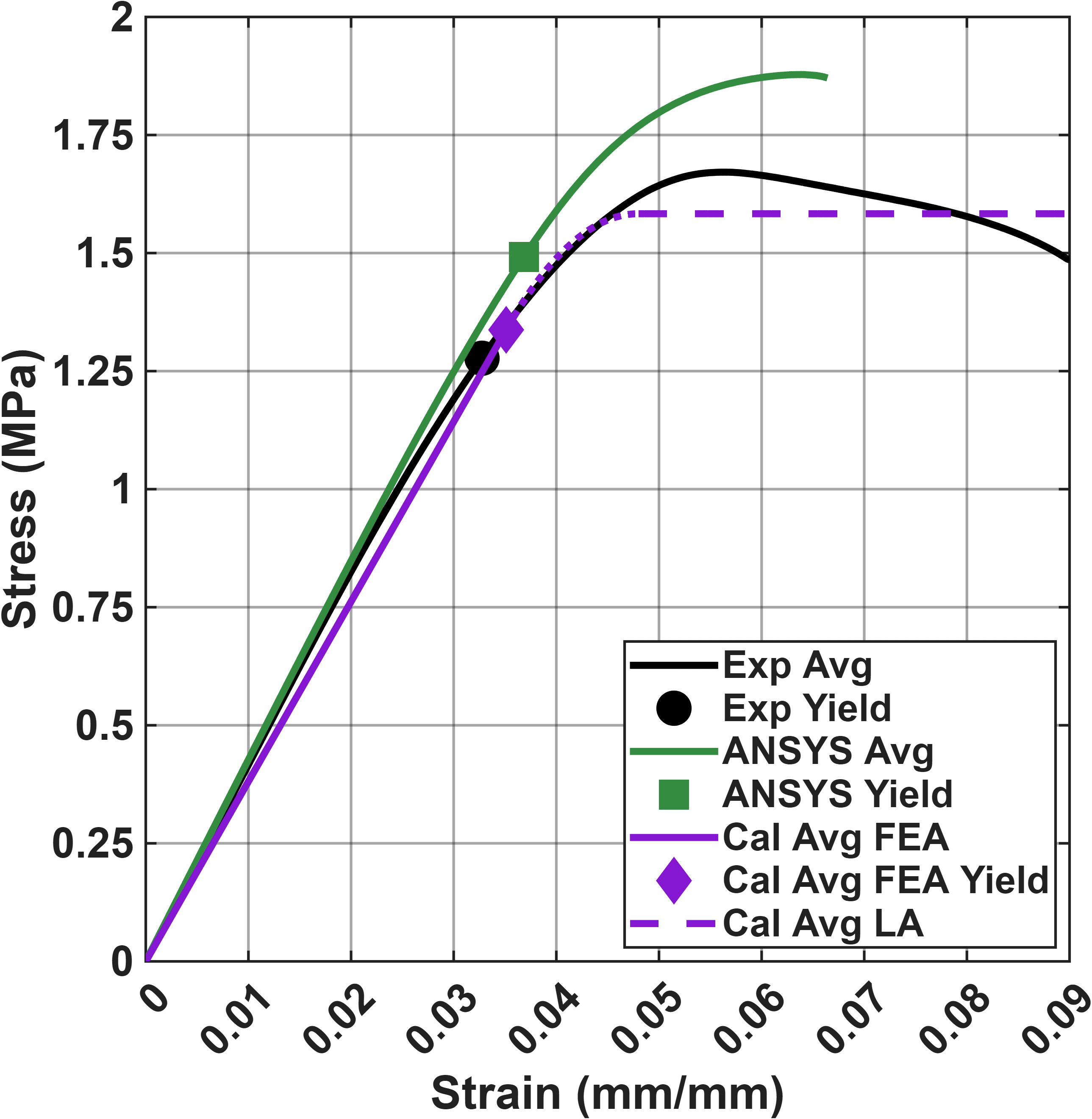} \\

\multicolumn{2}{c}{(d) $4\times4\times4$} \\[1em]

\includegraphics[width=\linewidth]{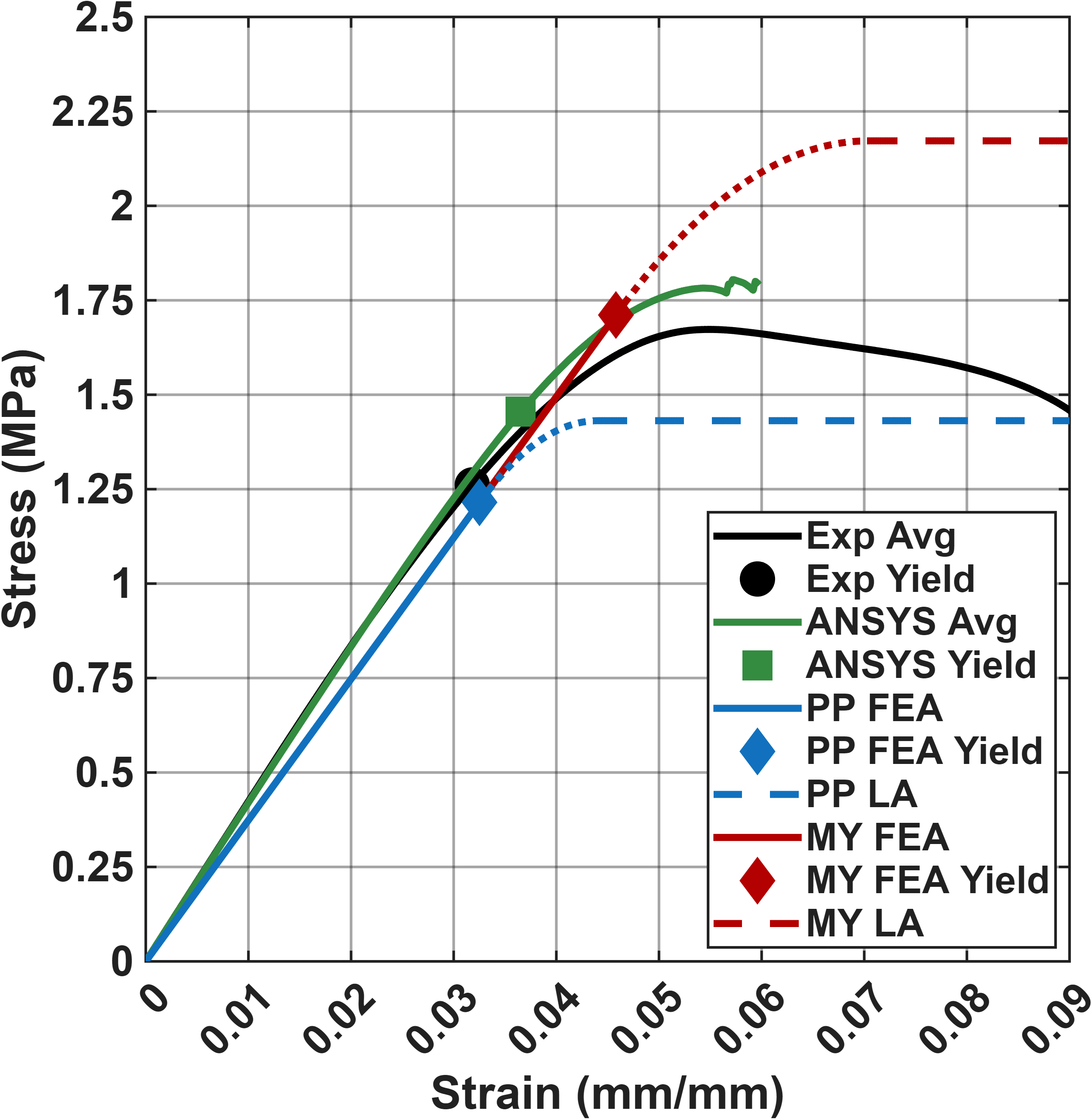} &
\includegraphics[width=\linewidth]{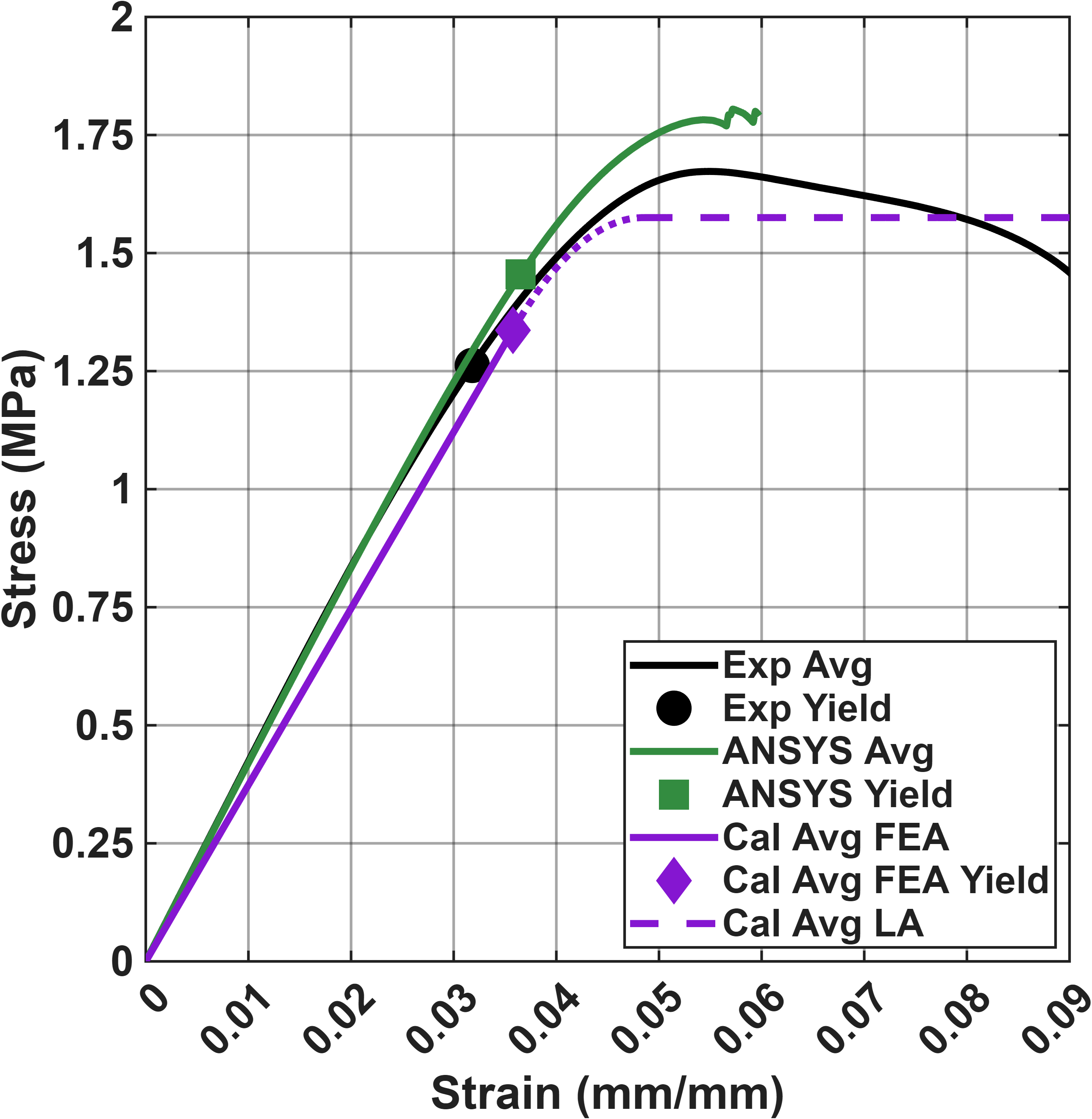} \\

\multicolumn{2}{c}{(e) $5\times5\times5$}

\end{tabular}

\caption{Comparison of stress-strain curves from experiments, FEA-LA, and ANSYS for: (a) $1\times1\times1$; (b) $2\times2\times2$; (c) $3\times3\times3$; (d) $4\times4\times4$; and (e) $5\times5\times5$ (continued).}
\label{fig:comparison_stress_strain_2}

\end{figure}

\begin{table}[htbp]
\centering
\footnotesize
\caption{Comparison of experimental (Exp.) results with ANSYS and the FEA-LA model (the range and calibrated (Cal.) value) for each lattice size. Percentage errors are calculated relative to the experimental values.}
\label{tab:accuracy_comparison_lattice_size}
\renewcommand{\arraystretch}{1.2}
\begin{tabular}{c c c c c c c c c}
\hline
\textbf{Lattice} &
\textbf{Property} &
\textbf{Exp.} &
\textbf{ANSYS} &
\textbf{Range} &
\textbf{Cal.} &
\textbf{ANSYS} &
\textbf{Range} &
\textbf{Cal.} \\
\textbf{Size} &
&
&
&
&
&
\textbf{Err.(\%)} &
\textbf{Err.(\%)} &
\textbf{Err.(\%)} \\
\hline

\multirow{4}{*}{1$\times$1$\times$1}
& $E^*$ & 49.196 & 47.901 & 47.042-51.467 & 49.196 & 2.6 & 4.4-4.6 & 0.0 \\
& $\sigma_\text{y}^*$ & 1.621 & 1.887 & 2.140-3.525 & 2.176 & 16.4 & 32.0-117.4 & 34.2 \\
& $\varepsilon_\text{y}^*$ & 0.035 & 0.041 & 0.044-0.072 & 0.044 & 18.0 & 24.1-104.3 & 26.1 \\
& $\sigma_\text{lim}^*$ & 2.176 & 2.335 & 2.140-3.525 & 2.176 & 7.3 & 1.6-62.0 & 0.0 \\
\hline

\multirow{4}{*}{2$\times$2$\times$2}
& $E^*$ & 43.389 & 44.306 & 38.272-41.873 & 41.873 & 2.1 & 11.8-3.5 & 3.5 \\
& $\sigma_\text{y}^*$ & 1.266 & 1.625 & 1.432-1.925 & 1.432 & 28.4 & 13.2-52.1 & 13.2 \\
& $\varepsilon_\text{y}^*$ & 0.031 & 0.039 & 0.034-0.046 & 0.034 & 24.1 & 9.7-47.5 & 9.7 \\
& $\sigma_\text{lim}^*$ & 1.734 & 1.984 & 1.769-2.408 & 1.769 & 14.4 & 2.0-38.8 & 2.0 \\
\hline

\multirow{4}{*}{3$\times$3$\times$3}
& $E^*$ & 42.442 & 43.301 & 35.936-39.317 & 39.317 & 2.0 & 15.3-7.4 & 7.4 \\
& $\sigma_\text{y}^*$ & 1.291 & 1.538 & 1.320-1.817 & 1.419 & 19.1 & 2.2-40.7 & 9.9 \\
& $\varepsilon_\text{y}^*$ & 0.032 & 0.038 & 0.034-0.046 & 0.036 & 15.7 & 3.5-42.5 & 11.3 \\
& $\sigma_\text{lim}^*$ & 1.717 & 1.915 & 1.597-2.314 & 1.717 & 11.5 & 7.0-34.8 & 0.0 \\
\hline

\multirow{4}{*}{4$\times$4$\times$4}
& $E^*$ & 41.671 & 42.826 & 34.819-38.095 & 38.095 & 2.8 & 16.4-8.6 & 8.6 \\
& $\sigma_\text{y}^*$ & 1.269 & 1.492 & 1.248-1.752 & 1.338 & 17.6 & 1.7-38.1 & 5.4 \\
& $\varepsilon_\text{y}^*$ & 0.032 & 0.037 & 0.033-0.046 & 0.035 & 13.5 & 0.9-41.7 & 8.2 \\
& $\sigma_\text{lim}^*$ & 1.672 & 1.878 & 1.477-2.224 & 1.583 & 12.4 & 11.7-33.0 & 5.3 \\
\hline

\multirow{4}{*}{5$\times$5$\times$5}
& $E^*$ & 42.349 & 42.127 & 34.154-37.367 & 37.367 & 0.5 & 19.4-11.8 & 11.8 \\
& $\sigma_\text{y}^*$ & 1.261 & 1.455 & 1.215-1.711 & 1.337 & 15.4 & 3.7-35.7 & 6.0 \\
& $\varepsilon_\text{y}^*$ & 0.032 & 0.037 & 0.033-0.046 & 0.036 & 15.0 & 2.3-44.1 & 12.6 \\
& $\sigma_\text{lim}^*$ & 1.673 & 1.789 & 1.431-2.172 & 1.575 & 6.9 & 14.5-29.8 & 5.9 \\
\hline
\multicolumn{9}{l}{\footnotesize\textit{Units:} $E^*$ (MPa), $\sigma_\text{y}^*$ (MPa), $\varepsilon_\text{y}^*$ (mm/mm), $\sigma_\text{lim}^*$ (MPa).} \\
\hline

\end{tabular}
\end{table}

\begin{table}[htbp]
\centering
\caption{Calibrated Young's modulus of the base material $E_\text{s}$ and effective length factor $K$ of for each lattice size.}
\label{tab:calibration_parameters}

\begin{tabular}{lcc}
\toprule
Lattice & $E_\text{s}$ (MPa) & $K$ \\
\midrule
$1\times1\times1$ & 1884.1 & 0.992   \\
$2\times2\times2$ & 1971.1 & 1   \\
$3\times3\times3$ & 1971.1 & 0.965   \\
$4\times4\times4$ & 1971.1 & 0.966  \\
$5\times5\times5$ & 1971.1 & 0.953  \\
\bottomrule
\end{tabular}

\end{table}

Fig.~\ref{fig:comparison_stress_strain_1} and Table~\ref{tab:accuracy_comparison_lattice_size} also illustrate the difference between the effective yield strength and maximum strength predicted by the FEA-LA model. For the \(1\times1\times1\) specimen, \(\sigma_\text{y}^*\) and \(\sigma_\text{lim}^*\) are identical, indicating that first-strut failure coincides with the maximum load capacity. In contrast, for the larger specimens, the FEA-LA model predicts that the lattice can continue to sustain additional load after the first strut fails due to load redistribution, as shown in Fig.~\ref{fig:5x5x5_exp_ansys_frames}(d)-(f). Specifically, the maximum load capacity exceeds the first-strut-failure load by \(23.5\%\), \(21.0\%\), \(18.3\%\), and \(17.8\%\) for the \(2\times2\times2\), \(3\times3\times3\), \(4\times4\times4\), and \(5\times5\times5\) lattices, respectively.

\begin{figure}[htbp]
\centering

\begin{tabular}{cc}
\includegraphics[width=0.45\textwidth]{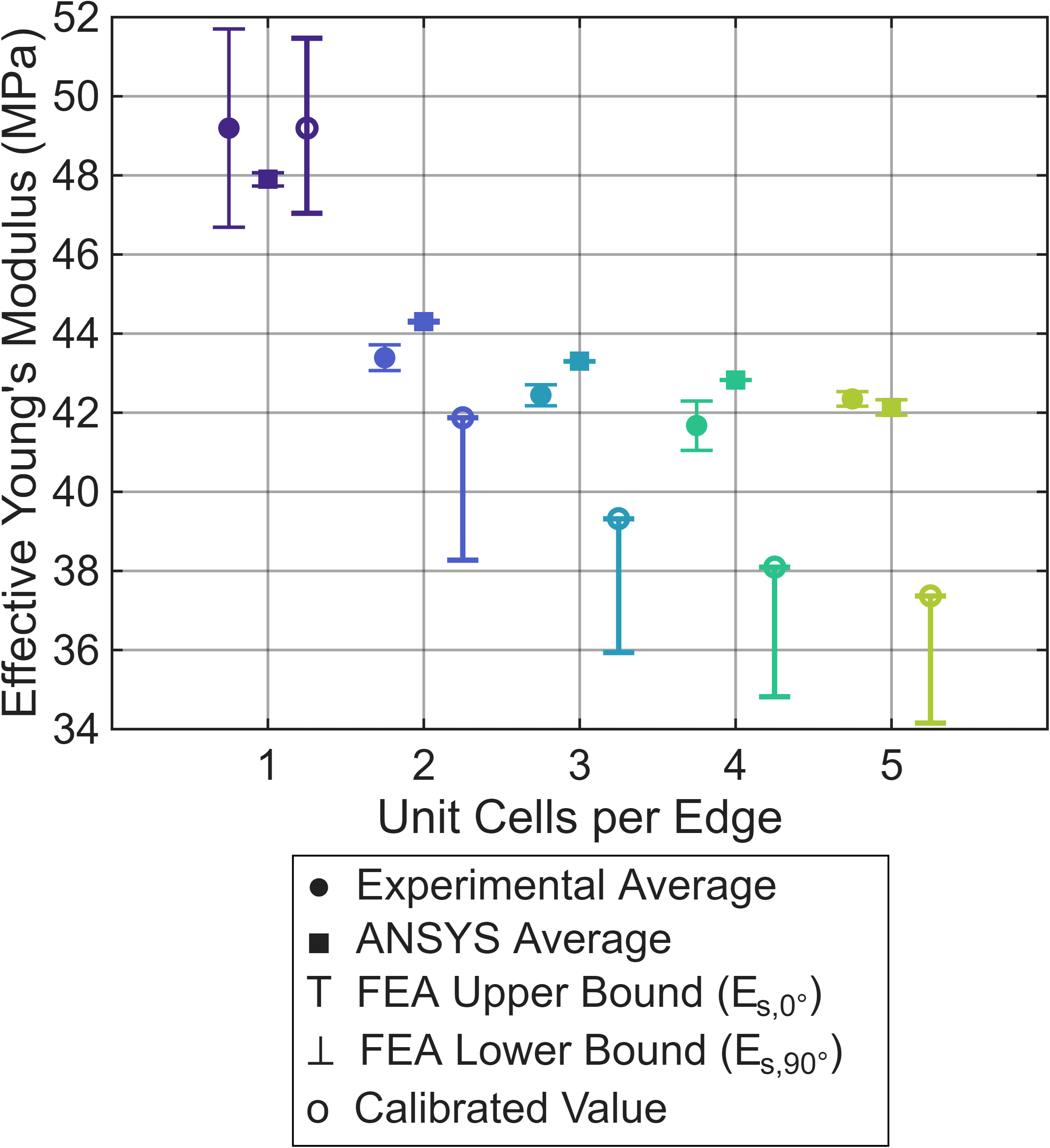} &
\includegraphics[width=0.45\textwidth]{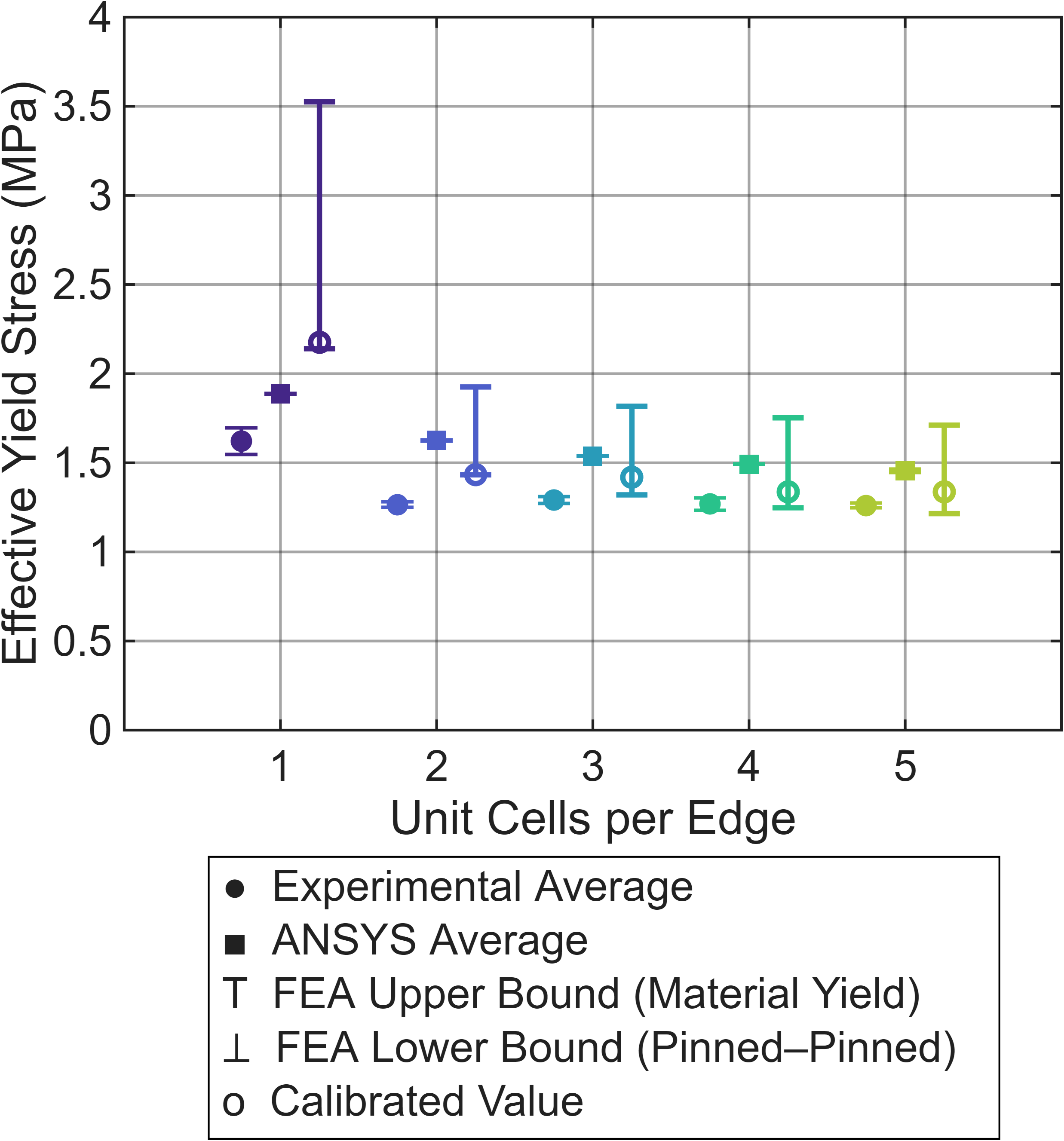} \\

(a) $E^*$ Homogenization &
(b) $\sigma_\text{y}^*$ Homogenization \\[1em]

\includegraphics[width=0.45\textwidth]{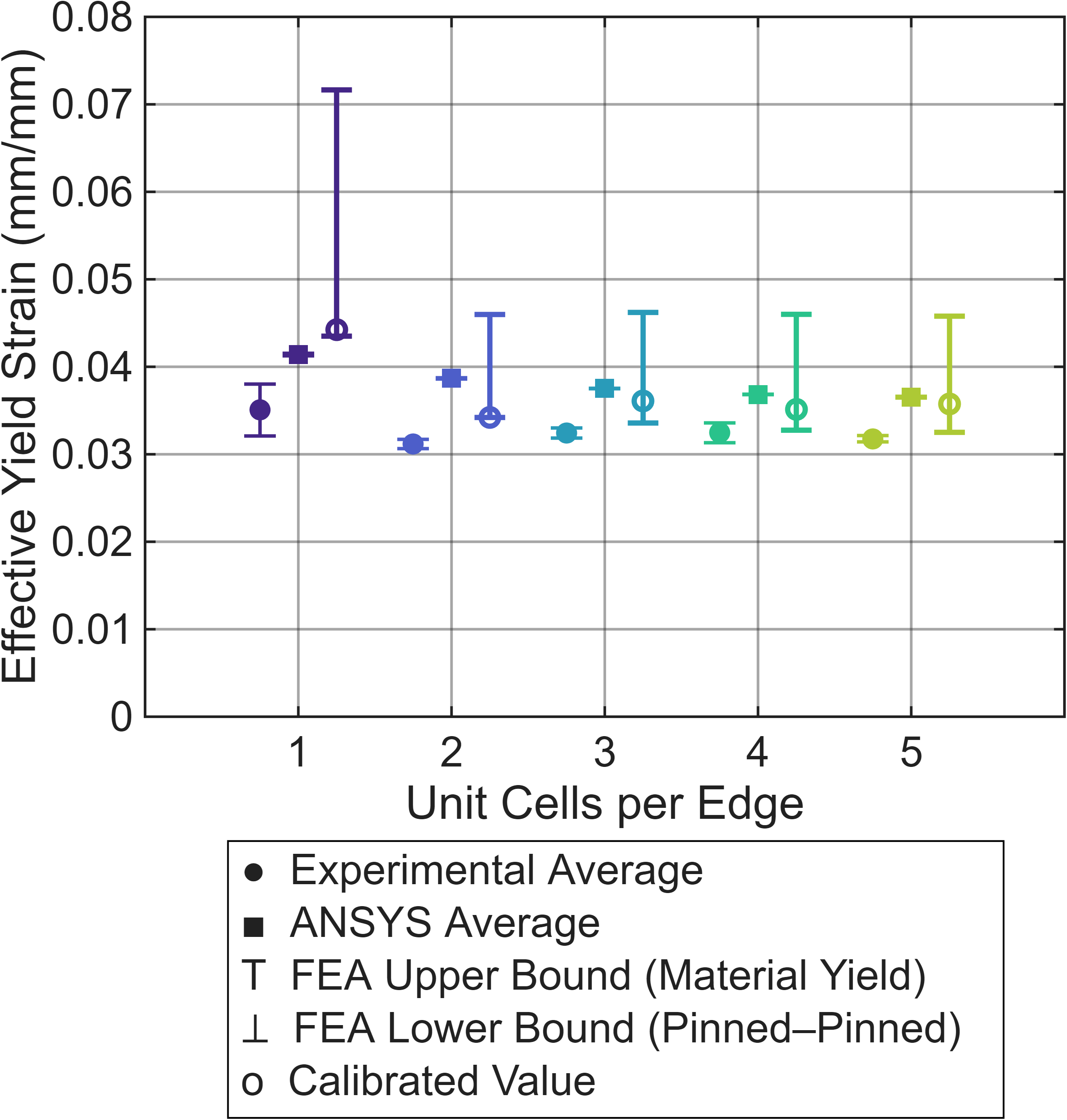} &
\includegraphics[width=0.45\textwidth]{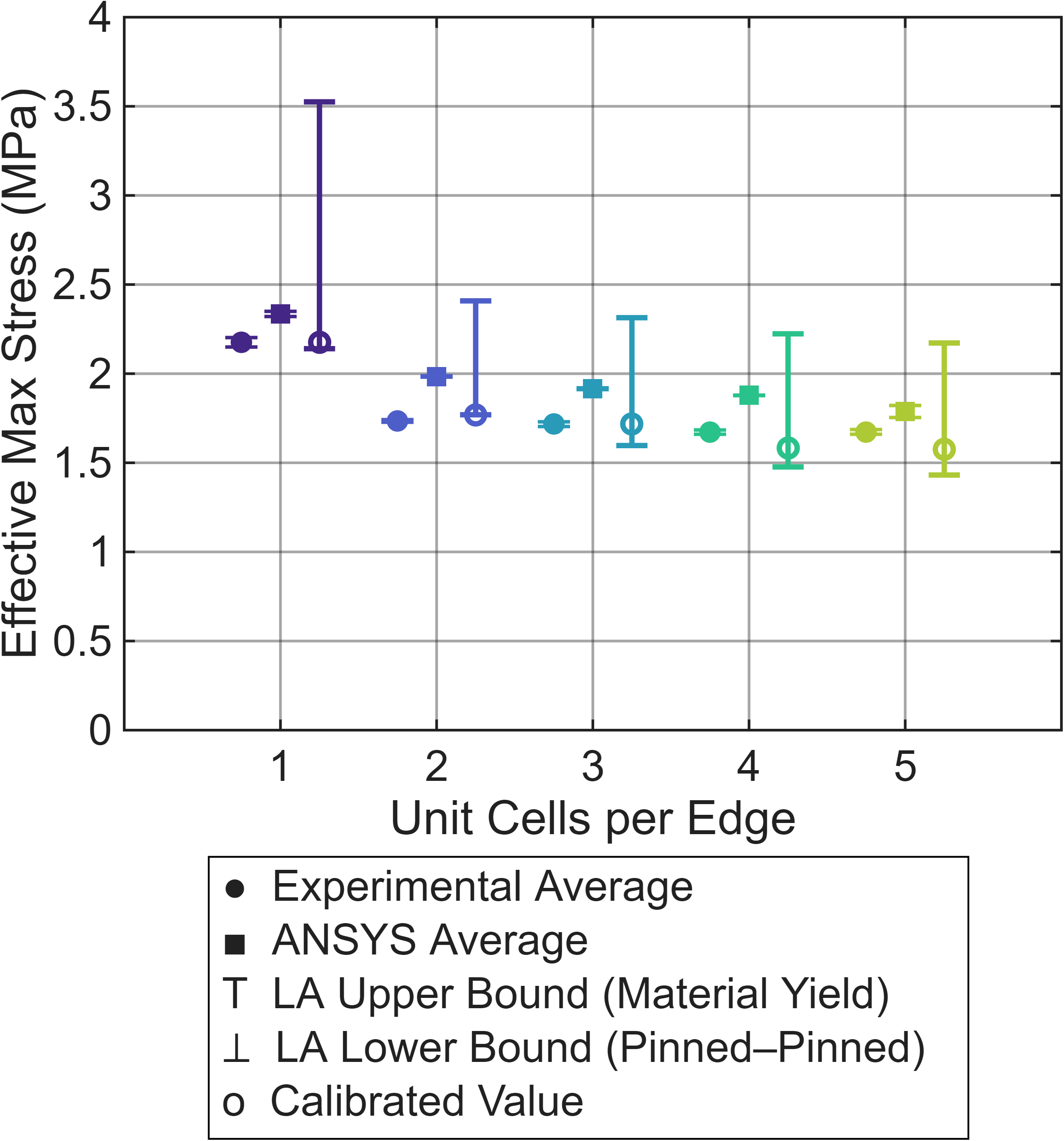} \\

(c) $\varepsilon_\text{y}^*$ Homogenization &
(d) $\sigma_\text{lim}^*$ Homogenization \\
\end{tabular}

\caption{Homogenization of the FEA-LA model's mechanical properties for the octet-truss lattice as lattice size increases, and comparison against experimental and ANSYS values: (a) effective Young's modulus $E^*$, (b) effective yield strength $\sigma^*_\text{y}$, (c) effective yield strain $\varepsilon^*_\text{y}$, and (d) effective maximum strength $\sigma^*_\text{lim}$.}
\label{fig:homogenization_exp_ansys}
\end{figure}

Fig.~\ref{fig:homogenization_exp_ansys} compares the mechanical properties as a function of lattice size obtained from the experiments, ANSYS simulations, and the FEA-LA model. The error bars for the experimental and ANSYS results represent the standard deviations calculated from the five samples for each lattice size. The FEA-LA model captures the homogenization trends in the effective Young's modulus, effective yield stress and strain, and effective maximum stress as the number of unit cells increases. For most properties, the FEA-LA predictions show improved agreement with the experimental and ANSYS results as the lattice size increases. The exception is \(E^*\), for which the discrepancy increases with lattice size, illustrating an inherent limitation of the bar-element representation in predicting the elastic response.

\subsubsection{Comparison of Computational Expense}

The primary objective of the FEA-LA model is to predict the elastic response and collapse load of lattice structures with significantly reduced computational cost compared to a full solid-element FEA model. Computational times were collected for each lattice configuration considered in the previous section for both the MATLAB bar-element FEA-LA model and ANSYS solid-element FEA model. They are presented in Table~\ref{tab:compute_costs}. The ANSYS solid-element FEA simulations were conducted on a supercomputer which features AMD EPYC 7702P processors. ANSYS CPU-hours are defined as allocated cores multiplied by wall time to peak load.  The FEA-LA computations were single-core MATLAB runs with an AMD Ryzen 7 7700X processor.

\begin{table}[H]
\centering
\small
\caption{Computational cost comparison between MATLAB bar-element FEA-LA and ANSYS solid-element FEA models across lattice sizes.}
\label{tab:compute_costs}

\begin{tabular}{l
                r r r
                r r}
\toprule
\multirow{2}{*}{Lattice} 
& \multicolumn{3}{c}{Solid-Element FEA (ANSYS)} 
& \multicolumn{2}{c}{FEA-LA (MATLAB)} \\
\cmidrule(lr){2-4} \cmidrule(lr){5-6}
& Wall Time (hr) 
& Cores 
& CPU-Hours 
& Wall Time (s) 
& CPU-Hours \\
\midrule

$1\times1\times1$ & 0.15 & 32 & 4.87 & 0.005 & $1.42\times10^{-6}$ \\
$2\times2\times2$ & 0.68 & 64 & 43.50 & 0.016 & $4.32\times10^{-6}$ \\
$3\times3\times3$ & 2.08 & 64 & 133.11 & 0.096 & $2.68\times10^{-5}$ \\
$4\times4\times4$ & 7.53 & 128 & 964.35 & 0.576 & $1.60\times10^{-4}$ \\
$5\times5\times5$ & 13.41 & 128 & 1716.82 & 2.662 & $7.39\times10^{-4}$ \\

\bottomrule
\end{tabular}
\end{table}

The ratio of ANSYS to FEA-LA PP-MY CPU-hour consumption spans approximately $10^{6.4}$ – $10^{7.0}$ across all lattice sizes, with a mean $\log_{10}$ ratio of 6.66. This corresponds to a consistent reduction of approximately 6-7 orders of magnitude in total computational cost for the reduced-order MATLAB formulation that computes the PP-MY range. The significantly higher computational cost of the ANSYS simulations is expected due to the use of a nonlinear solver which includes iterative contact detection, plasticity updates, and distributed-memory parallel communication overhead. These factors introduce substantial additional computational cost compared to the reduced-order MATLAB bar-element FEA-LA formulation.

\subsection{Parametric Study of Failure Modes}

\begin{figure}[htbp]
\centering

\setlength{\tabcolsep}{3pt}

\begin{tabular}{C{0.26\textwidth}C{0.26\textwidth}C{0.26\textwidth}}

\textbf{Uniaxial Compression} &
\textbf{Biaxial Compression} &
\textbf{Triaxial Compression} \\[0.5em]

\includegraphics[width=\linewidth]{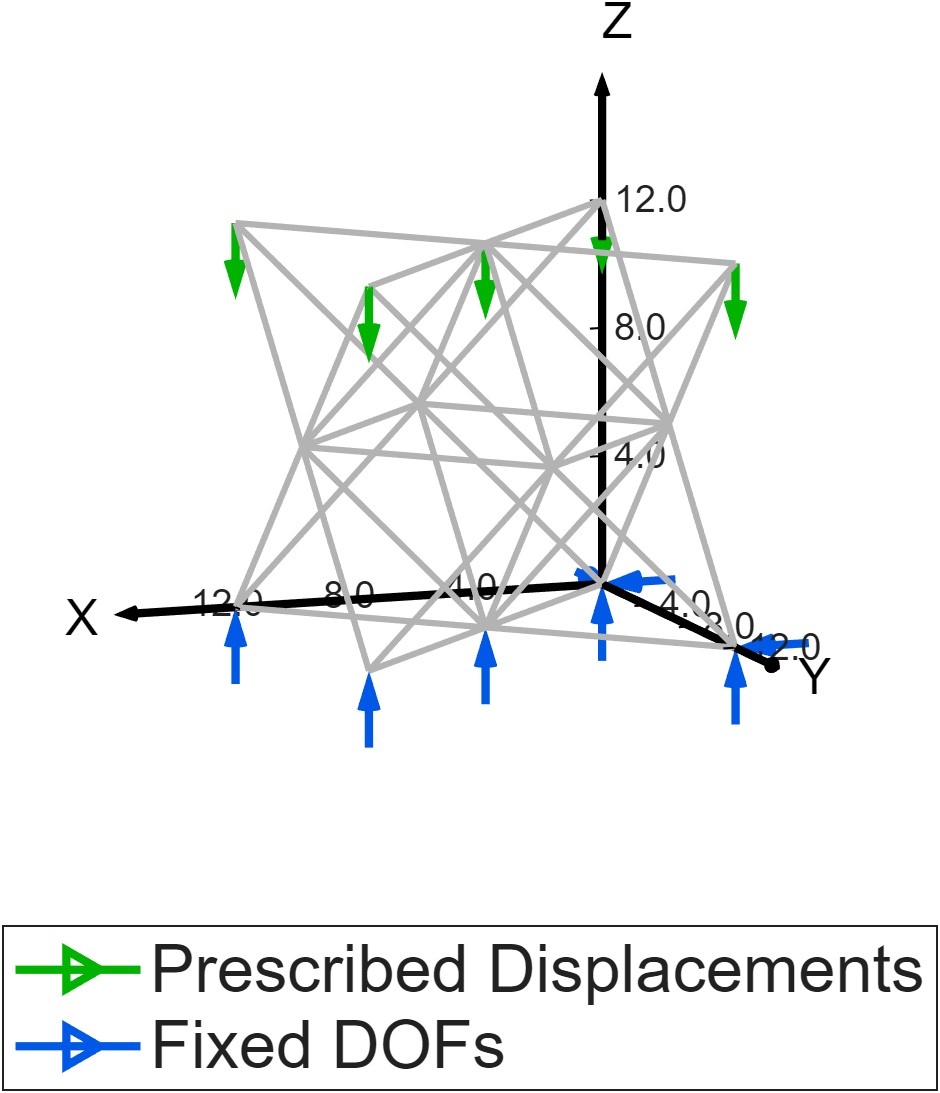} &
\includegraphics[width=\linewidth]{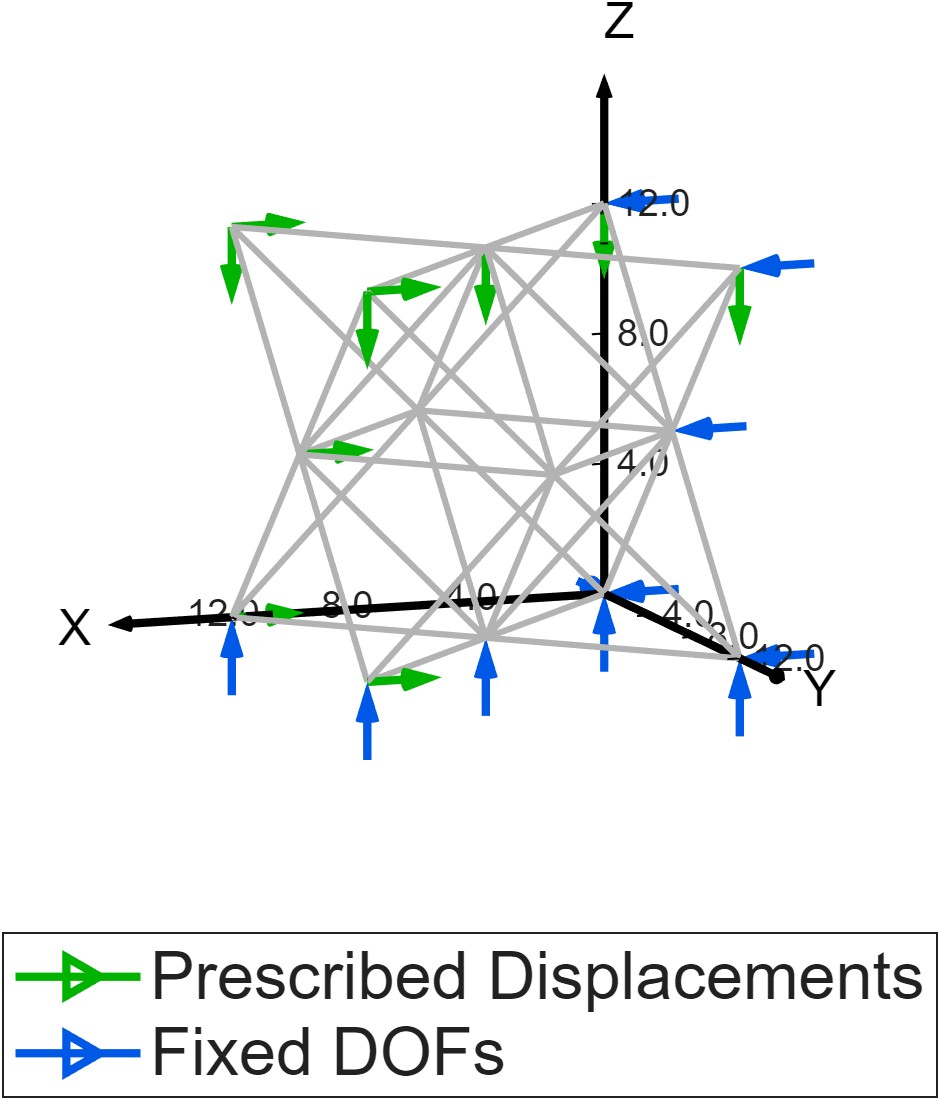} &
\includegraphics[width=\linewidth]{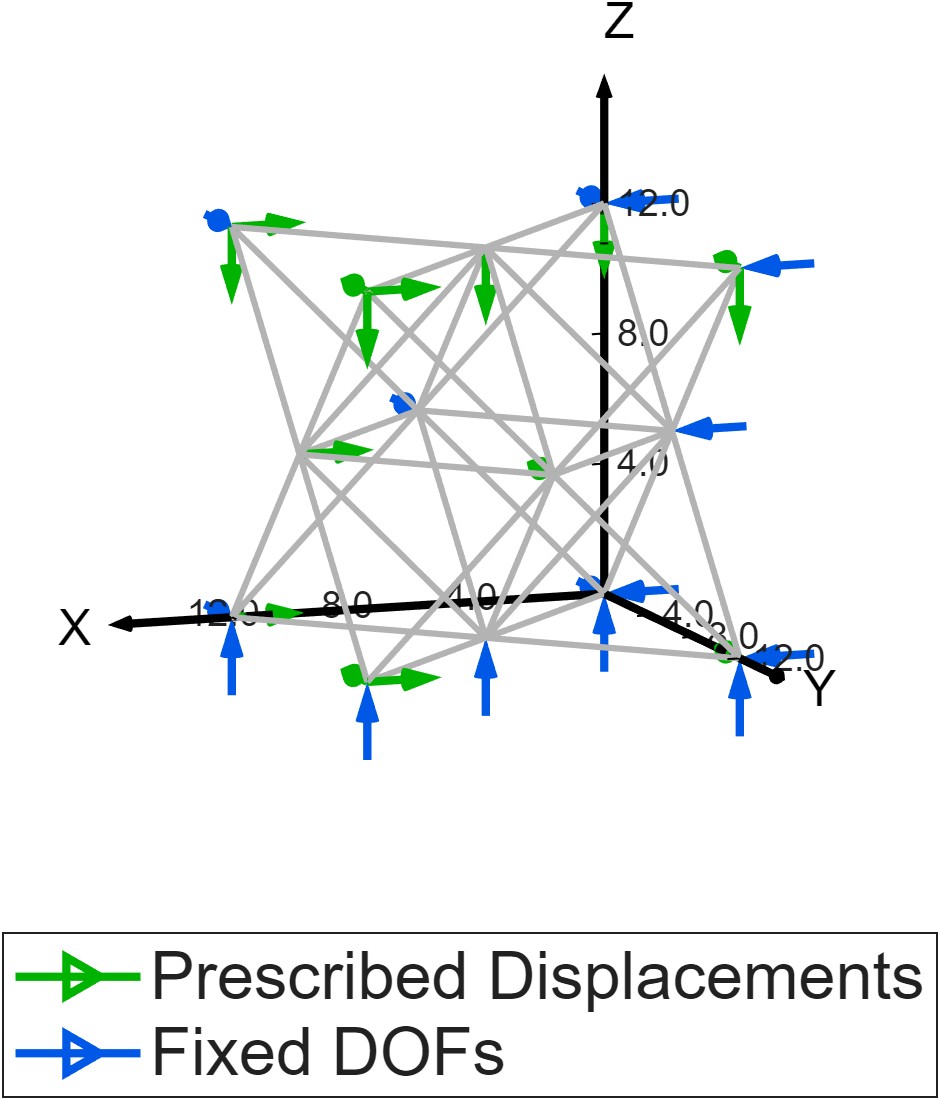} \\

\multicolumn{3}{c}{(a) FEA} \\[1em]

\includegraphics[width=0.85\linewidth]{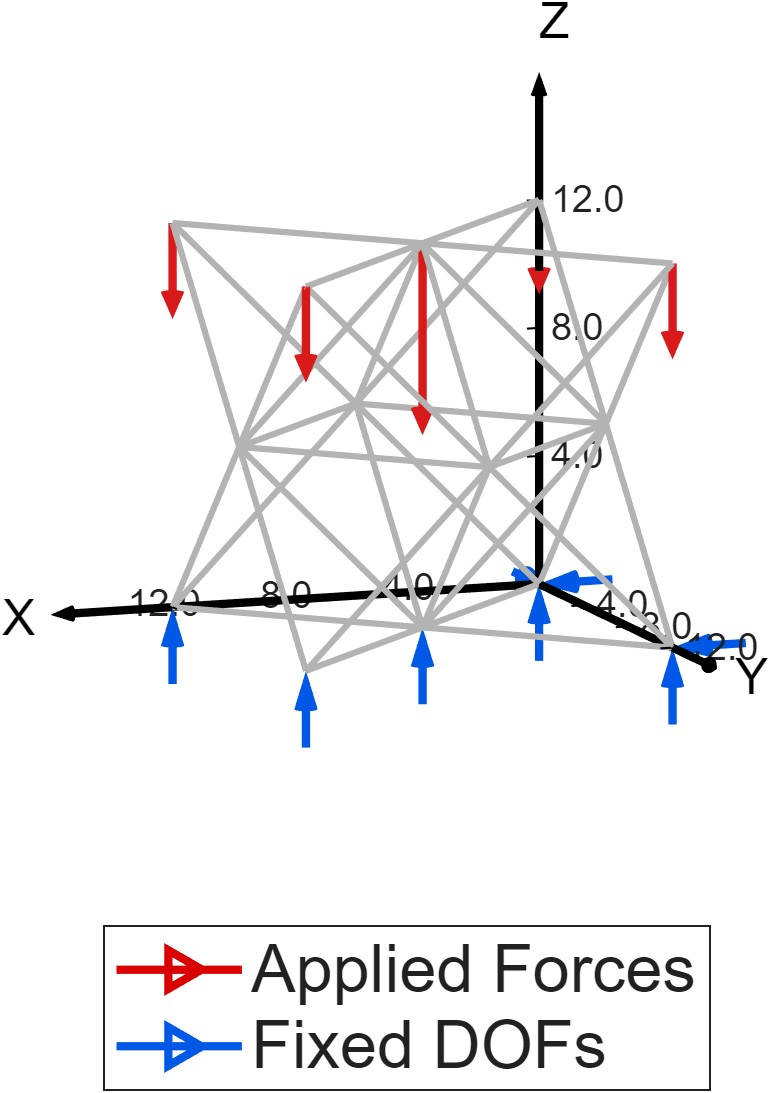} &
\includegraphics[width=0.85\linewidth]{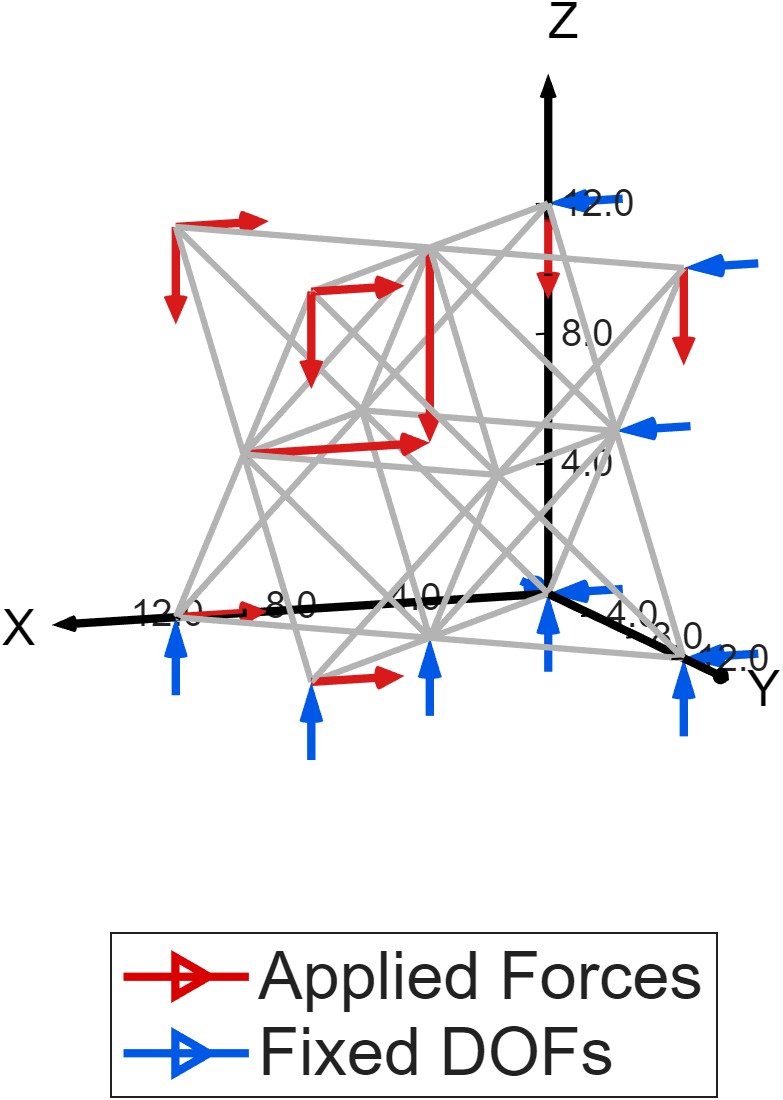} &
\includegraphics[width=0.85\linewidth]{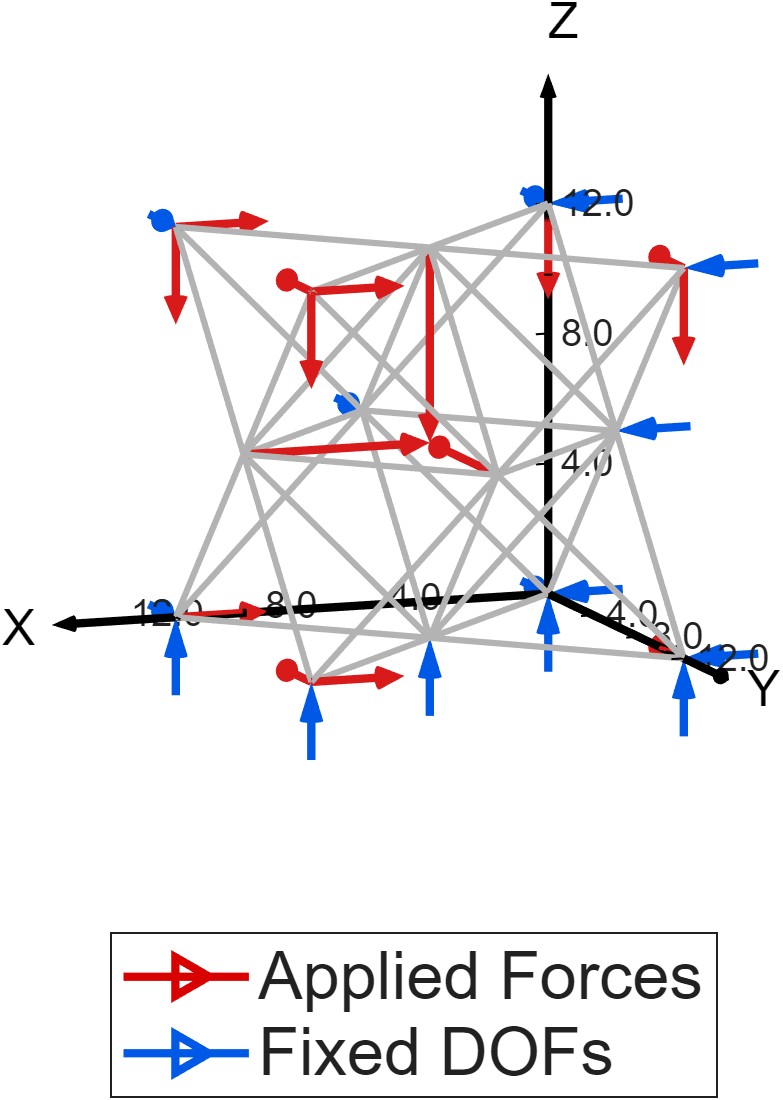} \\

\multicolumn{3}{c}{(b) LA}

\end{tabular}

\caption{Boundary conditions for the three loading cases in the parametric study: (a) FEA simulations, and (b) LA simulations.}
\label{fig:parameter_study_BCs}

\end{figure}

The experimental validation of the FEA-LA model demonstrated that increasing the number of unit cells reduces boundary effects and promotes homogenization of the effective mechanical response under uniaxial compression. Building on these results, the validated FEA-LA framework is used here to investigate the effects of lattice size on the failure behavior of octet-truss lattices under uniaxial, biaxial, and triaxial compression. The independent variables are the number of unit cells, ranging from \(1\times1\times1\) to \(5\times5\times5\), and the loading condition. The boundary conditions for each loading case are shown for a $1\times1\times1$ lattice in Fig.~\ref{fig:parameter_study_BCs}. The load pattern implemented for LA is extracted from the FEA reaction force pattern obtained by displacing the top surface nodes of the lattice downwards a uniform distance. Based on the validation results presented in Section~\ref{subsec:lattice_size_homogenization}, a pinned-pinned effective length factor ($K=1$) was selected for the following parameter study because it provided reasonable predictions while requiring no additional fitting. The Young's modulus of the base material was also selected as $E_\text{s} = 1886.4$~MPa as it corresponds to the average of the experimentally measured values for specimens printed in $0^{\circ}$ and $90^{\circ}$ orientations as discussed in Section~\ref{subsec:uniaxial_tension_base_mat}. These choices allow investigation of lattice behavior independent of experimental calibration. All other FEA-LA model settings are kept consistent with those described in Section~\ref{subsec:lattice_size_homogenization}. In this section, we discuss the stress and failure fields for the $5\times5\times5$ lattice under unaxial, biaxial, and triaxial compressions. The stress and failure fields for all the other lattice sizes are presented in Appendix \ref{sec:parameter_study_stress_failure_fields}. 

\begin{figure}[htbp]
\centering

\begin{tabular}{cc}
\includegraphics[width=0.31\textwidth]{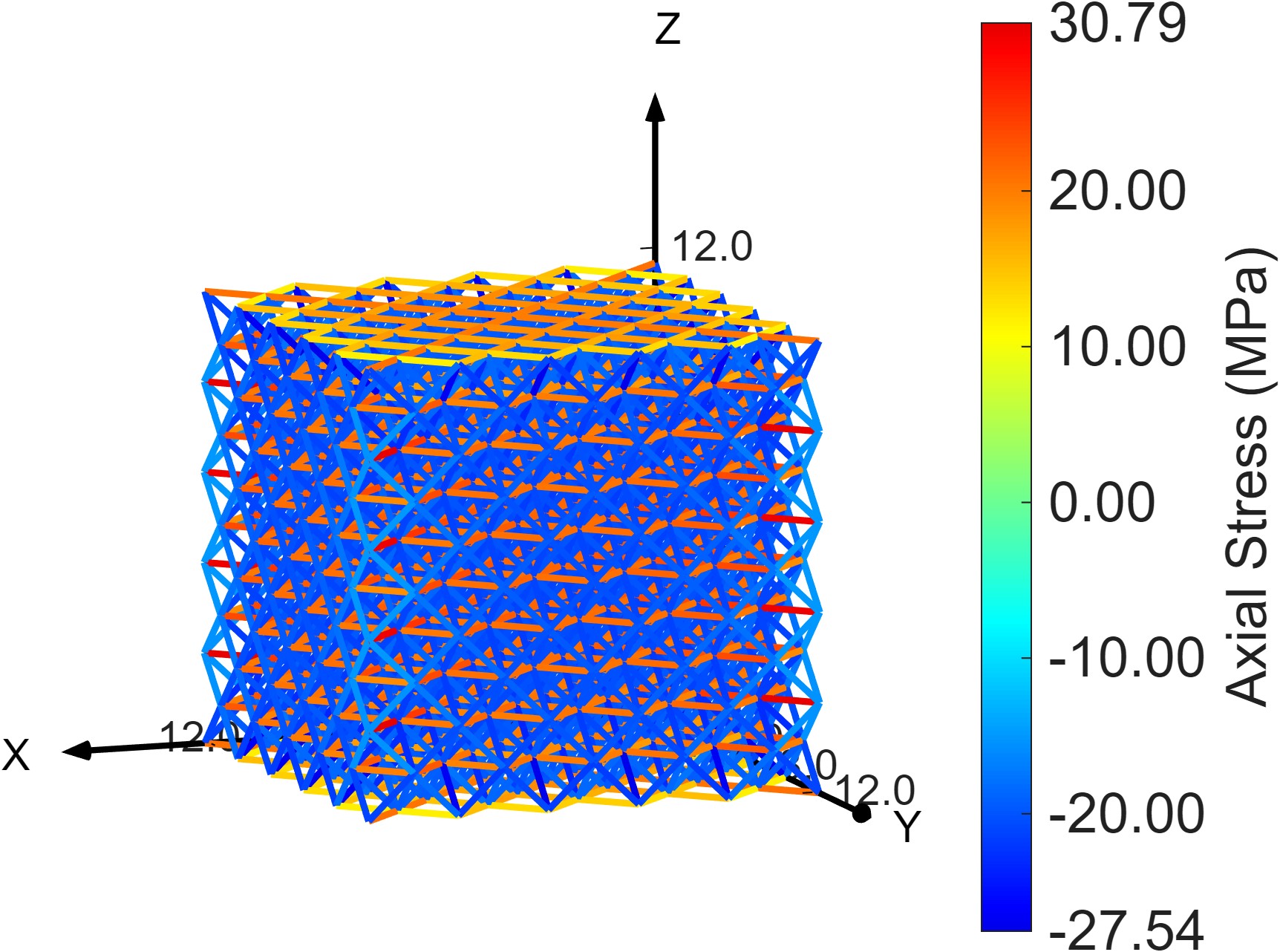} &
\includegraphics[width=0.31\textwidth]{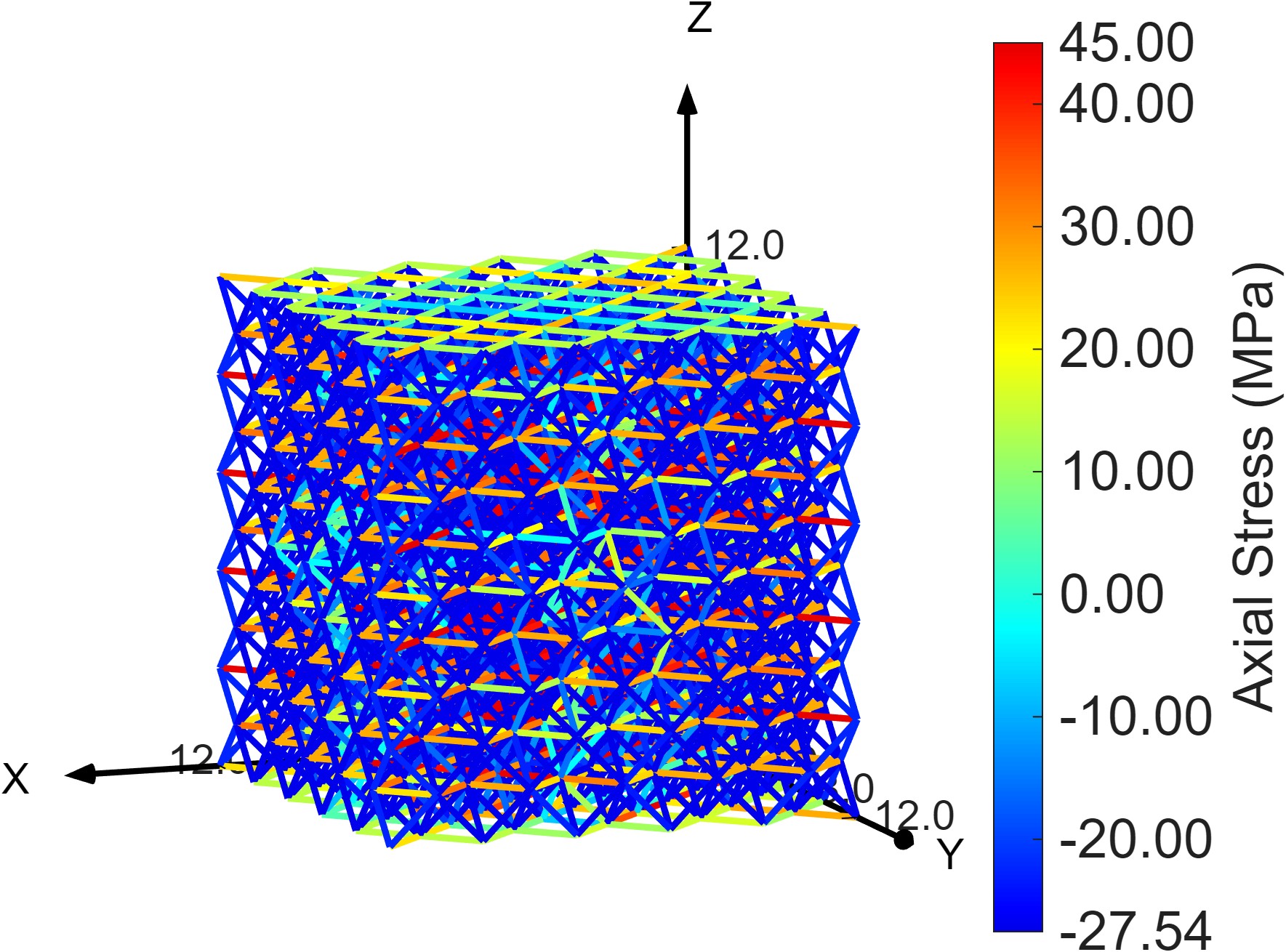} \\

(a) FEA Stress &
(b) LA Stress \\[1em]

\includegraphics[width=0.31\textwidth]{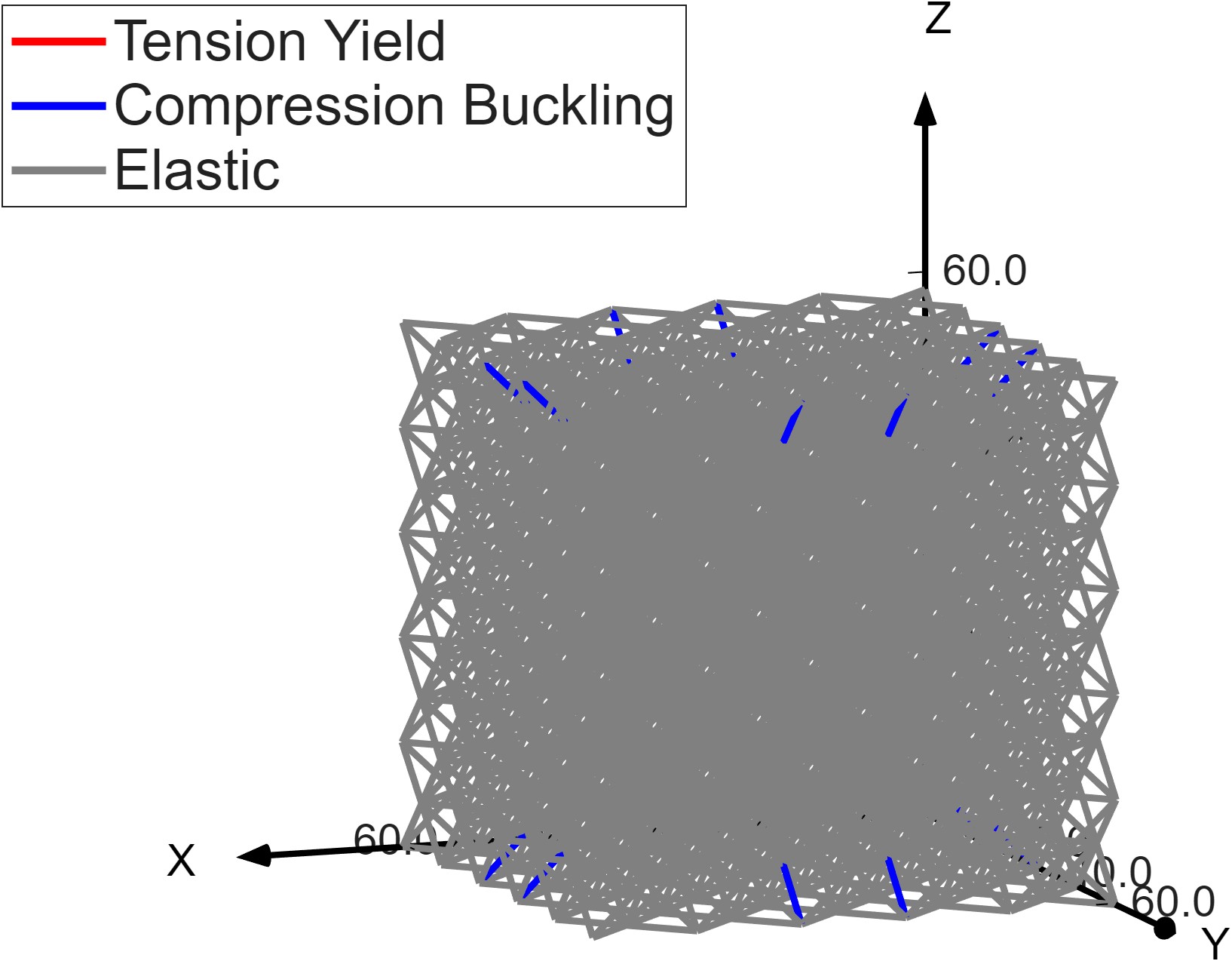} &
\includegraphics[width=0.31\textwidth]{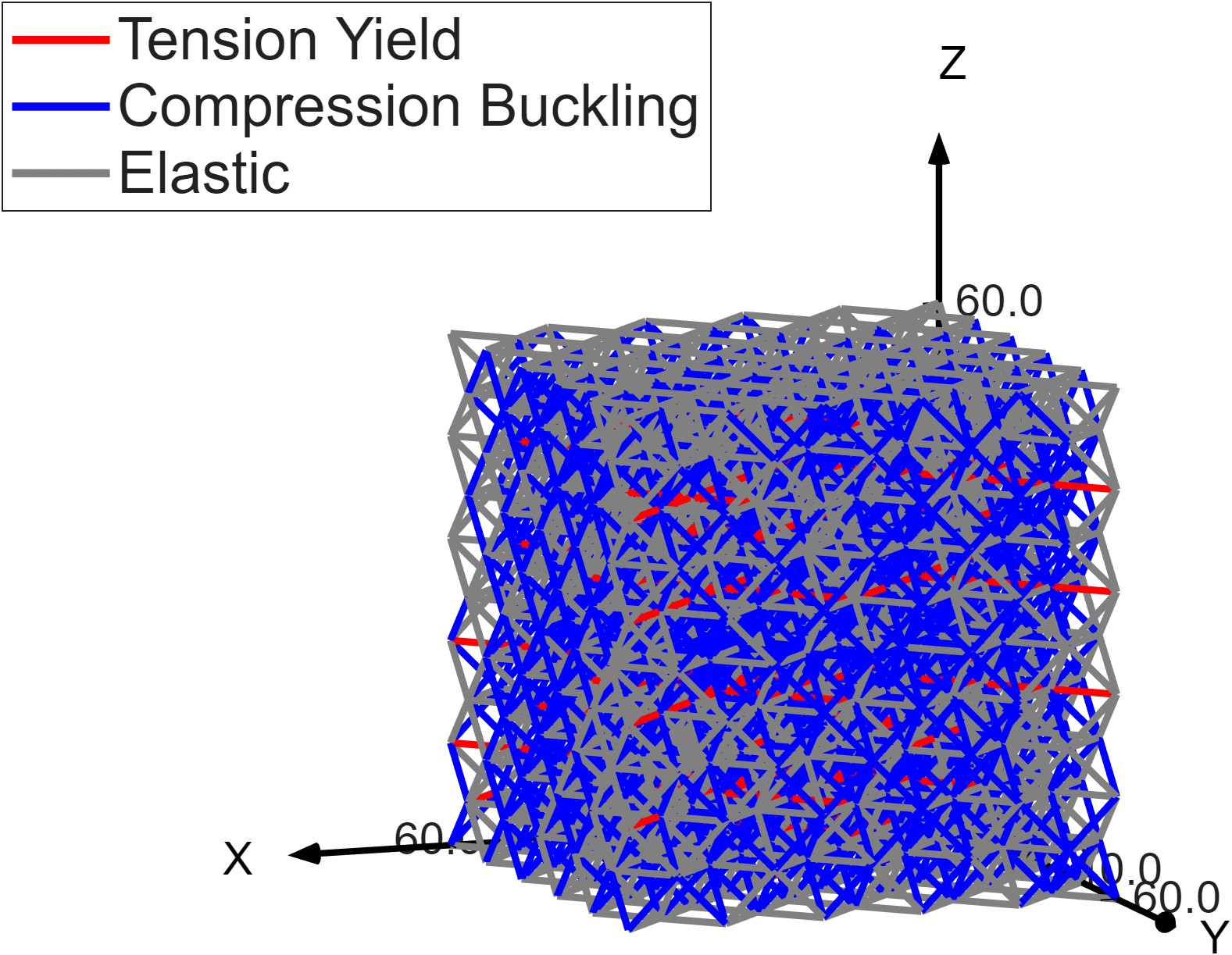} \\

(c) FEA Failure &
(d) LA Failure \\
\end{tabular}

\caption{Comparison of stress and failure fields predicted by the FEA-LA model for the \(5\times5\times5\) octet-truss lattice under uniaxial compression: (a) FEA stress field, (b) LA stress field, (c) FEA failure field, and (d) LA failure field.}
\label{fig:uniaxial_stress_failure_5x5x5_body}
\end{figure}

Fig.~\ref{fig:uniaxial_stress_failure_5x5x5_body} compares the stress and failure fields predicted by the FEA and LA models for the \(5\times5\times5\) octet-truss lattice under uniaxial compression. The FEA stress field in Fig.~\ref{fig:uniaxial_stress_failure_5x5x5_body}(a) represents the elastic force distribution at the onset of first-member failure, whereas the LA stress field in Fig.~\ref{fig:uniaxial_stress_failure_5x5x5_body}(b) represents the redistributed internal forces at the collapse load. Although the two models exhibit similar overall spatial patterns, the LA solution shows a broader range of member stresses, indicating substantial load redistribution after the first struts reach their capacities. This distinction is more evident in the corresponding failure fields. In the FEA prediction, Fig.~\ref{fig:uniaxial_stress_failure_5x5x5_body}(c), only a small number of struts reach their failure limits, and the failure is dominated by compressive buckling. In contrast, the LA collapse field in Fig.~\ref{fig:uniaxial_stress_failure_5x5x5_body}(d) contains a much larger number of failed struts distributed throughout the lattice, with compressive buckling as the dominant failure mechanism and a smaller number of struts reaching tensile yielding. These results illustrate that first-member failure does not necessarily correspond to structural collapse. Instead, the lattice can redistribute load among the remaining struts and sustain additional external loading before reaching its global collapse capacity.

The predicted failure modes are also qualitatively consistent with the experimental observations and ANSYS simulations shown in Fig.~\ref{fig:5x5x5_exp_ansys_frames}. In the experiments, buckling initiates in a localized group of struts near the top of the lattice around the first peak load, while the corresponding ANSYS results similarly exhibit localized deformation and elevated stresses in these regions. This behavior is consistent with the FEA prediction, in which first-member failure is dominated by compressive buckling and remains relatively localized. The experiments and ANSYS simulations also indicate that buckled struts can continue to carry load after the onset of instability, which is consistent with the load-redistribution mechanism represented by the LA model. It is worth noting, however, that a direct comparison of the locations of failed struts is difficult because lattice buckling is highly sensitive to small geometric imperfections and therefore occurs in a largely stochastic manner. Consequently, the specific struts that buckle first may vary among nominally identical experimental specimens and among ANSYS simulations with different imperfection patterns. The comparison is therefore made in terms of the dominant failure mechanism and the overall spatial characteristics of failure rather than through one-to-one matching of individual failed struts.



\begin{figure}[htbp]
\centering

\begin{tabular}{cc}
\includegraphics[width=0.31\textwidth]{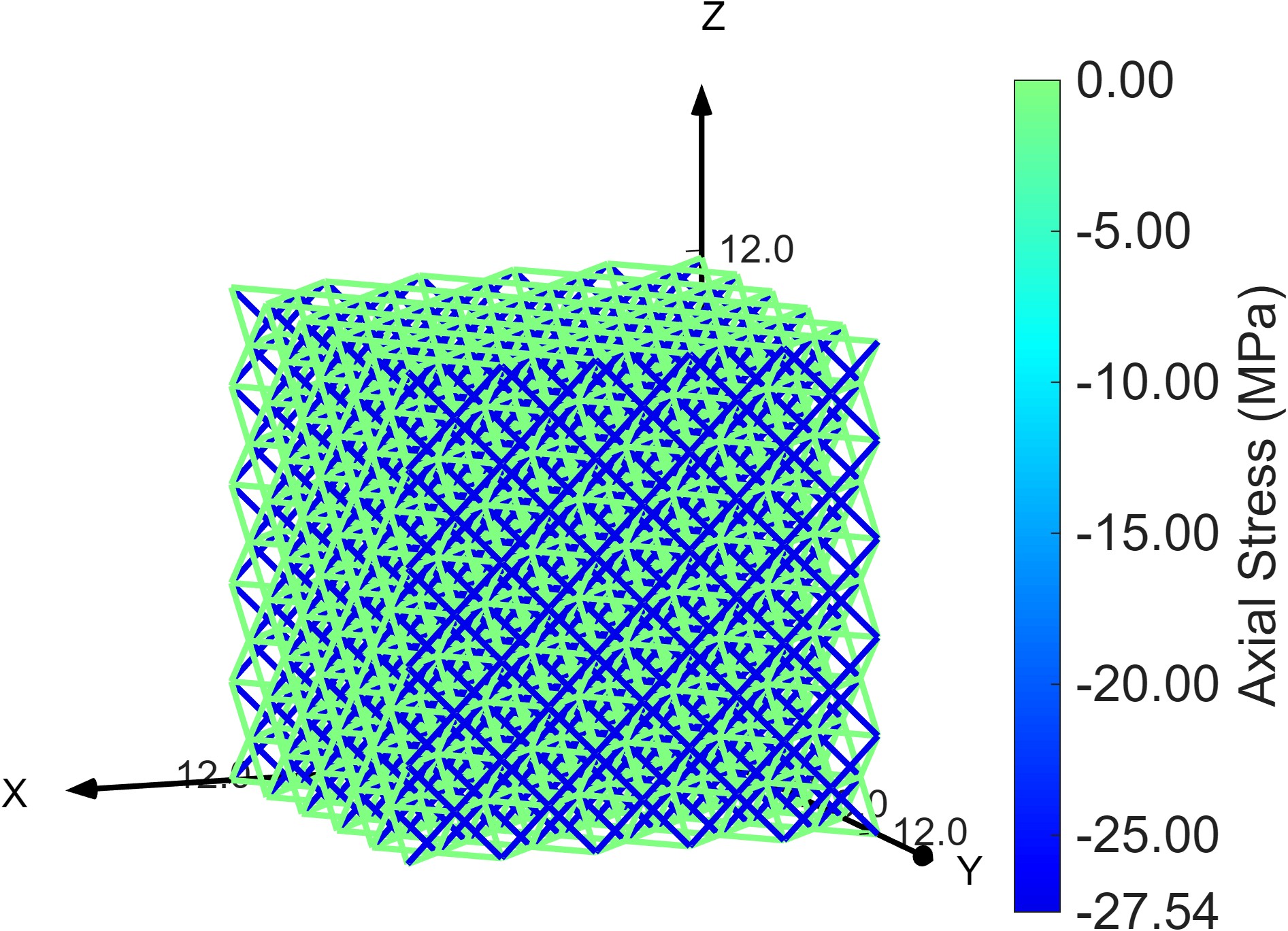} &
\includegraphics[width=0.31\textwidth]{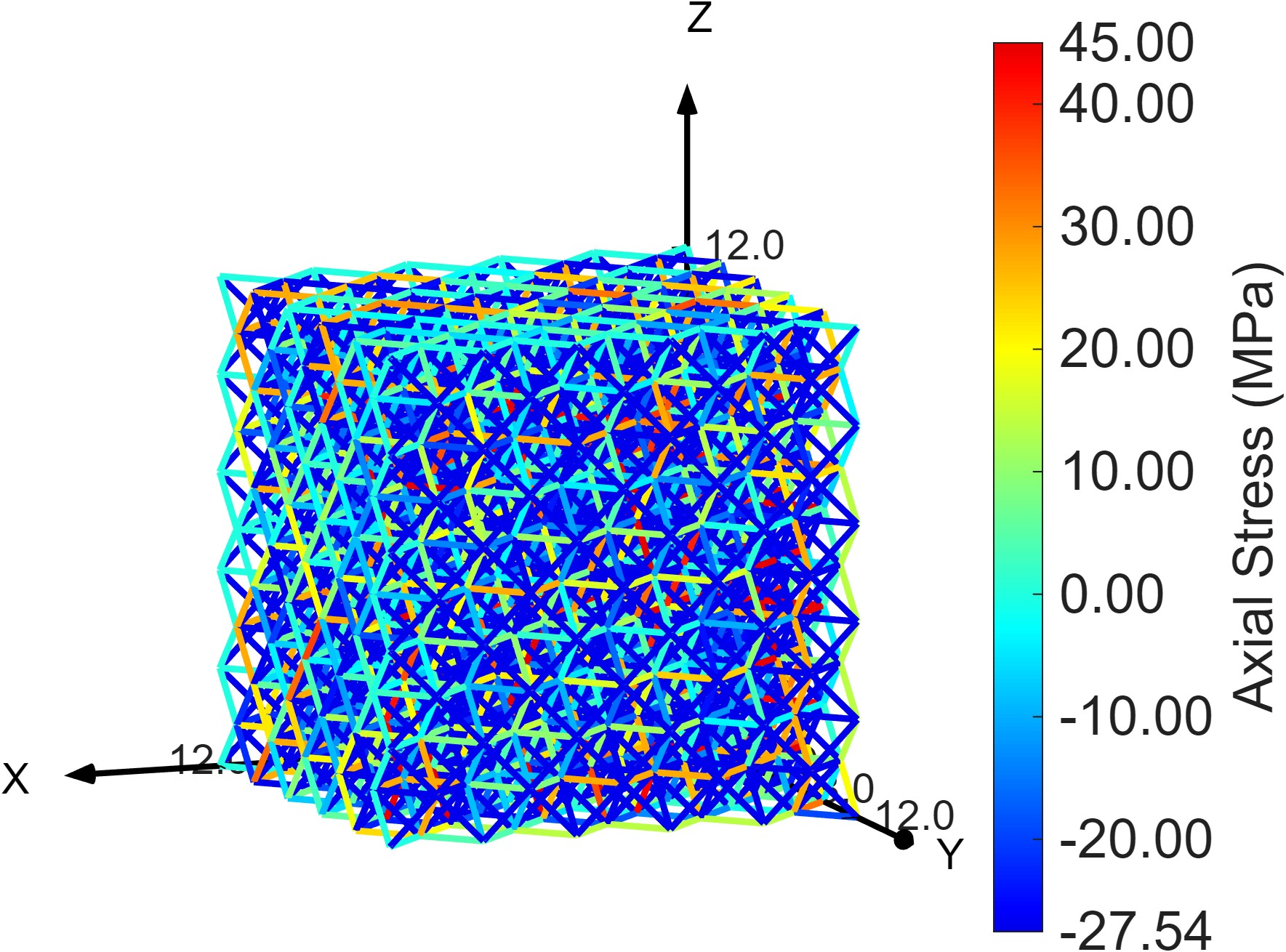} \\

(a) FEA Stress &
(b) LA Stress \\[1em]

\includegraphics[width=0.31\textwidth]{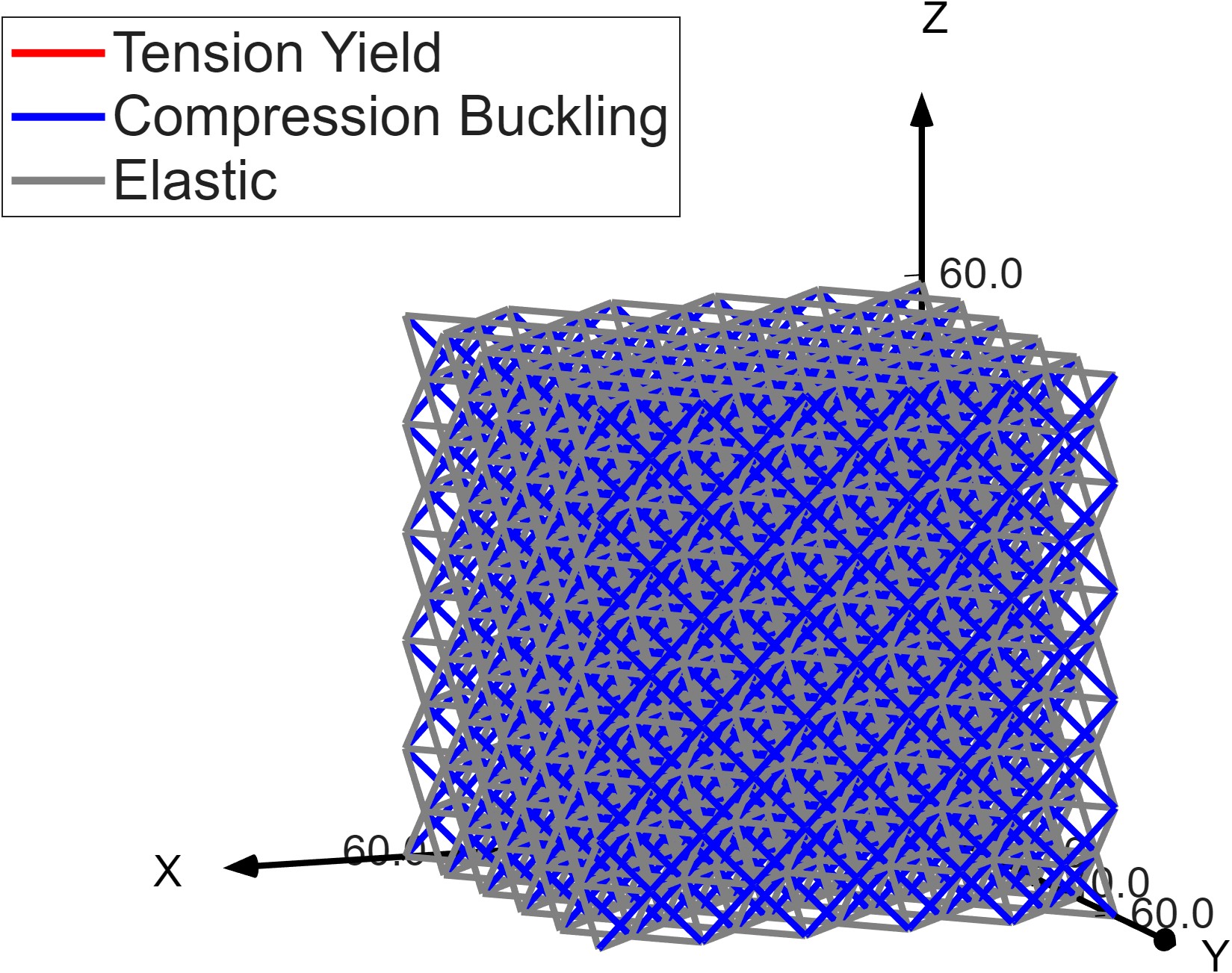} &
\includegraphics[width=0.31\textwidth]{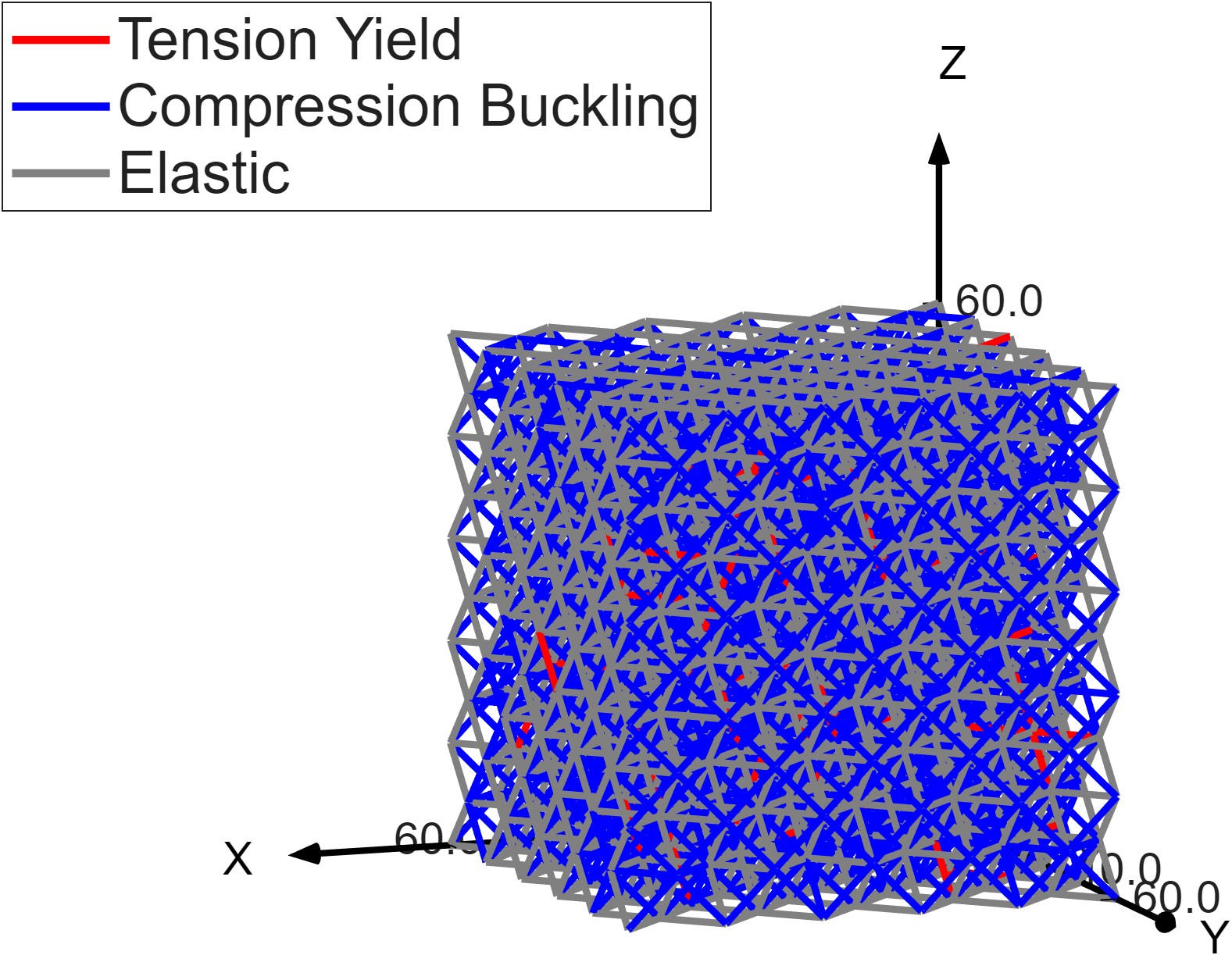} \\

(c) FEA Failure &
(d) LA Failure \\
\end{tabular}

\caption{Comparison of stress and failure fields predicted by the FEA-LA model for the \(5\times5\times5\) octet-truss lattice under biaxial compression: (a) FEA stress field, (b) LA stress field, (c) FEA failure field, and (d) LA failure field.}
\label{fig:biaxial_stress_failure_5x5x5_body}
\end{figure}

Fig.~\ref{fig:biaxial_stress_failure_5x5x5_body} compares the stress and failure fields predicted by the FEA and LA models for the \(5\times5\times5\) octet-truss lattice under biaxial compression. The FEA stress field in Fig.~\ref{fig:biaxial_stress_failure_5x5x5_body}(a) is dominated by compressive axial stresses, reflecting the symmetric biaxial loading condition. In contrast, the LA solution in Fig.~\ref{fig:biaxial_stress_failure_5x5x5_body}(b) exhibits a broader range of tensile and compressive member stresses as the internal forces redistribute at collapse. The corresponding failure fields in Figs.~\ref{fig:biaxial_stress_failure_5x5x5_body}(c) and~\ref{fig:biaxial_stress_failure_5x5x5_body}(d) are more similar than those observed under uniaxial compression. In both models, compressive buckling is distributed throughout a large portion of the lattice, indicating that biaxial compression activates a more spatially distributed set of load-carrying struts. The LA solution additionally predicts a small number of struts reaching tensile yielding as a result of load redistribution. Overall, the greater similarity between the FEA and LA failure fields suggests that, under biaxial compression, the elastic force distribution at first-member failure is closer to the internal force distribution required for global collapse than in the uniaxial loading case.



\begin{figure}[htbp]
\centering

\begin{tabular}{cc}
\includegraphics[width=0.31\textwidth]{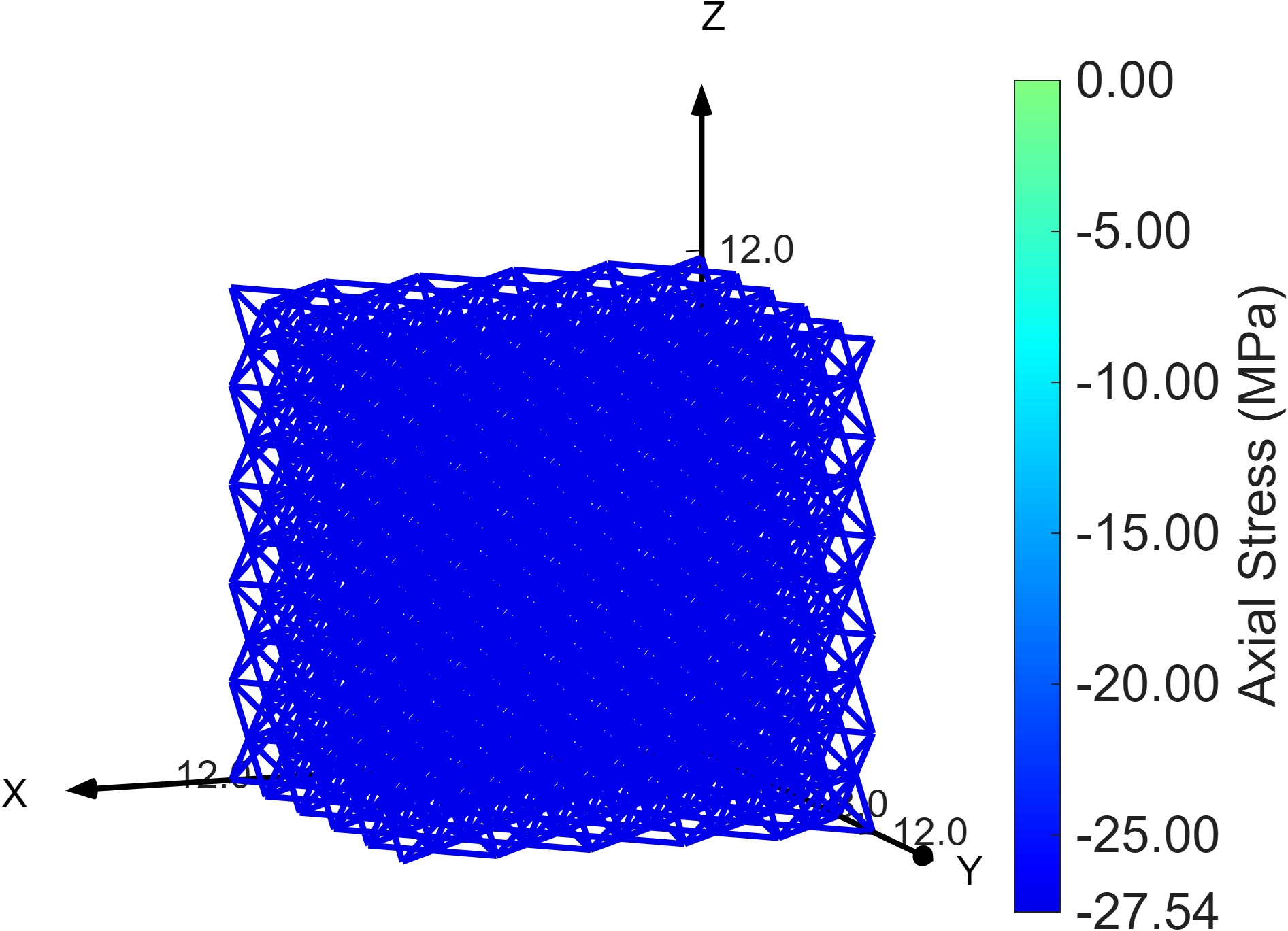} &
\includegraphics[width=0.31\textwidth]{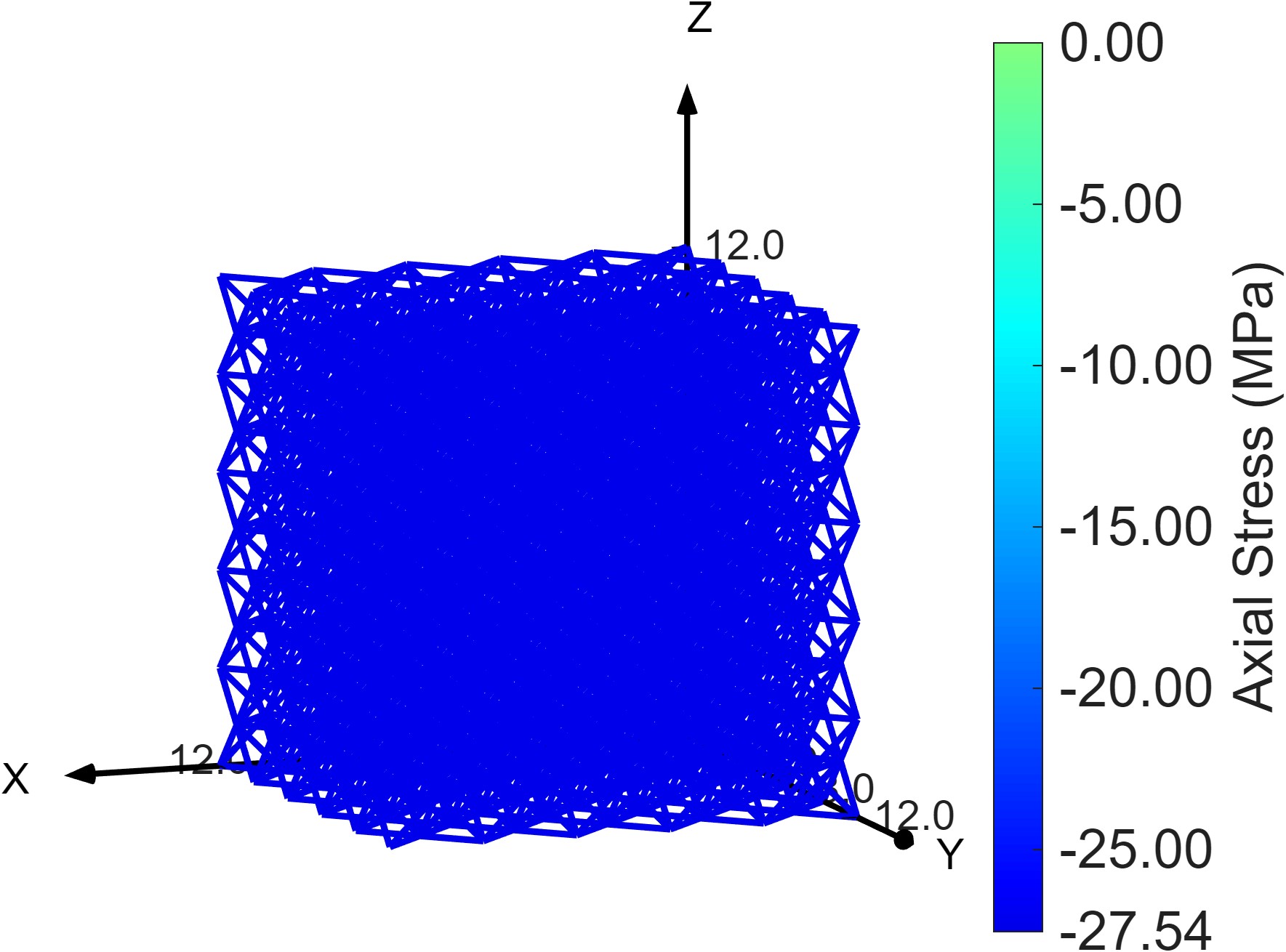} \\

(a) FEA Stress &
(b) LA Stress \\[1em]

\includegraphics[width=0.31\textwidth]{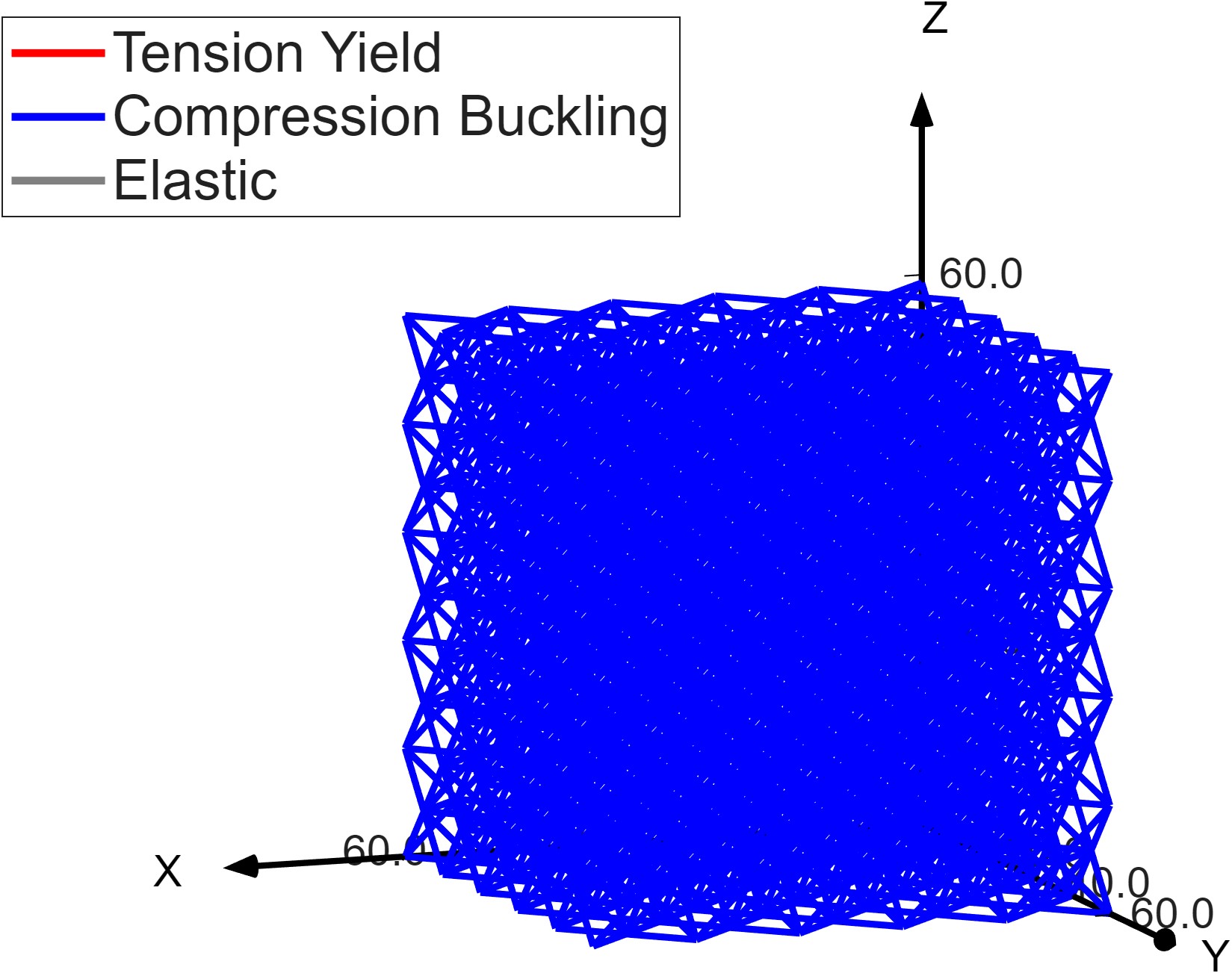} &
\includegraphics[width=0.31\textwidth]{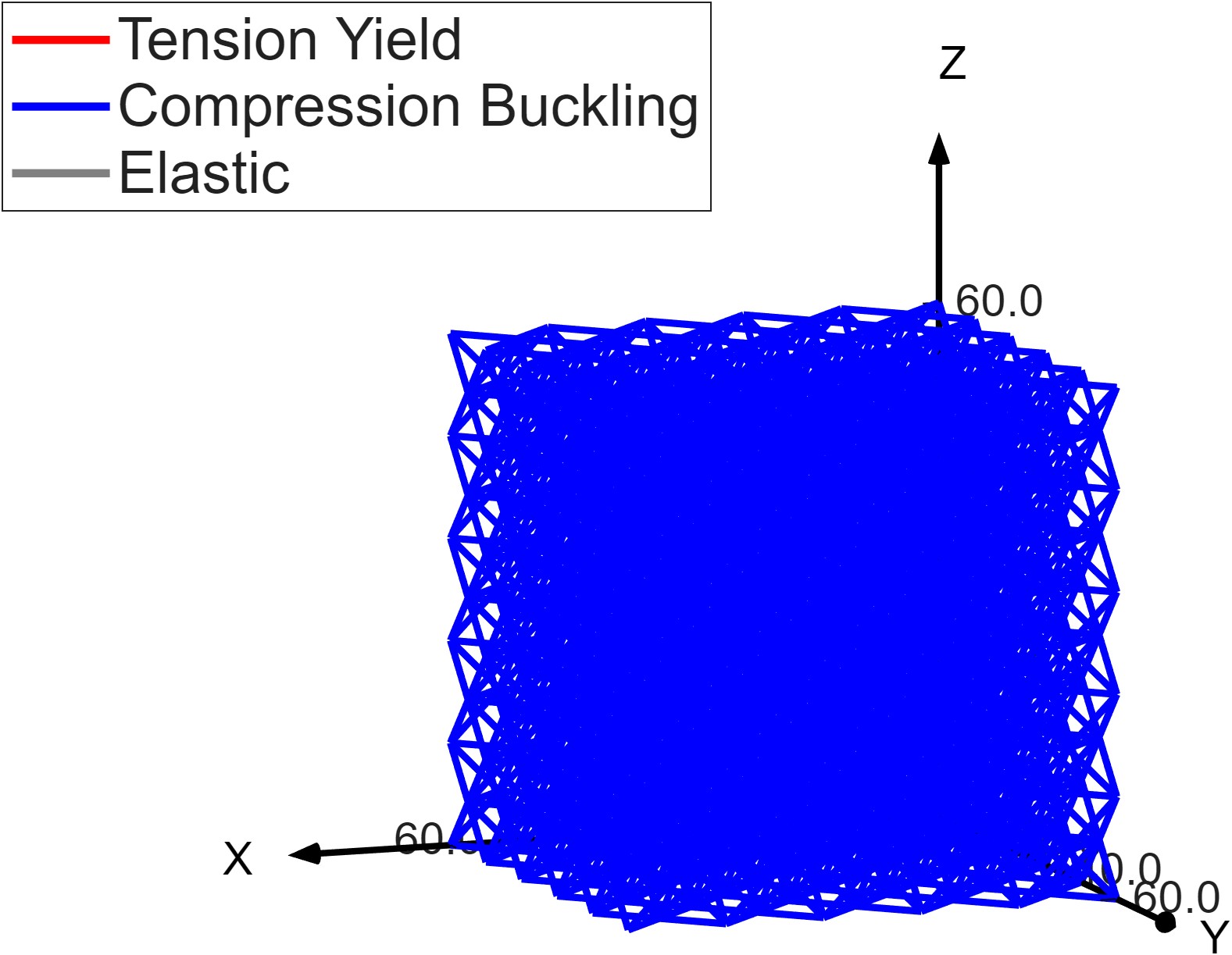} \\

(c) FEA Failure &
(d) LA Failure \\
\end{tabular}

\caption{Comparison of stress and failure fields predicted by the FEA-LA model for the \(5\times5\times5\) octet-truss lattice under triaxial compression: (a) FEA stress field, (b) LA stress field, (c) FEA failure field, and (d) LA failure field.}
\label{fig:triaxial_stress_failure_5x5x5_body}
\end{figure}

Fig.~\ref{fig:triaxial_stress_failure_5x5x5_body} compares the stress and failure fields predicted by the FEA and LA models for the \(5\times5\times5\) octet-truss lattice under triaxial compression. In contrast to the uniaxial and biaxial loading cases, the FEA and LA stress fields are nearly identical and are dominated by compressive axial stresses throughout the lattice, as shown in Fig.~\ref{fig:triaxial_stress_failure_5x5x5_body}(a) and (b). The corresponding failure fields in Fig.~\ref{fig:triaxial_stress_failure_5x5x5_body}(c) and (d) also show very similar distributions, with nearly all load-carrying struts reaching the compressive buckling limit and little evidence of tensile yielding. This strong agreement indicates that the highly symmetric triaxial loading condition produces a nearly uniform compressive force distribution, leaving limited opportunity for additional load redistribution in the LA solution. Consequently, the first-member-failure state predicted by FEA approaches the global collapse state predicted by LA under triaxial compression.



\begin{figure}[htbp]
\centering

\subfloat[Uniaxial compression]{
    \includegraphics[width=0.31\textwidth]{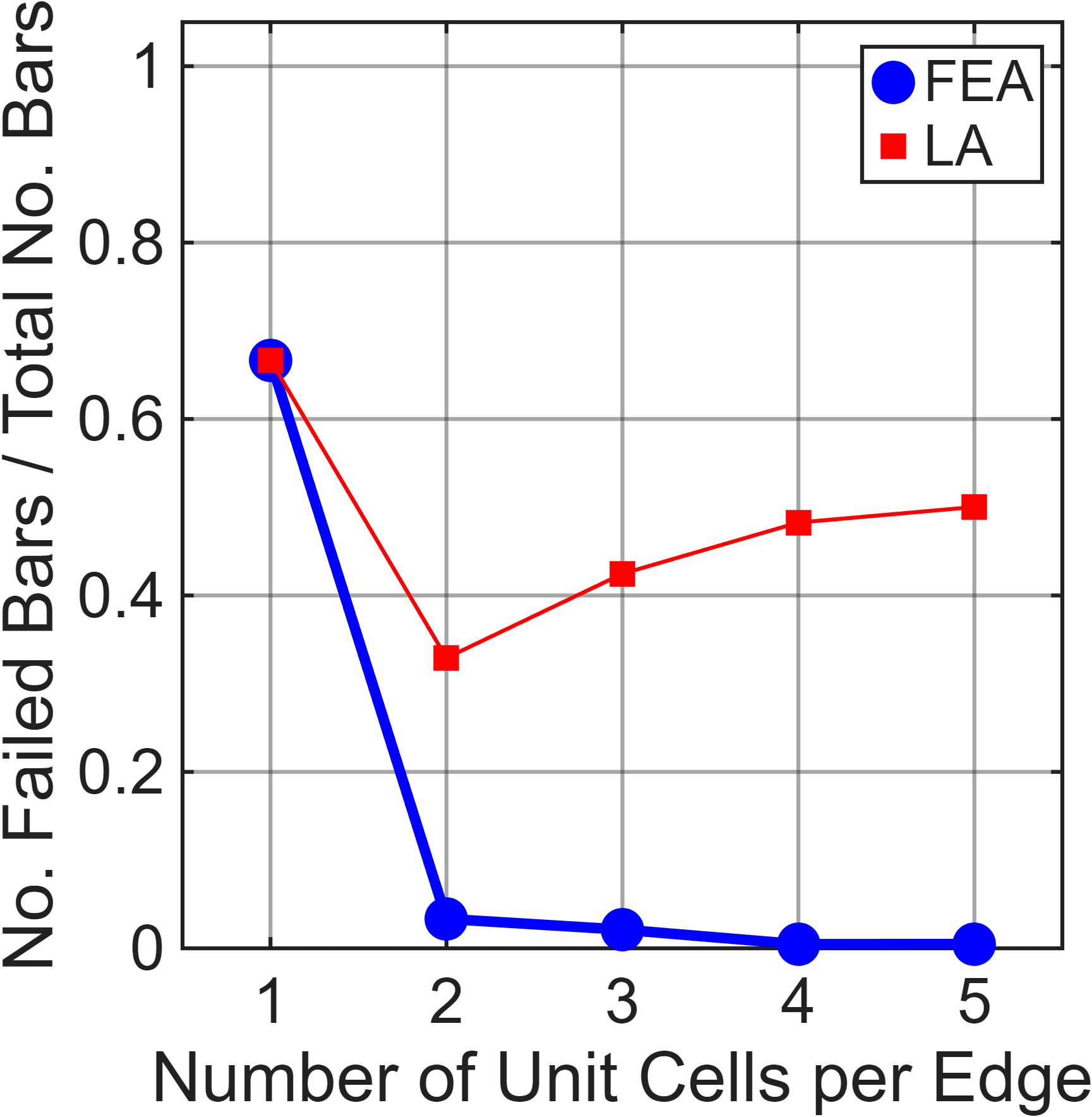}
    \label{fig:ps_uniaxial_compression}
}
\hfill
\subfloat[Biaxial compression]{
    \includegraphics[width=0.31\textwidth]{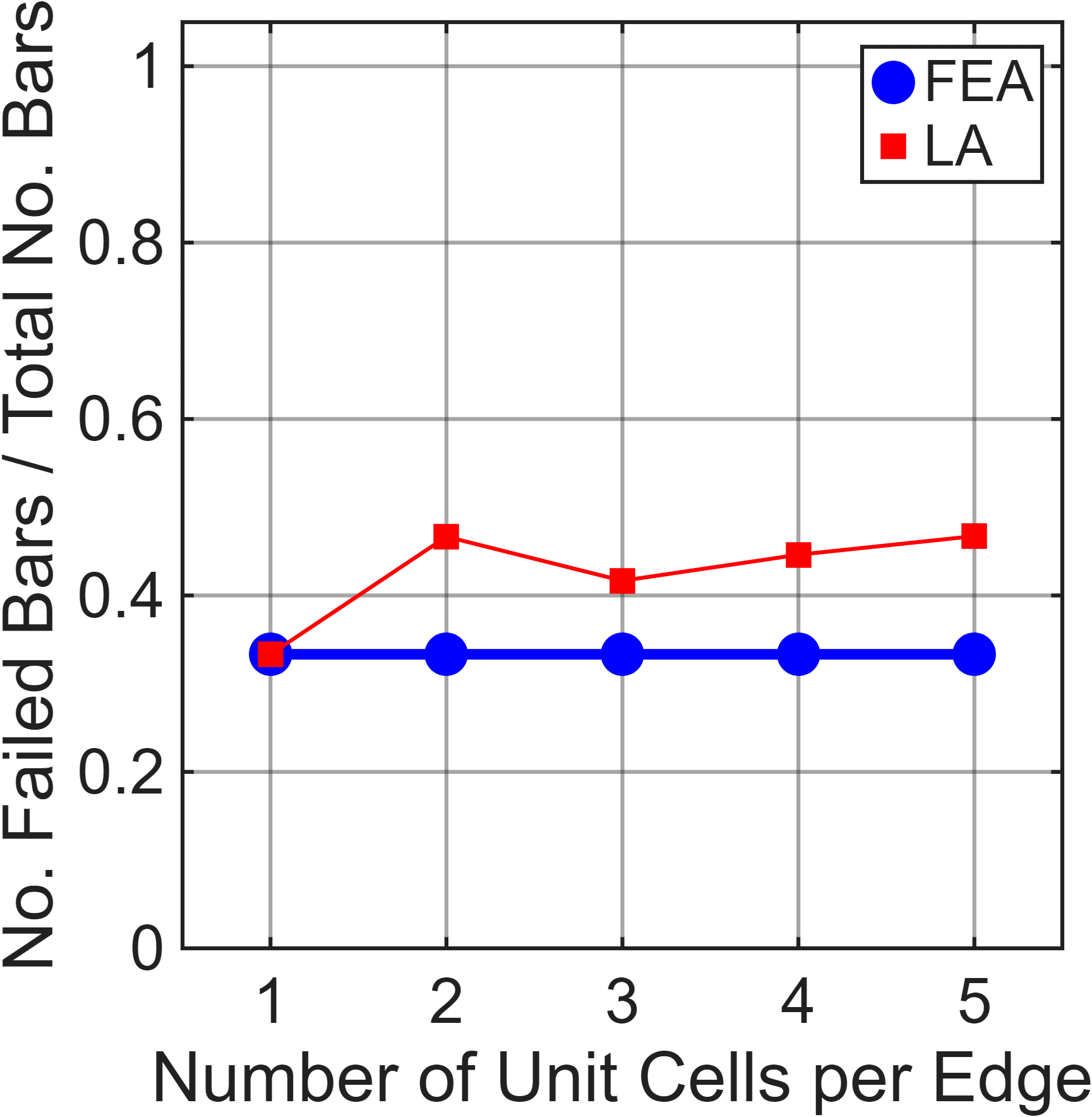}
    \label{fig:ps_biaxial_compression}
}
\hfill
\subfloat[Triaxial compression]{
    \includegraphics[width=0.31\textwidth]{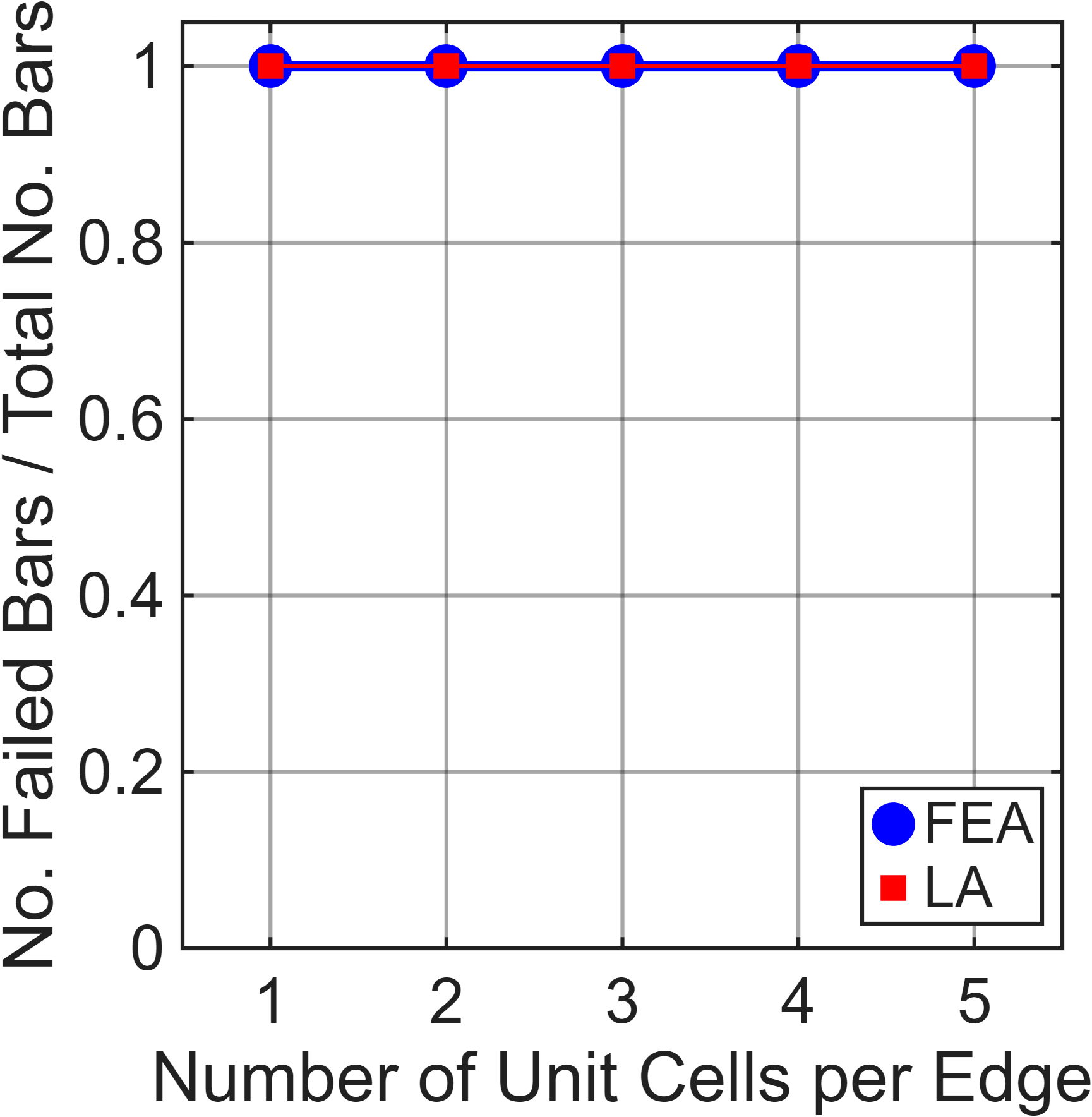}
    \label{fig:ps_triaxial_compression}
}

\caption{Failure ratios predicted by the FEA-LA model under: (a) uniaxial compression, (b) biaxial compression, and (c) triaxial compression.}
\label{fig:parameter_study_results}
\end{figure}

Fig.~\ref{fig:parameter_study_results} compares the fraction of failed struts predicted by the FEA and LA models as a function of lattice size under uniaxial, biaxial, and triaxial compression. Under uniaxial compression, the FEA failure ratio decreases rapidly from approximately 0.67 for the \(1\times1\times1\) lattice to nearly zero for the larger lattices, indicating that first-member failure becomes increasingly localized as the lattice size increases. In contrast, the LA failure ratio remains much higher, ranging from approximately 0.33 to 0.50 for the larger lattices, demonstrating that a substantial fraction of the struts must reach their capacity before global collapse occurs. Under biaxial compression, the FEA failure ratio remains approximately constant at 0.33 for all lattice sizes, while the LA failure ratio is moderately higher, approximately 0.41-0.47 for the larger lattices. This smaller difference between the FEA and LA predictions indicates reduced opportunity for load redistribution compared with uniaxial compression. Under triaxial compression, both models predict a failure ratio of approximately 1.0 for all lattice sizes, indicating that nearly all struts reach their compressive capacity simultaneously. Overall, the results show that the difference between first-member failure and global collapse decreases as the loading state progresses from uniaxial to biaxial to triaxial compression, while the influence of lattice size is most pronounced under uniaxial compression.


\section{Summary and Concluding Remarks} 
\label{sec:summary}

This work presents a computationally efficient FEA-LA framework for predicting the stiffness, strength, and failure behavior of stretch-dominated lattice structures under quasi-static loading. The framework combines bar-element FEA, which provides the elastic response and first-member-failure strength, with static LA, which predicts the global collapse capacity while allowing redistribution of internal member forces. Tensile yielding, compressive yielding, and Euler buckling are incorporated at the strut level within a linearly elastic-perfectly plastic idealization. The octet-truss lattice was selected as a representative stretch-dominated architecture to demonstrate and evaluate the framework.

The FEA-LA framework was first verified against analytical solutions for the effective elastic properties, strengths, and collapse envelopes of octet-truss lattices under simple and combined loading conditions. Excellent agreement was obtained between the analytical solutions and the FEA-LA predictions for both stress states and failure modes. The framework was then validated using uniaxial compression experiments on additively manufactured PETG octet-truss lattices ranging from \(1\times1\times1\) to \(5\times5\times5\) unit cells and further compared with high-fidelity solid-element simulations performed in ANSYS. The FEA-LA model successfully captured the effective stiffness, yield behavior, maximum strength, and the homogenization trends observed as the number of unit cells increased. The experimental and numerical results also demonstrated that first-member failure does not necessarily correspond to global collapse. For lattices larger than \(1\times1\times1\), load redistribution allowed the structures to sustain additional loading beyond the first-strut-failure point.

A major advantage of the proposed framework is its computational efficiency. Across the lattice sizes investigated, the FEA-LA model reduced the computational cost by approximately six to seven orders of magnitude relative to the ANSYS solid-element simulations while retaining reasonable accuracy in the predicted mechanical response. This reduction results from representing the lattice as a network of axial-force-carrying members and determining collapse through a linear programming formulation rather than explicitly resolving nonlinear deformation, contact, and progressive buckling using three-dimensional solid elements. The framework is therefore particularly suitable for early-stage design, large parametric studies, uncertainty quantification, and optimization problems requiring repeated evaluations of lattice mechanical performance.

The parametric study further demonstrated that the difference between first-member failure and global collapse depends strongly on both lattice size and loading condition. Under uniaxial compression, first-member failure becomes increasingly localized as the lattice size increases, while LA predicts substantial redistribution of load before global collapse. Under biaxial compression, the FEA and LA stress and failure fields become more similar, indicating reduced load-redistribution capacity. Under triaxial compression, the two approaches predict nearly identical stress and failure fields, with almost all load-carrying struts reaching their compressive buckling capacity simultaneously. These results demonstrate a progressive reduction in the importance of load redistribution as the loading state changes from uniaxial to biaxial and triaxial compression.

The present framework is intended primarily for stretch-dominated lattices whose mechanical response can be represented by axial strut forces. Consequently, it does not explicitly capture bending-dominated deformation, detailed joint behavior, local stress concentrations, post-buckling evolution, fracture, contact between collapsed struts, or progressive damage. Nevertheless, the close agreement with analytical solutions, experiments, and solid-element simulations demonstrates that the proposed FEA-LA framework provides an efficient and physically interpretable approach for rapidly estimating the stiffness, first-member-failure strength, collapse capacity, and associated failure modes of stretch-dominated mechanical metamaterials. The framework therefore provides a practical foundation for future extensions to more complex lattice architectures, loading conditions, material behaviors, and large-scale design and optimization studies.

Future work will extend the proposed framework in two directions. First, print-orientation-dependent base-material properties will be incorporated into individual struts to investigate how AM orientation affects lattice-level stiffness, strength, and failure behavior. Second, the framework will be extended to predict the initiation and evolution of shear-band-type failure patterns, enabling a more detailed characterization of localized collapse mechanisms in architected materials.
\section*{Acknowledgements} 
The material is based upon work supported by the NASA National Space Grant College and Fellowship Program and the Kentucky Space Grant Consortium under NASA award number 80NSSC25M7090. X.S. gratefully acknowledges support from Oak Ridge Associated Universities through the Ralph E. Powe Junior Faculty Enhancement Award and from the University of Kentucky (UK) through the Boeing Student Projects Award. The authors also thank the Department of Chemical and Materials Engineering at UK for assistance with experimental testing, and the Center for Computational Sciences at UK for access to and support with the Morgan Compute Cluster and associated research computing resources. A portion of the data analysis was guided and carried out at the Jet Propulsion Laboratory, California Institute of Technology, under a contract with the National Aeronautics and Space Administration (80NM0018D0004).

\bibliographystyle{unsrtnat}
\bibliography{references}

\cleardoublepage
\appendix
\titleformat{\section}
  {\normalfont\Large\bfseries}
  {Appendix~\Alph{section}.}
  {0.5em}
  {}

\setcounter{section}{0}

\renewcommand{\thesection}{\Alph{section}}

\numberwithin{figure}{section}
\numberwithin{table}{section}
\numberwithin{equation}{section}

\renewcommand{\thefigure}{\thesection.\arabic{figure}}
\renewcommand{\thetable}{\thesection.\arabic{table}}
\renewcommand{\theequation}{\thesection.\arabic{equation}}

\section{ANSYS Mesh Convergence Study}
\label{sec:ANSYSMeshConvergenceStudy}
\begin{figure}[htbp]
\centering

\subfloat[]{
    \includegraphics[width=0.45\textwidth]{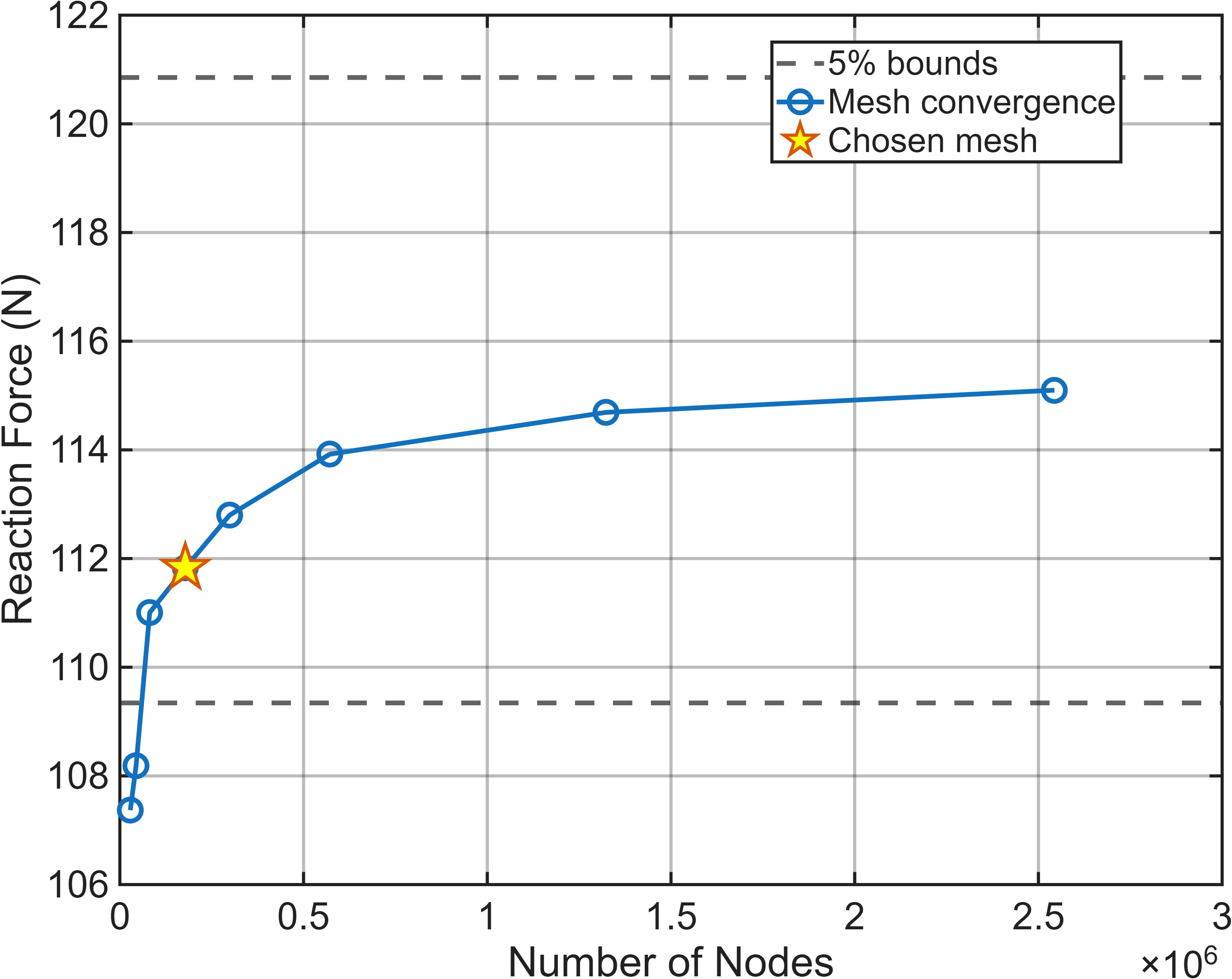}
    \label{fig:elastic_convergence}
}
\hfill
\subfloat[]{
    \includegraphics[width=0.45\textwidth]{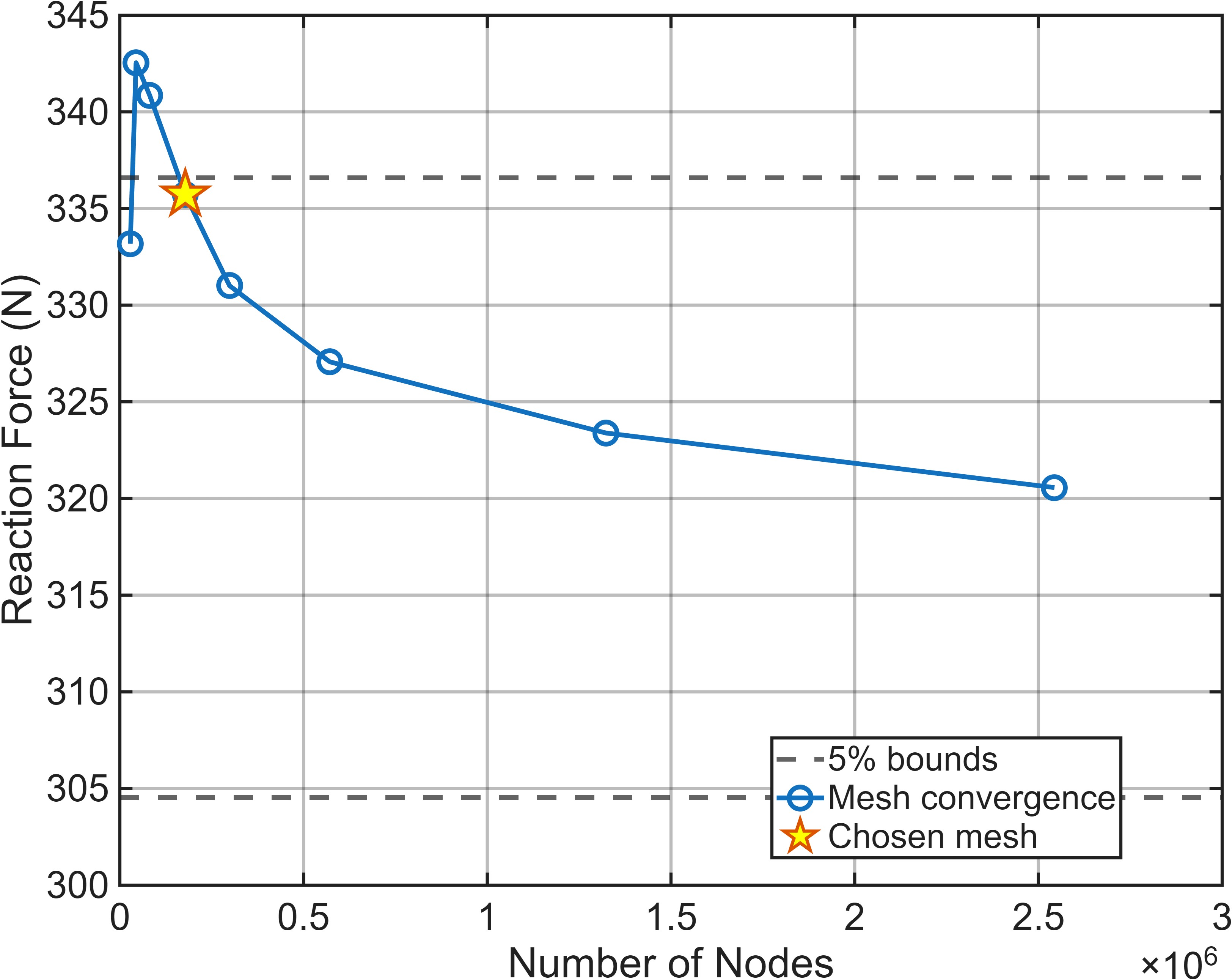}
    \label{fig:plastic_convergence}
}

\caption{ANSYS mesh-convergence study: (a) reaction force in the elastic region; and (b) reaction force in the plastic region.}
\label{fig:mesh_convergence}
\end{figure}

A mesh convergence study was conducted on a $1\times1\times1$ octet-truss lattice within ANSYS Mechanical 2025 R2. The model setup is explained in Section \ref{sec:Ansys_setup}. The element size was systematically reduced from 0.6 mm to 0.12 mm, and the corresponding number of nodes, reaction force at a displacement of -0.198 mm (elastic region), and reaction force at a displacement of -1.1 mm (plastic region) were recorded for each mesh. The resulting convergence behavior of both reaction forces is shown in Fig.~\ref{fig:mesh_convergence}. The selected mesh consisted of a 0.3 mm element size, 178k nodes, and 112.5k elements. This mesh was selected as it was the coarsest tested mesh that produced reaction forces within 5\% of the most refined mesh solution while following the converged response trend. This provided a balance between solution accuracy and computational cost.

\cleardoublepage 

\section{Stress-Strain Curves from Experiments and ANSYS Simulations}
\label{sec:ExpAnsysResults}
\begin{figure}[htbp]
\centering

\subfloat[$1\times1\times1$]{
    \includegraphics[width=0.31\textwidth]{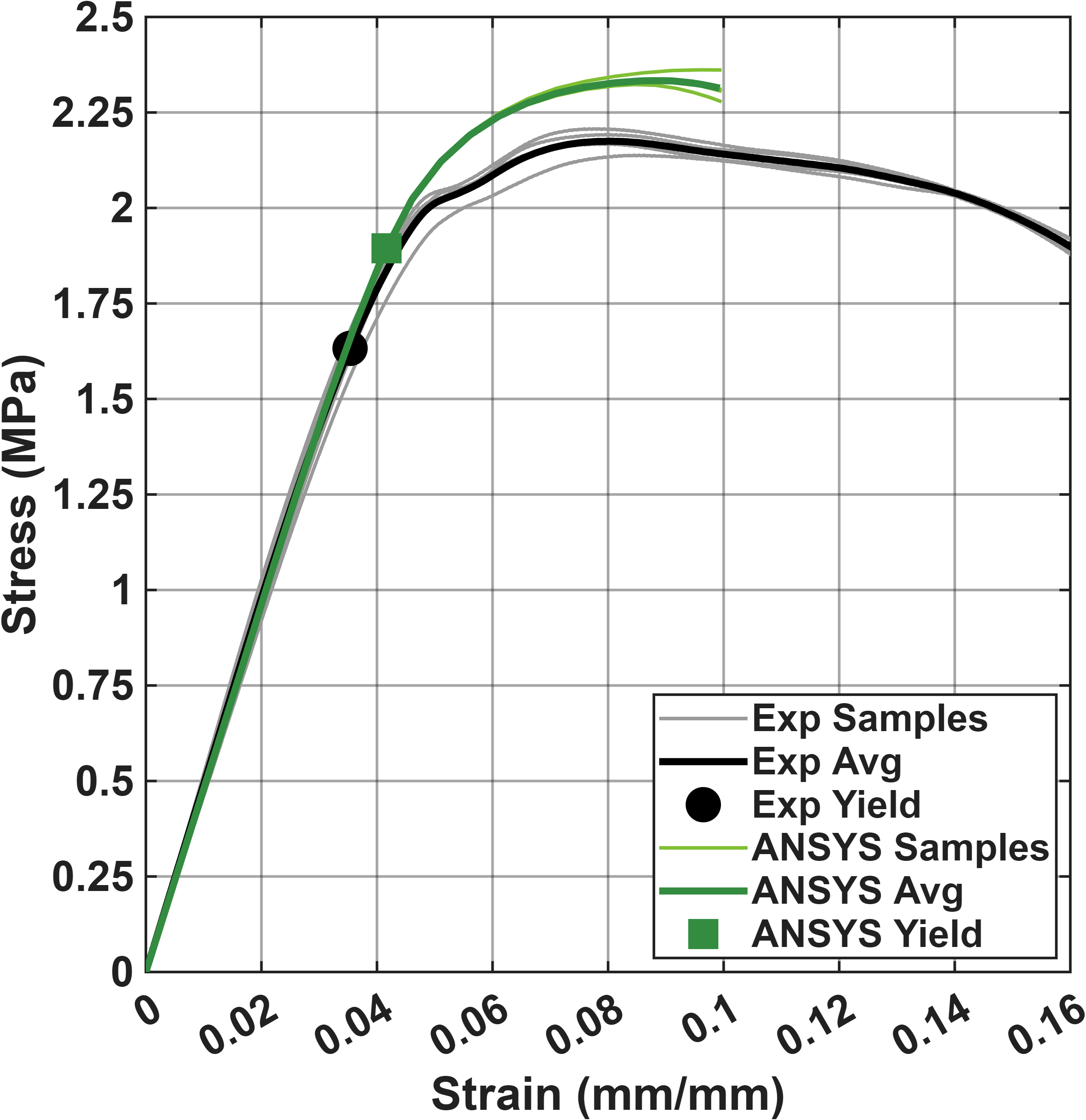}
    \label{fig:curve1}
}
\hfill
\subfloat[$2\times2\times2$]{
    \includegraphics[width=0.31\textwidth]{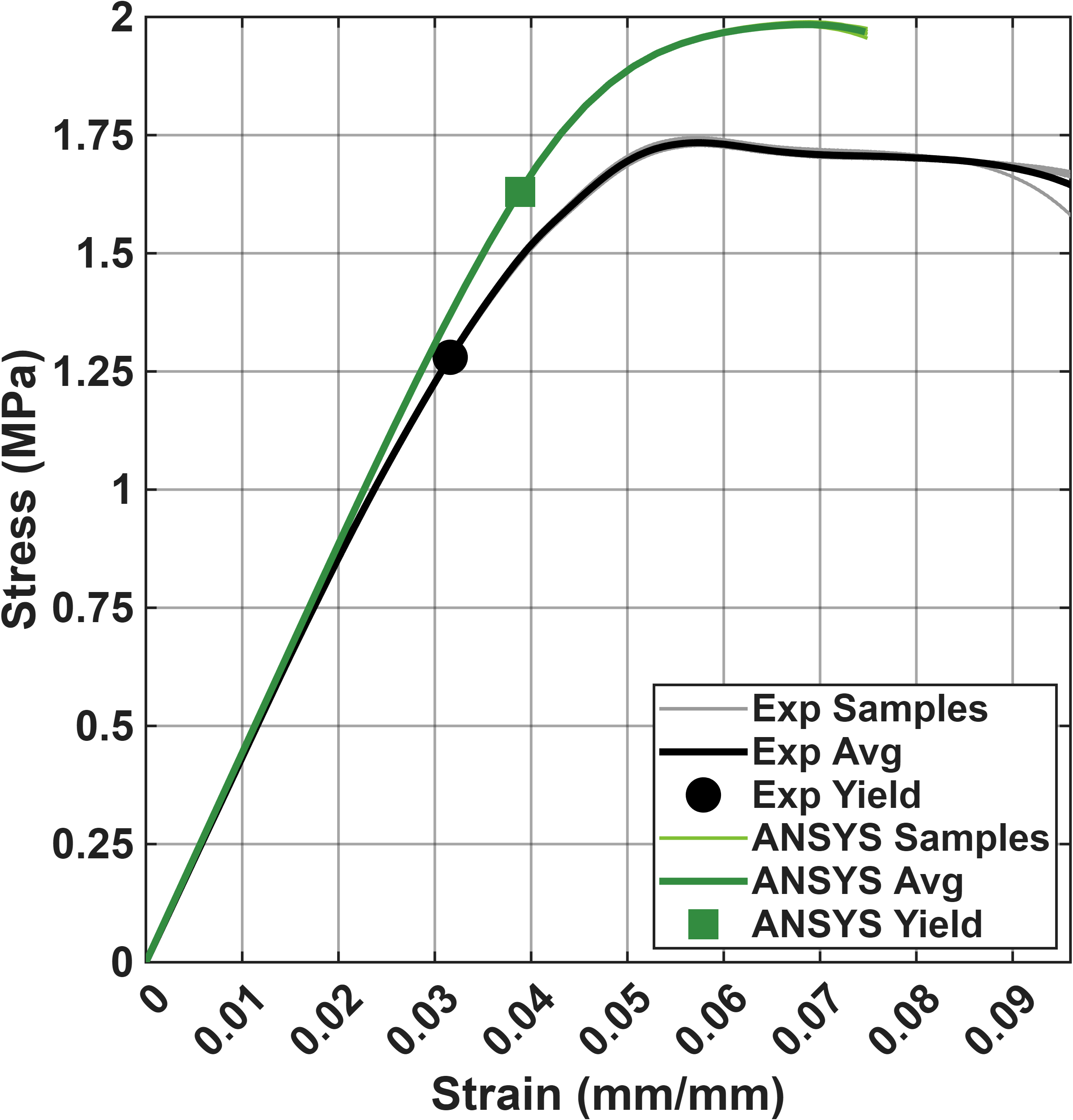}
    \label{fig:curve2}
 }
\hfill
\subfloat[$3\times3\times3$]{
    \includegraphics[width=0.31\textwidth]{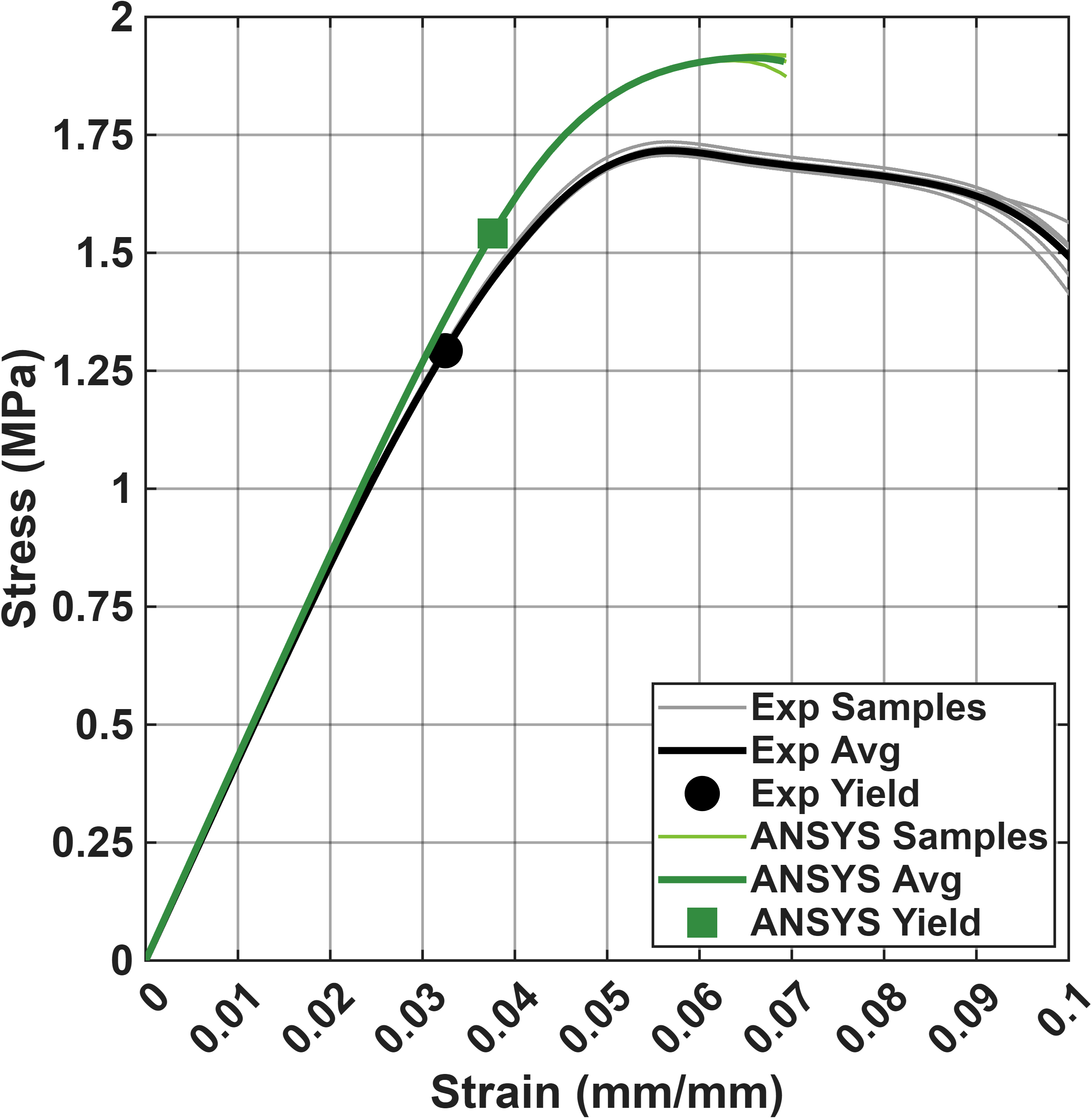}
    \label{fig:curve3}
}

\vspace{0.5em}

\makebox[\textwidth][c]{
    \subfloat[$4\times4\times4$]{
        \includegraphics[width=0.31\textwidth]{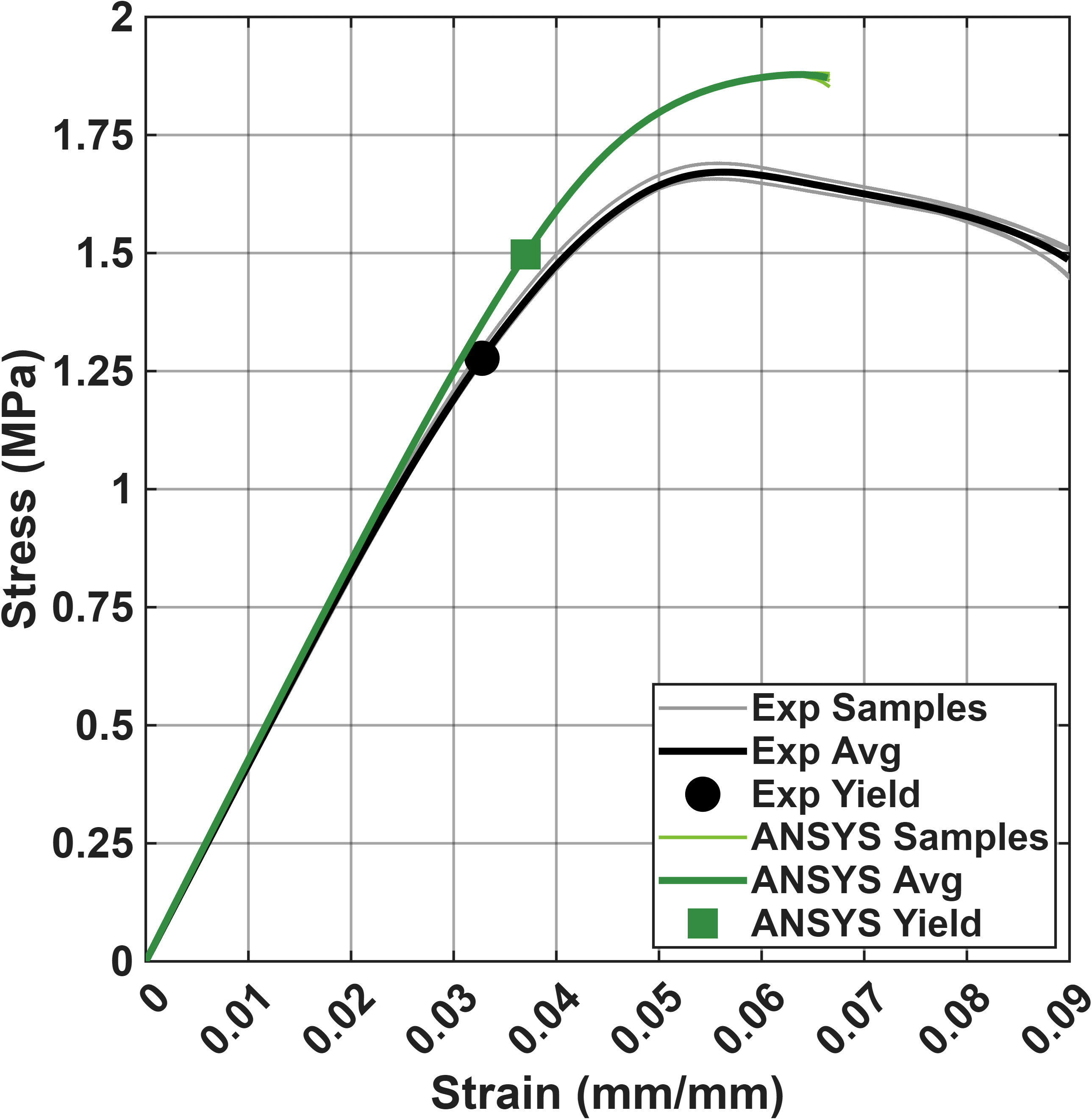}
        \label{fig:curve4}
    }
    \hspace{1em}
    \subfloat[$5\times5\times5$]{
        \includegraphics[width=0.31\textwidth]{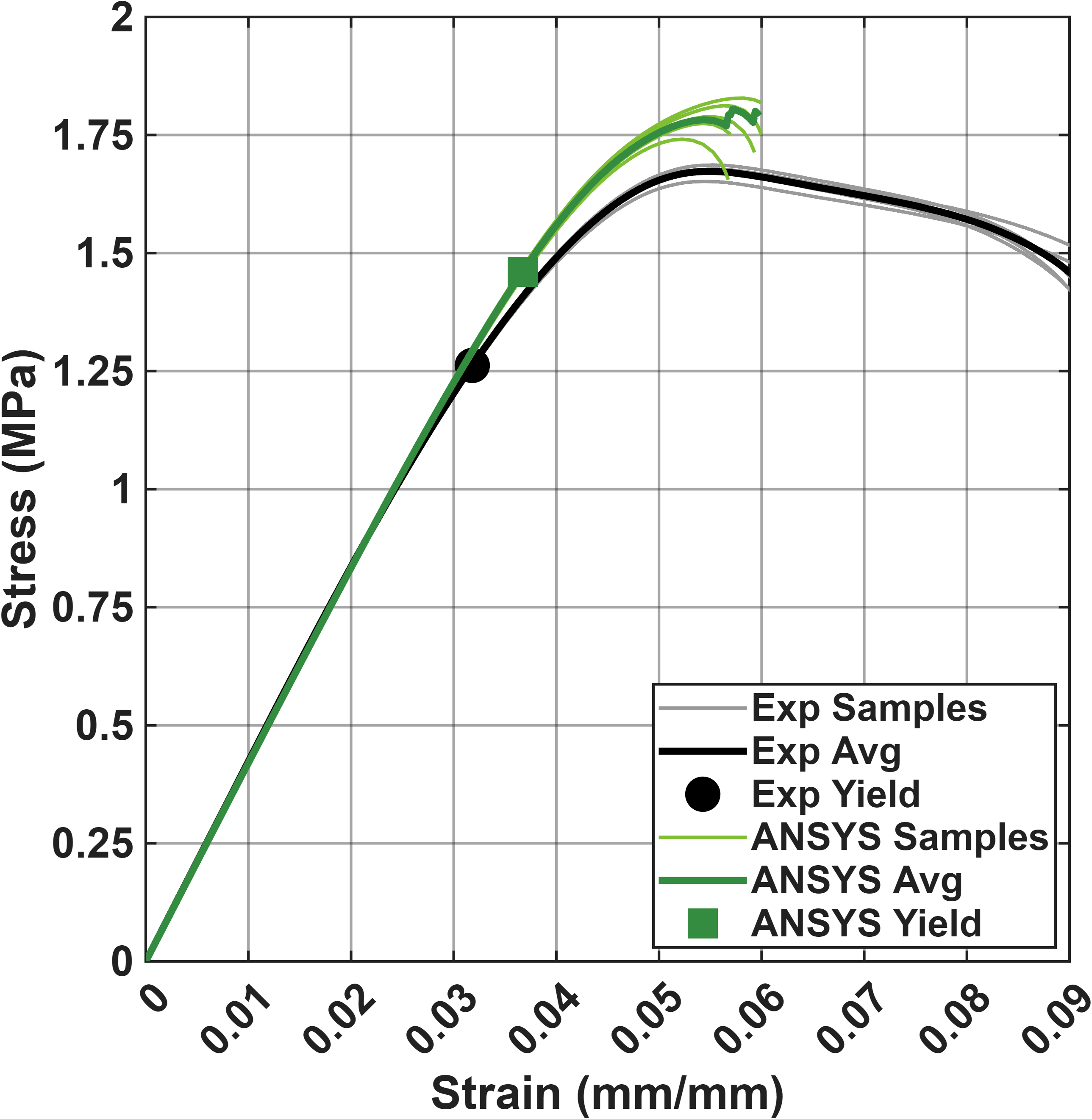}
        \label{fig:curve5}
    }
}

\caption{Experimental and ANSYS stress-strain responses of octet-truss lattices with increasing numbers of unit cells: (a) $1\times1\times1$; (b) $2\times2\times2$; (c) $3\times3\times3$, (d) $4\times4\times4$; and (e) $5\times5\times5$.}
\label{fig:exp_ansys_curves}
\end{figure}

\begin{figure}[H]
    \centering
    \includegraphics[width=0.8\textwidth]{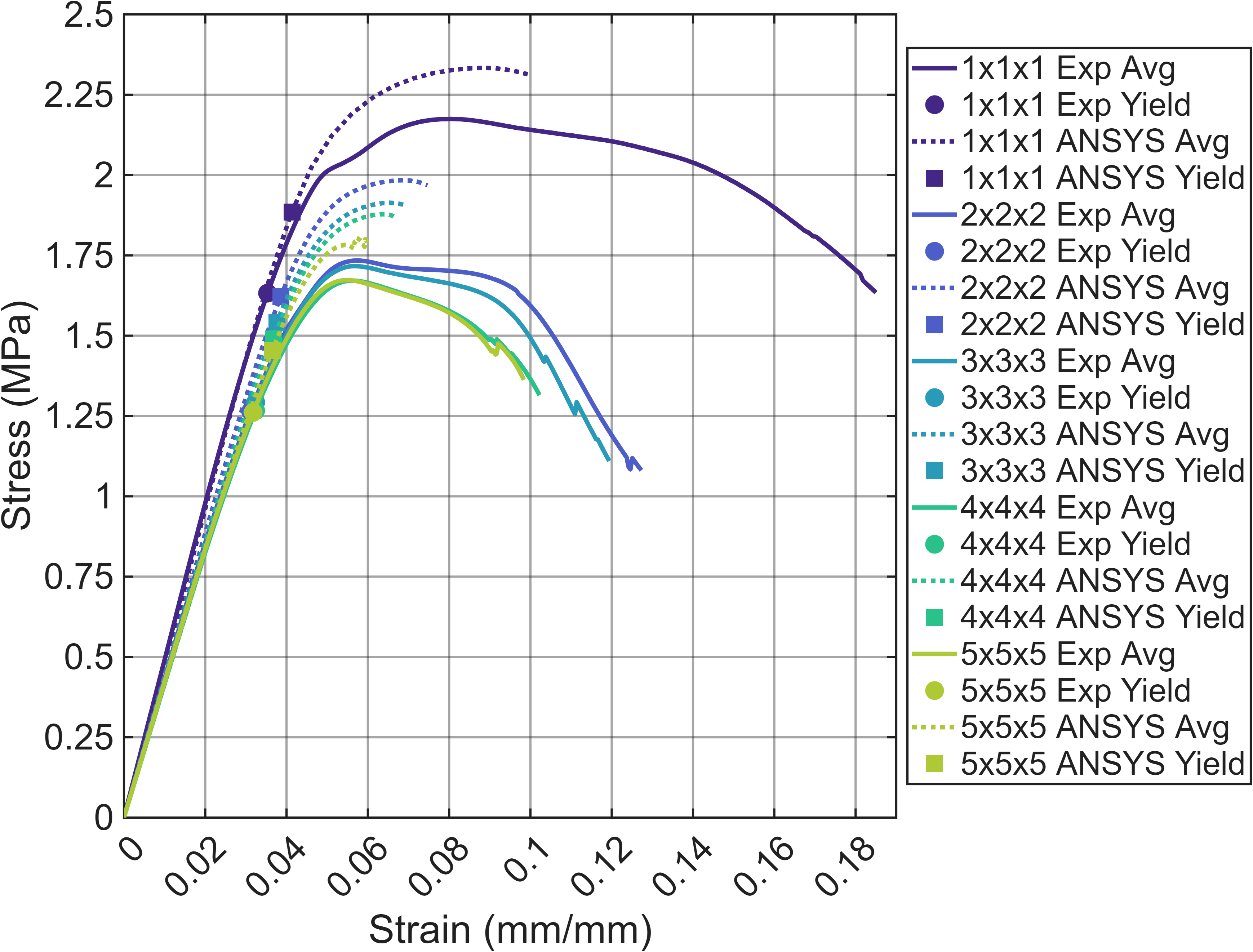}
    \caption{Homogenization of experimental and ANSYS stress-strain responses of octet-truss lattices with increasing numbers of unit cells.}
    \label{fig:exp_ansys_homogenization}
\end{figure}

A preliminary step is to plot each curve and obtain an average stress-strain curve for both the experimental and ANSYS samples. Fig.~\ref{fig:exp_ansys_curves} shows these curves for each lattice size. There is excellent consistency among both the experimental and ANSYS samples with the largest spread among samples occurring in the plastic peak region. An investigation of the homogenization of the stress-strain response of the lattices as the number of unit cells increase and the edge effects are diminished is conducted. This homogenization is illustrated in Fig.~\ref{fig:exp_ansys_homogenization} which shows the stress-strain curves collapsing onto each other as the number of unit cells increases, especially for the experimental data.

\cleardoublepage 

\section{Stress and Failure Fields in the Parametric Study}
\label{sec:parameter_study_stress_failure_fields}
\begin{figure}[htbp]
\centering

\begin{tabular}{cc}
\includegraphics[width=0.31\textwidth]{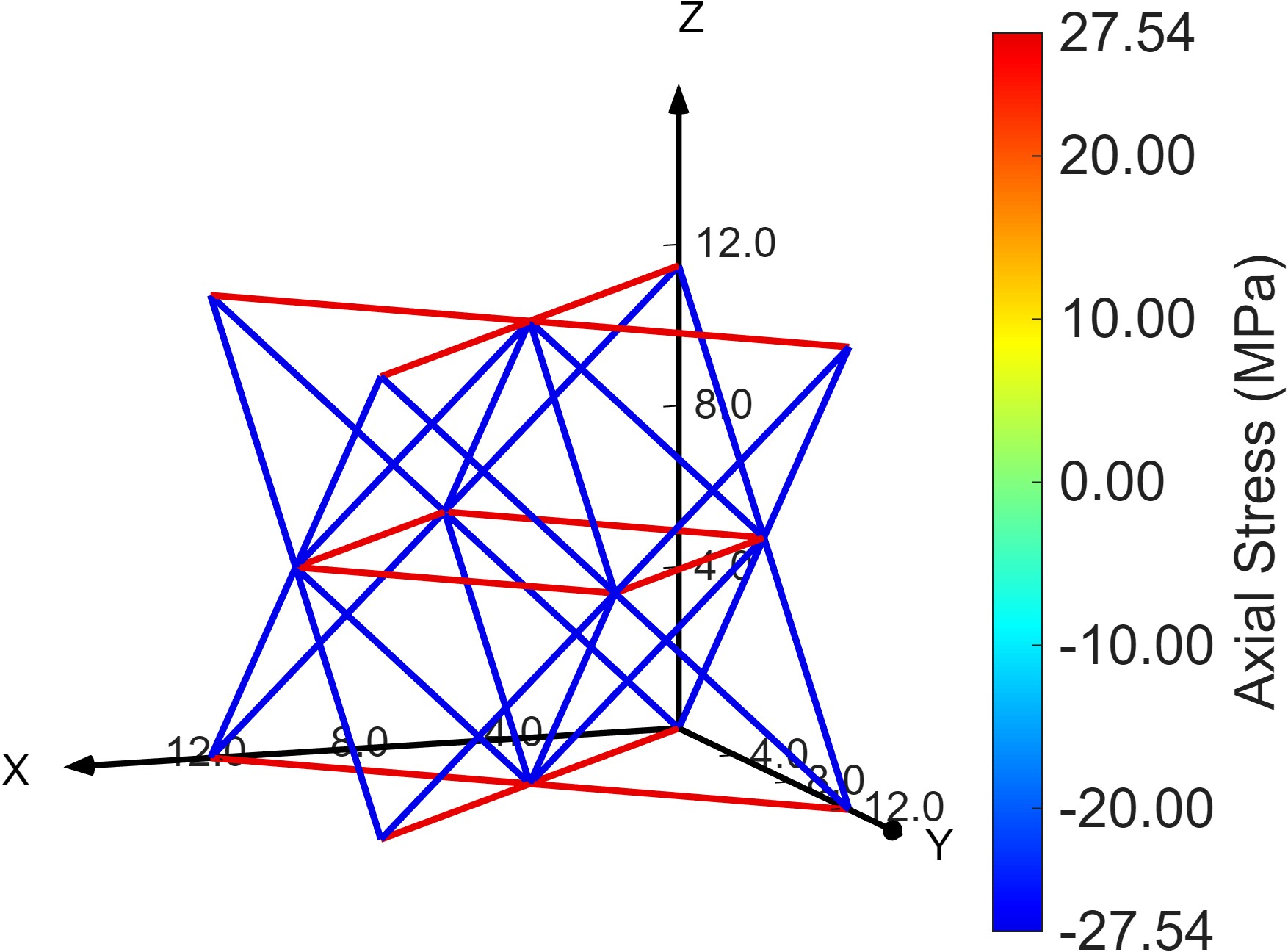} &
\includegraphics[width=0.31\textwidth]{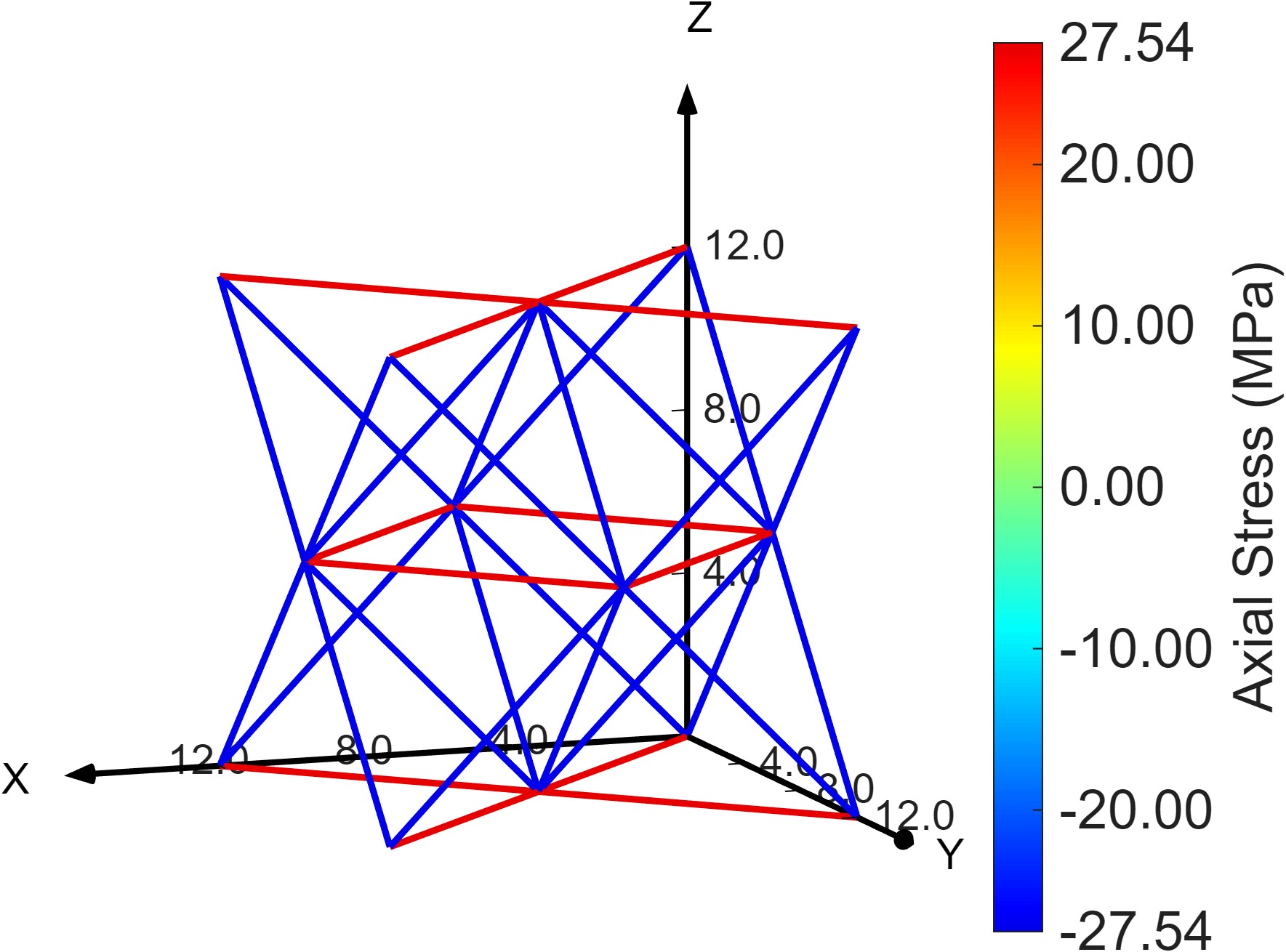} \\

(a) FEA Stress &
(b) LA Stress \\[1em]

\includegraphics[width=0.31\textwidth]{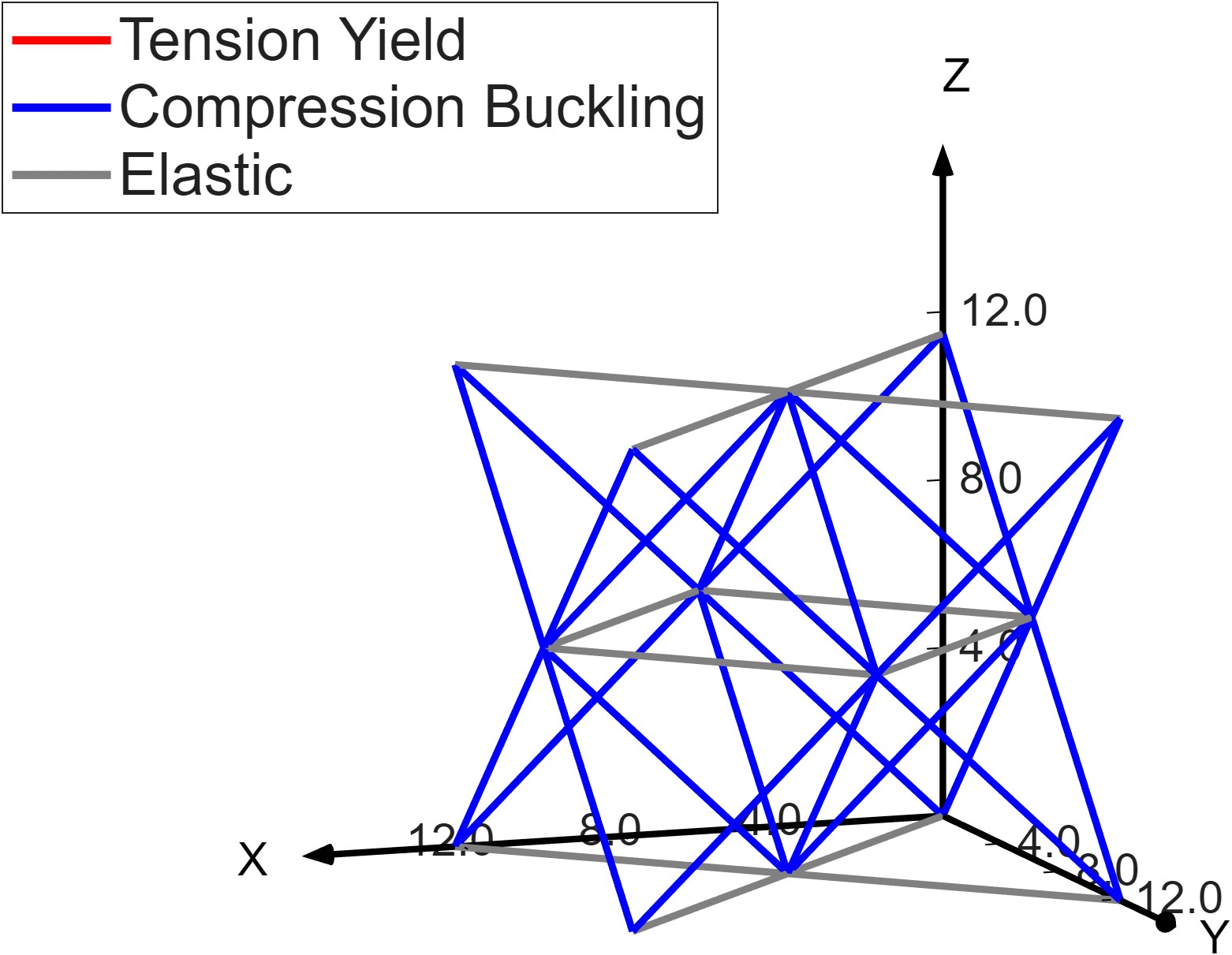} &
\includegraphics[width=0.31\textwidth]{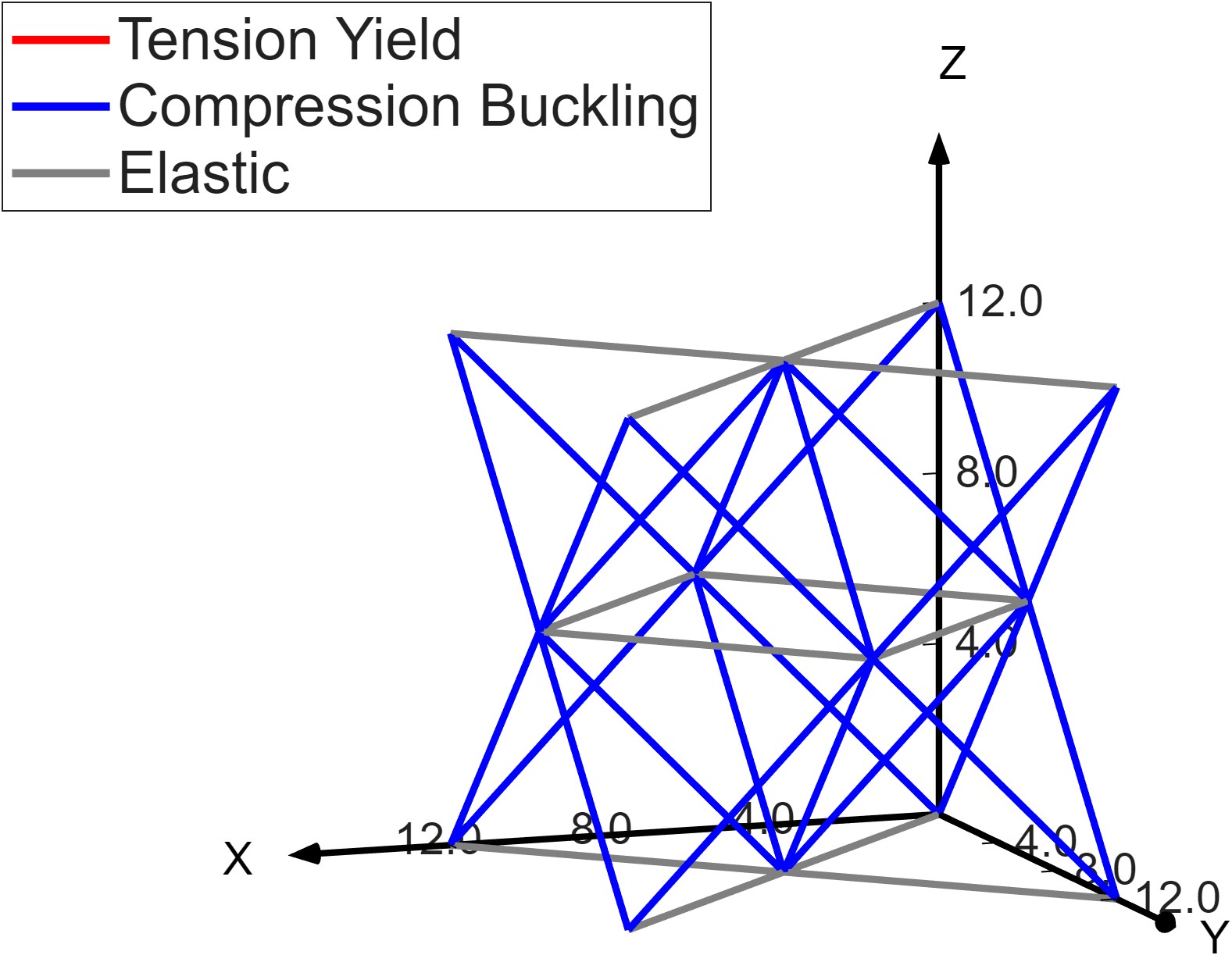} \\

(c) FEA Failure &
(d) LA Failure \\
\end{tabular}

\caption{Comparison of stress and failure fields predicted by the FEA-LA model for the \(1\times1\times1\) octet-truss lattice under uniaxial compression: (a) FEA stress field, (b) LA stress field, (c) FEA failure field, and (d) LA failure field.}
\label{fig:uniaxial_stress_failure_1x1x1}
\end{figure}

\begin{figure}[htbp]
\centering

\begin{tabular}{cc}
\includegraphics[width=0.31\textwidth]{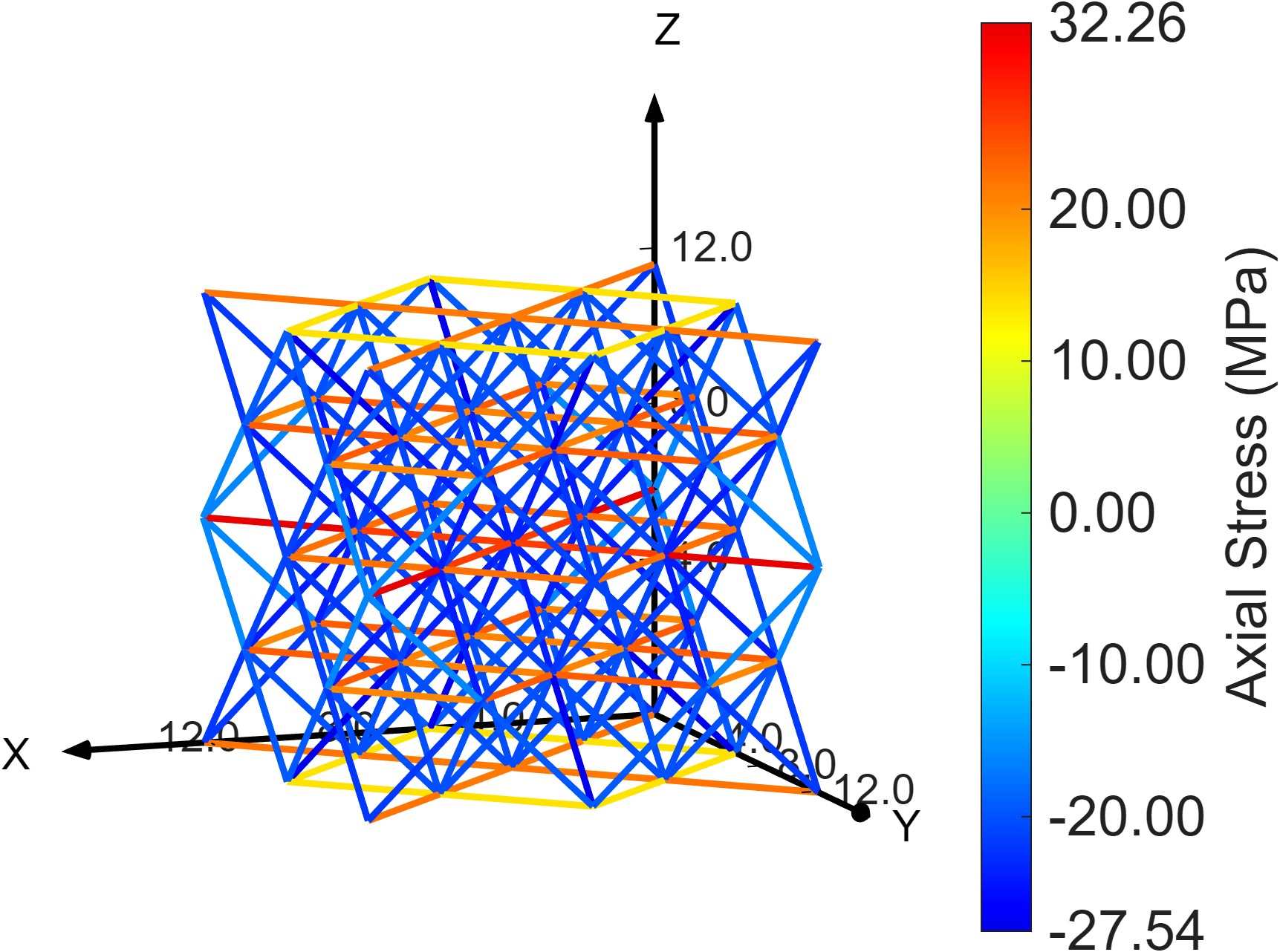} &
\includegraphics[width=0.31\textwidth]{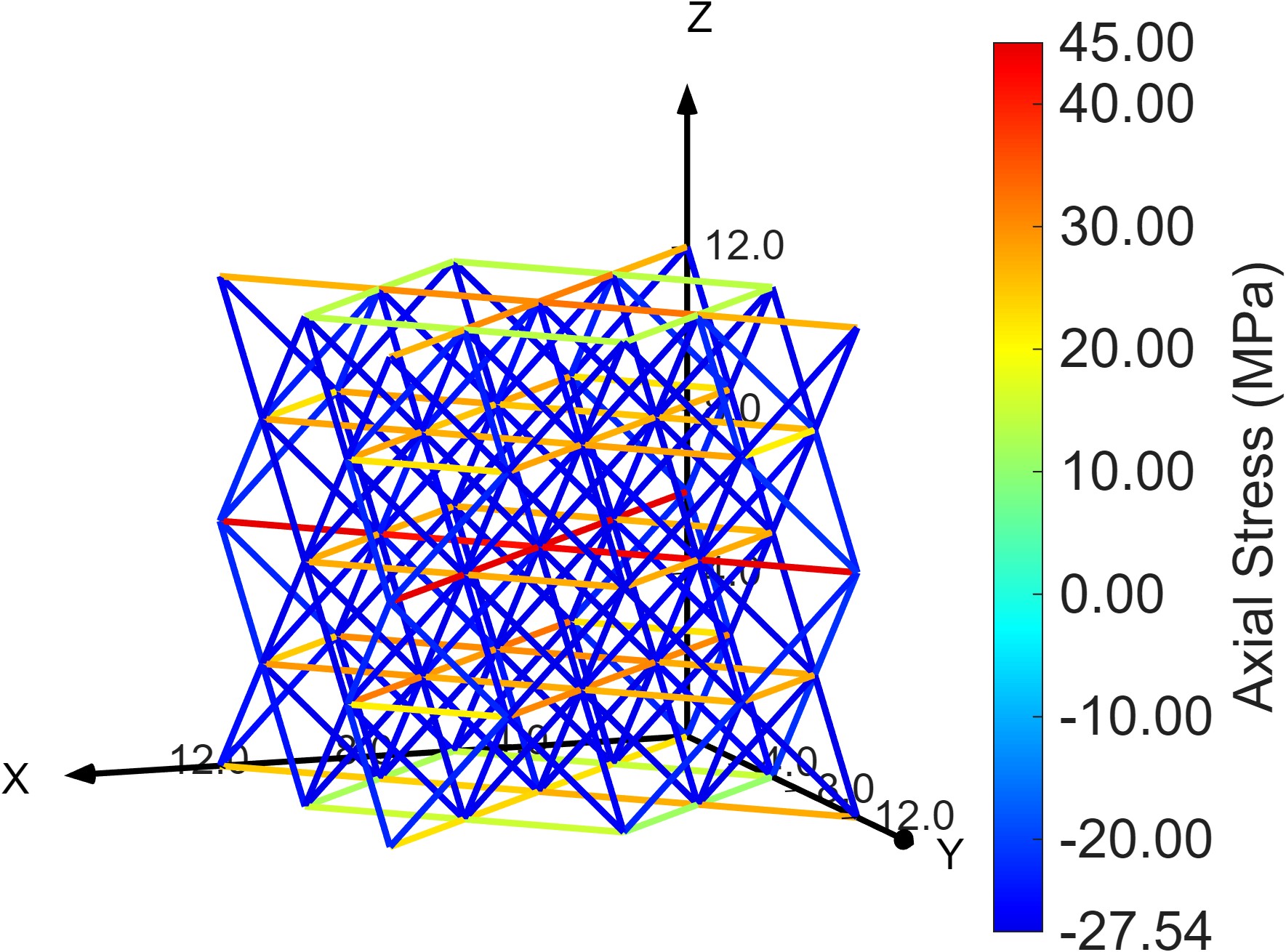} \\

(a) FEA Stress &
(b) LA Stress \\[1em]

\includegraphics[width=0.31\textwidth]{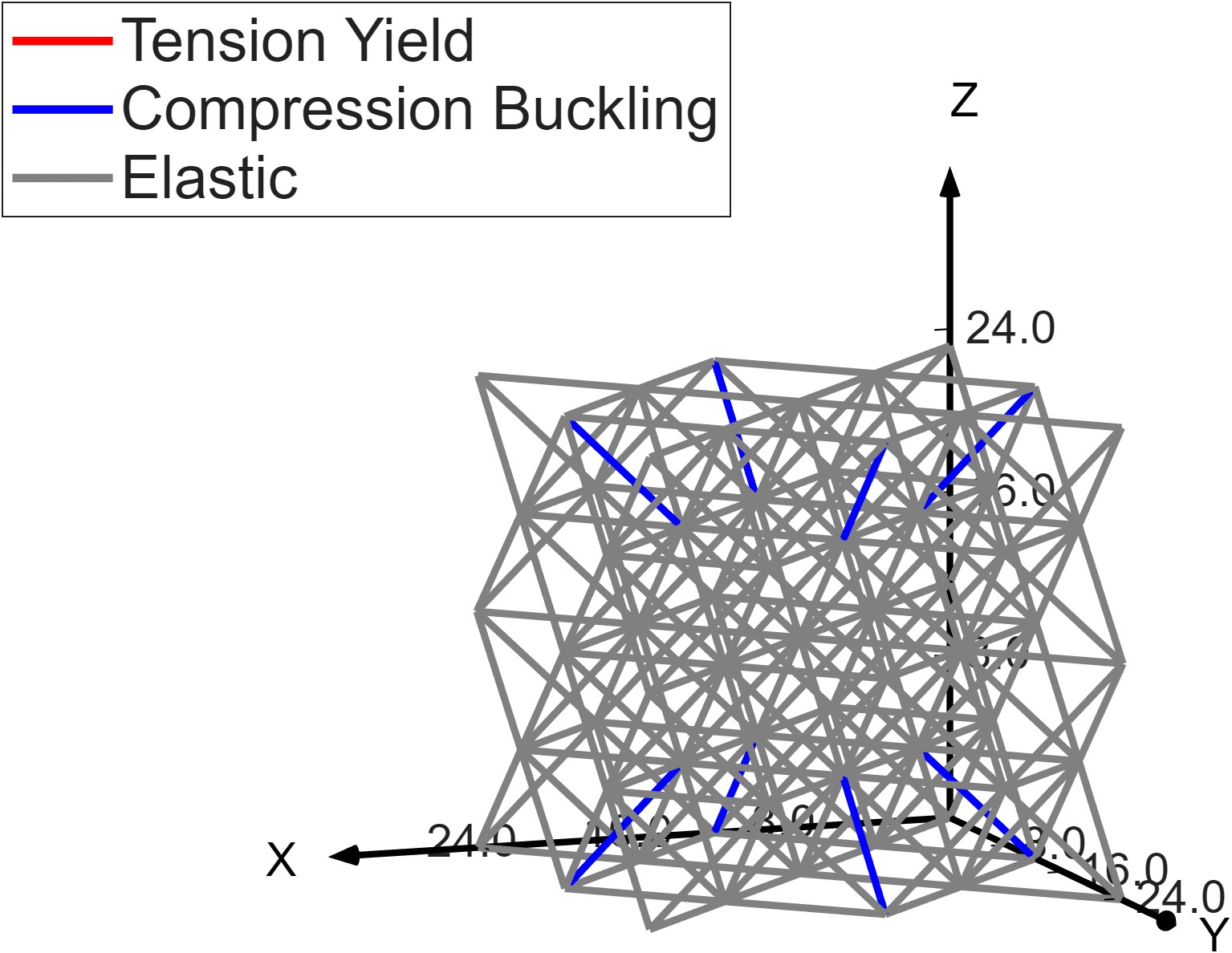} &
\includegraphics[width=0.31\textwidth]{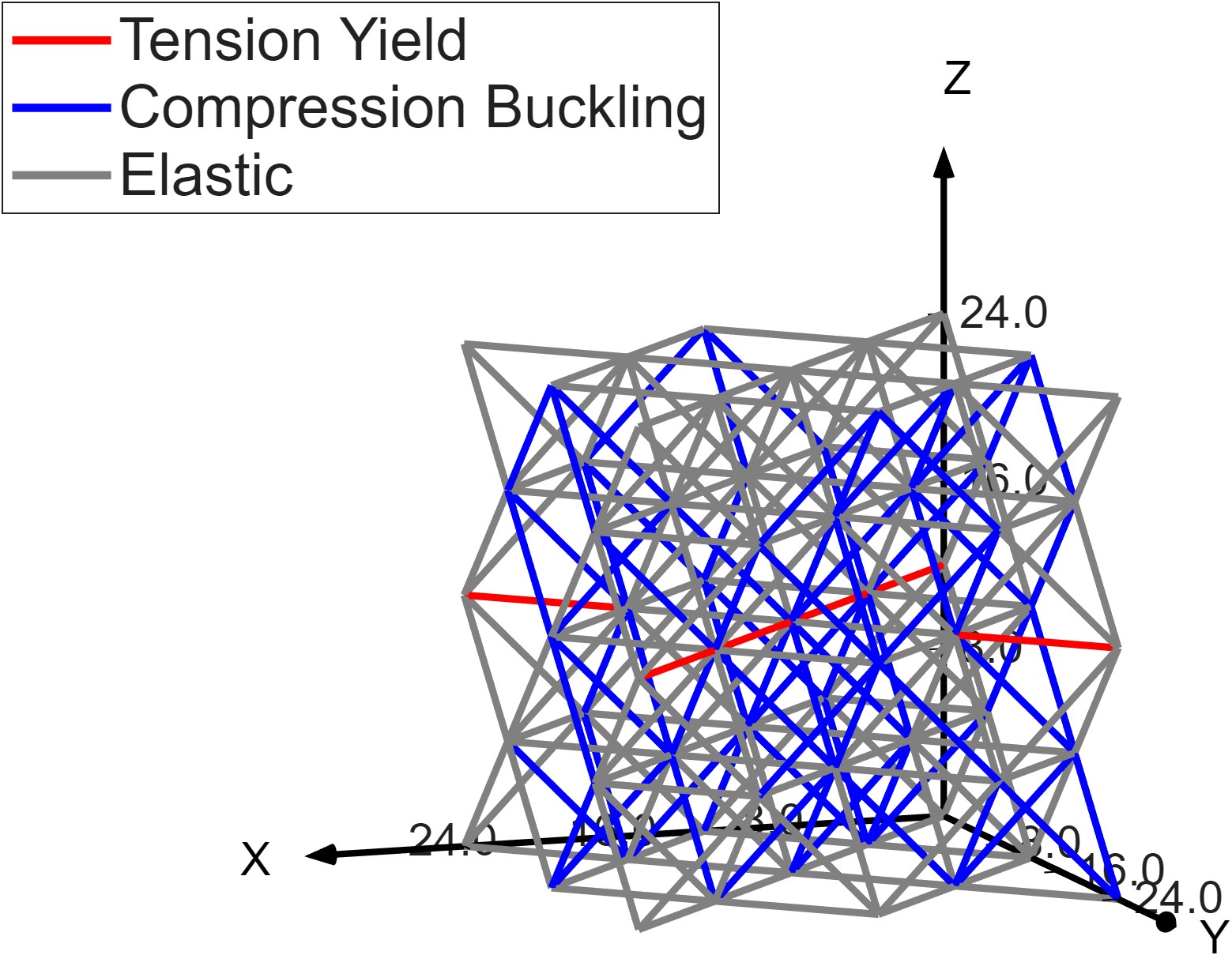} \\

(c) FEA Failure &
(d) LA Failure \\
\end{tabular}

\caption{Comparison of stress and failure fields predicted by the FEA-LA model for the \(2\times2\times2\) octet-truss lattice under uniaxial compression: (a) FEA stress field, (b) LA stress field, (c) FEA failure field, and (d) LA failure field.}
\label{fig:uniaxial_stress_failure_2x2x2}
\end{figure}

\begin{figure}[htbp]
\centering

\begin{tabular}{cc}
\includegraphics[width=0.31\textwidth]{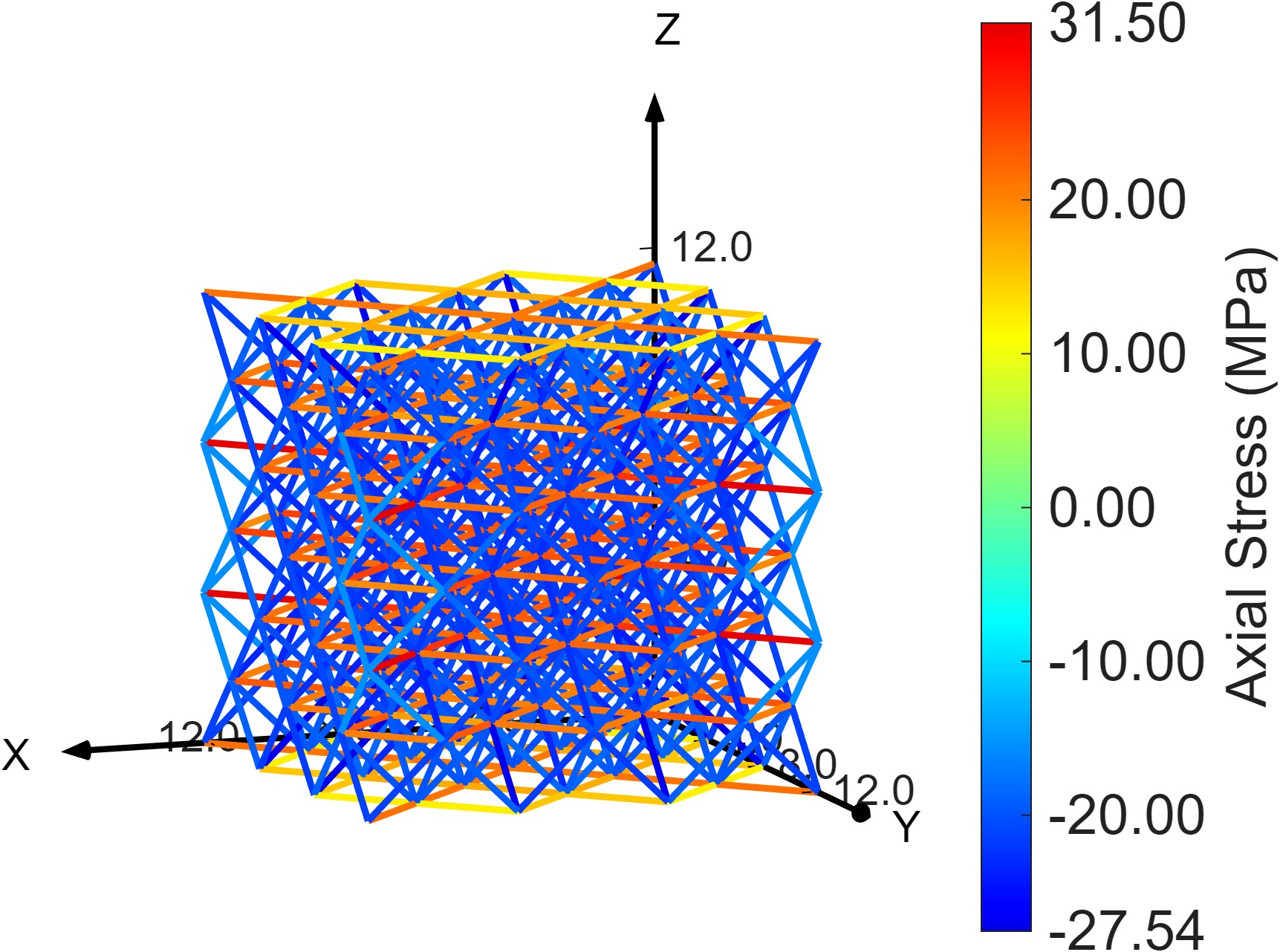} &
\includegraphics[width=0.31\textwidth]{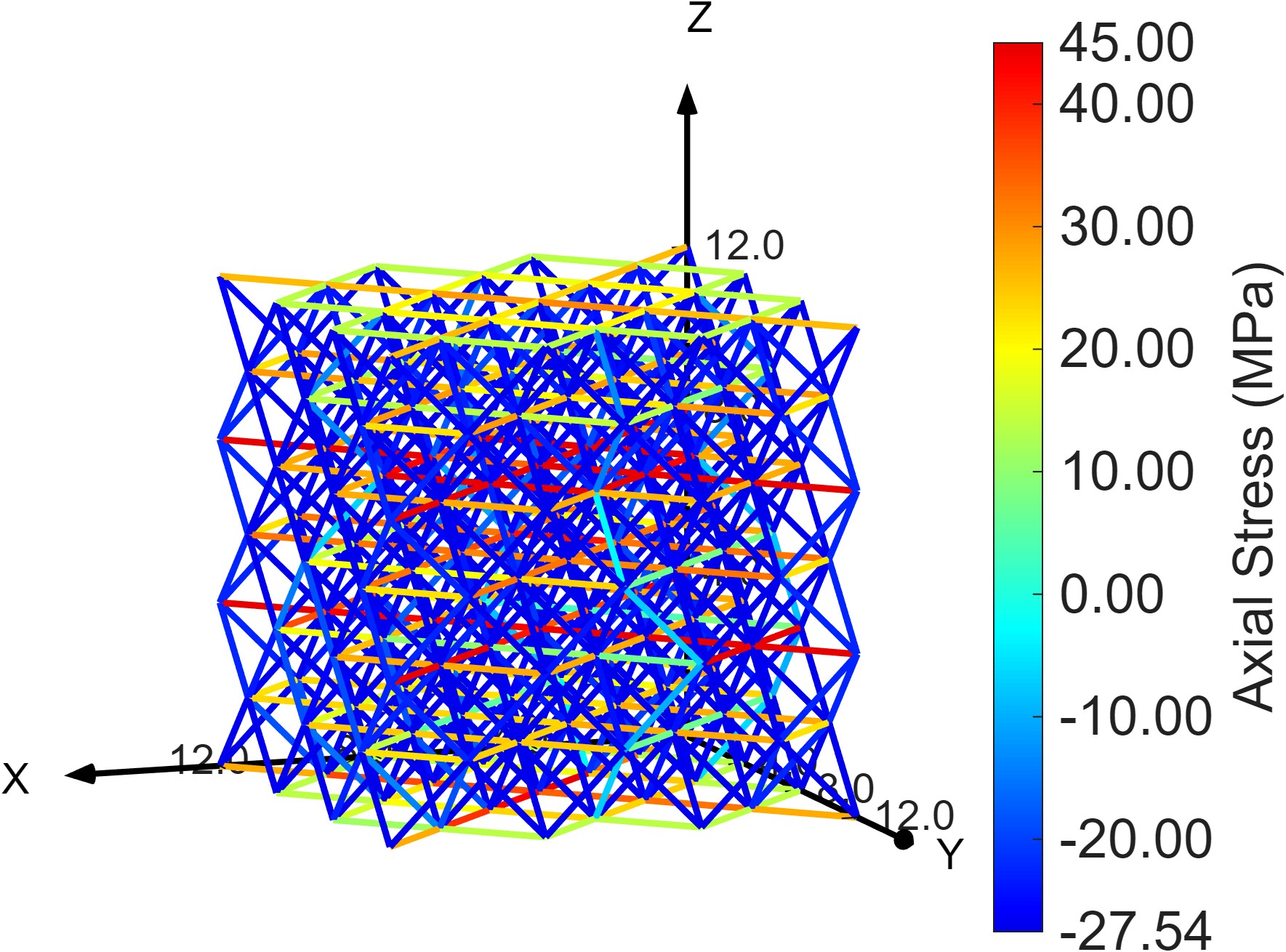} \\

(a) FEA Stress &
(b) LA Stress \\[1em]

\includegraphics[width=0.31\textwidth]{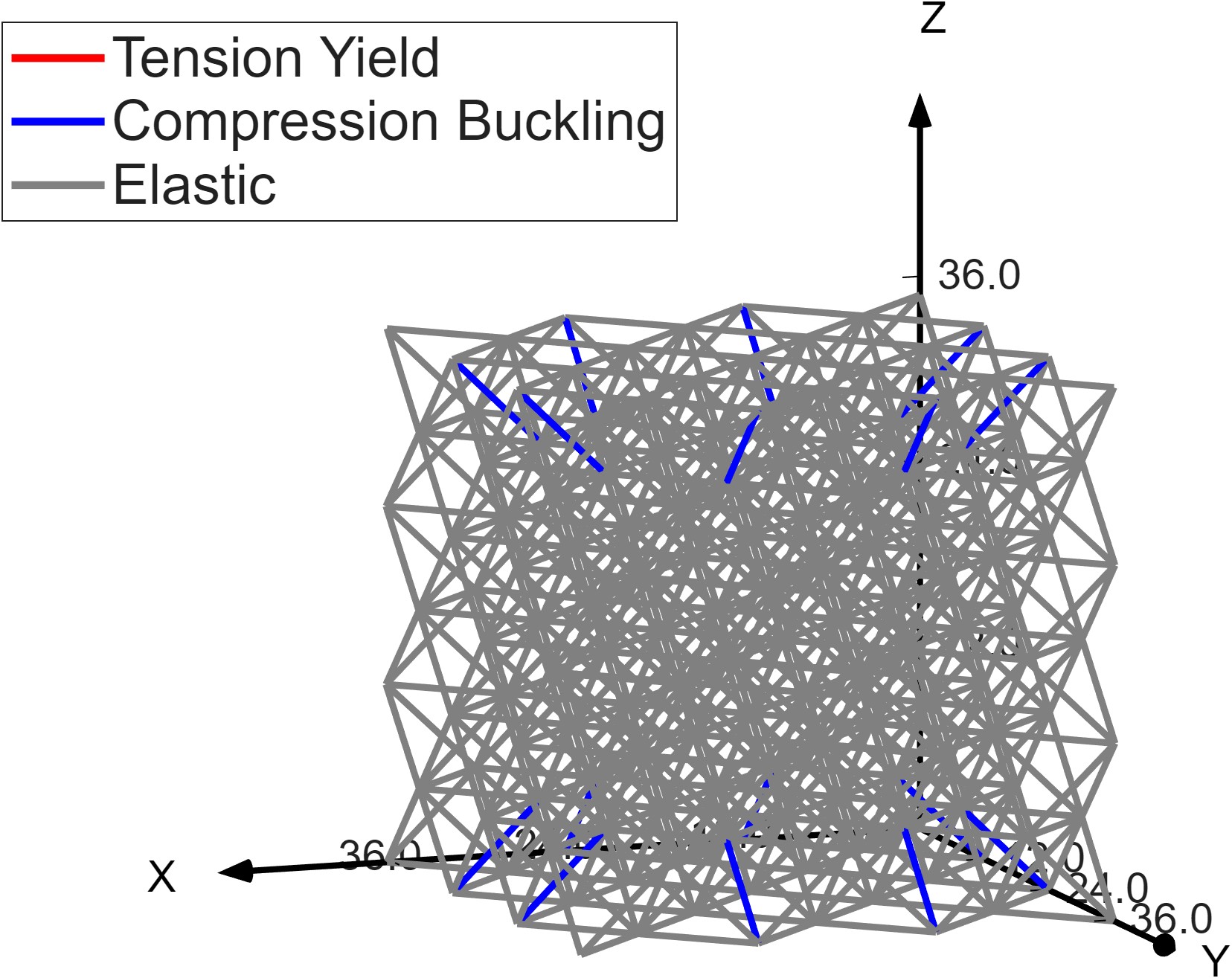} &
\includegraphics[width=0.31\textwidth]{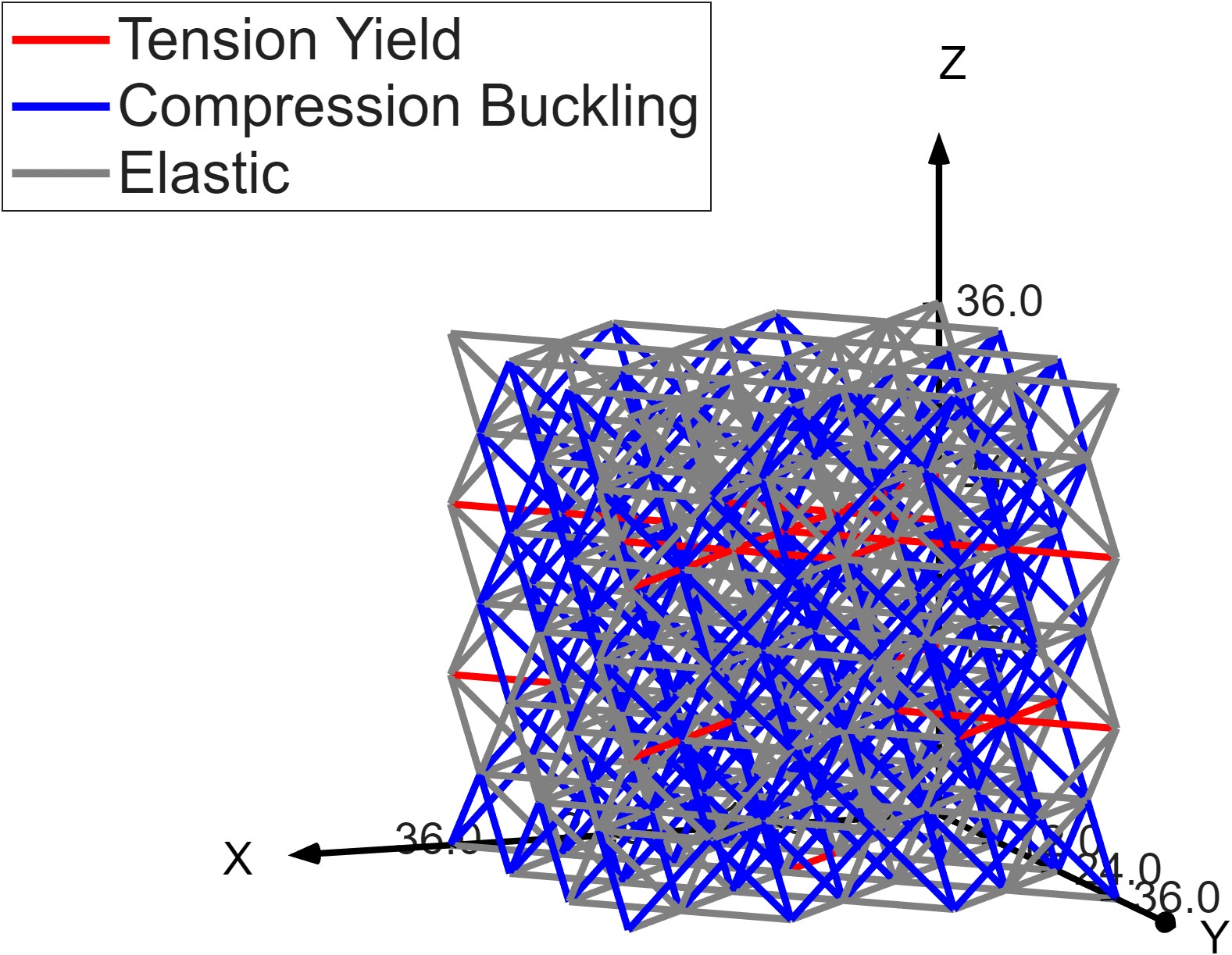} \\

(c) FEA Failure &
(d) LA Failure \\
\end{tabular}

\caption{Comparison of stress and failure fields predicted by the FEA-LA model for the \(3\times3\times3\) octet-truss lattice under uniaxial compression: (a) FEA stress field, (b) LA stress field, (c) FEA failure field, and (d) LA failure field.}
\label{fig:uniaxial_stress_failure_3x3x3}
\end{figure}

\begin{figure}[htbp]
\centering

\begin{tabular}{cc}
\includegraphics[width=0.31\textwidth]{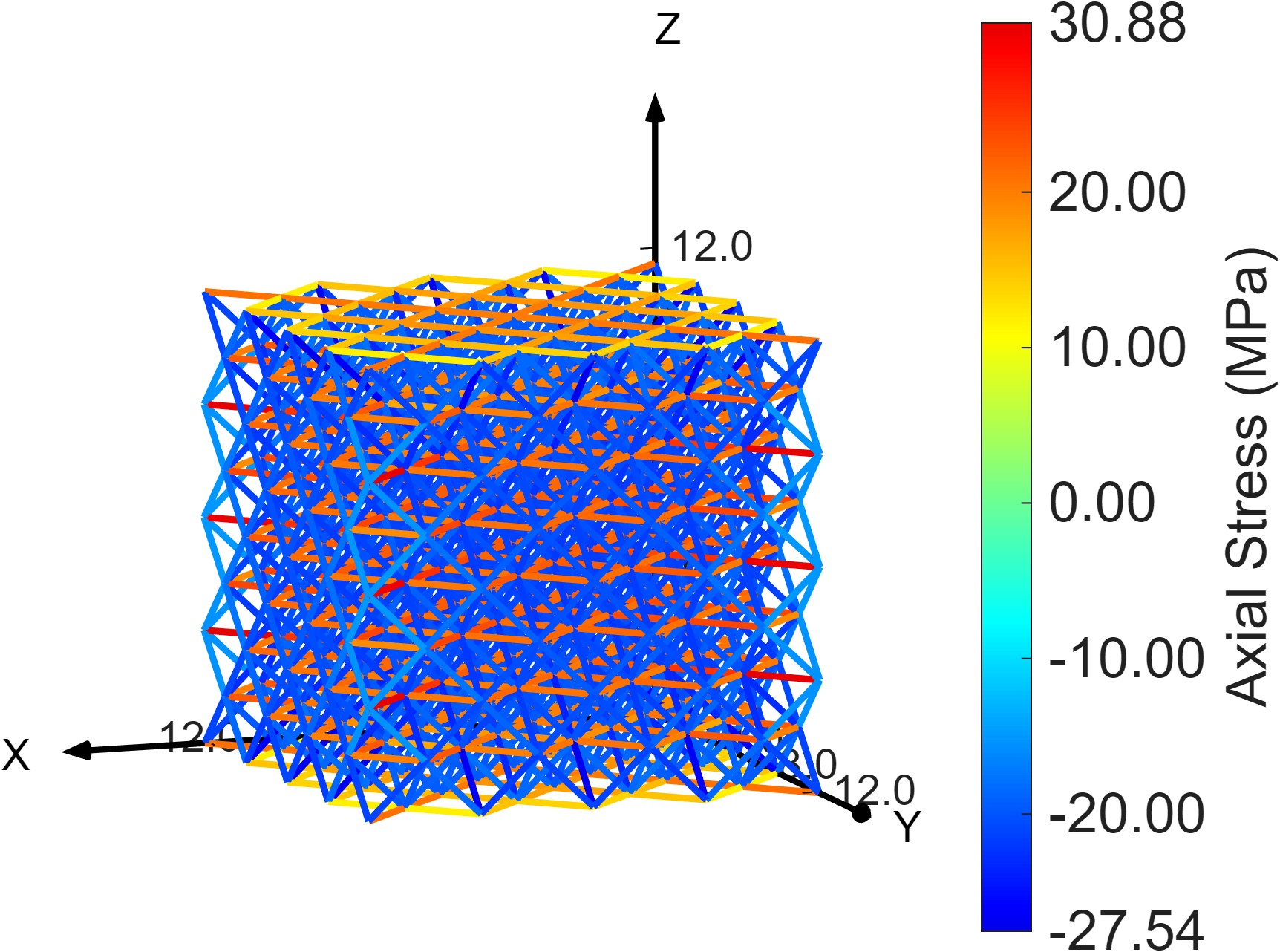} &
\includegraphics[width=0.31\textwidth]{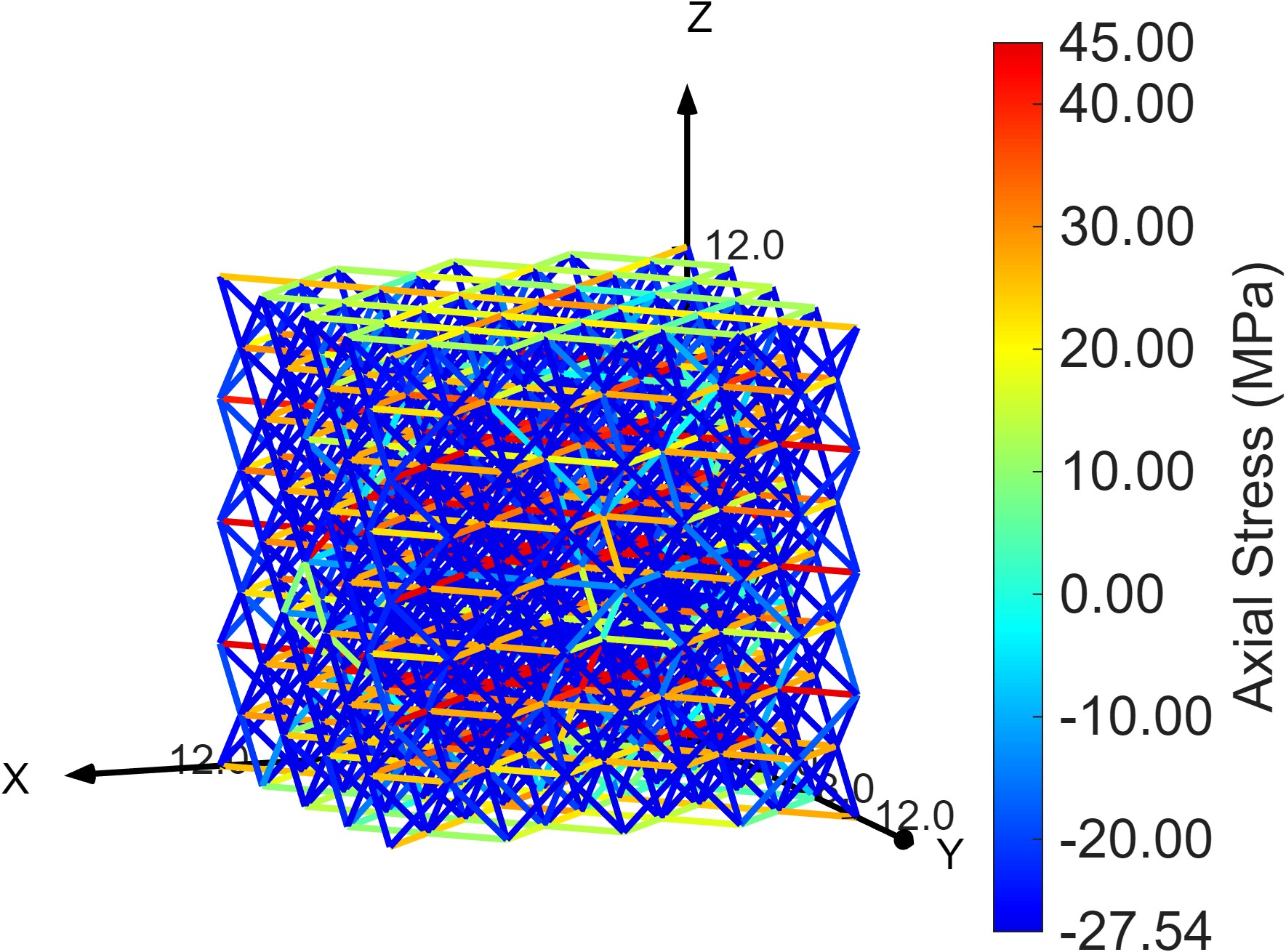} \\

(a) FEA Stress &
(b) LA Stress \\[1em]

\includegraphics[width=0.31\textwidth]{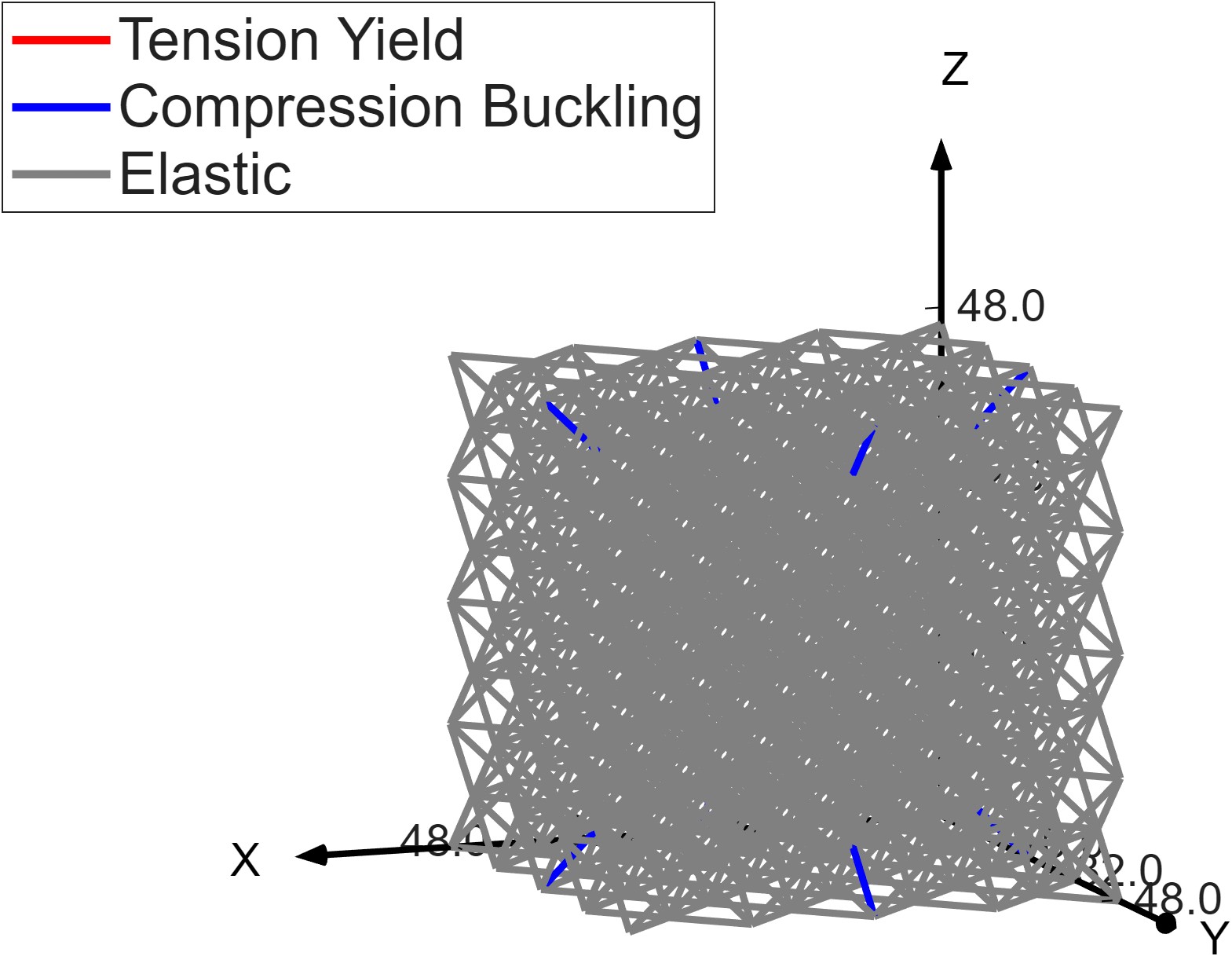} &
\includegraphics[width=0.31\textwidth]{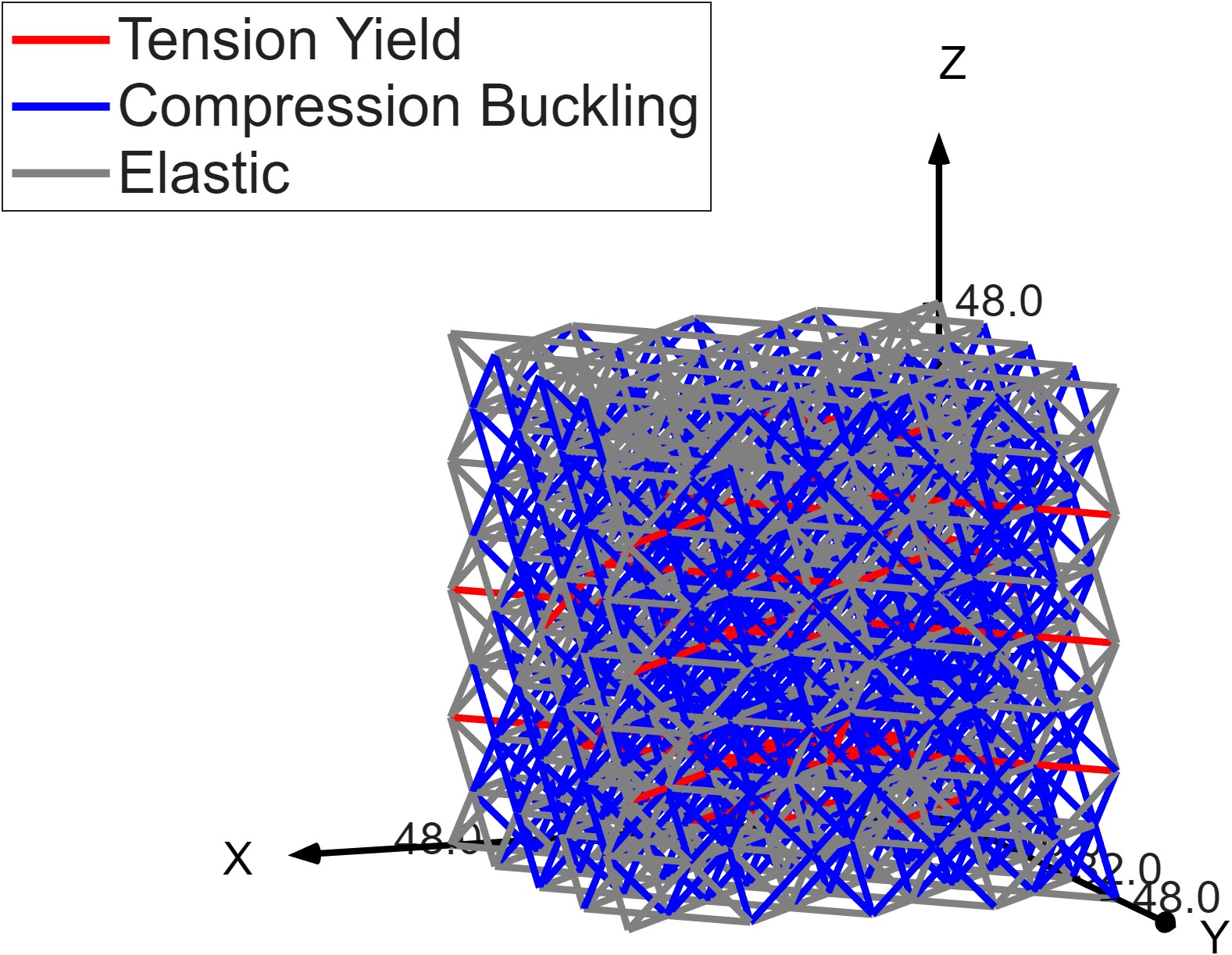} \\

(c) FEA Failure &
(d) LA Failure \\
\end{tabular}

\caption{Comparison of stress and failure fields predicted by the FEA-LA model for the \(4\times4\times4\) octet-truss lattice under uniaxial compression: (a) FEA stress field, (b) LA stress field, (c) FEA failure field, and (d) LA failure field.}
\label{fig:uniaxial_stress_failure_4x4x4}
\end{figure}

\begin{figure}[htbp]
\centering

\begin{tabular}{cc}
\includegraphics[width=0.31\textwidth]{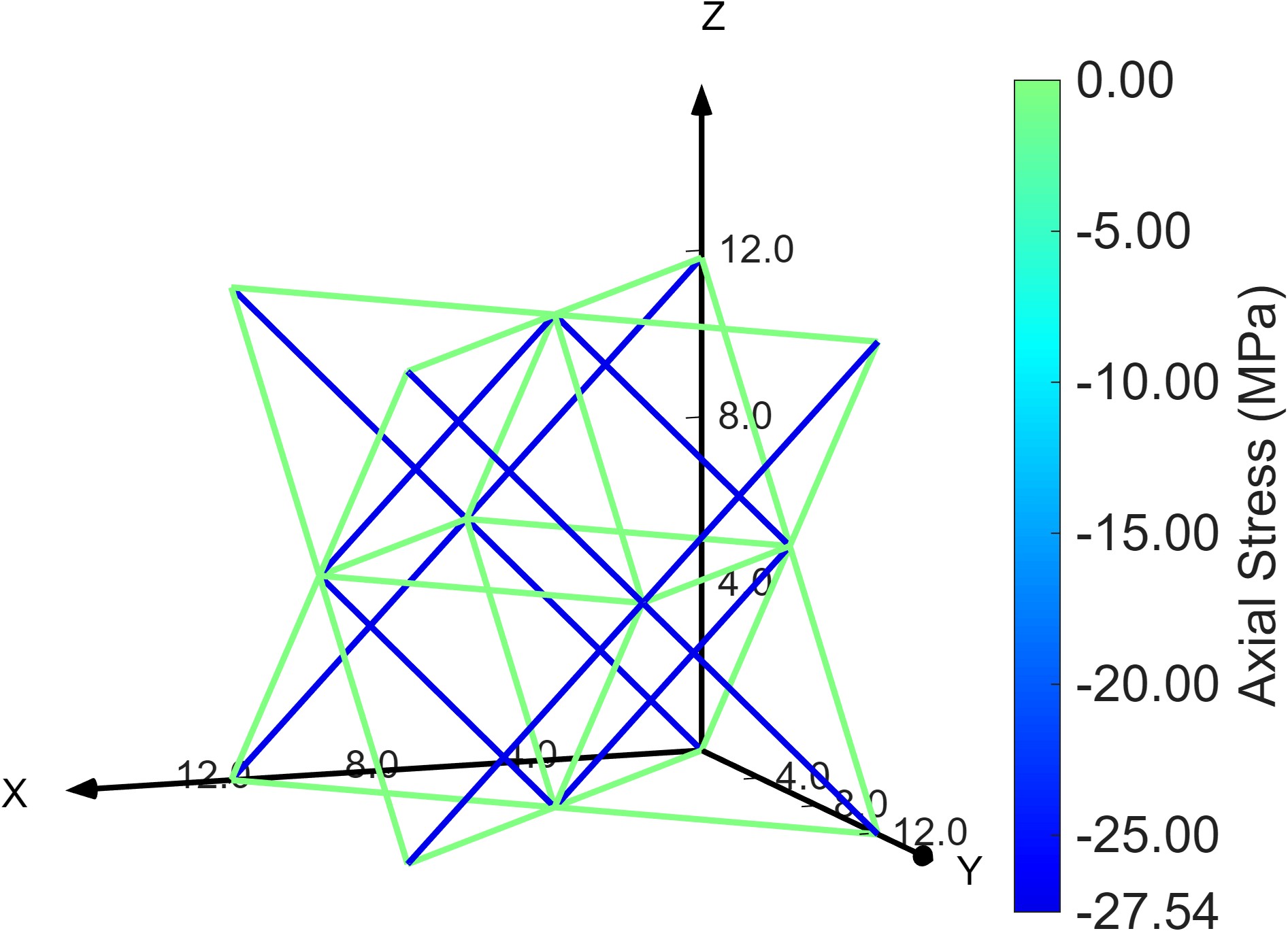} &
\includegraphics[width=0.31\textwidth]{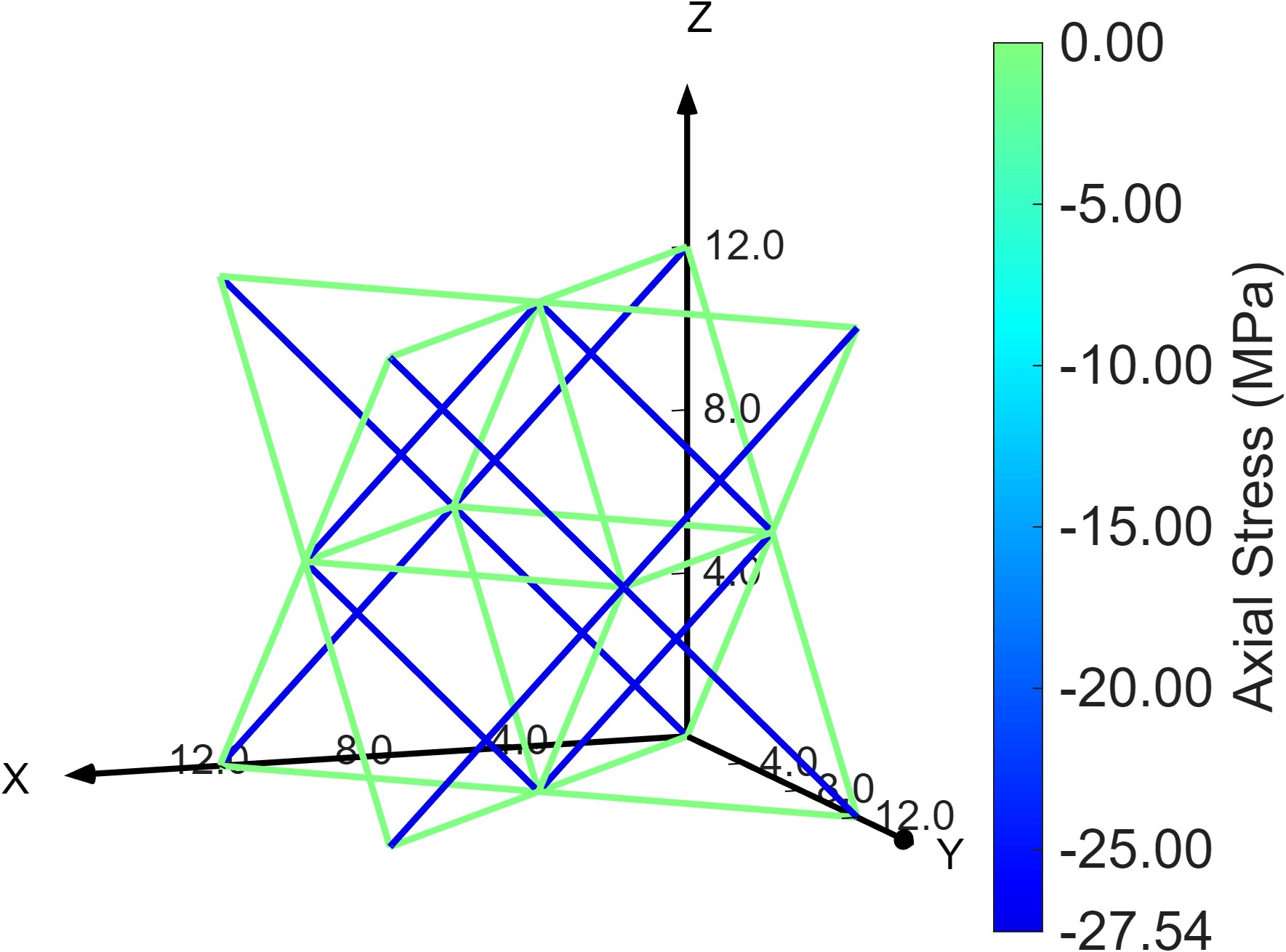} \\

(a) FEA Stress &
(b) LA Stress \\[1em]

\includegraphics[width=0.31\textwidth]{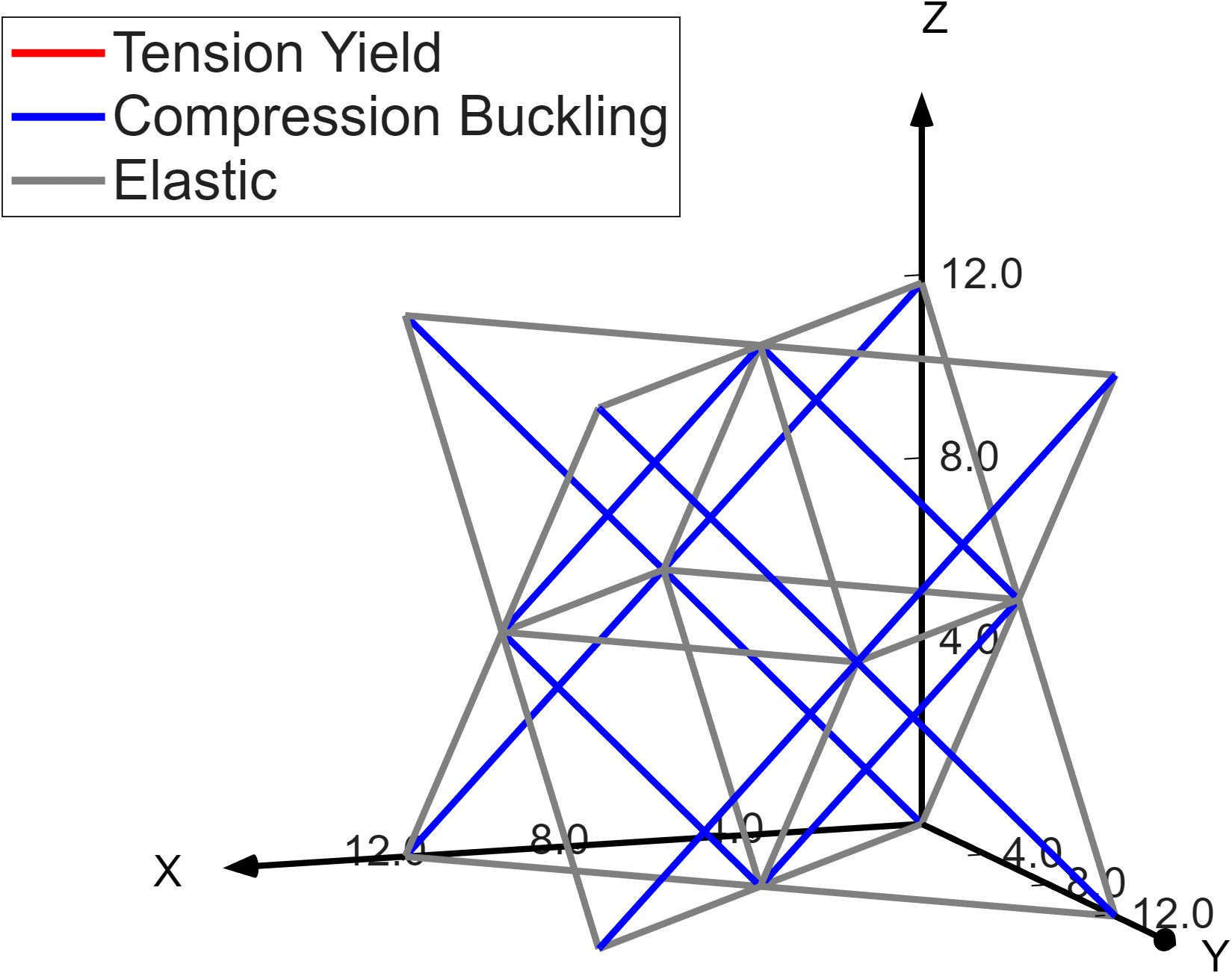} &
\includegraphics[width=0.31\textwidth]{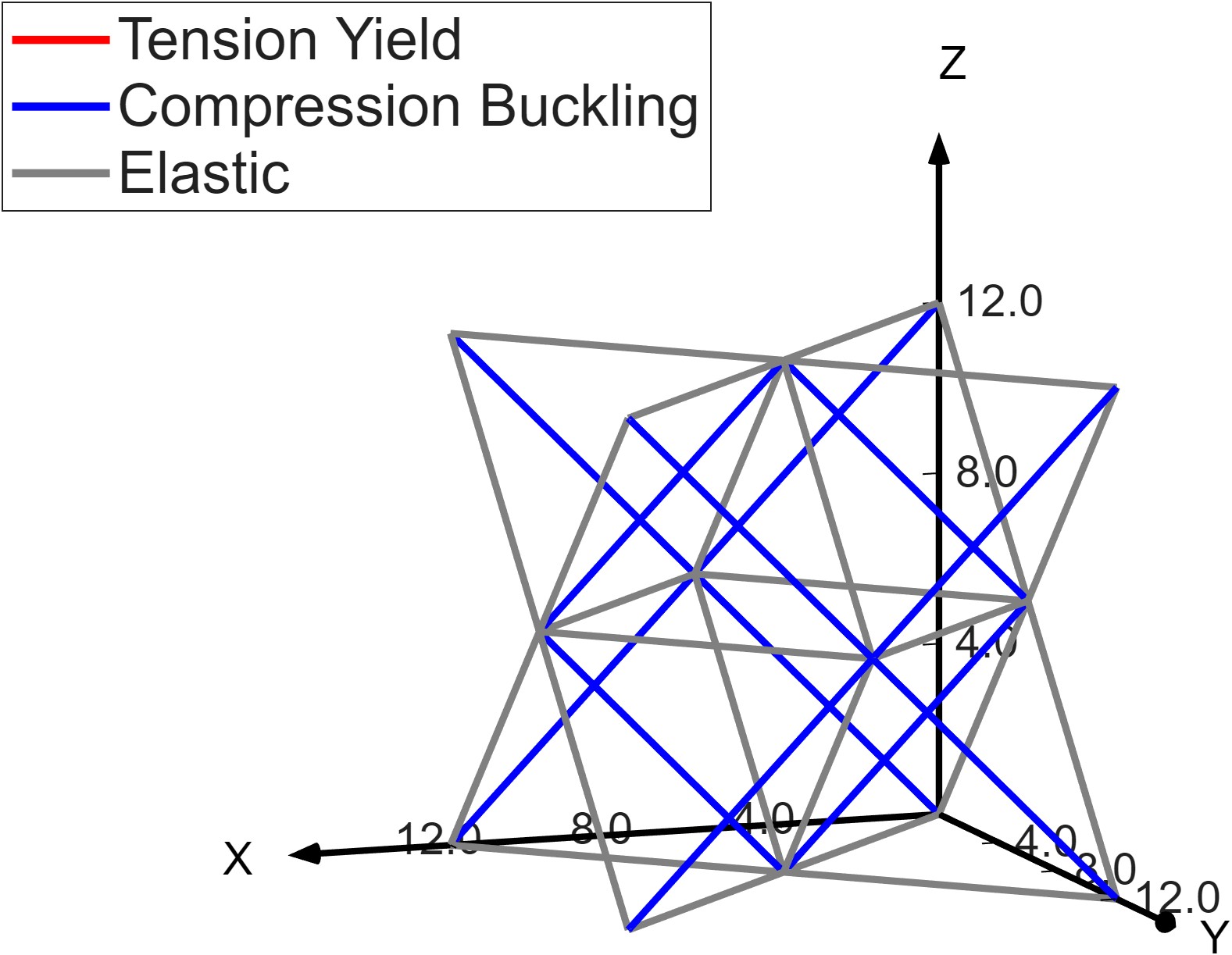} \\

(c) FEA Failure &
(d) LA Failure \\
\end{tabular}

\caption{Comparison of stress and failure fields predicted by the FEA-LA model for the \(1\times1\times1\) octet-truss lattice under biaxial compression: (a) FEA stress field, (b) LA stress field, (c) FEA failure field, and (d) LA failure field.}
\label{fig:biaxial_stress_failure_1x1x1}
\end{figure}

\begin{figure}[htbp]
\centering

\begin{tabular}{cc}
\includegraphics[width=0.31\textwidth]{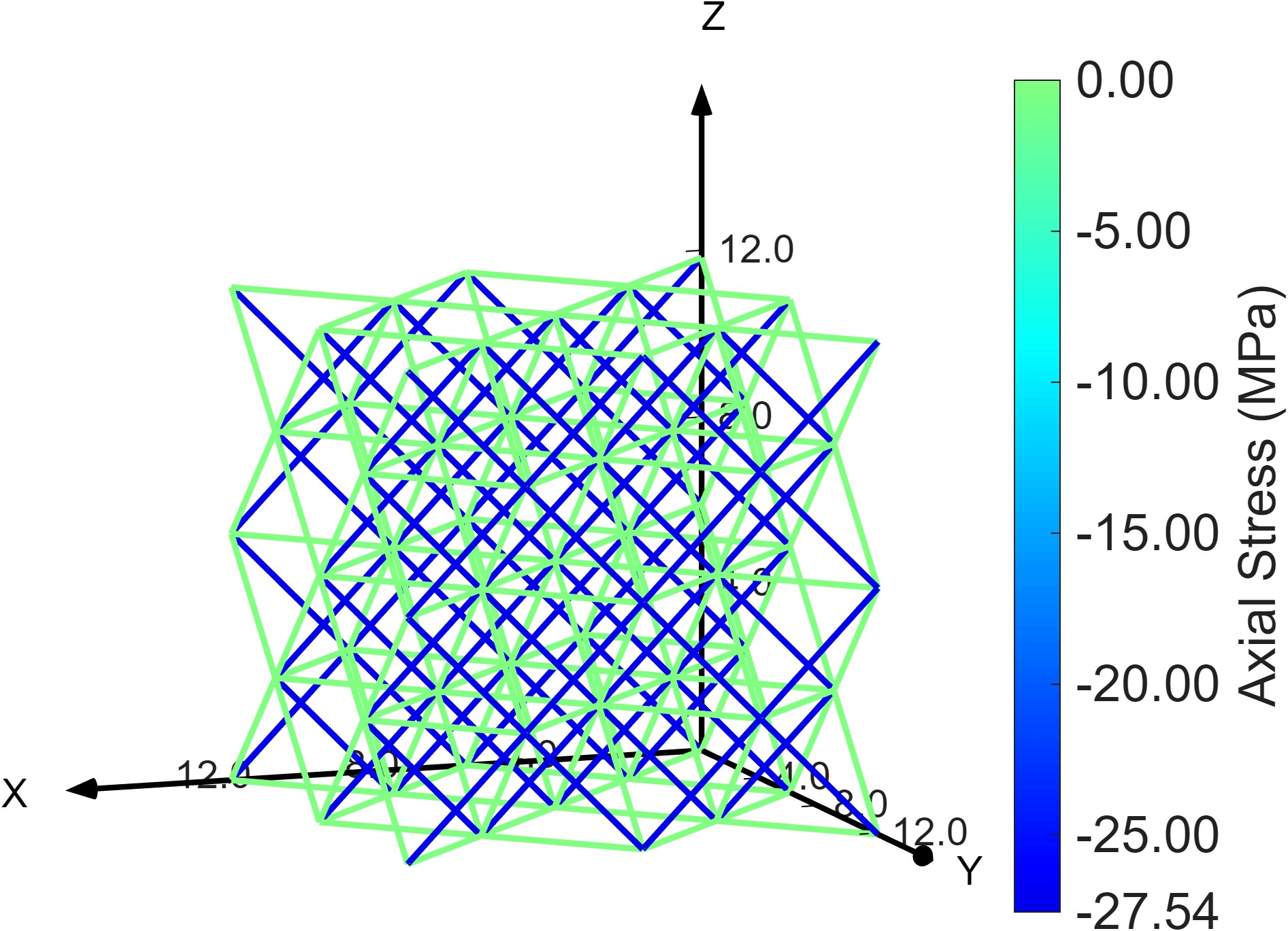} &
\includegraphics[width=0.31\textwidth]{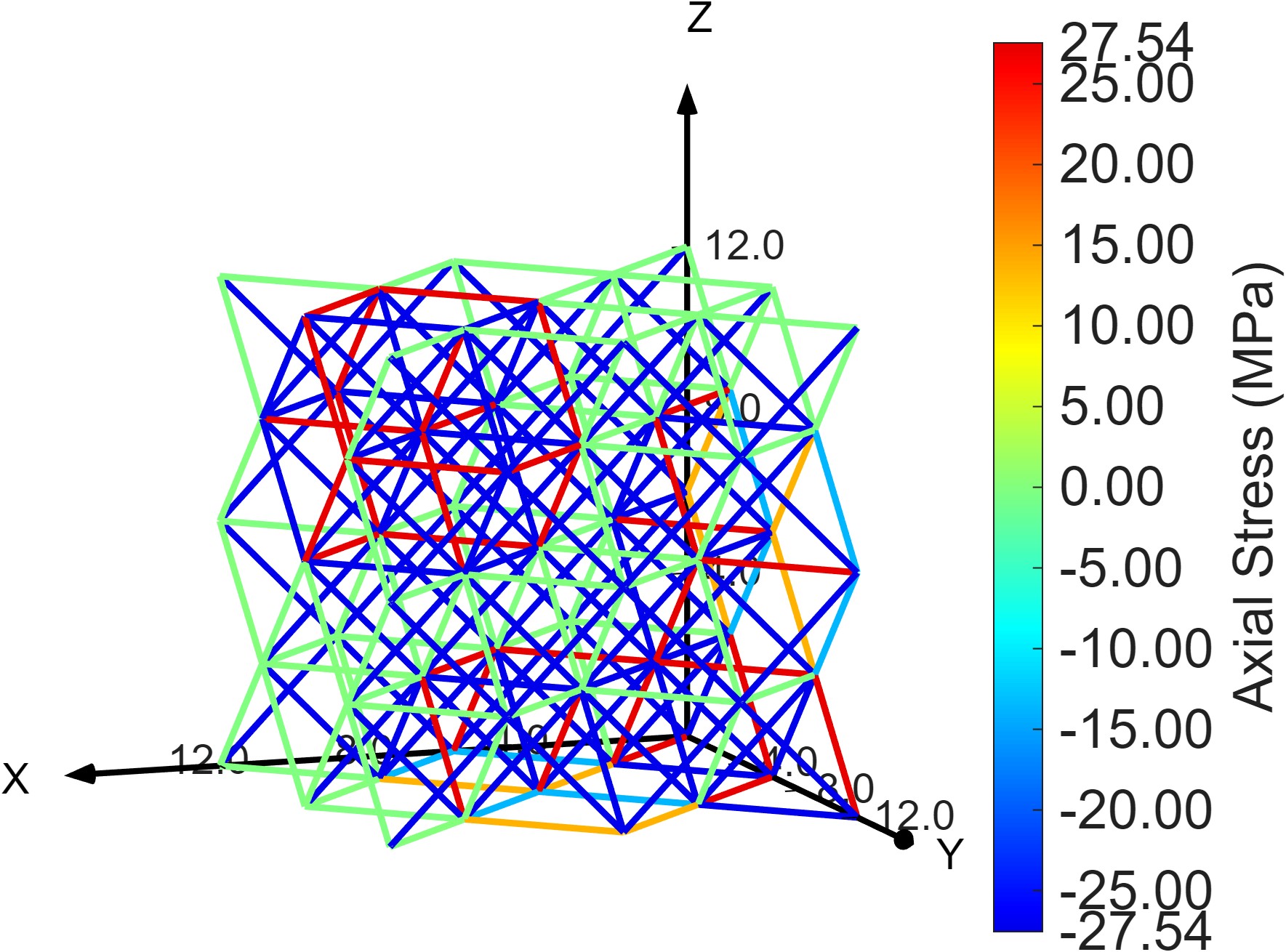} \\

(a) FEA Stress &
(b) LA Stress \\[1em]

\includegraphics[width=0.31\textwidth]{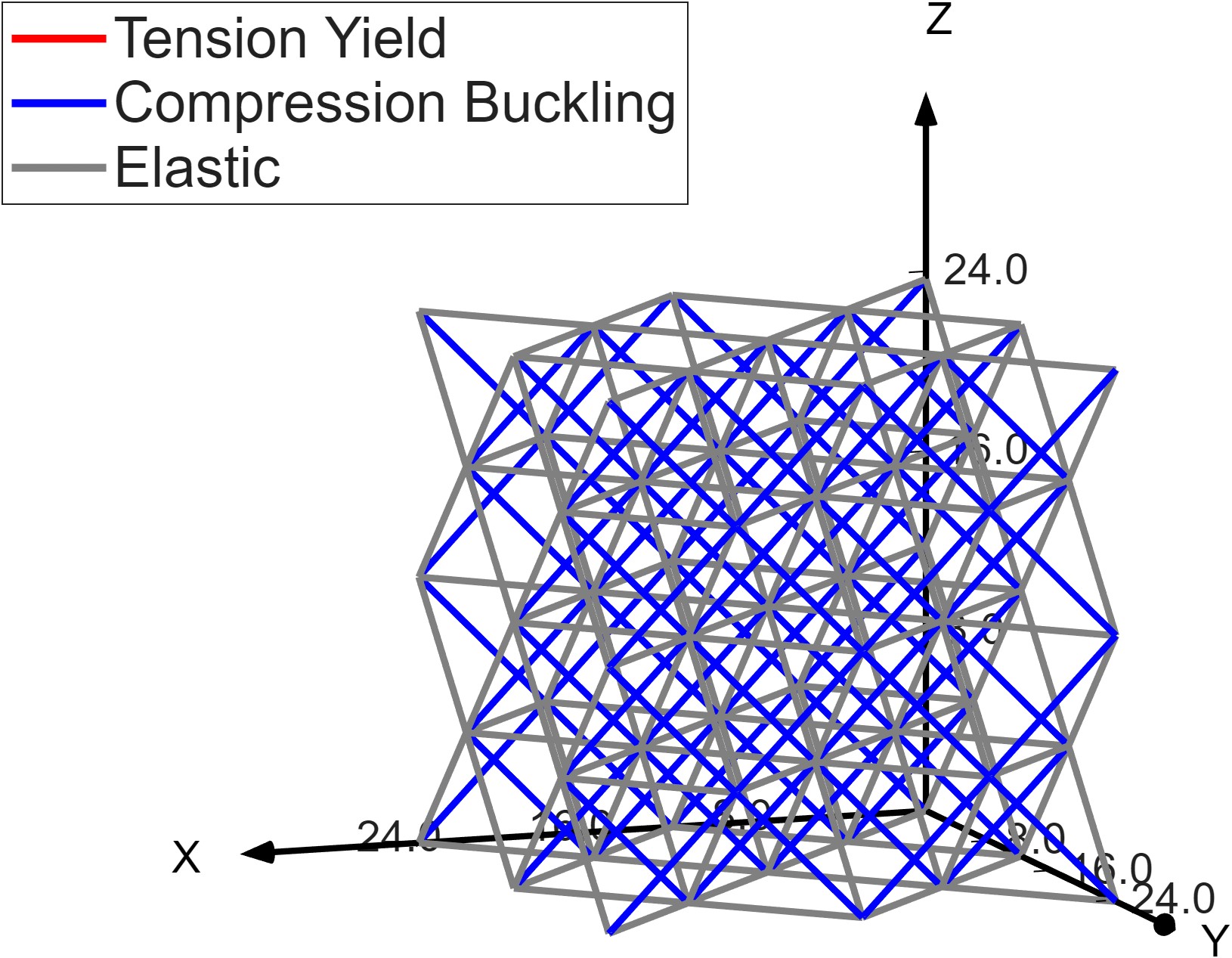} &
\includegraphics[width=0.31\textwidth]{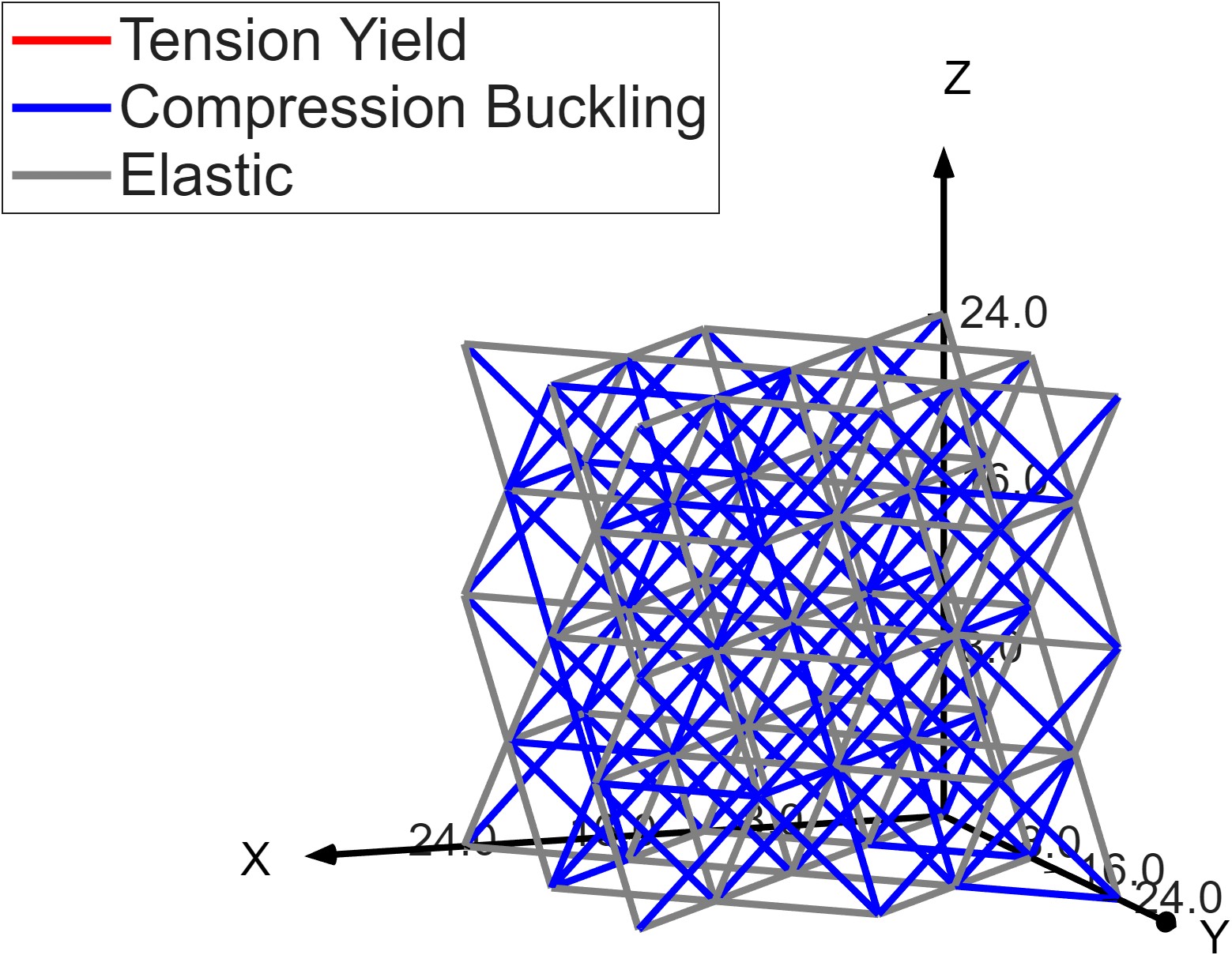} \\

(c) FEA Failure &
(d) LA Failure \\
\end{tabular}

\caption{Comparison of stress and failure fields predicted by the FEA-LA model for the \(2\times2\times2\) octet-truss lattice under biaxial compression: (a) FEA stress field, (b) LA stress field, (c) FEA failure field, and (d) LA failure field.}
\label{fig:biaxial_stress_failure_2x2x2}
\end{figure}

\begin{figure}[htbp]
\centering

\begin{tabular}{cc}
\includegraphics[width=0.31\textwidth]{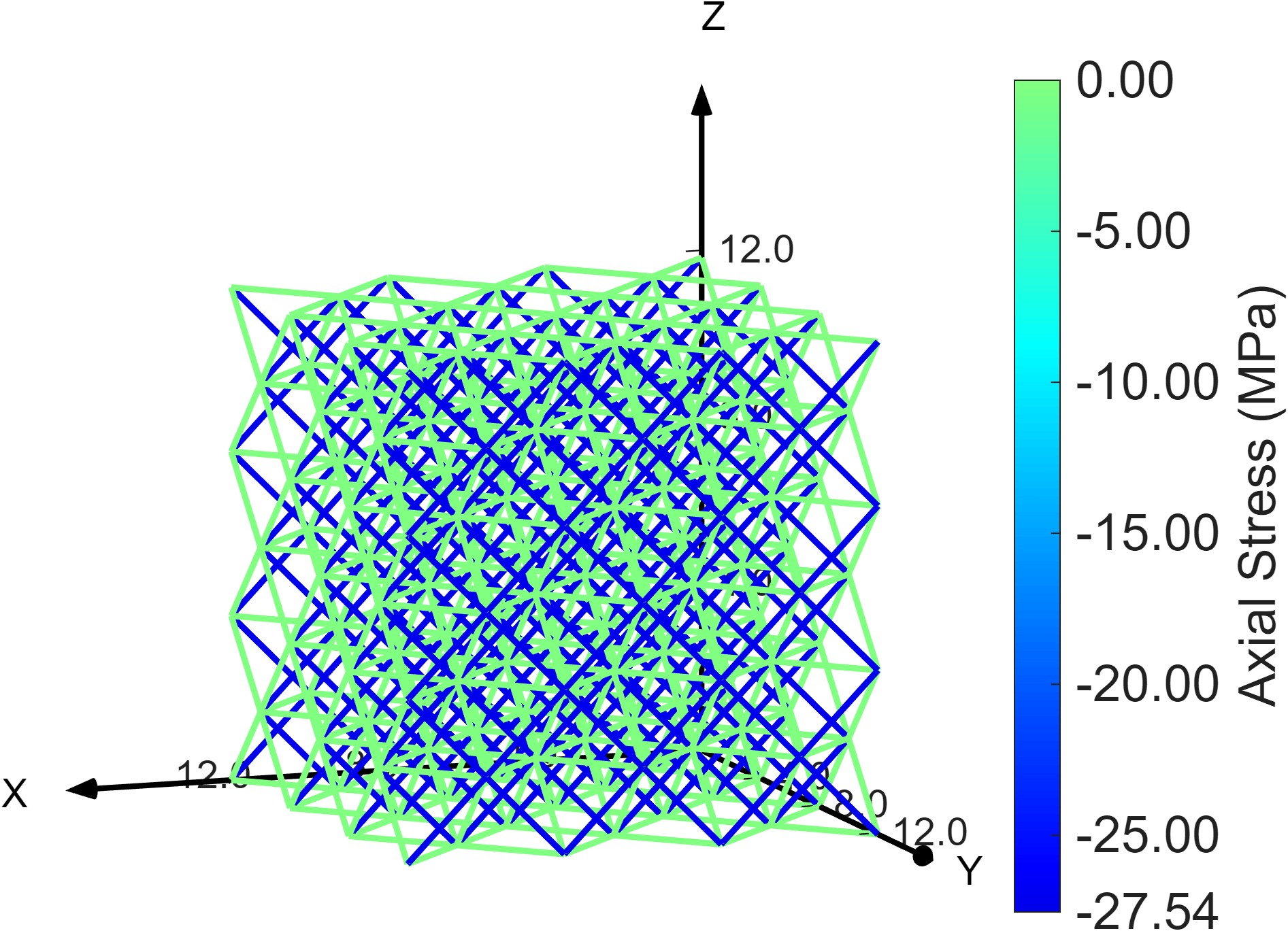} &
\includegraphics[width=0.31\textwidth]{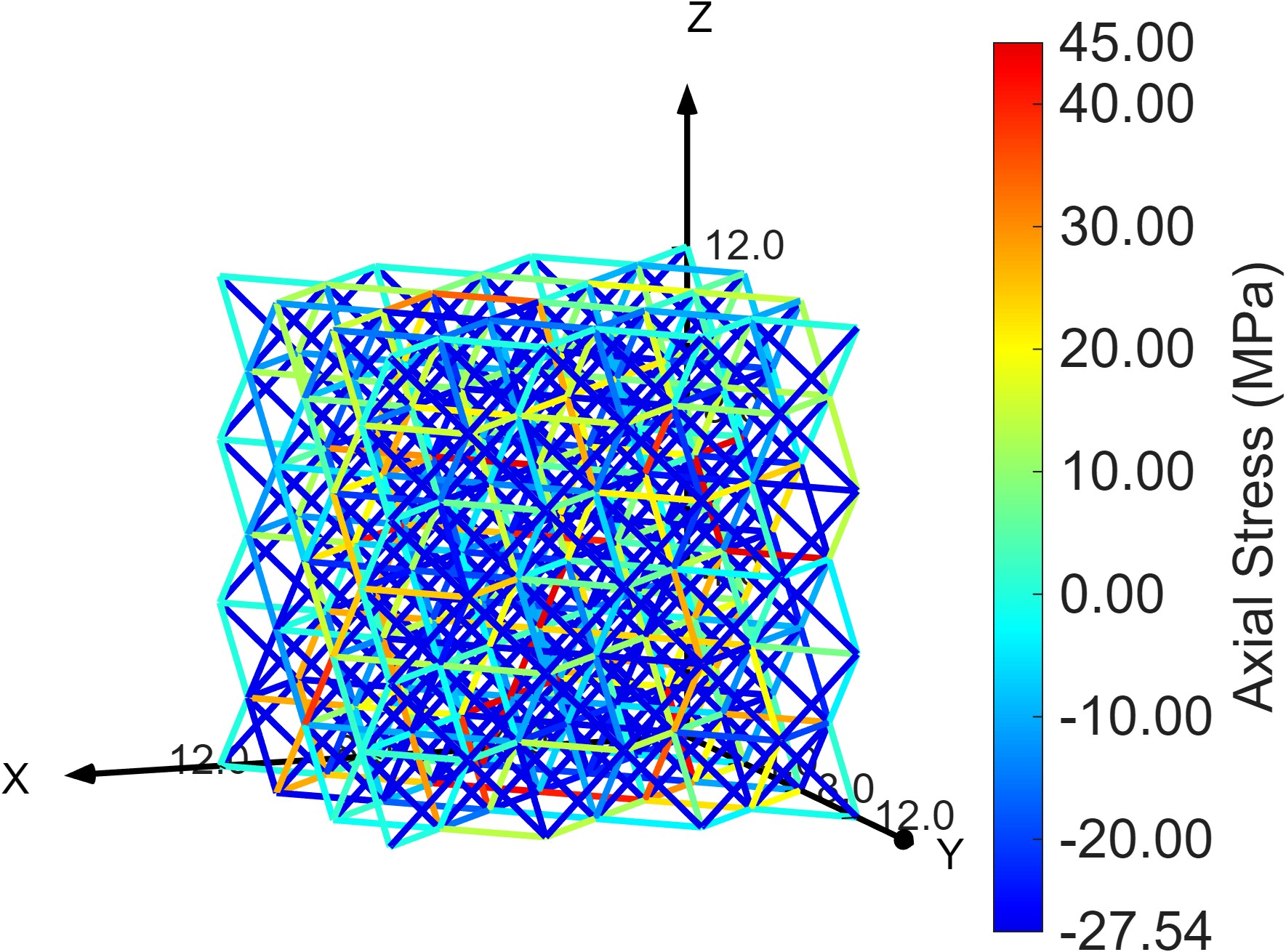} \\

(a) FEA Stress &
(b) LA Stress \\[1em]

\includegraphics[width=0.31\textwidth]{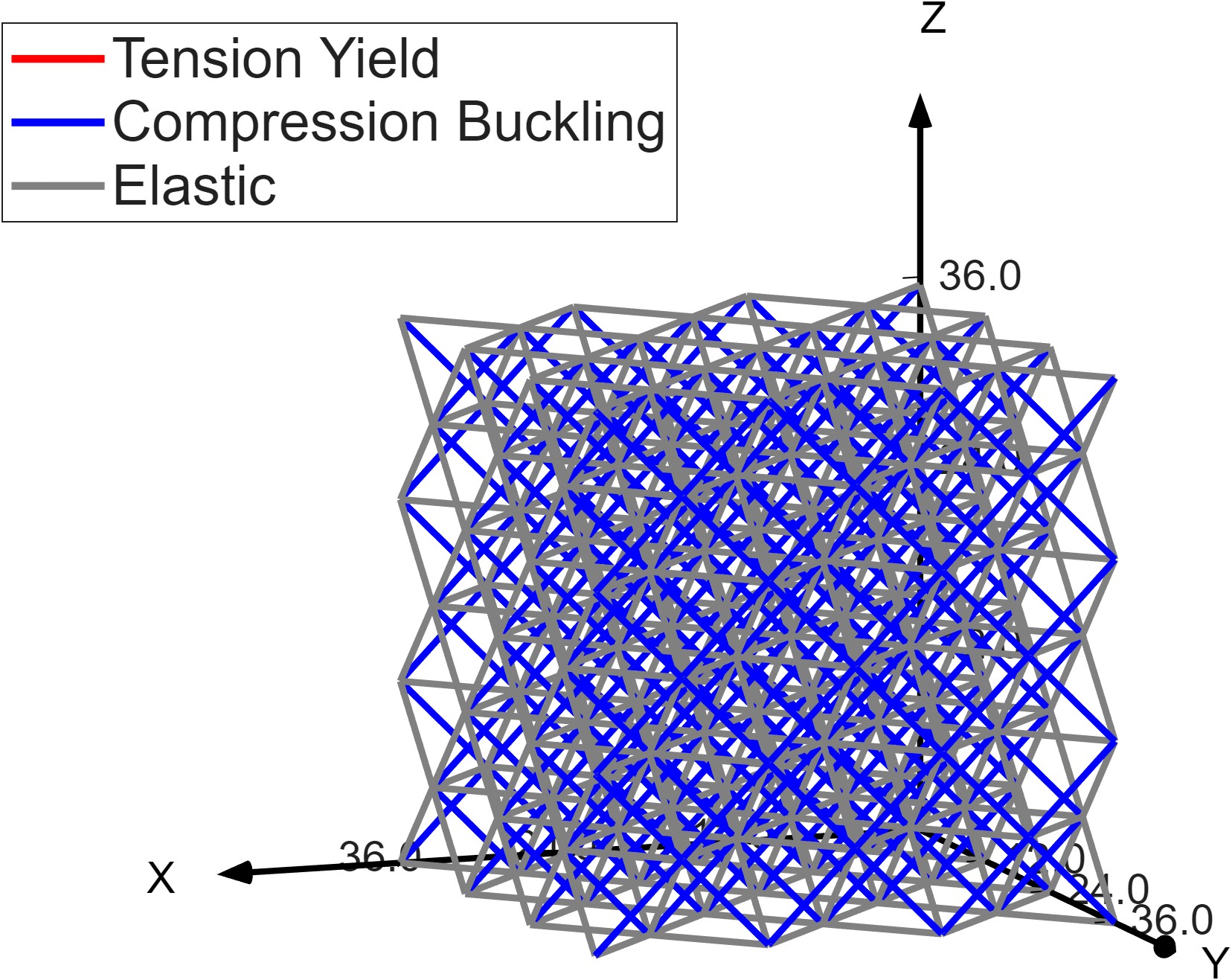} &
\includegraphics[width=0.31\textwidth]{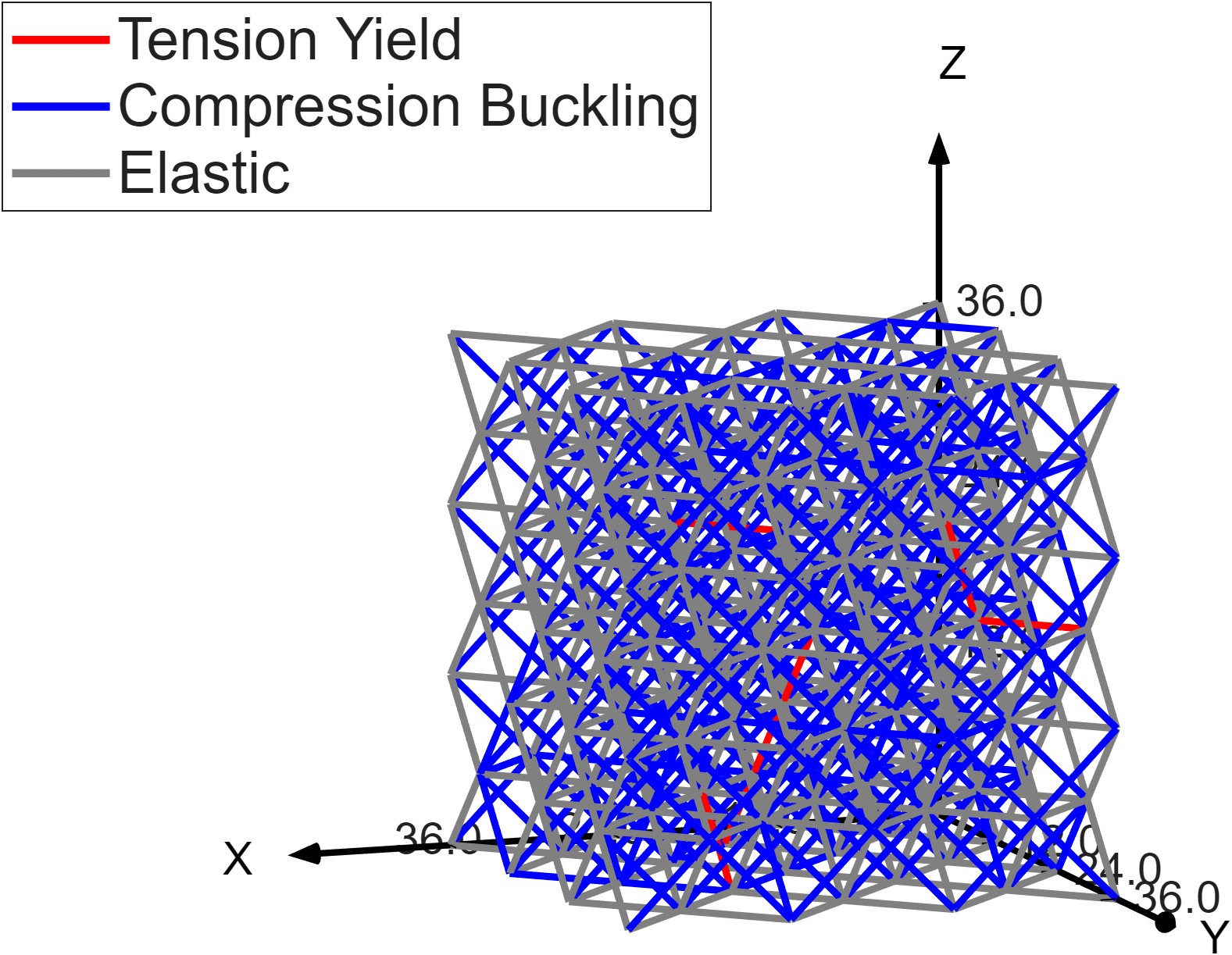} \\

(c) FEA Failure &
(d) LA Failure \\
\end{tabular}

\caption{Comparison of stress and failure fields predicted by the FEA-LA model for the \(3\times3\times3\) octet-truss lattice under biaxial compression: (a) FEA stress field, (b) LA stress field, (c) FEA failure field, and (d) LA failure field.}
\label{fig:biaxial_stress_failure_3x3x3}
\end{figure}

\begin{figure}[htbp]
\centering

\begin{tabular}{cc}
\includegraphics[width=0.31\textwidth]{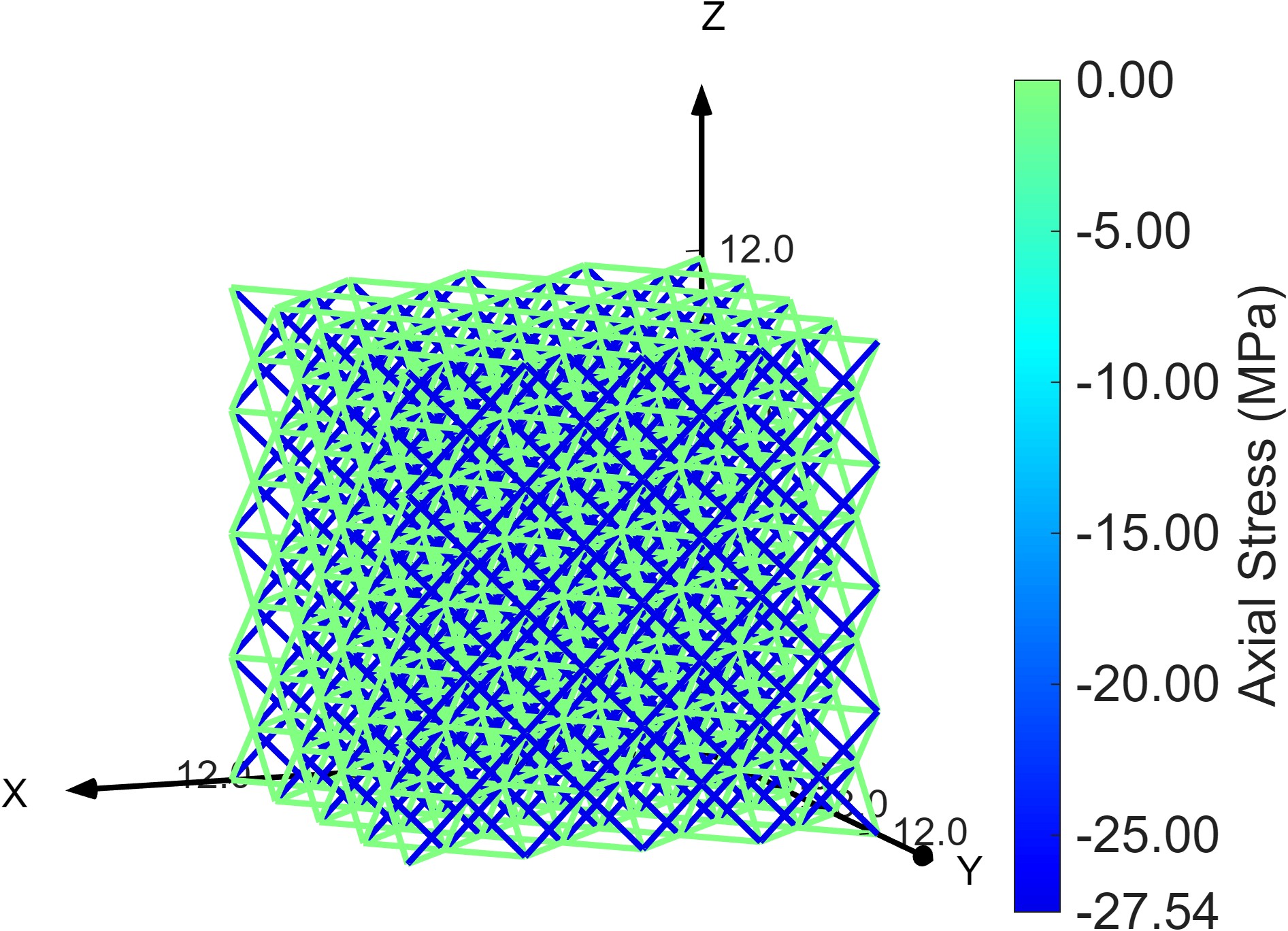} &
\includegraphics[width=0.31\textwidth]{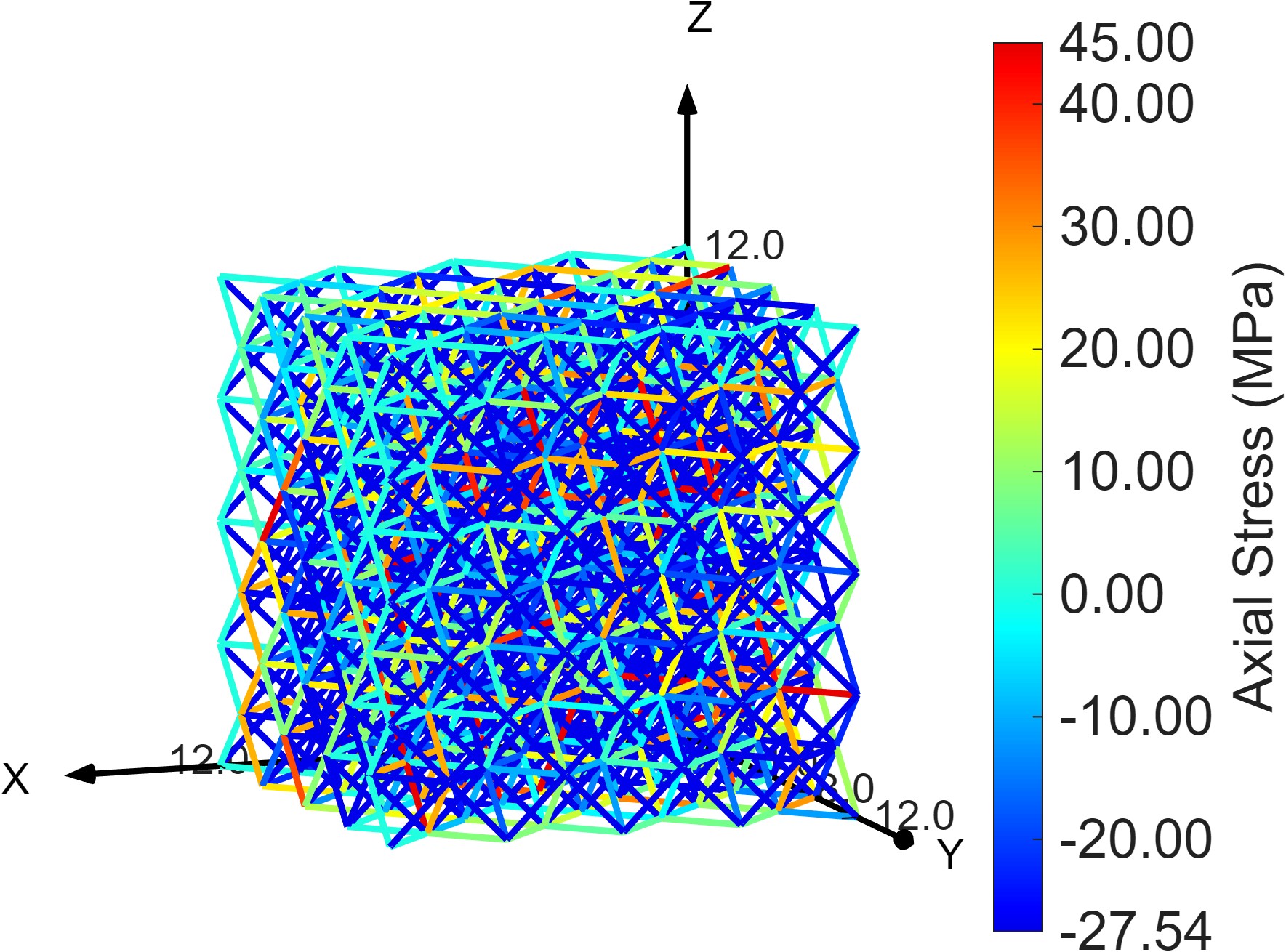} \\

(a) FEA Stress &
(b) LA Stress \\[1em]

\includegraphics[width=0.31\textwidth]{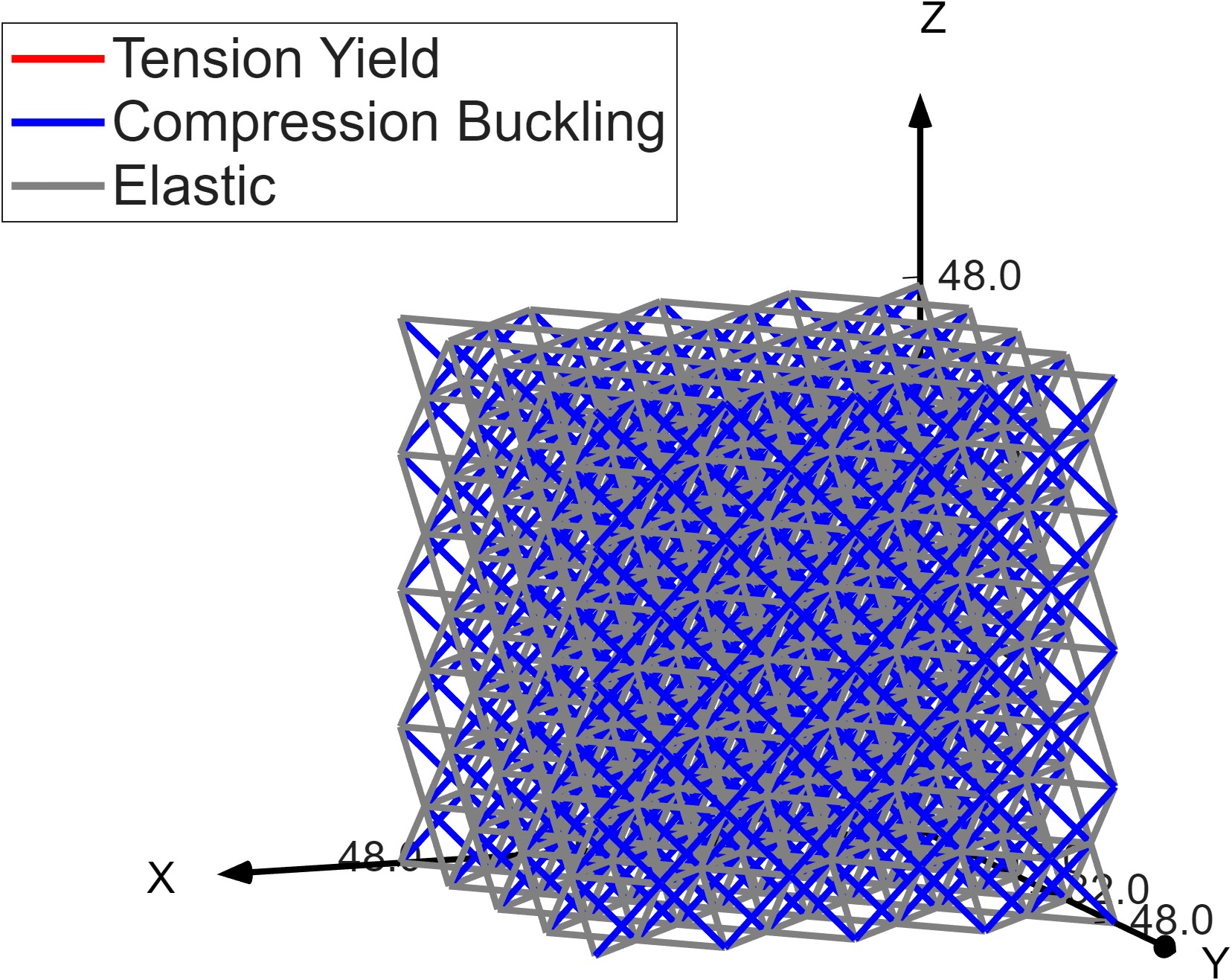} &
\includegraphics[width=0.31\textwidth]{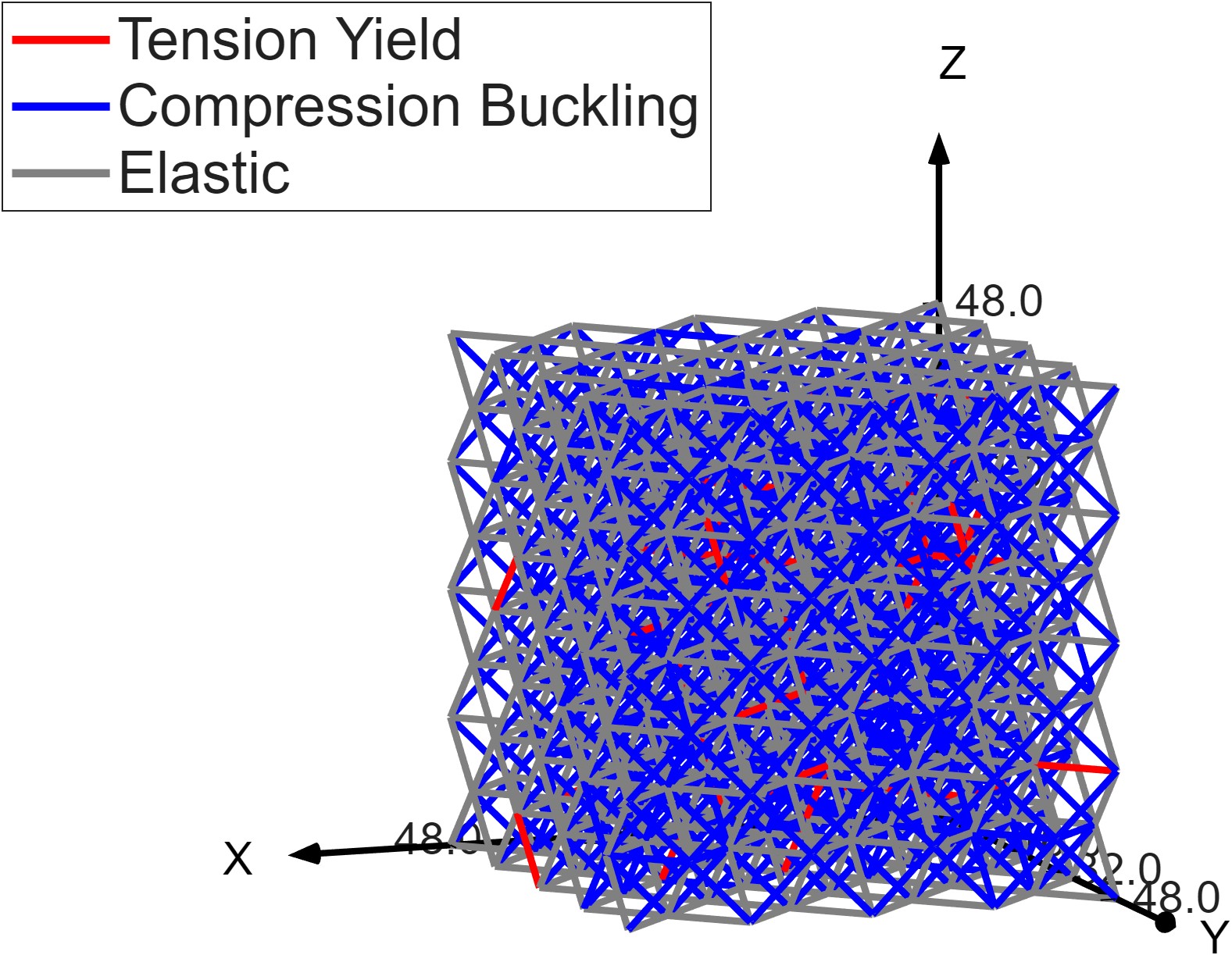} \\

(c) FEA Failure &
(d) LA Failure \\
\end{tabular}

\caption{Comparison of stress and failure fields predicted by the FEA-LA model for the \(4\times4\times4\) octet-truss lattice under biaxial compression: (a) FEA stress field, (b) LA stress field, (c) FEA failure field, and (d) LA failure field.}
\label{fig:biaxial_stress_failure_4x4x4}
\end{figure}

\begin{figure}[htbp]
\centering

\begin{tabular}{cc}
\includegraphics[width=0.31\textwidth]{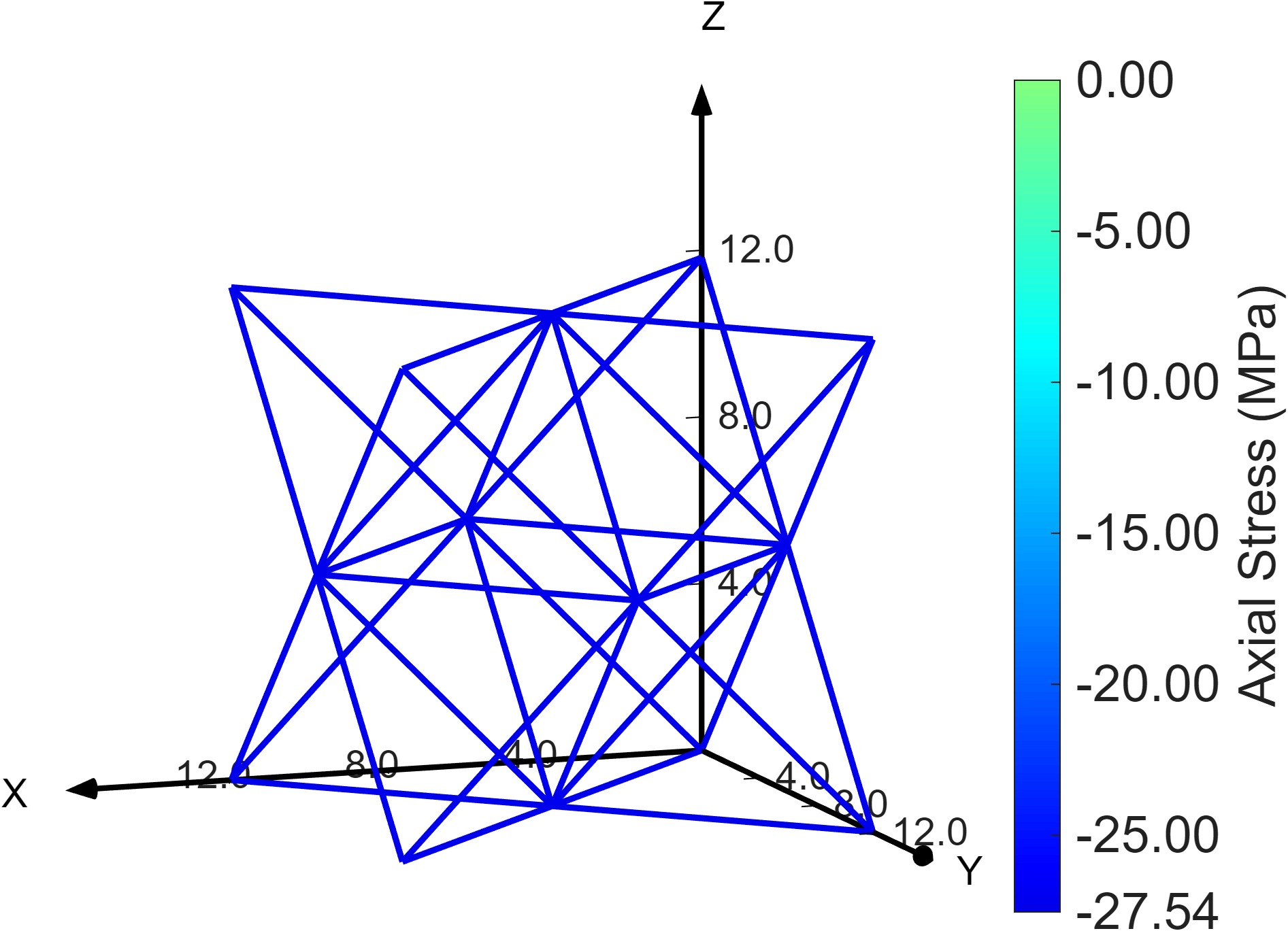} &
\includegraphics[width=0.31\textwidth]{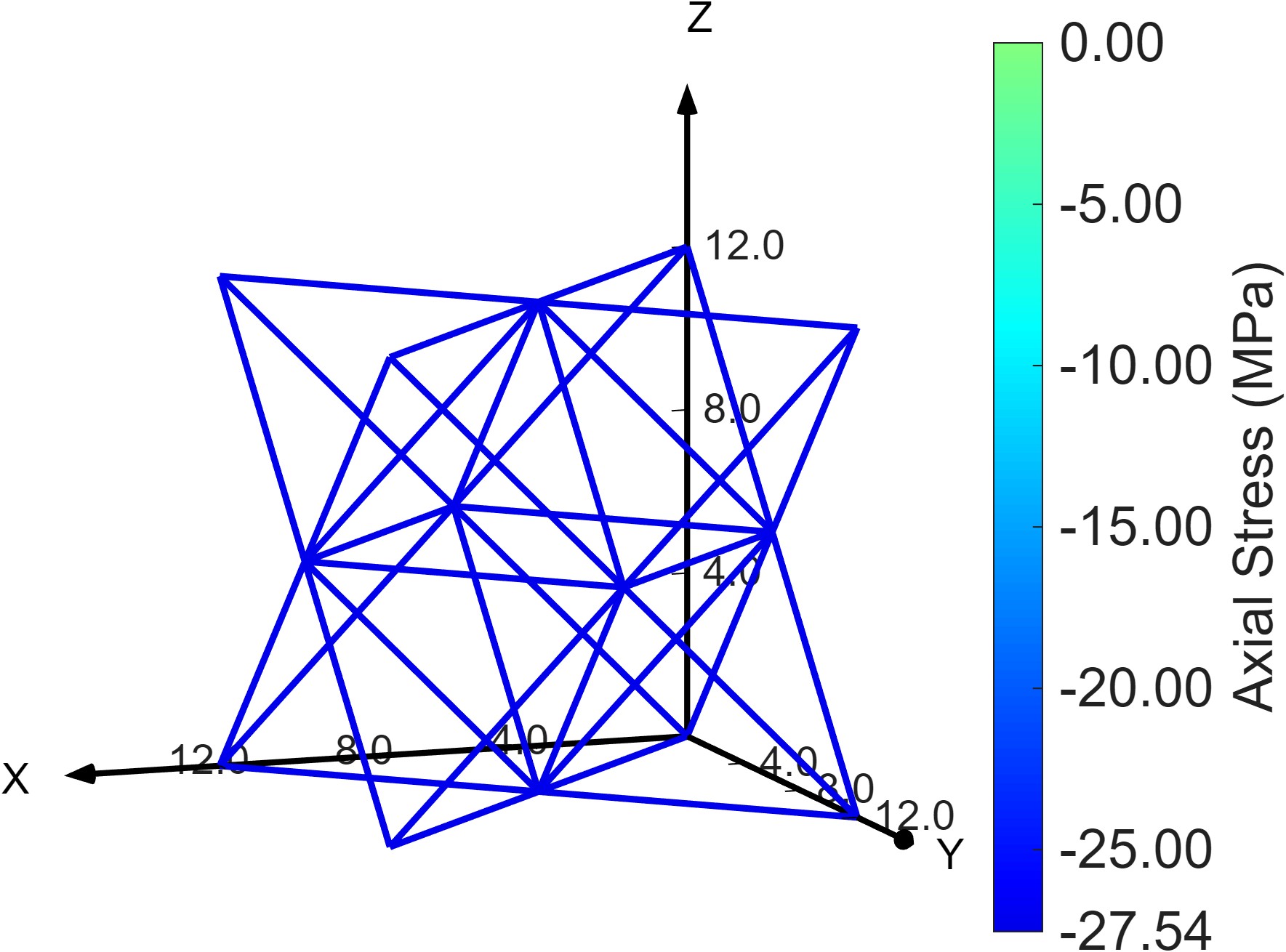} \\

(a) FEA Stress &
(b) LA Stress \\[1em]

\includegraphics[width=0.31\textwidth]{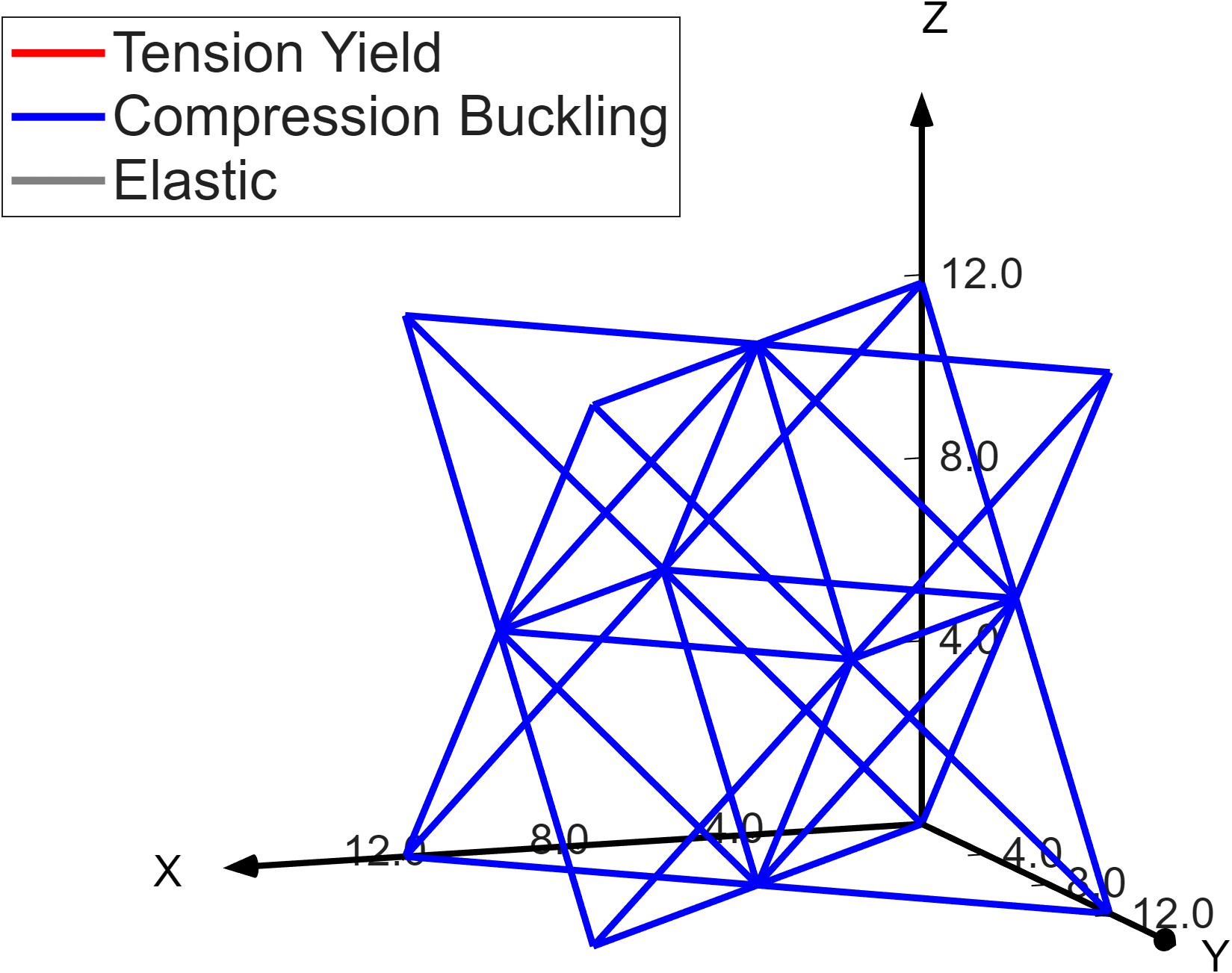} &
\includegraphics[width=0.31\textwidth]{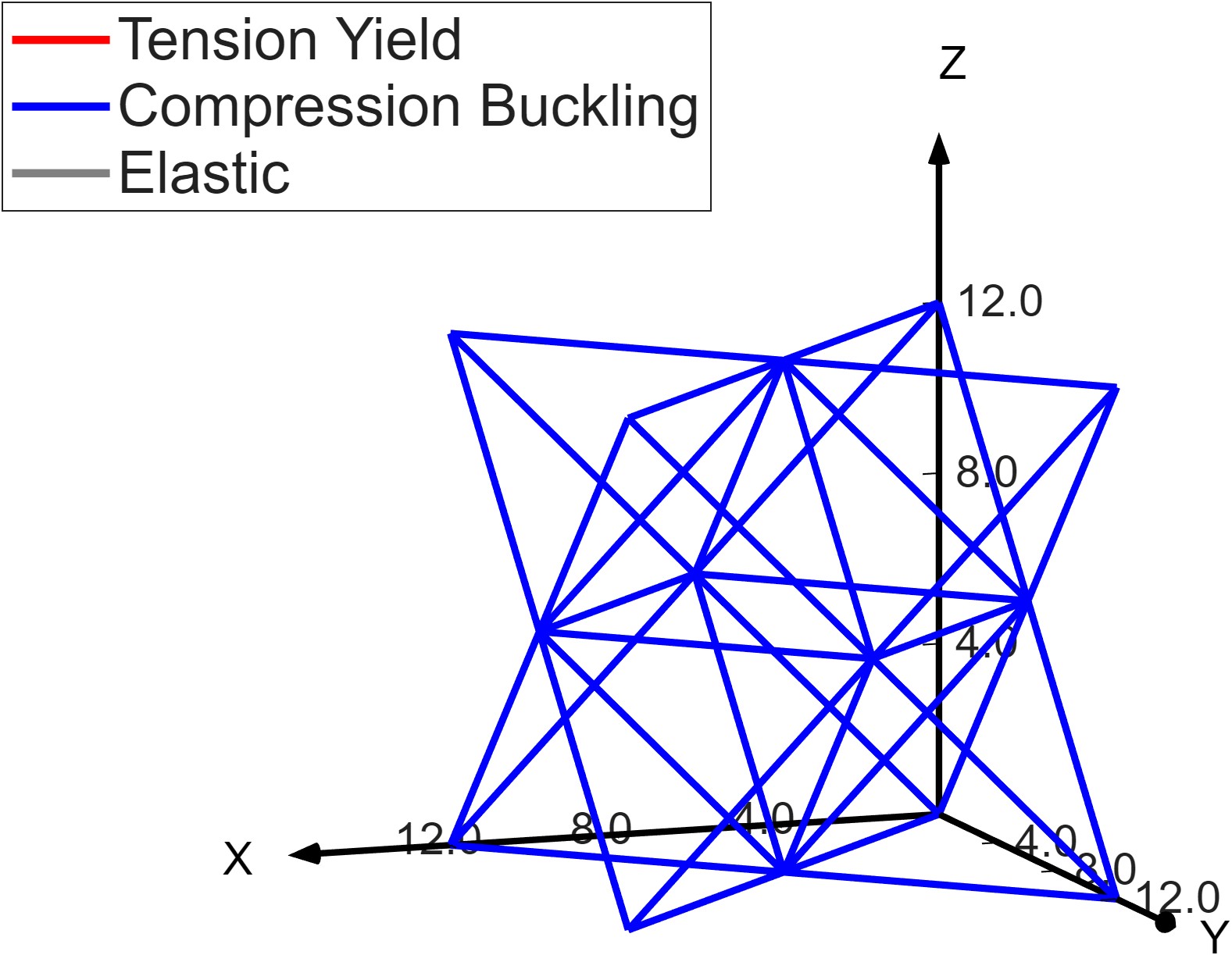} \\

(c) FEA Failure &
(d) LA Failure \\
\end{tabular}

\caption{Comparison of stress and failure fields predicted by the FEA-LA model for the \(1\times1\times1\) octet-truss lattice under triaxial compression: (a) FEA stress field, (b) LA stress field, (c) FEA failure field, and (d) LA failure field.}
\label{fig:triaxial_stress_failure_1x1x1}
\end{figure}

\begin{figure}[htbp]
\centering

\begin{tabular}{cc}
\includegraphics[width=0.31\textwidth]{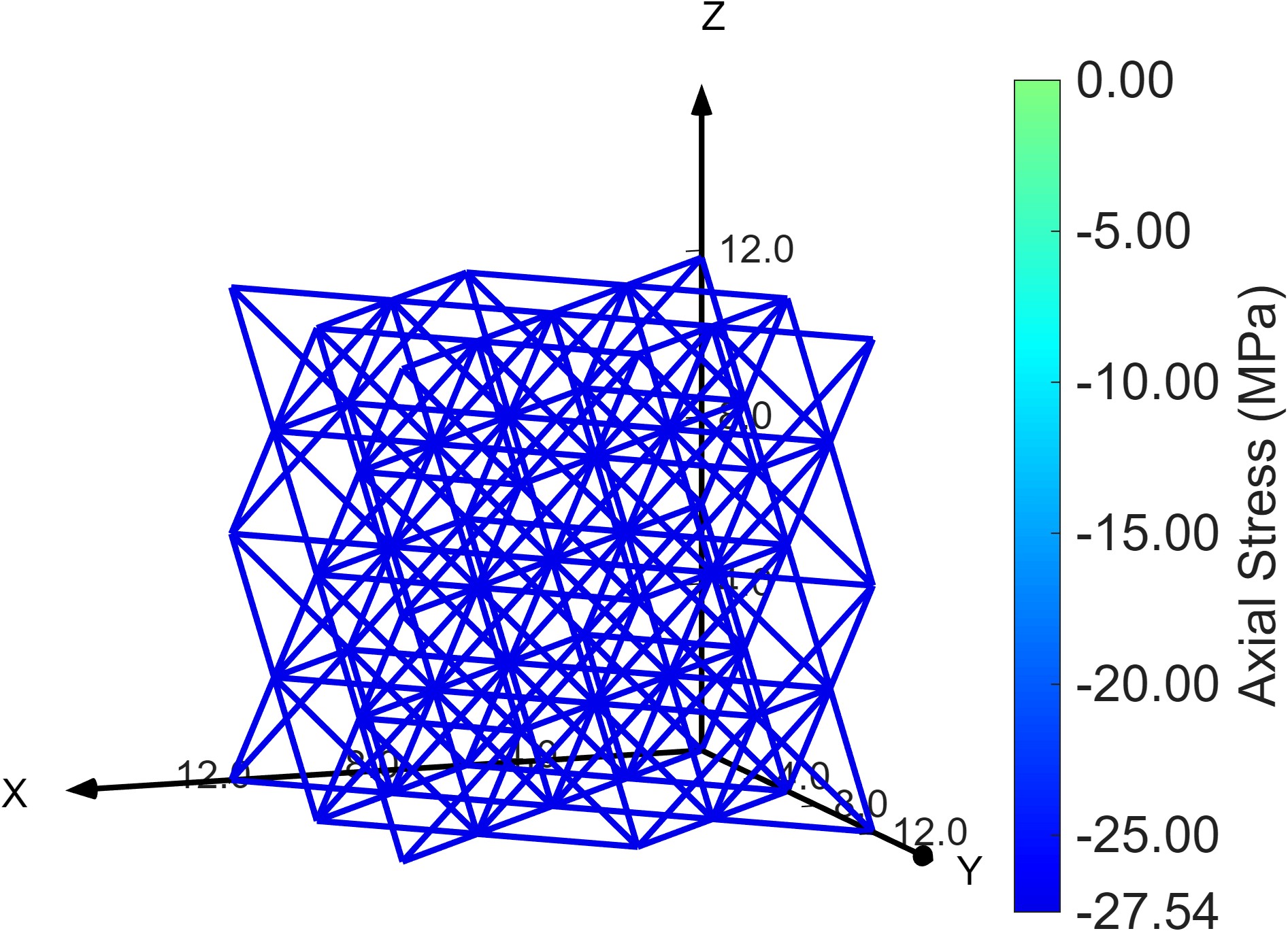} &
\includegraphics[width=0.31\textwidth]{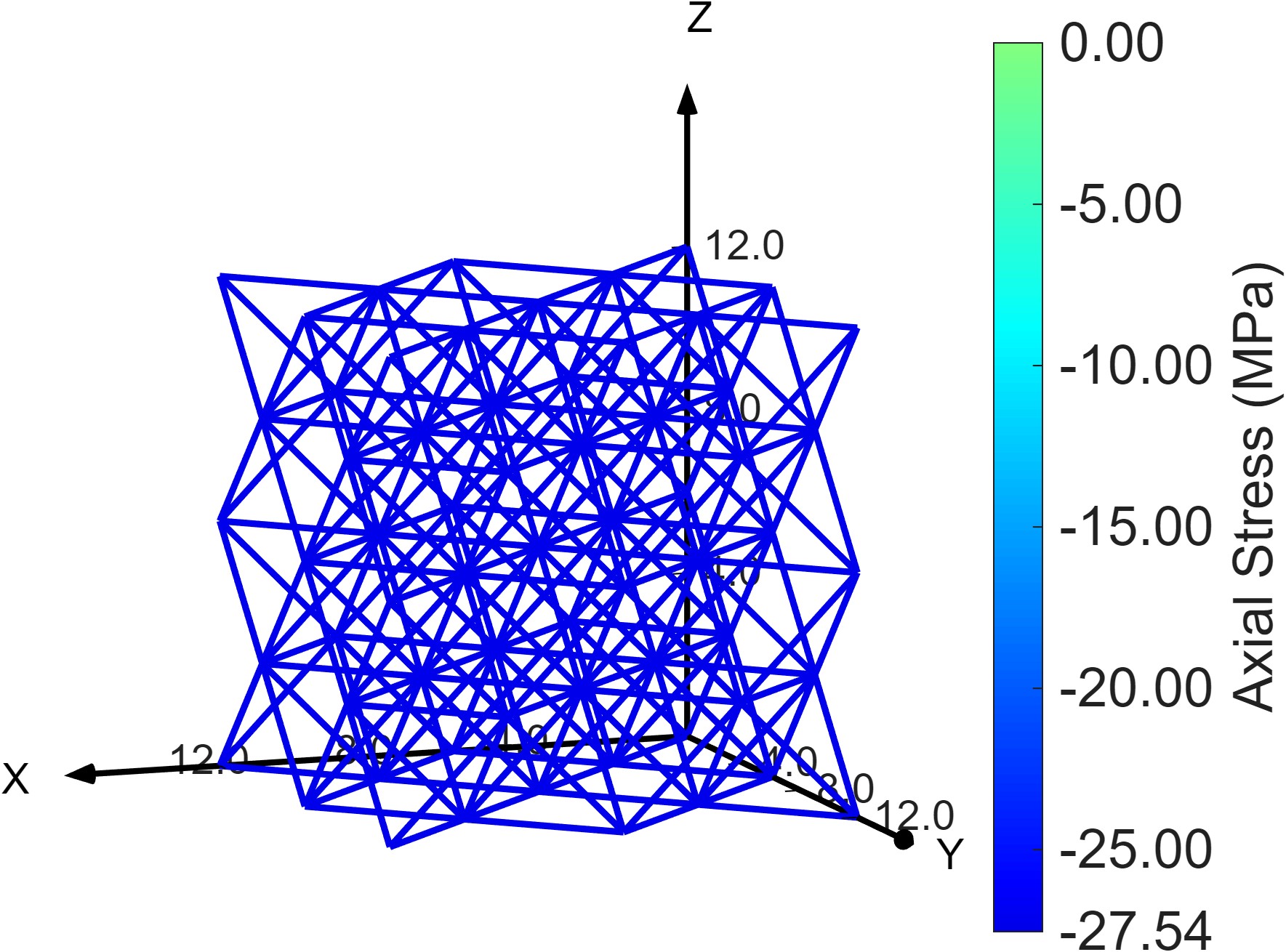} \\

(a) FEA Stress &
(b) LA Stress \\[1em]

\includegraphics[width=0.31\textwidth]{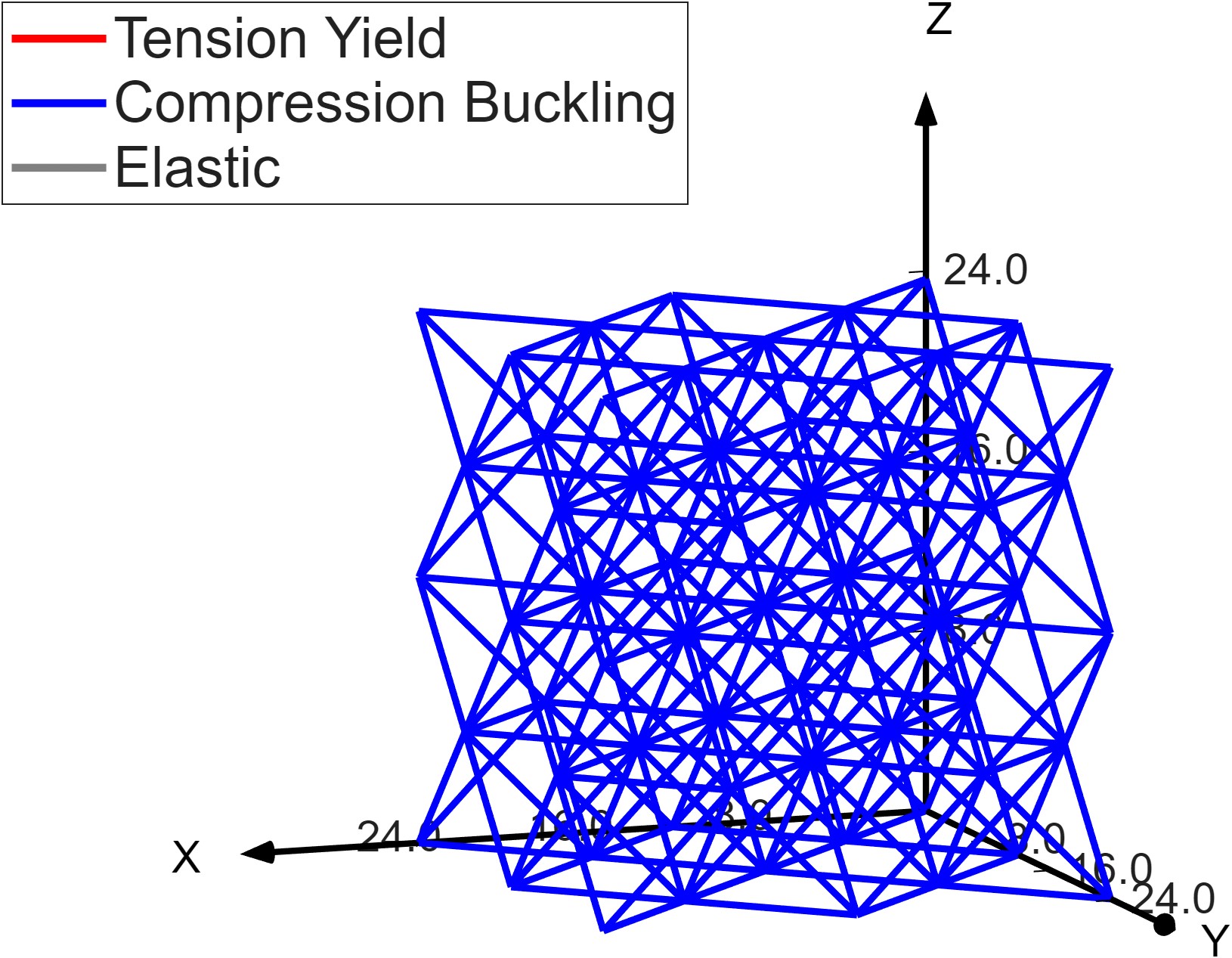} &
\includegraphics[width=0.31\textwidth]{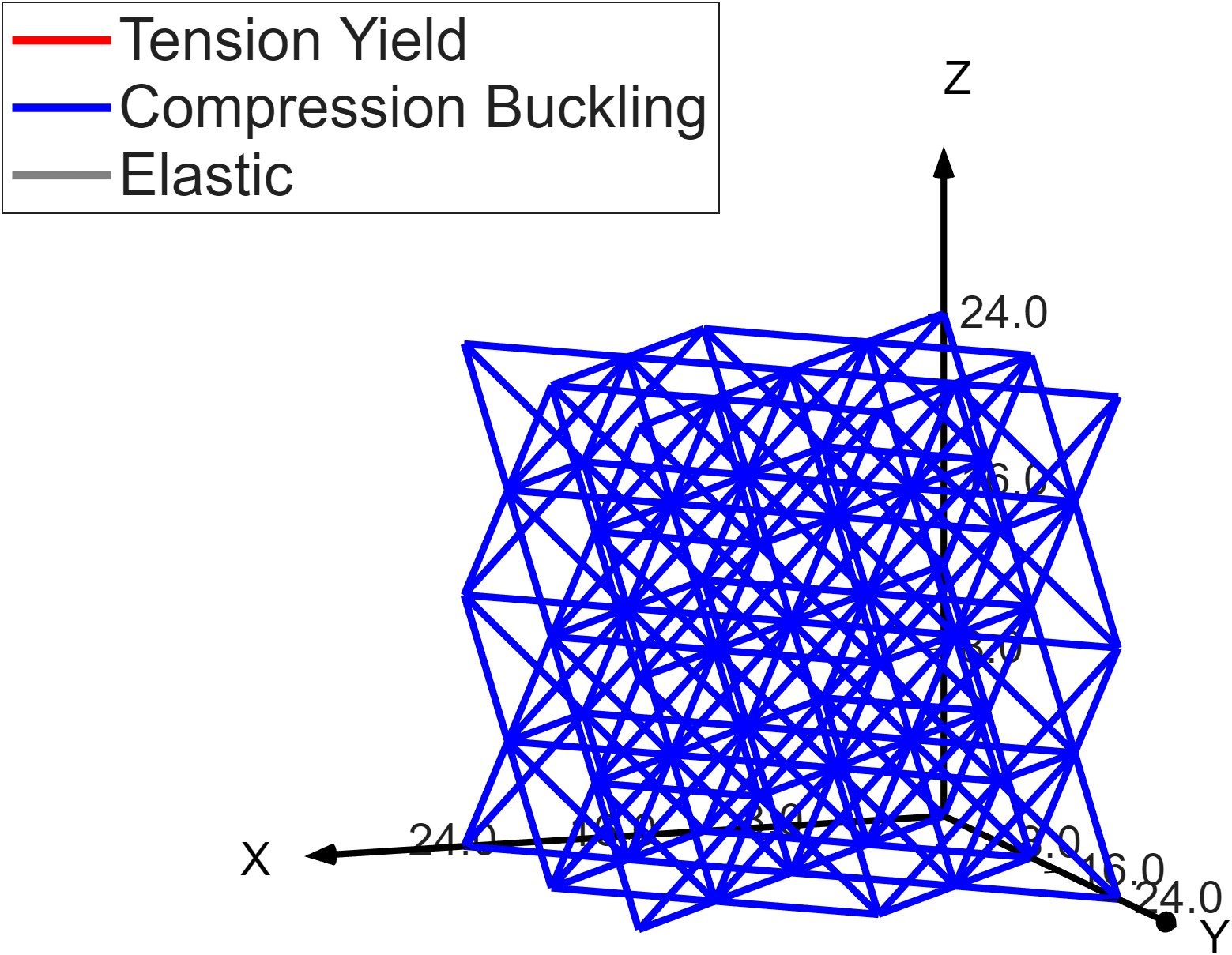} \\

(c) FEA Failure &
(d) LA Failure \\
\end{tabular}

\caption{Comparison of stress and failure fields predicted by the FEA-LA model for the \(2\times2\times2\) octet-truss lattice under triaxial compression: (a) FEA stress field, (b) LA stress field, (c) FEA failure field, and (d) LA failure field.}
\label{fig:triaxial_stress_failure_2x2x2}
\end{figure}

\begin{figure}[htbp]
\centering

\begin{tabular}{cc}
\includegraphics[width=0.31\textwidth]{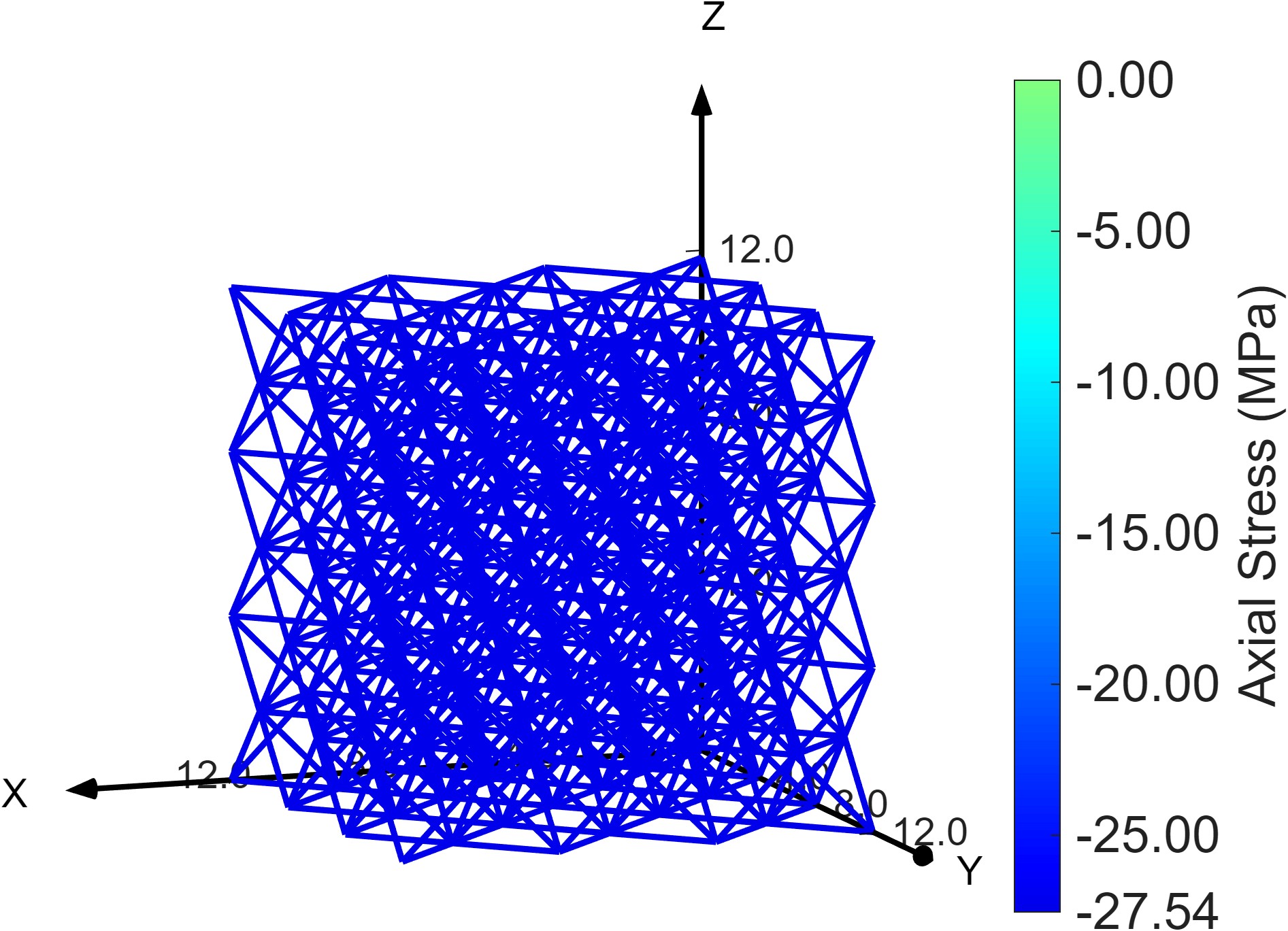} &
\includegraphics[width=0.31\textwidth]{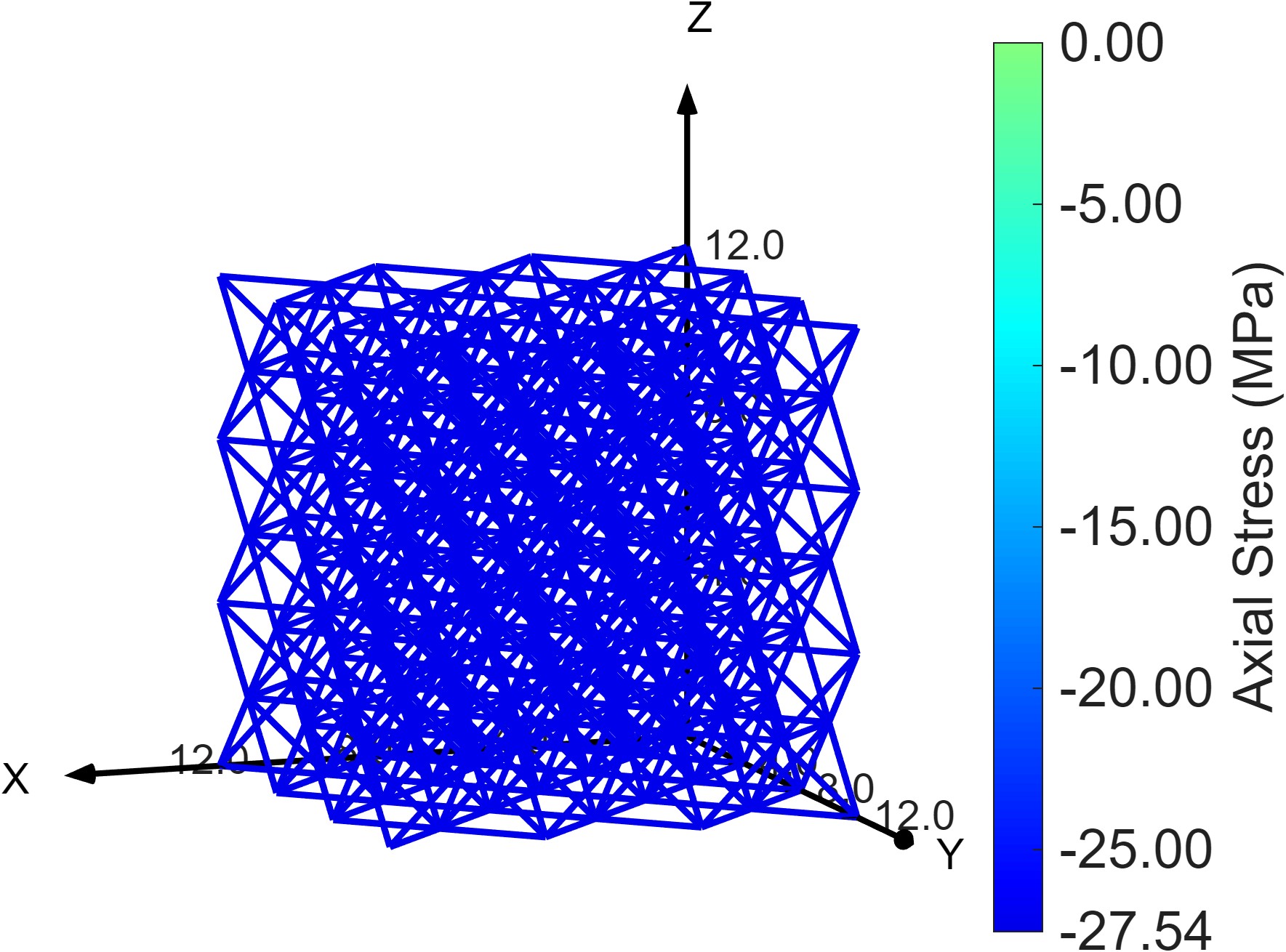} \\

(a) FEA Stress &
(b) LA Stress \\[1em]

\includegraphics[width=0.31\textwidth]{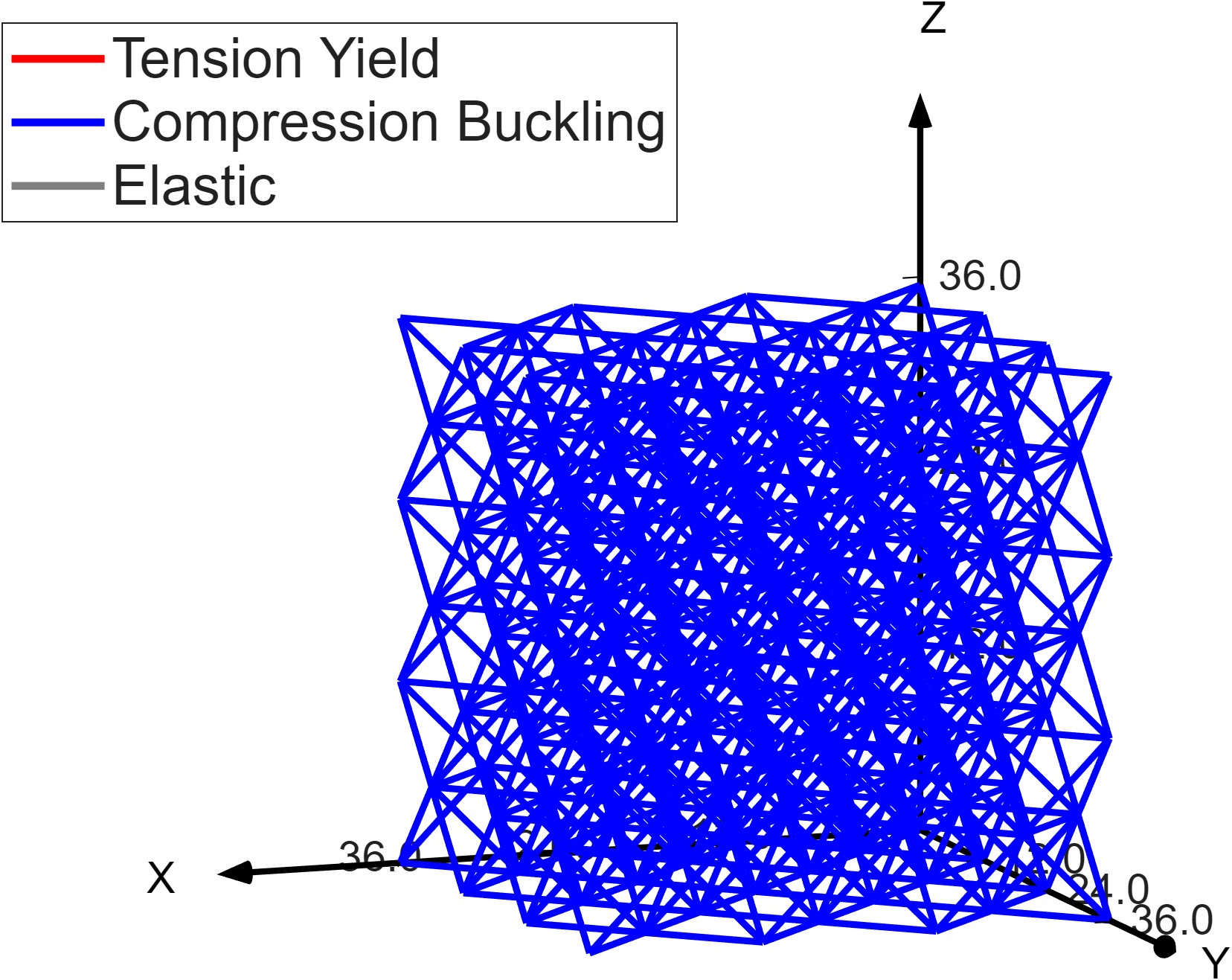} &
\includegraphics[width=0.31\textwidth]{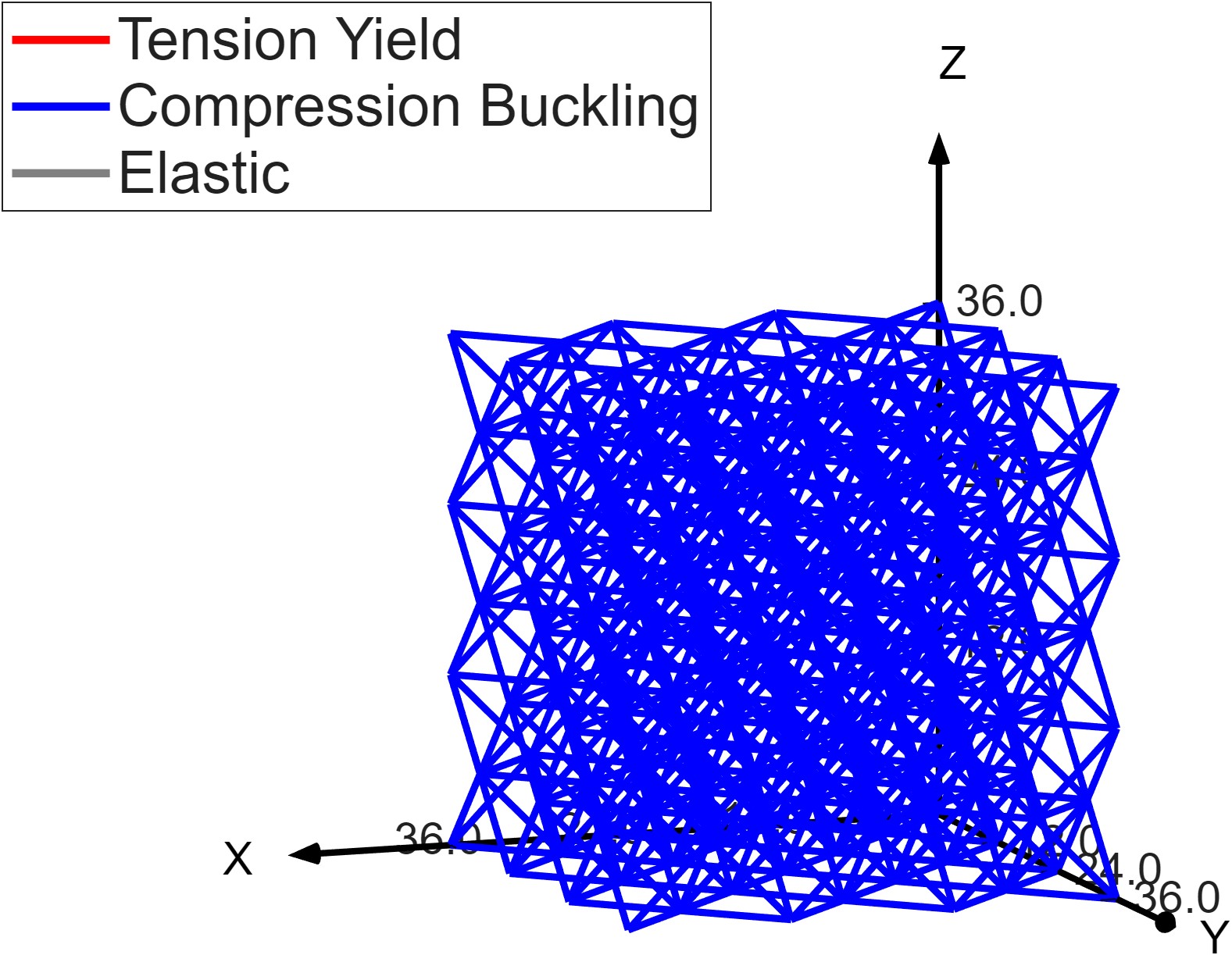} \\

(c) FEA Failure &
(d) LA Failure \\
\end{tabular}

\caption{Comparison of stress and failure fields predicted by the FEA-LA model for the \(3\times3\times3\) octet-truss lattice under triaxial compression: (a) FEA stress field, (b) LA stress field, (c) FEA failure field, and (d) LA failure field.}
\label{fig:triaxial_stress_failure_3x3x3}
\end{figure}

\begin{figure}[htbp]
\centering

\begin{tabular}{cc}
\includegraphics[width=0.31\textwidth]{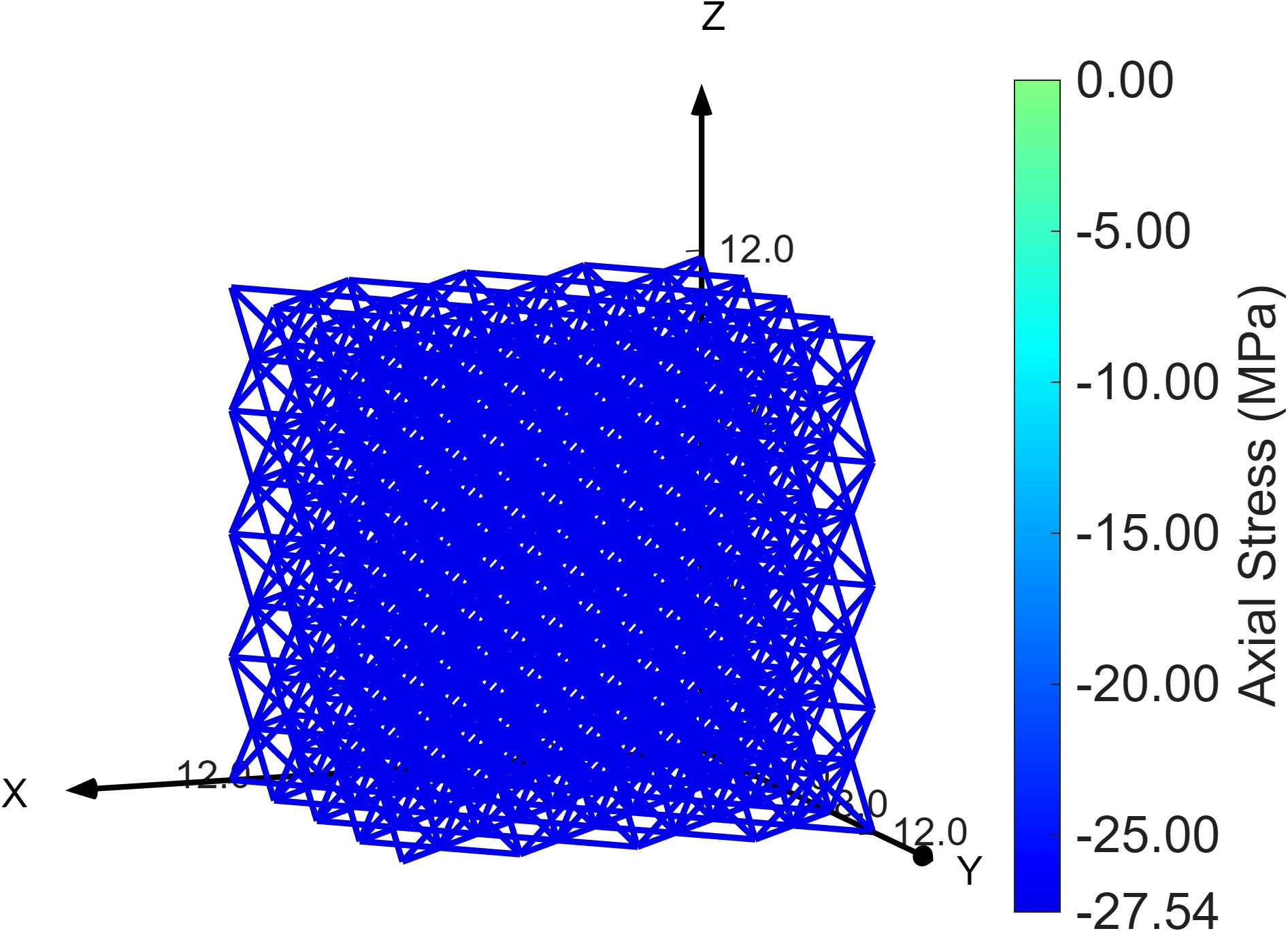} &
\includegraphics[width=0.31\textwidth]{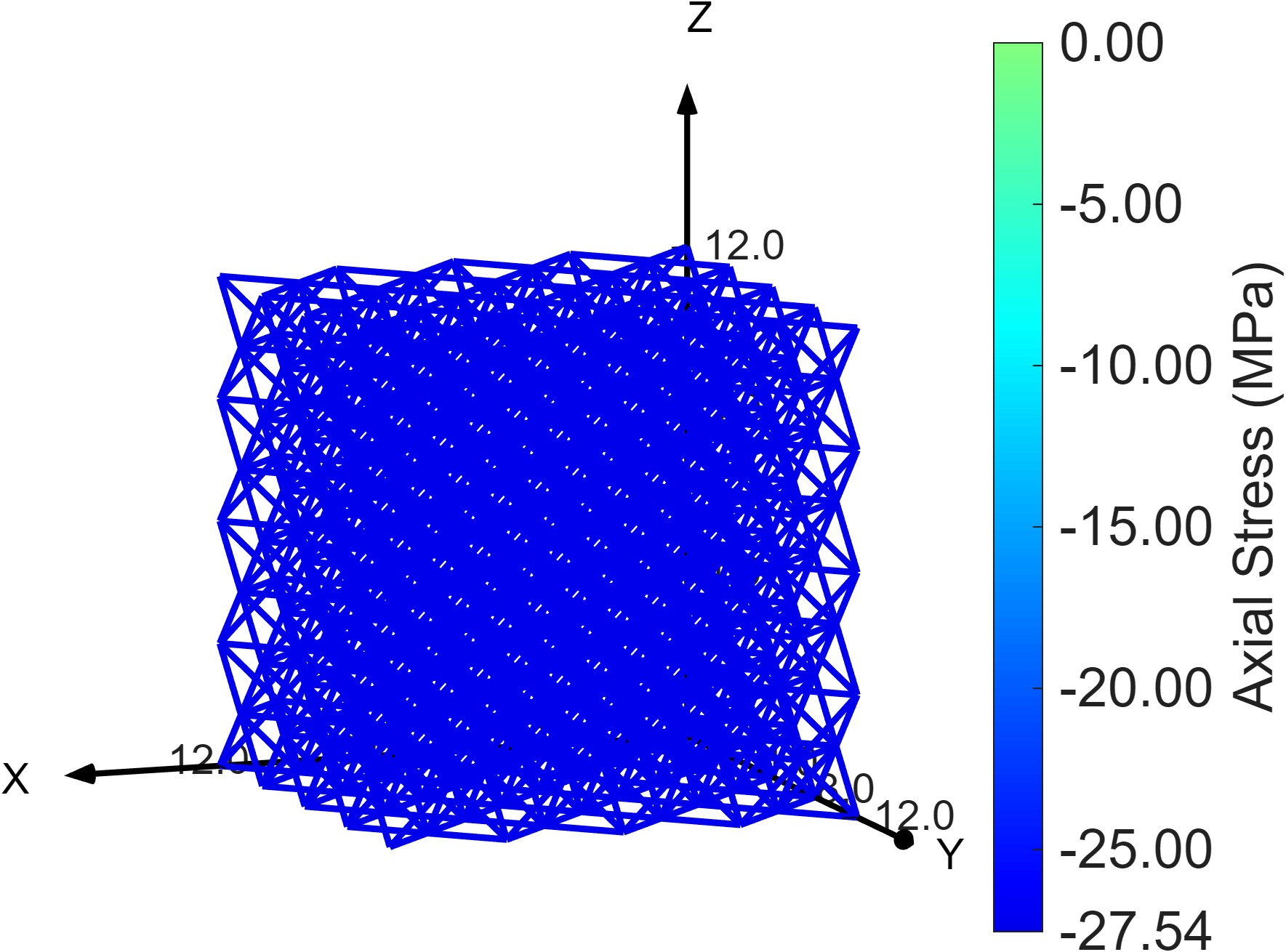} \\

(a) FEA Stress &
(b) LA Stress \\[1em]

\includegraphics[width=0.31\textwidth]{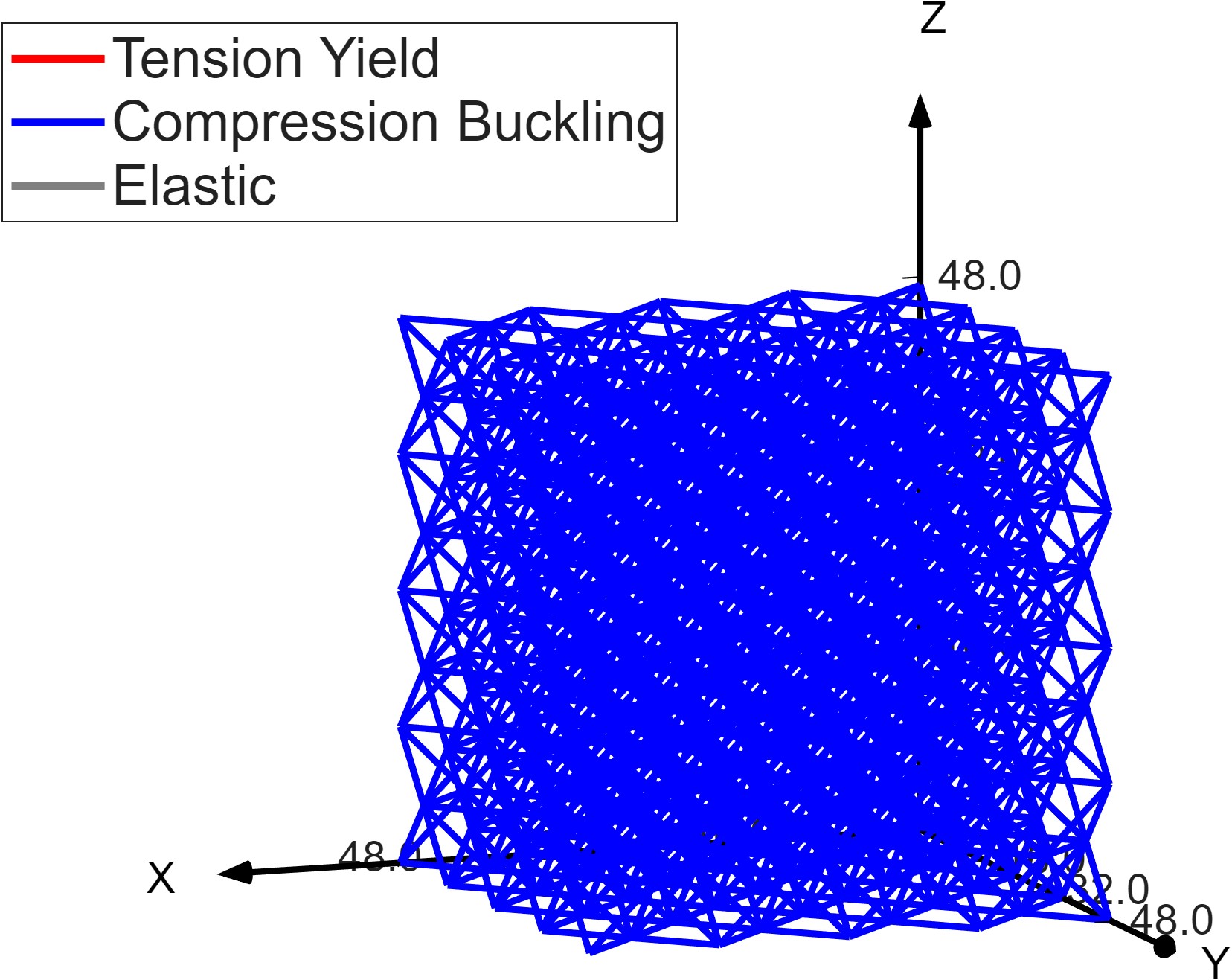} &
\includegraphics[width=0.31\textwidth]{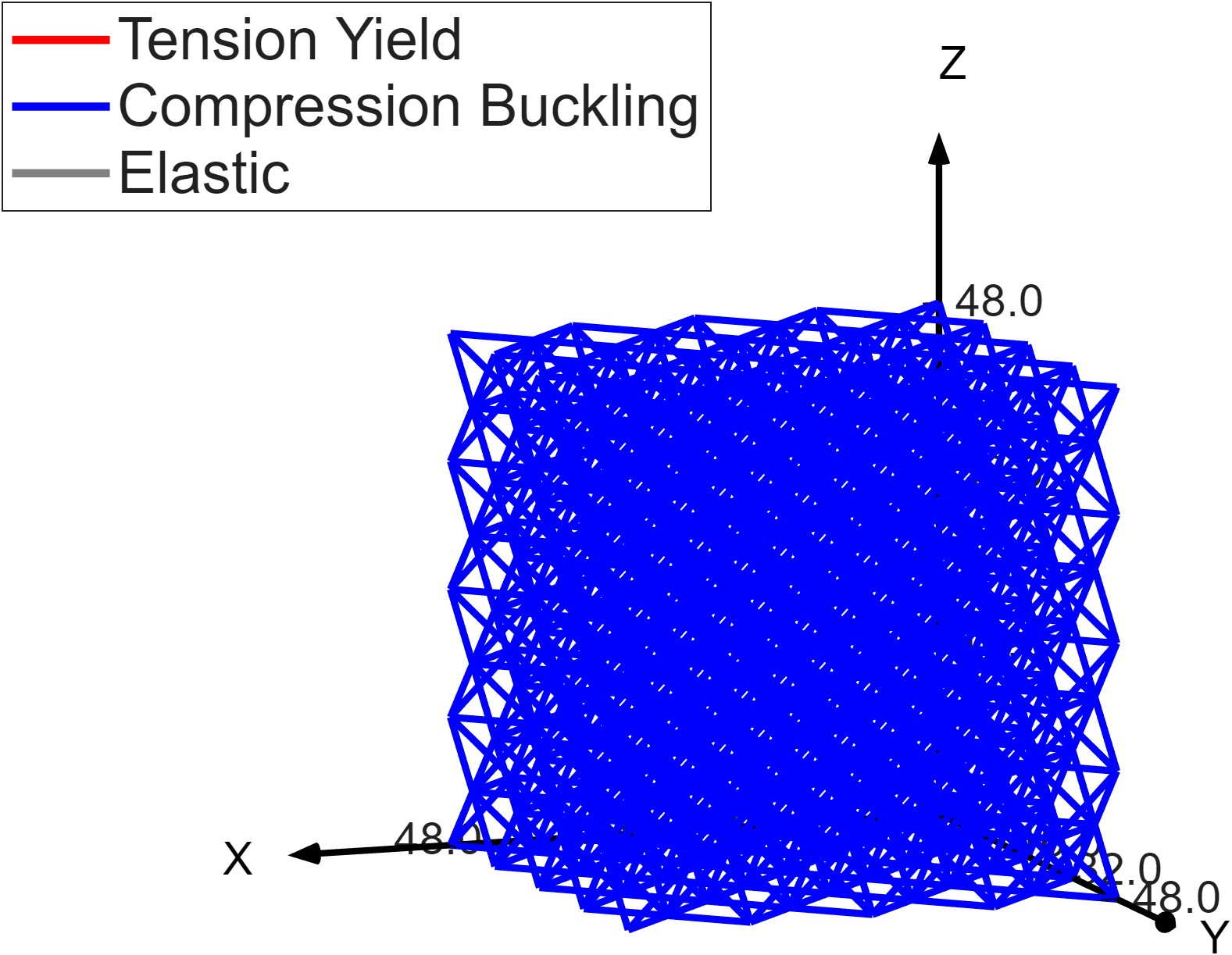} \\

(c) FEA Failure &
(d) LA Failure \\
\end{tabular}

\caption{Comparison of stress and failure fields predicted by the FEA-LA model for the \(4\times4\times4\) octet-truss lattice under triaxial compression: (a) FEA stress field, (b) LA stress field, (c) FEA failure field, and (d) LA failure field.}
\label{fig:triaxial_stress_failure_4x4x4}
\end{figure}

This appendix presents the stress and failure fields predicted by the FEA and LA models for the \(1\times1\times1\) through \(4\times4\times4\) octet-truss lattices under uniaxial, biaxial, and triaxial compression (Figs.~\ref{fig:uniaxial_stress_failure_1x1x1}-\ref{fig:triaxial_stress_failure_4x4x4}), complementing the \(5\times5\times5\) results discussed in the main text. Under uniaxial compression, the difference between the FEA first-member-failure state and the LA collapse state generally becomes more pronounced as the lattice size increases, indicating increased load redistribution prior to global collapse. Under biaxial compression, the FEA and LA failure fields are more similar, although the LA model still predicts additional redistribution and a larger number of failed struts. Under triaxial compression, the FEA and LA stress and failure fields are nearly identical across all lattice sizes, with failure dominated by compressive buckling throughout the lattice. Overall, the results in this appendix further illustrate how the extent of load redistribution depends on both lattice size and loading condition.



\FloatBarrier

\end{document}